%% file: lecture_notes_db.tex
\documentclass[11pt,a4paper]{article}

\input{preamble.tex}

\usepackage{graphicx}
\usepackage{tikz}

\AddToHookNext{shipout/background}{%
    \begin{tikzpicture}[remember picture,overlay]
        \node[anchor=south east,
        inner sep=1,
        opacity=0.5]
        at 
        ([xshift=75mm,
        yshift=-30mm]
        current page.south east)
        {\includegraphics[width=16cm]{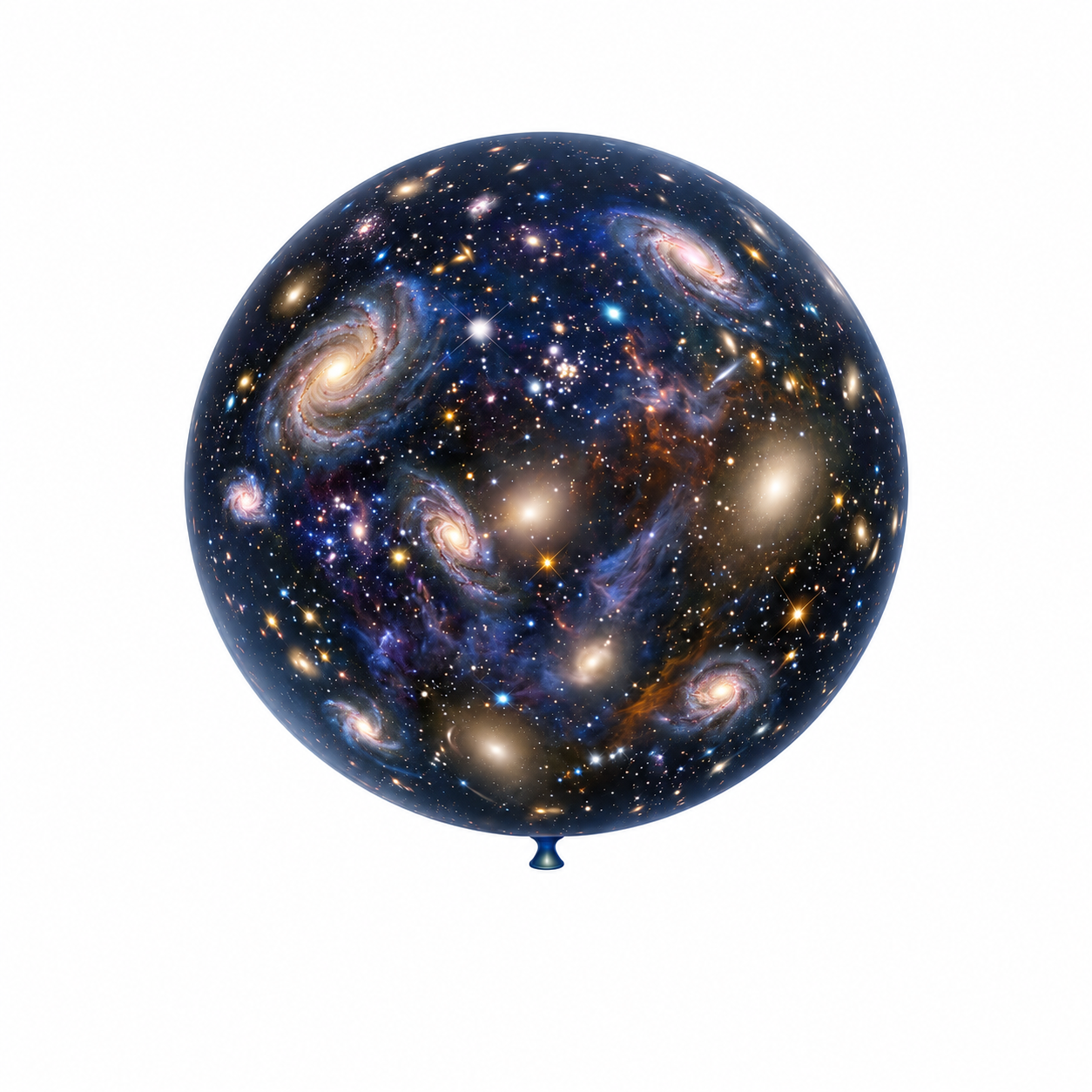}};
    \end{tikzpicture}%
}

\title{An Invitation to Dark Bubble Cosmology:\\[.5ex] \flushright{\Large Dark Energy, Braneworlds, and the Swampland}}

\author[1]{Ivano Basile,}
\emailAdd{ibasile@mpp.mpg.de}

\author[2,3]{Alessandro Borys,}
\emailAdd{alessandro.borys@dfa.unict.it}

\author[4]{Joaquin Masias,}
\emailAdd{jmasias@mpp.mpg.de}

\author[5,6]{Benjamin Muntz,}
\emailAdd{benjamin.muntz@nottingham.ac.uk}

\author[7]{and Daniel~Panizo}
\emailAdd{panizofisico@gmail.com}

\affiliation[1]{INFN sezione di Torino, Via Pietro Giuria 1, 10125 Torino, Italy}

\affiliation[2]{Department of Physics, University of Catania, 
Via Santa Sofia 64, 1-95125 Catania, Italy}

\affiliation[3]{INFN-Sezione di Catania, 
Via Santa Sofia 64, 1-95123 Catania, Italy}

\affiliation[4]{Max-Planck-Institut für Physik (Werner-Heisenberg-Institut), Boltzmannstraße 8, 85748 Garching, Germany}

\affiliation[5]{Nottingham Centre of Gravity, University of Nottingham, University Park, Nottingham NG7 2RD, United Kingdom}
\affiliation[6]{School of Physics and Astronomy, University of Nottingham, University Park, Nottingham NG7 2RD, United Kingdom}
\affiliation[7]{Department of Physics \& Astronomy, Kyoto University, Kyoto 606-8502, Japan}

\abstract{The Dark Bubble model proposes that a four-dimensional cosmology with a positive cosmological constant can emerge on an expanding brane mediating a transition between two metastable anti-de Sitter vacua. Motivated by the Swampland program, this novel braneworld construction offers an alternative route to realizing lower-dimensional cosmologies within string theory. This review serves as a self-contained pedagogical introduction to the Dark Bubble model, surveying the progress made since its inception in 2018, and discusses outstanding open questions.
}

\begin{document}

\maketitle

\newpage

\input{contents/1_invitation.tex}
\input{contents/2_introduction.tex}
\input{contents/3_foundations.tex}
\input{contents/4_basic_db.tex}
\input{contents/5_gravity_strings.tex}

\input{contents/6_decoration.tex}
\input{contents/7_stringy_embedding.tex}

\input{contents/8_challenges.tex}

\input{contents/9_conclusions.tex}

\section*{Acknowledgement}
The authors would like to thank A. Padilla, V. Van Hemelryck and T. Van Riet for their useful suggestions and comments on this draft, as well as U. Danielsson and S. Giri for stimulating discussions.  The work of AB is supported by Regione Sicilia, Avviso 15/2024 (PR FSE+ 2021-2027). Moreover, AB would like to thank the II Institute for Theoretical Physics of the University of Hamburg for hospitality during the final part of this project. The work of D.P. was partially supported by JSPS KAKENHI Grant-in-Aid for Scientific Research (No. 24KF0232). D.P. would also like to thank \textit{all} collaborators and colleagues with whom he has had the pleasure of blowing bubbles\footnote{He is leaving academia riding one of those bubbles.}.

\newpage

\appendix

\input{contents/appendix_material/app_useful_formulae.tex}

\small

\bibliographystyle{JHEP}
\bibliography{DarkBubble}

\end{document}

%% file: preamble.tex
\usepackage[utf8]{inputenc}
\usepackage{uniinput}
\usepackage{jheppubmod}

\usepackage{amsmath}
\usepackage{cancel}
\usepackage{bigints}
\usepackage{tikz-cd}
\usepackage{physics}
\usepackage{tikz}
\usetikzlibrary{shadings}
\usepackage{tensor}

\usepackage{booktabs}
\usepackage{tabularx}
\usepackage{multirow}
\usepackage{enumitem}
\usepackage{rotating}
\usepackage{adjustbox}

\usepackage{graphicx}
\usepackage{svg}
\usepackage{svgcolor}
\usepackage{float}
\usepackage{subcaption}
\usepackage{pdfpages}
\usepackage{diagbox}
\usepackage{hyperref}
\usepackage{xcolor}
\usepackage[table]{xcolor}
\usepackage{listings}
\usepackage{soul}
\usepackage{comment}
\usepackage[skip=5pt plus1pt, indent=12pt]{parskip}
\usepackage[stable, hang, flushmargin]{footmisc}
\usepackage[most]{tcolorbox}

\usepackage{cite}
\usepackage{poetry}
\usepackage{epigraph}

\definecolor{paper_Blue}{RGB}{0,70,160}
\definecolor{paper_Teal}{RGB}{28,138,170}
\definecolor{paper_Purple}{RGB}{100,50,135}
\definecolor{paper_Orange}{RGB}{210,110,30}
\definecolor{paper_Grey}{RGB}{90,90,90}
\definecolor{paper_Pink}{RGB}{190,82,130}
\definecolor{paper_Black}{RGB}{20,20,20}

\hypersetup{
    colorlinks=true,
    linkcolor=paper_Purple,
    citecolor=paper_Purple,
    filecolor=paper_Purple,
    urlcolor=paper_Purple,
}
\definecolor{tablePurple}{RGB}{100,50,135}
\definecolor{tableBlue}{RGB}{28,138,166}
\definecolor{tableText}{RGB}{34,34,34}
\renewcommand{\d}{\mathrm{d}}
\newcommand{\dpar}[0]{\text{d}}
\newcommand{\bea}{\begin{eqnarray}}
\newcommand{\eea}{\end{eqnarray}}
\newcommand{\be}{\begin{equation}}
\newcommand{\ee}{\end{equation}}

\newcommand{\T}{\mathfrak{T}}
\newcommand{\R}{\mathfrak{R}}

\newcommand{\circled}[2][black]{%
\tikz[baseline=(char.base)]{
\node[shape=circle,draw=#1,thick,inner sep=2pt] (char) {#2};
}}

\usepackage[most]{tcolorbox}

\tcbset{discussion display/.style={
    before upper={%
    \setlength{\abovedisplayskip}{0pt}%
    \setlength{\abovedisplayshortskip}{0pt}%
    \noindent
  }
}}

\newtcolorbox{discussionbox}[1][]{
  enhanced,
  colback=paper_Blue!20!white,
  colframe=black,
  colupper=black,
  boxrule=1.1pt,
  arc=3.5mm,
  boxsep=0pt,
  left=8pt, right=8pt,
  top=8pt, bottom=8pt,
  underlay={%
    \begin{tcbclipinterior}
      \path[fill=white,shift={(interior.south west)}]
        (0.5mm,7.5mm) -- (0.5mm,3.5mm)
        arc[start angle=180,end angle=270,radius=3mm]
        -- (15mm,0.5mm)
        .. controls (11mm,0.5mm) and (7.4mm,1.5mm) .. (3.5mm,1.5mm)
        .. controls (1.35mm,1.5mm) and (0.5mm,4.2mm)
        .. (0.5mm,7.5mm) -- cycle;
    \end{tcbclipinterior}%
  },
  #1
}

\pgfdeclareradialshading{bubblefill}{\pgfpoint{1.0cm}{0.8cm}}{
  color(0cm)=(gray!10!white);
   color(0.3cm)=(paper_Purple!15!white);
  color(1cm)=(paper_Purple!30!black!80!);
  color(1.1cm)=(black!20!white);
  color(1.3cm)=(black!15!paper_Purple)
}

%% file: contents/1_invitation.tex
\section{Learning Outcomes}

\newcommand{\outcomesfoundations}{
\begin{itemize}
    \item What are CdL and BT instantons? How do they describe vacuum decay?
    \item What is the non-SUSY AdS conjecture and why is it crucial for the Dark Bubble?
  \item Hypersurfaces, geometry and junction conditions
\end{itemize}}
\newcommand{\outcomesdarkenergy}{
\begin{itemize}
    \item What is the simplest cosmology induced on a bubble?
    \item What determines the cosmological constant on the bubble? 
\end{itemize}
}

\newcommand{\outcomesgravity}{
\begin{itemize}
    \item How does an observer living on the bubble experience \emph{gravity}?
    \item How do Gauss-Codazzi equations induce the gravity on the bubble? 
    \item How can matter on the brane be interpreted as strings attached to the bubble?
\end{itemize}
}
\newcommand{\outcomesdecorating}{
\begin{itemize}
    \item Great, now we have gravity sorted out. What about the rest of the bubble world?
    \item Backreaction, backreaction, backreaction: why adding matter to the bubble requires computing its bulk backreaction.
    \item How to include dust, radiation, EM and gravitational waves on the bubble.
\end{itemize}
}
\newcommand{\outcomesstringy}{
\begin{itemize}
    \item Two different embeddings of the Dark Bubble in string theory, which break SUSY using two distinct mechanisms.
    \item What role do string corrections play in the bubble dynamics?
    \item What phenomenological conclusions follow from these constructions?
\end{itemize}
}
\newcommand{\outcomeschallenges}{
\begin{itemize}
    \item How does the Dark Bubble differ from earlier braneworld models?
    \item What remains to be understood about boundary conditions, non-abelian fields and the relation to Swampland conjectures?
\end{itemize}
}
\newcommand{\conclusions}{
\begin{itemize}
    \item Summary, challenges of the Dark Bubble and new perspectives
    \item Future directions to explore.
    \end{itemize}}

\newcommand{\intro}{
\begin{itemize}
        \item Why should you care about braneworld models? 
        \item Motivations and general features of the Dark Bubble.
    \end{itemize}}
\begin{description}
\item[Introduction] \hspace{10cm}
    \intro 
    
\item[The World on a Brane] \hspace{10cm}
    \outcomesfoundations 
    \item[Dark Energy on an Expanding Bubble]\hspace{10cm}
    \outcomesdarkenergy 
    
    \item[The Dark Bubble's Gravity]\hspace{10cm}
   \outcomesgravity
    \item[Decorating the Induced Expanding Cosmos] \hspace{10cm}
    \outcomesdecorating
    \item[Stringy Embeddings of the Dark Bubble \& Phenomenology]\hspace{10cm}
    \outcomesstringy
    \item[Legacy Braneworlds Comparison \& Dark Bubble's Challenges] \hspace{10cm}
    \outcomeschallenges

\item[Outlook]\hspace{10cm}

    \conclusions
\end{description}

\newpage

%% file: contents/2_introduction.tex
\section{Introduction}
\label{sec: Introduction}
\begin{tcolorbox}
    \intro
\end{tcolorbox}

There is strong observational evidence that our universe is currently experiencing an epoch of accelerated expansion \cite{Planck:2018vyg} and the currently unknown source for this acceleration is generally dubbed dark energy. The simplest option to describe dark energy has long been considered to be including a positive cosmological constant, known as the $\Lambda\mathrm{CDM}$ model. Alternatives with dynamical dark energy, for example scalar driven quintessence, have also seen renewed attention in light of recent results that may prefer departures from a pure cosmological constant \cite{DESI:2025zgx}. While phenomenological models have been very successful \cite{Wetterich:1987fm, Ratra:1987rm, Caldwell:1997ii, Chevallier:2000qy, Linder:2002et, Copeland:2006wr, Borys:2026sna}, describing a \textit{fundamental} theory of dark energy has proven to be extremely challenging. Any framework attempting this must address the smallness of the cosmological constant $\Lambda_{cc}\simeq 10^{-120}M_{\mathrm{Pl}}^4$, which is known to be problematic from the perspective of the Standard Model of particle physics, and one of the clearest smoking gun signatures of new physics.

On the other hand, string theory is perhaps the most technically robust framework we have to study fundamental physics, and in particular quantum gravity, having for instance properly accounted for black hole microstates \cite{Strominger:1996sh}. It is then natural to try and describe dark energy within string theory as well, however this is easier said than done. While controlled anti-de Sitter (AdS) vacua are commonplace in string theory, any controlled (quasi-)de Sitter (dS) phases are much harder to construct \cite{Ooguri:2018wrx, Danielsson:2018aa, Berglund:2023aa}, . The standard strategy is to compactify six of the initial ten directions on a Ricci-flat compact manifold down to four dimensions. The resulting EFT is then determined by moduli fields that encode deformations of the internal geometry. One then must balance higher-form fluxes, D$p$-branes, $O$-planes and higher loop terms in order to stabilise the moduli at a positive energy locus \cite{Kachru:2003aw, Balasubramanian:2005zx}. Manifolds with non-vanishing internal curvature have also been used to construct vacua at tree level \cite{Andriot:2019wrs, Andriot:2020wpp}. 

 Flux compactifications in type IIB are among the most mature setups in string theory model building, where, despite many technical advances, constructing consistent vacua remains extremely challenging. Compactification from ten to four dimensions generically results in a plethora of massless scalar fields, which must be stabilised to avoid violating fifth-force constraints. Moduli stabilisation has been a central topic in string phenomenology for decades, yet many proposed constructions (see \cite{Schachner:2025vol,McAllister:2025qwq} for recent candidates) do not explicitly demonstrate the stabilisation of all moduli in a controlled regime \cite{Danielsson:2018aa, Berglund:2023aa}.

Additionally, positive vacuum energy requires supersymmetry breaking, and parametric control is not guaranteed. It is often unclear whether a given dS construction is stable against higher-order corrections, and tachyonic or runaway directions in moduli space are also a recurring issue \cite{Danielsson:2012et, Andriot:2021rdy}. A further difficulty is that the internal manifold is often not parametrically smaller than the four-dimensional curvature radius (AdS or dS radius).\footnote{See \cite{DeWolfe:2005aa} for an early proposal for a static realisation of scale separation, and \cite{Cribiori:2021djm,Farakos:2020phe,Tringas:2023vzn,Tringas:2025bwe,Tringas:2025uyg,VanHemelryck:2025qok,Aparici:2026qme, Arboleya:2026irl} for more recent constructions. An alternative in which scale separation is realised dynamically was discussed in \cite{Andriot:2025cyi}.} The lack of scale separation would then undermine the validity of the four-dimensional EFT at the curvature scale.

Beyond these challenges of constructing controlled vacua, one must resolve the cosmological constant problem, as achieving a sufficiently small positive vacuum energy typically requires extreme fine-tuning \cite{Gordillo-Ruiz:2025xcg}. These difficulties have led to the conjecture that metastable dS vacua may not exist at all in certain limits of string theory \cite{Ooguri:2018wrx, Bedroya:2019snp}.

 The Swampland program \cite{Ooguri:2006in, Palti:2019pca} produced a set of conjectures that aims to distinguish which EFTs admit a UV completion into quantum gravity from those which do not. One way to find wiggle room is to loosen the assumption that our universe is described by a bona fide four-dimensional EFT of gravity. In principle, a theory might provide an accurate four-dimensional description at long distances without originating from a conventional compactification. Braneworld scenarios realise this sort of setup, i.e. our universe may live on a lower-dimensional hypersurface embedded in a higher-dimensional spacetime. In this type of constructions, the effective four-dimensional gravitational dynamics is induced by the bulk together with junction conditions on the brane, and only at the level of the equations of motion. Gravity is then effective in the sense that it emerges from the equations of motion on the brane rather than from a fundamental four-dimensional gravitational action that reproduces Einstein-Hilbert at low energies. Models with large compact extra dimensions \cite{Arkani:1998aa} and warped geometries \cite{Randall:1999aa, Karch:2000ct} have received considerable attention in this context, typically from a bottom-up perspective. 

This review aims to cover a braneworld model in string theory known as the \textbf{Dark Bubble}. Since the original proposal \cite{Banerjee:2018aa, Banerjee:2019fzz}, the framework has been developed in several directions, including the inclusion of matter and radiation on the brane \cite{Danielsson:2022aa, Basile:2023aa}, the embedding into concrete string theory setups \cite{Danielsson:2023alz, Basile:2025lek, Menet:2026mle}, and the study of black holes and other localised objects on the brane \cite{Banerjee:2021aa, Danielsson:2024frw}.  According to Dark Bubble cosmology, our universe is identified with the worldvolume of an expanding codimension-one interface, in a five-dimensional bulk AdS spacetime. The bubble mediates the decay of a metastable non-supersymmetric AdS into a more stable AdS with lower cosmological constant, and the induced geometry on the wall is dS \cite{Danielsson:2023aa} or more generally FLRW \cite{Basile:2025lek} cosmology. 

The Dark Bubble can be singled out among braneworld scenarios, by the fact that its existence is actually supported by the Swampland arguments. The weak gravity conjecture \cite{Arkani-Hamed:2007aa}, applied to the higher-form gauge fields that support a flux AdS vacuum, suggests the existence of a charged brane whose tension is bounded by its charge. In a supersymmetric vacuum that bound can be saturated, and the configuration is static. Once supersymmetry is broken, the brane can nucleate, and in fact, according to the AdS conjecture \cite{Ooguri:2017aa} any non-supersymmetric AdS vacuum supported by flux must decay. There is then an expanding bubble mediating the decay where our universe lives. The key point is that the effective four-dimensional cosmological constant is controlled by how close the bubble's tension is to the critical value, which in string theory corresponds to the tree-level tension of a $\mathrm{D}3$-brane. A small positive four-dimensional cosmological constant $\Lambda_4$ then signals that the five-dimensional bulk AdS is decaying into a slightly more negative AdS. A recurring obstacle in braneworld scenarios, and the subject of much recent work \cite{Danielsson:2022aa, Basile:2023aa, Danielsson:2023alz, Danielsson:2025ffk}, is to include realistic matter on the brane and ensure it couples correctly to the induced four-dimensional gravity, while also localising gravity on the brane. Since one does not start from four-dimensional Einstein-Hilbert gravity, due to the fact that the extra dimensions are large, this can be highly non-trivial.

By now, the Dark Bubble has accumulated enough literature (see Table \ref{tab:papers} below with papers organised by topic) to warrant the present comprehensive review, which is structured as follows: In section \ref{sec: Foundations} we review basic aspects of bubble nucleation, Coleman-de Luccia and Brown-Teitelboim instantons, unstable AdS vacua, the geometry of hypersurfaces, junction conditions and braneworld constructions in general. In section \ref{sec: Basic Dark Bubble} we discuss the cosmology induced on the Dark Bubble assuming the simplest case of pure cosmological constant. In section \ref{sec: gravity_and_strings} we try to address the question of how a four-dimensional observer experiences gravity, focusing on gravity as induced by bulk strings. In section \ref{sec: Decorating} we revisit how to introduce matter and radiation on the brane, focusing on electromagnetic and gravitational waves. In section \ref{sec: Embedding} we review concrete embeddings of the brane in string theory, where supersymmetry is broken by different mechanisms. In section \ref{sec: challenges} we compare the Dark Bubble to other braneworld scenarios and discuss challenges to realising our universe on the Dark Bubble. Finally, in section \ref{sec: Conclusions}, we will provide some concluding thoughts and outlook that may motivate you, dear reader, to accept this \textit{invitation} to explore the Dark Bubble.

\begin{table}[!b]
    \centering
    
    \begingroup
    \renewcommand{\arraystretch}{1.1}
    \setlength{\tabcolsep}{10pt}
    \begin{tcolorbox}[
        colback=white,
        colframe=black,
        boxrule=0.3pt,
        arc=2mm,
        boxsep=0pt,
        left=0pt,
        right=0pt,
        top=2pt,
        bottom=2pt
    ]
        \begin{tabularx}{\linewidth}{p{0.30\linewidth}|X}
            \textbf{Topic} & \textbf{References} \\
            \hline
            Initial Proposals & \cite{Banerjee:2018aa, Banerjee:2019fzz} \\
            Gravity Behaviour & \cite{Banerjee:2020aa, Banerjee:2020ab, Danielsson:2025ffk} \\
            Gravitational Waves & \cite{Danielsson:2022aa} \\
            Holography \& Black Holes & \cite{Banerjee:2021aa, Banerjee:2023aa, Danielsson:2024frw} \\
            Stringy Embeddings & \cite{Danielsson:2023aa, Basile:2020ab, Basile:2021ab, Basile:2025lek, CaoHNam:2025rnu, Menet:2026mle, Banerjee:2018aa} \\
            Pheno \& Contents & \cite{Danielsson:2021aa, Banerjee:2019fzz, Basile:2023aa, Danielsson:2023alz, Basile:2025lwx, Koga:2019aa, Koga:2021aa, Koga:2022aa, Dohi:2024exd, Danielsson:2026emdb} \\
            Summaries & \cite{Banerjee:2021ac, Banerjee:2022aa, Panizo:2024aa, Danielsson:2026wqp} \\
        \end{tabularx}
    \end{tcolorbox}
    \endgroup
    \caption{Overview of all Dark Bubble related papers sorted by topic.}
    \label{tab:papers}
\end{table}

\newpage

%% file: contents/3_foundations.tex
\section{The World on a Brane}
\label{sec: Foundations}

\begin{tcolorbox}
    In this section you will learn:
    \outcomesfoundations
\end{tcolorbox}

The Dark Bubble model rests on the interplay of three pillars: 

\begin{itemize}
    \item \textbf{Vacuum decays} and their instanton solutions.
    \item \textbf{The non-supersymmetric AdS instability conjecture} and its consequences.
    \item \textbf{The geometry of domain walls}: in particular how inside/outside regions and hypersurface are related by the Israel junction conditions and Gauss-Codazzi equations.
\end{itemize}

The purpose of this section is to introduce the foundation for each of these theoretical tools needed for later parts of these notes. In Section \ref{subsec: Instantons} we will describe the instantons associated with false vacuum decay via a tunnelling process, both in the basic field theoretic case as well as with the addition of gravity. section \ref{subsec: Swampland} will present a quick overview of the non-supersymmetric AdS instability conjecture, pertaining to the decay of metastable AdS vacua through bubble nucleation. This mechanism lies at the very core of the Dark Bubble. The mathematical technology to understand the geometry of the nucleated brane, i.e.~the instanton solution, mediating the decay of the AdS vacua will be studied in section \ref{subsec: Junction}. We will understand how the junction conditions imprint the behaviour of such a brane. For reference,\footnote{The Randall-Sundrum model is a close cousin to the Dark Bubble as they share many similarities in their theoretical constructions (some places only differing by signs!). Their braneworld physics is nevertheless incredibly different. Although it is not necessary to be acquainted with the Randall-Sundrum construction on a first reading of the Dark Bubble, the reader may find it instructive to see the comparison.} we also provide a quick summary of the Randall-Sundrum \cite{Randall:1999ab} model in section \ref{subsec: braneworlds}.

\subsection{Instantons}
\label{subsec: Instantons}

Instantons are solutions to the classical Euclidean equations of motion which interpolate between real classical motions of the system, thus providing a semiclassical description of how the system tunnels from one classical regime to another. Although the variety of instanton descriptions in the literature is vast, we will focus only on two types of instantons closely related to the Dark Bubble construction: Coleman-de Luccia (CdL) \cite{Coleman:1980aa} and Brown-Teitelboim (BT) \cite{Brown:1988kg}.

\subsubsection{Coleman-de Luccia}

\begin{figure}[h!]
	\includegraphics[width = \textwidth]{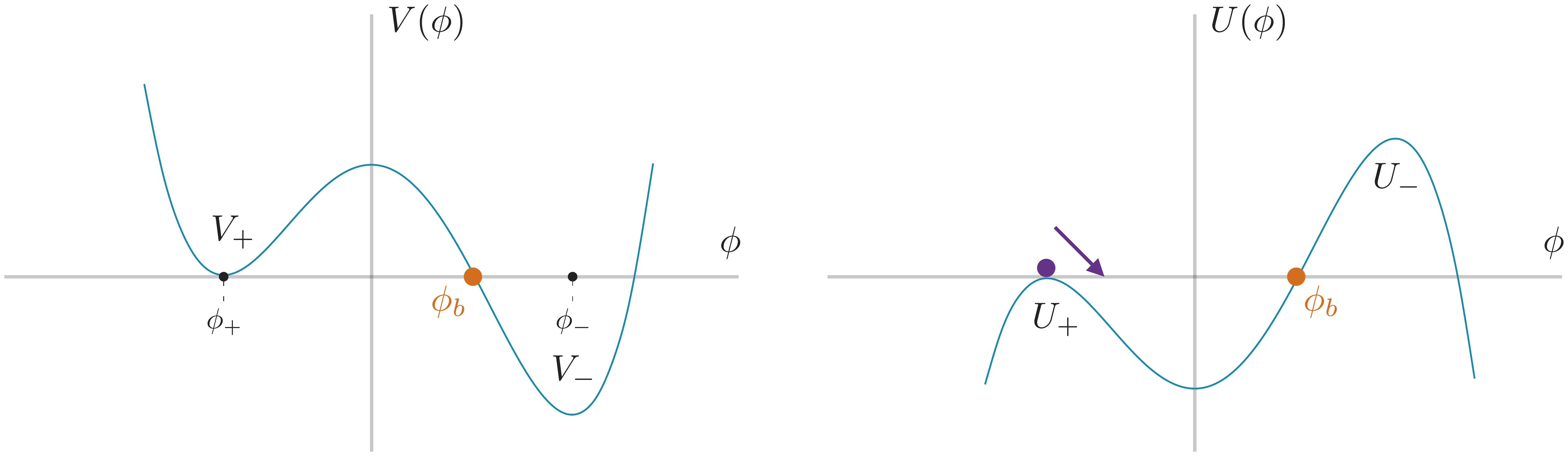}
	\caption{\textbf{Left:} The \textcolor{paper_Teal}{potential $V(\phi)$} with its local and global minima. \textbf{Right:} The inverted \textcolor{paper_Teal}{potential $U(\phi)$}. This allows us to think in terms of the motion of a \textcolor{paper_Purple}{particle}. Starting from higher-minimum at $\phi_{+}$, we then see that it can roll up to \textcolor{paper_Orange}{$\phi_{b}$} and \emph{bounce} back --- hence the name for this type of solutions.}
	\label{fig: potential}
\end{figure}

Consider a theory in $D$-dimensional spacetime with a single scalar field $\phi(x^M)$, with indices $M=0,\dots,D-1$, subject to a potential $V(\phi)$. Let us assume that this potential has \textit{two} non-degenerate minima $V_{\pm}\equiv V(\phi_\pm)$, such that $V_{+} > V_{-}$. A candidate shape of this potential is sketched in figure \ref{fig: potential}. The action governing the dynamics of such configuration is
\begin{equation}
    \label{eq: action_field}
    S = \int \dpar^{D}x \left(\frac{1}{2}\partial_{M}\phi\partial^{M}\phi- V(\phi)\right)\,.
\end{equation}
From a classical point of view, if the scalar field $\phi$ is at rest in the local minimum $V_{+}$, it will not have enough energy to climb over the potential barrier and reach the global minimum $V_{-}$. However, if quantum mechanics is taken into account, there is a probability that the field will tunnel through the barrier and land in the global minimum $V_{-}$. In this context, we call the local minimum $V_{+}$ a \textit{metastable} or \textit{false} vacuum, as it will eventually decay to the \textit{true} vacuum $V_{-}$.

The process described above was studied by Coleman and Callan in \cite{Coleman:1977aa, Coleman:1977bb}. The underlying physics of these decays is a first order transition\footnote{This is to say that the amount of energy absorbed or released by the system is fixed.} and can be easily understood by a thermodynamic analogy: consider a fluid that is heated homogeneously to the temperature where it starts boiling. In its initial liquid phase---despite you trying as hard as possible to keep an even distribution of temperature---there may be thermodynamic fluctuations, where the local temperature differs slightly from the surrounding volume. If this variation is favourable towards the phase transition, a bubble of vapour phase will appear. This bubble faces one of two fates: either it will collapse in on itself, or continue to expand until all the liquid has undergone the phase transition to vapour. Its evolution is essentially determined by a competition between two effects. On the one hand, creating the interface between two phases comes at the expense of surface energy, which grows with the area of the bubble. On the other hand, converting a region of the liquid into vapour lowers the bulk free energy, and this gain grows with the volume of the bubble. A small bubble therefore tends to collapse, because the surface energy cost dominates. Sufficiently large bubbles will instead expand, because there it becomes energetically favourable for the bubble to grow at the expense of the surrounding parent phase. The threshold between the two branches of evolution is the critical radius, at which the gain in volume energy exactly balances the cost in surface energy.

The above thermodynamic analogy applies similarly to vacuum decay in field theory. We are here presented with a field decorating an empty spacetime, initially in its false vacuum state. In this case, not thermodynamical, but quantum fluctuations of the vacuum can occur and trigger the phase transition towards the true vacuum configuration in some specific region. This happens via the nucleation of a spherically symmetric bubble. In the semi-classical approximation, $\hslash \rightarrow 0$, the probability per unit of volume, $\Gamma$, that such an event takes place is given by\footnote{This can be deduced from the transition matrix element of the false vacuum evolving in time. When non-perturbative $\hslash$-corrections are taken into account, the associated energy eigenvalues get a negative imaginary part, proportional to $e^{-B/\hslash}$ \cite{Coleman:1977aa,Coleman:1977bb}. Identifying the corrections with the non-Hermitian piece of the evolution operator $\mathcal{H}$ of the system, one can then relate the imaginary part of the energy with the decay channel $\Gamma$.}
\begin{equation}
    \label{eq: decay}
    \Gamma \sim e^{-B}\, \left(1 + \mathcal{O}(\hslash)\right)\,.
\end{equation}
The quantity 
\begin{equation}
    B \equiv S_{E}(\phi_{b}) - S_{E}(\phi_{+})\,,
\end{equation}
better known as the \textit{bounce action}, is the difference between the Euclidean action of the system evaluated on-shell in the false vacuum and the instanton configuration. The corresponding instanton is called the \textit{bounce}. Now, you may ask, what makes this a `bounce'? Recall that the instanton calculation is performed after Wick rotating to Euclidean time, $t\mapsto \tau = it$. One also often works in the thin-wall approximation, in which the difference in energy density between the two vacua is small compared to the height of the barrier separating them. In that regime the wall interpolating between the two phases is thin relative to the bubble radius. After the Wick rotation the potential effectively appears with the opposite sign, so it is convenient to introduce the inverted potential $U(\phi)=-V(\phi)$, shown in figure \ref{fig: potential}. The bounce can then be visualised as the trajectory of a particle moving in $U(\phi)$: it starts near the false vacuum, rolls to a turning point, and then returns. The value that the scalar field takes at the bounce is denoted $\phi_b$.

Given these assumptions, and using the implied $O(D)$ symmetry of the Euclidean configuration, all dependence on the coordinates $x^M=(\tau,x^i)$ can be expressed in terms of the radial variable $r=\sqrt{\tau^2+x_ix^i}$. After Wick rotation, the action \eqref{eq: action_field} decomposes into three contributions,
\begin{equation}
    \label{eq: action_computation}
    \begin{split}
        S_{E}^{\rm total}
        &\simeq \Omega_{D-1}\int_{R}^{\infty} \dpar r \, r^{D-1} \left[\frac{1}{2}\left(\frac{\dpar \phi_{+}}{\dpar r}\right)^{2}- U_{+}(\phi_{+})\right]
        \\
        &\quad + \Omega_{D-1}\int_{0}^{R} \dpar r \, r^{D-1} \left[\frac{1}{2}\left(\frac{\dpar \phi_{-}}{\dpar r}\right)^{2}- U_{-}(\phi_{-})\right]
        \\
        &\quad + \Omega_{D-1}R^{D-1}\underbrace{\int_{\rm wall}\dpar r \left[\frac{1}{2}\left(\frac{\dpar \phi_{b}}{\dpar r}\right)^{2}- U(\phi_b)+U_{+}(\phi_{+})\right]}_{\equiv \mathsf{S}_1}.
    \end{split}
\end{equation}
Here we have used the thin-wall approximation to replace $r^{D-1}$ by $R^{D-1}$ across the narrow wall region, while retaining the radial dependence of the field profile $\phi_b(r)$ inside the integral. The signs of the potential terms follow from our definition $U=-V$. Moreover
\begin{equation}
    \label{eq: area_instanton}
    \Omega_{D-1}=\frac{2\pi^{D/2}}{\Gamma(D/2)}
\end{equation}
denotes the area of the unit $(D-1)$-sphere.
The first integral in \eqref{eq: action_computation} comes from the region outside the bubble. There the phase transition has not yet taken place, so the field remains in the false vacuum $\phi_+$. The second integral comes from the interior, where the field is approximately in the true vacuum $\phi_-$. In both regions the field is constant, so its gradient vanishes.
The third term comes from the bubble wall, where the field interpolates between the two vacua. The one-dimensional integral across the wall, conventionally denoted by $\mathsf{S}_1$, gives its tension. At leading thin-wall order, this integral is evaluated neglecting the small energy difference between the minima, treating them as degenerate for the wall calculation. The potential must therefore be evaluated along the profile $\phi_b(r)$, while the term $U_+(\phi_+)$ subtracts the vacuum contribution already included in the bulk integrals.

Writing $\varepsilon=V_+-V_->0$ and setting $V_+=0$, we have $U_+=0$ and $U_-=\varepsilon$. The bounce action then reduces to
\begin{equation}
    \label{eq: action_evaluated}
    \begin{split}
        B &= S_{E}(\phi_{b})- S_{E}(\phi_{+})\\ 
        &= \Omega_{D-1}\, \left(R^{D-1}\, \mathsf{S}_1 - \frac{R^{D}}{D} \varepsilon\right) \,.
    \end{split}
\end{equation}
In relation to the discussion of bubble formation and expansion, we see how the term proportional to $R^{D-1}$ represents the surface tension of the bubble, while the term proportional to $R^D$ is the gain in vacuum energy from converting the bubble interior to the true vacuum.

Extremising the action with respect to the bubble radius $R$ then determines the preferred nucleation radius $R_0=(D-1)\mathsf{S}_1/\varepsilon$. Substituting this value back into the action yields the bounce action
\begin{equation}\label{eq: bounce_action_onshell}
    B = \frac{\Omega_{D-1}}{D}\,\left(\frac{D-1}{\varepsilon}\right)^{D-1}\, \mathsf{S}_1^{D}\,.
\end{equation}
In this way we have found the closed-form expression for the semiclassical suppression exponent $B$ in the thin-wall approximation. Its explicit value depends on the wall contribution $\mathsf{S}_1$, and hence on the detailed shape of the potential. For smaller values of $B$, the less suppressed the decay is, and therefore the more probable the nucleation process.

The discussion so far has omitted the effect of \textit{gravity}. In ordinary quantum field theory, a false vacuum can decay whenever an appropriate bounce solution exists. Once the theory is coupled to gravity, however, this conclusion can change. Coleman and de Luccia showed in \cite{Coleman:1980aa} that gravitational effects can stabilise some false vacua, rendering them effectively persistent.\footnote{The bounce action \eqref{eq: bounce_action_onshell} is shown to receive a gravitational correction of the form
\begin{equation}
    B_{\rm gravity} = \frac{B}{\left[1 - \left(\dfrac{R_{0}}{2 \Lambda_{D}}\right)^2\right]^{2}}\,,
\end{equation}
where $R_{0}$ is the radius that extremises (\ref{eq: action_evaluated}) and $\Lambda_{D}$ is the effective $D$-dimensional cosmological constant, following \cite{Coleman:1980aa}.} We now explain the basic physical reason for this.

The bubble is nucleated at the radius $R_0$ that extremises the Euclidean action. Forming such a bubble costs energy proportional to its tension $\sigma$ times its area. But where does this energy come from? By conservation of energy, it is compensated by a decrease in vacuum energy inside the bubble, which is proportional to the vacuum-energy difference times the enclosed volume. The competition between these two contributions is encoded in \eqref{eq: action_evaluated}: the wall term increases with the bubble area, whereas the vacuum-energy term grows with its volume. 

\begin{figure}[h!]
	\includegraphics[width = \textwidth]{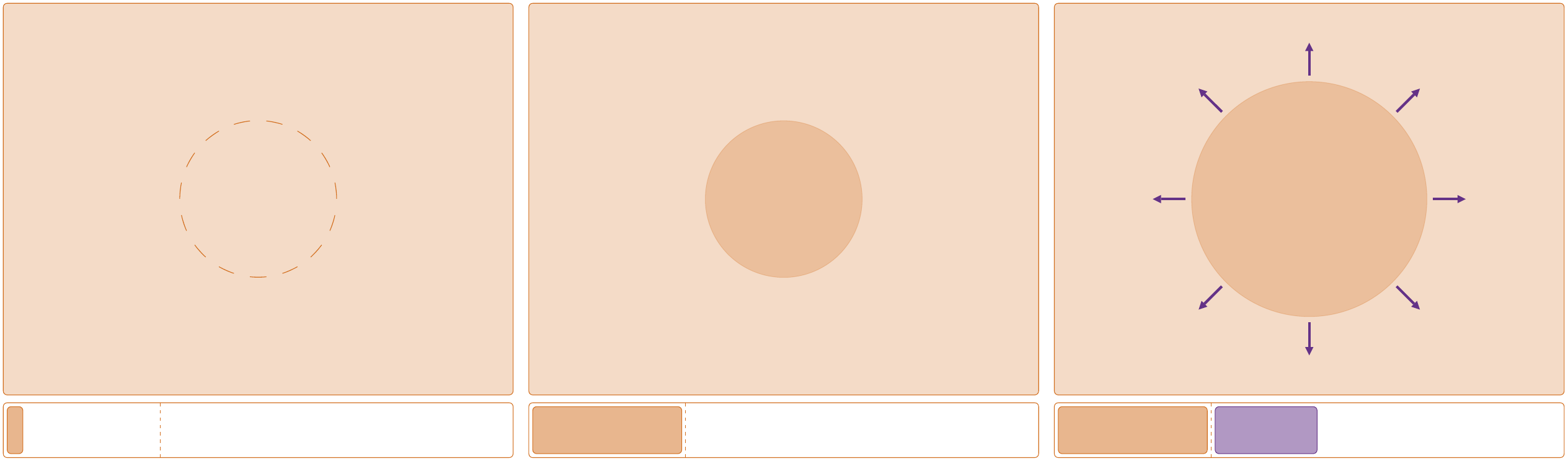}
	\caption{From left to right: Bubble nucleation requires a delicate balance between the surface energy (represented by the \textcolor{paper_Orange}{dashed line}) and the vacuum energy difference (the bar under each rectangle). When the values are \textit{exactly} equal to compensate each other, a bubble will nucleate at rest. However, if more energy is extracted from the decay than required to form the bubble, the bubble expands by that surplus \textcolor{paper_Purple}{kinetic energy}.}
	\label{fig: instanton_evolution}
\end{figure}

This immediately gives the threshold for the bubble's subsequent evolution. At the critical radius, the gain from lowering the vacuum energy inside the bubble exactly balances the cost of creating the wall, so the bubble nucleates at rest. A bubble smaller than its critical size collapses, because the wall contribution dominates. A larger bubble expands, because it becomes energetically favourable to convert more of the parent vacuum into the daughter vacuum, despite it being necessary to also blow up the bubble. In the Lorentzian evolution, this excess energy is the kinetic energy of the wall, so the bubble accelerates outwards and asymptotically approaches the speed of light, as illustrated in figure \ref{fig: instanton_evolution}. 

This balance can be summarised schematically by
\begin{equation}
    \left\vert V_{\rm after} - V_{\rm before}\right\vert = E_{\rm wall} + E_{\rm kin}\,,
\end{equation}
where $E_{\rm wall}$ is the energy required to create the wall and $E_{\rm kin}$ is the kinetic energy carried by the expansion of the bubble. Gravity modifies this balance, and in some cases does so strongly enough to prevent the decay altogether.

\subsubsection{Brown-Teitelboim}
The previous discussion describes a single vacuum decay event. One may then ask whether the same framework can accommodate a sequence of successive decays. Brown and Teitelboim showed in \cite{Brown:1988kg} that this is indeed possible once antisymmetric tensor fields are included in the bubble action.

Let us therefore consider a vacuum with cosmological constant $\Lambda_D$ in the presence of an anti-symmetric tensor field strength $F=\dpar A$, where $A$ is the corresponding gauge potential. In this setting, the nucleated membrane is charged under $A$. The Euclidean action describing such instantons is
\begin{equation}
    \label{eq: action_bt}
    \begin{split}
        S_{E} &= -\frac{1}{2\kappa_{D}}\int \dpar^{D}x \sqrt{g} \left[ R^{(D)}- 2\Lambda_{D}\right] + \sigma \int \dpar^{D-1} y \sqrt{h} + \frac{1}{\kappa_{D}}\int \dpar^{D-1}x \sqrt{g} \, K\\
        &\qquad  +\frac{1}{(D-1)!}\int \dpar^{D}x \sqrt{g}\,  \nabla_{M} \left( F^{M\cdots} A_{\cdots}\right)- \frac{1}{2 D!} \int \dpar^{D}x \sqrt{g} \, |F|^{2}\\
        &\qquad +\frac{q}{(D-1)!}\int \dpar^{D-1}y\, A_{M_{1}\cdots M_{D-1}} e^{M_{1}}_{m_{1}}\cdots e^{M_{D-1}}_{m_{D-1}}\epsilon^{m_{1}\cdots m_{D-1}}\,,
    \end{split}
\end{equation}
where $\epsilon$ is the Levi-Civita symbol. The first line gives the gravitational contribution to the full spacetime.\footnote{A more detailed discussion is given in section \ref{subsec: Junction}, beginning with Eq.~\eqref{eq: total_action}.} In the present case, the only energy-momentum localised on the boundary of the decaying region, namely the brane, is its tension $\sigma$. The second line contains the bulk contribution of the field strength together with the associated boundary term, while the third line describes the coupling of the brane to the gauge potential $A$.

Since $F$ is a top-form field, it must be proportional to the volume form,
\begin{equation}
    \label{eq: electric_field}
    F_{M_{1} \cdots M_{D}}=E(x) \epsilon_{M_{1} \cdots M_{D}},
\end{equation}
for some scalar function $E(x)$, which may be interpreted as an electric field. The equation of motion for $A$ implies that $E(x)$ is constant away from the brane sources localised on the worldvolume $x = X(y)$
\begin{equation}
    \label{eq: eom_E_field}
    \partial_L {E}(x) \,\epsilon^{L \, {M}_{1} \cdots M_{D-1}}=-q \int \mathrm{d}^{D-1} y \,\delta\left(x^\alpha-X^\alpha(y)\right) e_{m_1}^{M_{1}} \cdots e_{m_{D-1}}^{M_{D-1}} \epsilon^{m_1 \cdots m_{D-1}}\,.
\end{equation}

This shows that the electric field $E(x)$ \textit{jumps} by one unit of charge $q$ across the brane.\footnote{By charge conservation, this discontinuity is carried by the bubble wall, i.e.~the brane.} This jump provides an additional contribution to lowering the vacuum energy through brane nucleation. Indeed, substituting \eqref{eq: electric_field} into the action \eqref{eq: action_bt} allows one to read off an effective cosmological constant
\begin{equation}
    \label{eq: effective_cc}
    \Lambda_{\rm eff} = \Lambda_{D} + \tfrac{1}{2}\kappa_{D} E^{2}\,.
\end{equation}
Accordingly, when the equation of motion \eqref{eq: eom_E_field} is imposed, the action \eqref{eq: action_bt} can be written as 
\begin{equation}
    \label{eq: action_bt_simple}
    \begin{split}
        S_{E} =& -\frac{1}{2\kappa_{D}}\int \dpar^{D}x \sqrt{g} \left(\, R^{(D)}- 2\Lambda_{D}\right) + \frac{1}{2 D!} \int \dpar^{D}x \sqrt{g} \, |F|^{2}\\
        & + \sigma \int \dpar^{D-1} y \sqrt{h} + \frac{1}{\kappa_{D}}\int \dpar^{D-1}x \sqrt{g} \, K\,.
    \end{split}
\end{equation}
Let us now consider the decay channel \eqref{eq: decay} associated with the nucleation of a single bubble of lower vacuum energy\footnote{Since the decay may occur repeatedly, it would be more precise to speak of a \textit{less false} vacuum. We nevertheless keep the standard terminology.} in the presence of the tensor field $A$. Here we only quote the main result of \cite{Brown:1988kg}; the reader interested in the full derivation is referred to the original paper.

The bounce corresponding to the action \eqref{eq: action_bt_simple} is
\begin{equation}\label{eq: instanton_bounce_BT}
    \begin{split}
        B=\ & \sigma \, \Omega_{D-1}\, R^{D-1}\\
        & + \frac{1}{\kappa_{D}}\left\vert\left[ \frac{2 \Lambda_{i}}{(D-2)} \text{Vol}_D\left(R, \epsilon_{i}, \Lambda_{i}\right)+ (D-1)\, \epsilon_{i}\, \sqrt{\tfrac{1}{R^{2}}-\tfrac{2 \Lambda_{i}}{(D-2)(D-1)}} \Omega_{D-1}\, R^{D-1}\right]\right\vert^{-}_{+}\,,
    \end{split}
\end{equation}
\normalsize
where we have dropped the subscript ``eff'' on $\Lambda$ and replaced it with index $i\in \{+,-\}$ denoting respectively the region outside  and inside the bubble. $\epsilon_i$ denotes the choice of orientation for the normal $n_\mu$ to the hypersurface $\Sigma$.\footnote{This will be discussed in detail in section \ref{subsec: Junction}.} The corresponding volume of the inside region, together with the complementary part of the outside, reads\footnote{This is the fraction of the background volume that is converted into the inside region when the bubble is created, i.e.~the \textcolor{paper_Orange}{dashed volume} in figure \ref{fig: instanton_evolution}. If the effective cosmological constant satisfies $\Lambda < 0$, the trigonometric functions in \eqref{eq: volume_instanton} should be replaced by hyperbolic ones.} 
\begin{equation}
    \begin{aligned}
        \label{eq: volume_instanton}
        V_D\left(R, \epsilon_{\mathrm{i}}, \Lambda_{\mathrm{i}}\right)  &=\int_{\pm} \mathrm{d}^D x \sqrt{g} \\
        &= \left(\frac{(D-1)(D-2)}{2\left|\Lambda_{\mathrm{i}}\right|}\right)^{D/2} \Omega_{D-1}\\
        &\qquad 
        \times \left\vert\int_1^{\sigma_{\mathrm{i}}\left[1-2 \Lambda_{\mathrm{i}} R^2 / (D-2)(D-1)\right]^{1 / 2}} \mathrm{~d}(\cos x) \sin ^{D-2} x\right\vert\,.
    \end{aligned}
\end{equation}
As in the Coleman-de Luccia case, one determines the preferred nucleation radius by extremising the action $B$ with respect to $R$. Substituting the resulting value $R_0$ back into $B$ then gives the semiclassical nucleation probability for a Brown-Teitelboim bubble in $D$ dimensions. This will be important later when computing tunnelling probabilities for Dark Bubble configurations in section \ref{sec: Embedding}. We now turn to the connection between these instanton solutions and the Swampland program.

\subsection{The non-supersymmetric AdS instability conjecture}
\label{subsec: Swampland}

By the time of writing, our dear reader may have already heard tales of or perhaps even beheld some of the dangers hidden in the obscure bogs of the \textbf{Swampland}.\footnote{If this is your first encounter with the Swampland, we bid you welcome! Recall that it can be dangerous to travel alone---take this brief introduction as a guide through the next few sections, and equip yourself later with the Swampland references cited along the way.} The aim of the Swampland program is to identify universal patterns that can serve as practical criteria for distinguishing ''good'' EFTs from ``bad'' ones on the basis of general principles. These criteria, which remain conjectural at present,\footnote{See \cite{Heidenreich:2024aa} for some of the first progress towards proving one such criterion.} are meant to delineate the boundary between the landscape of EFTs that can arise from a UV-complete theory of quantum gravity and those that cannot \cite{Vafa:2005aa}.

Since its inception in \cite{Vafa:2005aa}, the web of Swampland conjectures has grown considerably. More recently, it has become increasingly clear that many of these conjectures are related, suggesting that they may be different manifestations of a smaller set of more fundamental principles of quantum gravity \cite{Gendler:2020aa, Palti:2019pca,vanBeest:2021aa, Brennan:2017aa, Agmon:2022aa, Grana:2021aa}. We will not attempt to survey that broad web of ideas here; several excellent reviews already do so \cite{Agmon:2022aa,Palti:2019pca,vanBeest:2021aa}. These conjectures have also inspired a broad range of
constructions and phenomenological models; see e.g.\cite{Gonzalo:2022aa, Anchordoqui:2023aa, Obied:2023aa, Lust:2023zql, Anchordoqui:2025epz, Shiu:2025ycw, Cribiori:2025oek, Andriot:2025los, Bedroya:2025fwh, Masias:2025hui, Lust:2025auk, Brunelli:2026qkp} for a small sample. Instead, we emphasize one conjecture in particular: the non-supersymmetric AdS instability conjecture. This is the Swampland input most directly tied to the Dark Bubble construction, because it provides the underlying reason to expect a brane-mediated decay of the AdS vacua that will appear later.

To motivate this conjecture, let us first briefly digress by reviewing the weak gravity conjecture (WGC) \cite{Arkani-Hamed:2007aa}. The WGC may be summarised as follows: 
\begin{discussionbox}\centering
    Gravity, in the absence of supersymmetry, is the weakest force\\ in a theory of quantum gravity with gauge interactions.
\end{discussionbox}
Consider a $D$-dimensional effective field theory with a $U(1)$ gauge symmetry, coupled to gravity, and described by the action
\begin{equation}
    \label{eq: swamp_action_gauge}
    S = \int \, \dpar^{D}X \sqrt{-g}\left[\frac{1}{2 \kappa_{D}} \,  R^{(D)}- \frac{1}{4 g_{YM}^{2}} \mathfrak{F}_{MN}\mathfrak{F}^{MN}\right],
\end{equation}
where $g_{YM}$  is the gauge coupling. The electric version\footnote{The magnetic version of the statement will not play a role in what follows, so we refer the reader to \cite{Arkani-Hamed:2007aa}.} of the WGC states that there must exist a particle of mass $m$ and charge $q$ satisfying \cite{Arkani-Hamed:2007aa}
\begin{equation}
    \label{eq: swamp_WGC}
    \frac{D-3}{D-2}\,m^2 \leq \frac{g_{\rm{YM}}^2q^2}{\kappa_D} \, 
\end{equation}
Furthermore, in the absence of supersymmetry, this is expected to be a strict inequality.\footnote{The usual intuition is that only supersymmetry can relate mass, tied to spacetime symmetry, and charge, tied to an internal symmetry, in such a way that the bound is exactly saturated \cite{Mandula:1967aa}.}

More generally, one may consider anti-symmetric tensor gauge fields of rank $p$, which couple electrically to $(p-1)$-dimensional (black\footnote{The adjective ``black'' is sometimes added by analogy with black holes, since these branes can also possess horizons.}) branes. The WGC is then expected to extend to such objects as well. In the presence of an abelian $p$-form with gauge coupling $g$ and no dilaton coupling, the conjecture requires the existence of a charged $(p-1)$-brane of tension $T$ and integer charge $Q$ such that \cite{Arkani-Hamed:2007aa, Heidenreich:2016aa}
\begin{equation}\label{eq: swamp_wgc_general}
    \frac{p(D-p-2)}{D-2}\, T^{2} \leq \frac{g^{2} Q^{2}}{\kappa_{D}}\,,\qquad 1\leq p\leq D-3\,.
\end{equation}

We now turn to $D$-dimensional AdS vacua supported by fluxes. As is familiar from flux compactifications \cite{VanRiet:2023aa}, such fluxes---let us denote them collectively by $f$---generate a potential that can stabilise some of the moduli of the compactification. Suppose that the resulting minimum is AdS. These fluxes are Hodge dual to top-form gauge field strengths $\mathfrak{F}_D$, associated with gauge potentials $\mathfrak{C}_{D-1}$. Such a potential couples to a charged $(D-2)$-brane. In the spacetime, this object appears as a codimension-one hypersurface, that is, a $(D-1)$-dimensional slice of the $D$-dimensional spacetime. It is precisely this kind of brane that will later play the role of the domain wall in the Dark Bubble construction. It carries a tension $T$ and a charge $Q$. For a domain wall $p=D-1$, so the black-brane bound \eqref{eq: swamp_wgc_general} does not apply.

Let us now place such a hypersurface in the AdS vacuum. It separates two regions with different values of the supporting flux. By charge conservation, the flux takes the value of $f$ on one side of the brane and $f+Q$ on the other.\footnote{More precisely, one should think of the flux as the integral of $F_p$ over the non-trivial internal $p$-cycle of the compact space.} If the ambient vacuum is supersymmetric, the brane may saturate the BPS bound, in which case it can remain static and simply interpolate between two different supersymmetric configurations. For a non-supersymmetric flux vacuum, the existence of a brane with $T<Q$ in the conventions below is a separate conjecture \cite{Ooguri:2017aa}. In that case the tension is too small to balance the electric repulsion sourced by the flux difference across the wall. The result is an instability: it becomes energetically favourable for the brane to expand, thereby converting the region with flux $f+Q$ into one with flux $f$.

This is the essential physical picture behind the non-supersymmetric AdS instability conjecture, which states that:
\begin{discussionbox}\centering
    Any non-supersymmetric AdS geometry supported by flux is unstable.
\end{discussionbox}
In other words, supersymmetry is the only known mechanism that can protect such an AdS vacuum from this mode of brane-mediated decay. The modern form of this conjecture was articulated in \cite{Ooguri:2017aa, Freivogel:2016aa}, though its roots go back to the earlier idea of \textit{AdS fragmentation} \cite{Maldacena:1999aa}. There it was argued that, in a $D$-dimensional AdS space supported by a spacetime-filling flux, there exist charged $(D-2)$-branes that can nucleate and expand towards the AdS boundary, leaving behind a geometry with one less unit of flux. Whether such a process can occur depends precisely on the charge-to-tension ratio of the brane. To make this statement more concrete, let us briefly examine the instanton solution\footnote{Since the decay proceeds through brane nucleation, it is a non-perturbative process governed by the corresponding instanton, namely the Euclidean brane solution.} that mediates this decay.

Consider the following parametrisation of the $\mathrm{AdS}_D$ metric,
\begin{equation}
    \dpar s^2=L^2\left(\cosh^2 \left(r\right) \dpar \tau^2 + \dpar r^2 + \sinh^{2}\left(r\right) \dpar \Omega_{d-2}^2\right)\,,
\end{equation}
where $L$ is the AdS radius. A spherical $(D-2)$-brane of radius $r(\tau)$, wrapping $S^{D-2}$ and evolving in Euclidean time $\tau$, is described by the action \cite{Ooguri:2017aa}
\begin{equation}
    S=L^{D-1} \Omega_{D-2} \int \dpar \tau \left(T \sinh ^{D-2} \left(r\right) \sqrt{\cosh ^2 \left(r\right) + \left(\frac{\dpar r}{\dpar \tau}\right)^2}-Q\,  \sinh ^{D-1} \left(r\right)\right)\,,
\end{equation} 
where $\Omega_{D-2}$ is the volume of the unit $(D-2)$-sphere. Solving the Euclidean equations of motion, one finds that the spherical brane extremising the action has radius
\begin{equation}
    r_{0}= \tanh^{-1}\left(\frac{T}{Q}\right)
\end{equation}
in Planck units. In Lorentzian signature, this corresponds to a bubble nucleated at rest with radius $r_{0}$, which then expands and mediates the vacuum decay.

For $T<Q$ we obtain
\begin{equation}
    r_{0}<\tanh^{-1}\left(1\right)\,,
\end{equation} where $\tanh^{-1}(1)=\infty$. This means that the instanton has finite radius and finite Euclidean action. A non-supersymmetric AdS vacuum can therefore decay through nucleation of such a brane. By contrast, in a supersymmetric vacuum a BPS brane can have $T=Q$. In that case the radius is pushed to infinity, so the solution degenerates into a planar, non-expanding brane interpolating between two supersymmetric vacua rather than describing a genuine decay process.

At this point, one can pose the following question: even if the interior and exterior regions each solve their respective equations of motion, what conditions must the interpolating brane satisfy for the full composite spacetime (interior--brane--exterior) to solve the equations of motion \emph{globally}? The answer is provided by the junction conditions, to which we turn now.

\subsection{Hypersurfaces and junction conditions}
\label{subsec: Junction}

The aim of this section is to give a compact mathematical overview of hypersurfaces and their geometry, to provide tools needed for later parts of these notes. We have noted already how the decay of flux-supported AdS vacua can be described in terms of the nucleation of a charged brane. In the simplest examples, such a brane will be of codimension one and, for that reason, we will mainly restrict attention to this case. Readers eager to venture into higher codimension embeddings are invited to explore \cite{Shen:2024aa,Chu:2021aa,Bayntun:2010aa}. Generalised junction conditions for arbitrary codimension are discused in \cite{Charmousis:2005ey}, which might be necessary to embed a nucleating universe in setups without scale separation (see sec. \ref{sec: challenges}).

We define a hypersurface $\Sigma$ as a `slice' of a higher-dimensional manifold $\mathcal{M}$ with metric $g_{\mu\nu}$. More precisely,
\begin{equation}
    \label{eq: def_hyper}
    \Sigma = \big\{x^{\alpha} \in \mathcal{M}\ \big\vert\ \Phi(x^{\alpha}) = 0 \big\} \subset \mathcal{M}\,.
\end{equation}
The implicit function or embedding map $\Phi$ specifies the hypersurface by selecting the locus on which it vanishes. A familiar example is the two-sphere of radius $R$ embedded in three-dimensional flat Euclidean space, 
\begin{equation}
    \label{eq: simple_sphere}
    \Phi(x,y,z) = x^{2} + y^{2} + z^{2} - R^{2} = 0\,.
\end{equation}
This description of the sphere indeed respects the definition in (\ref{eq: def_hyper}). One may then introduce coordinates intrinsic to the hypersurface itself, for instance $y^a = \{\phi,\theta\}$ on the sphere, and express the ambient coordinates $x^\alpha=\{x,y,z\}$ in terms of them through usual parametric relations. In general, this is written as
\begin{equation}
    \label{eq: def_parametric}
    x^{\alpha} = x^{\alpha} (y^{a})\,.
\end{equation}
So for the sphere example
\begin{equation}
    \begin{split}
        x &= R  \cos \phi \sin \theta\,,\\
        y &= R \ \sin \phi \sin \theta\,,\\
        z &= R \cos \theta\,.
    \end{split}
\end{equation}
Before proceeding, let us fix the notation used throughout the rest of these notes:
\begin{discussionbox}
    \centering
    \textbf{Extrinsic coordinates} on $\mathcal{M}$ are denoted by Greek indices $\{\alpha, \beta, \gamma, \cdots\}$.\\
    \textbf{Intrinsic coordinates} on $\Sigma$ are denoted by Latin indices $\{a,b,c, \cdots\}$.
\end{discussionbox}
With the hypersurface now defined, the next step is to introduce the geometric objects adapted to it. The two basic ingredients are the normal and tangent vectors. Together they encode how the hypersurface sits inside the ambient space.

For the sphere in ordinary Euclidean space, the normal vector is easy to picture: an acicular arrow pointing orthogonally away from the surface, either inward or outward with respect to $\Sigma$ (don't step on it!). In a general spacetime, however, and once Lorentzian signatures are allowed, this intuition is perhaps not as straightforward. We can define a unit normal vector $n^\alpha$ by first imposing unitarity,
\begin{equation}
    n^{\alpha}n_{\alpha} = \epsilon = \begin{cases}
        +1\,, & \Sigma\ \text{timelike}\\
        -1 \,, & \Sigma\ \text{spacelike}
    \end{cases}\,.
\end{equation}
(Note that null hypersurfaces are trickier and require separate treatment; see \cite{Poisson:2004aa}.) Furthermore, we require that $n^{\alpha}$ points in the direction of \emph{increasing} $\Phi$, namely $n^\alpha\partial_\alpha\Phi>0$. In the case of spacelike hypersurfaces which we are interested in, the normal vector thus points in the direction of growing spatial sections. With this convention the normal vector is\footnote{We invite the reader to try and apply this formula to Eq.~\eqref{eq: simple_sphere} in a flat background. Otherwise see section \ref{sec: first_recipe}.}
\begin{equation}
    \label{eq: def_normal}
    n_{\alpha} = \frac{\epsilon\, \partial_{\alpha}\Phi}{\sqrt{\abs{g^{\mu\nu}\,\partial_{\mu}\Phi\, \partial_{\nu}\Phi}}}\,.
\end{equation}
Unlike the normal vector, tangent vectors lie entirely within the hypersurface. They are obtained by differentiating the embedding function with respect to the intrinsic coordinates.
\begin{equation}\label{eq: tangent_vector}
    e^{\alpha}_{a} = \frac{\partial x^{\alpha}}{\partial y^{a}}
\end{equation}
Since the $x^\alpha$ are coordinates on the ambient manifold and the $y^a$ are coordinates on $\Sigma$, $e^\alpha_a$ is precisely the Jacobian of the embedding. Then, by construction, tangent and normal vectors are orthogonal
\begin{equation}
    n_{\alpha}e^{\alpha}_{a} = 0\,.
\end{equation}
Furthermore, the tangent vectors also allow us to project or pull back the ambient metric to the hypersurface. Restricting the line element of the bulk geometry to displacements tangent to $\Sigma$ gives
\begin{equation}\label{eq: def_induced}
    \begin{split}
        ds^2\Big|_{\Sigma} = \underbrace{ g_{\alpha \beta}\frac{\partial x^{\alpha}}{\partial y^{a}}\frac{\partial x^{\beta}}{\partial y^{b}}}_{h_{ab}} \, \dpar y^{a} \dpar y^{b}\,,
    \end{split}
\end{equation}
where $h_{ab}$ is called the \textbf{induced metric} or first fundamental form; this is the metric intrinsically seen by an observer confined to the $\Sigma$.

One can always decompose the ambient metric in terms of the normal and tangential pieces through the following completeness relation
\begin{equation}\label{eq: completeness}
    g^{\alpha\beta} = \epsilon \, n^{\alpha}n^{\beta} + h^{ab} e^{\alpha}_{a}e^{\beta}_{b}\,.
\end{equation}
This decomposition will recur throughout the rest of the discussion, as it is the basic bridge between the geometry of the bulk and the geometry induced on the hypersurface. 

Next consider a tensor field $A^{\alpha\beta\cdots}$ defined on $\Sigma$, with no components along the normal direction (i.e.~contraction with $n_\alpha$ in any index vanishes). Such a tensor can be decomposed as
\begin{equation}\label{eq: tangential_tensor}
    A^{\alpha\beta\cdots}
    = A^{ab\cdots}e^\alpha_a e^\beta_b\cdots
    = (h^{ai}h^{bj}\cdots) A_{ij\cdots}(e^\alpha_a e^\beta_b\cdots)\,.
\end{equation}
One may then ask how its derivatives split into intrinsic and extrinsic pieces. If we project the ambient covariant derivative onto the hypersurface in every index, we recover the \emph{intrinsic} covariant derivative,
\begin{equation}\label{eq: def_intrinsic_cov}
    \begin{split}
        \nabla_c A^{ab\cdots}
        &= (e^\gamma_c e^a_\alpha e^b_\beta\cdots)
        \nabla_\gamma A^{\alpha\beta\cdots} \\
        &= \partial_c A^{ab\cdots}
        + \Gamma^a_{ci} A^{ib\cdots}
        + \Gamma^b_{ci} A^{ai\cdots}
        + \cdots\,.
    \end{split}
\end{equation}
Here $e^a_\alpha=h^{ab}g_{\alpha\beta}e^\beta_b$ projects an ambient index onto the tangent space of $\Sigma$.
But this is not the full story. The same ambient derivative also contains information about how the hypersurface bends inside the ambient manifold. To expose this, we could decompose the derivative into its tangential and normal components, starting with
\begin{equation}
    \label{eq: def_extrinsic}
    \begin{split}
        e^{\beta}_{b}\nabla_{\beta}A_{\alpha}  &= g_{\alpha \gamma}\,  e^{\beta}_{b} \nabla_{\beta}A^{\gamma}\\
         &=\left( \epsilon n_{\alpha}n_{\gamma} + h_{ij} e^{i}_{\alpha}e^{j}_{\gamma}\right) \, e^{\beta}_{b}\nabla_{\beta}A^{\gamma} \\
         &=\epsilon \left(n_{\gamma}e^{\beta}_{b}\nabla_{\beta}A^{\gamma}  \right)n_{\alpha} + h_{ij} \underbrace{\left(e^{j}_{\gamma}e^{\beta}_{b}\nabla_{\beta}A^{\gamma} \right)}_{\nabla_{b}A^{j}}e^{i}_{\alpha}
    \end{split}
\end{equation}
and using the fact that $A^{\gamma}n_{\gamma} = 0$, as we assume that the tensor $A_{\alpha}$ is completely tangential. This allows us to write
\begin{equation}\label{eq: intri_ext}
    e^\beta_b\nabla_\beta A_\alpha =e^a_\alpha\bigg( \nabla_{b}A_{a} - \epsilon A^{c} \underbrace{\left(e^{\gamma}_{c}e^{\beta}_{b}\nabla_{\beta} n_{\gamma}\right)}_{K_{bc}} n_{\alpha}\bigg)\,.
\end{equation}
The symmetric tensor
\begin{equation}\label{eq: extrinsic_curvature}
    K_{ab} = e^{\alpha}_{a}e^{\beta}_{b}\nabla_{\beta} n_{\alpha}
\end{equation}
is the \emph{extrinsic curvature}, or second fundamental form, measures deviations from the ambient geometry. Note how it depends on the embedding on $\Sigma$ in $\mathcal{M}$, since different embedding functions lead to different normal vectors. Its trace computed after contracting with the induced metric $h_{ab}$ gives
\begin{equation}\label{eq: extrinsic_curvature_trace}
    K = K^{ab} h_{ab} = \nabla_{\alpha} n^{\alpha}\,.
\end{equation}
The main takeaway is therefore that the covariant derivative computed via Eqs.~\eqref{eq: def_extrinsic} and \eqref{eq: intri_ext} is not, in general, purely tangential. The extrinsic curvature controls the normal piece, thus measuring precisely how the hypersurface is curved as an embedded object inside the higher-dimensional geometry. If $K_{ab}=0$, then the hypersurface is, in this sense, said to be `extrinsically flat'.

\subsubsection{Gauss-Codazzi Equations}
The next natural question is whether the intrinsic curvature of the hypersurface can also be expressed in terms of bulk quantities and the extrinsic curvature. The answer is yes, and the resulting relations are known as the Gauss-Codazzi equations.

Recall first that the intrinsic Riemann tensor is defined via the parallel transport of some vector $A^a$ by
\begin{equation}\label{eq: Riemann_tensor_cov}
    [\nabla_{a}, \nabla_{b}] \, A^{c} = R^{c}_{dba}\, A^{d}\,.
\end{equation}
In the same spirit as the previous discussion on the extrinsic curvature, one can then relate the intrinsic curvature to the ambient Riemann tensor and the extrinsic curvature. This requires a somewhat tedious amount of algebra, so for the sake of brevity we refer the curious reader to \cite{Poisson:2004aa}. One finds
\begin{discussionbox}[discussion display]
\begin{equation}\label{eq: gc_equations}
    \begin{split}
         e_a^\alpha e_b^\beta e_c^\gamma e_d^\delta R_{\alpha \beta \gamma \delta} &= R_{abcd} + \epsilon \left(K_{ad} K_{bc}-K_{ac} K_{bd}\right),\\
       n^{\mu}  e_a^\alpha e_b^\beta e_c^\gamma R_{\mu \alpha \beta \gamma}  &= \nabla_{c} K_{ab} - \nabla_{b} K_{ac}\,.
    \end{split}   
\end{equation}
\end{discussionbox}
These are the \textbf{Gauss-Codazzi} equations. They express the fact that the intrinsic curvature seen on the hypersurface is not independent of the bulk geometry: beyond the ambient curvature, it also cares about the way $\Sigma$ is embedded in $\mathcal{M}$, hence the dependence on the extrinsic curvature of $\Sigma$.

Although the Riemann tensor contains valuable information about the geometry, it is for many physical applications more convenient to work with the Ricci tensor and Ricci scalar. Using the decomposition of the metric in Eq.~\eqref{eq: completeness} one readily finds
\begin{equation}
    \begin{split}
        R_{\alpha \beta} & =g^{\mu \nu} R_{\mu \alpha \nu \beta} \\
    & =\left(\epsilon n^\mu n^v+h^{m n} e_m^\mu e_n^v\right) R_{\mu \alpha \nu \beta} \\
    & =\epsilon n^\mu n^v R_{\mu \alpha \nu \beta} + h^{m n} e_m^\mu e_n^vR_{\mu \alpha \nu \beta} \,,
    \end{split}
\end{equation}
and
\begin{equation}\label{eq: Ricci_split}
    \begin{split}
        R^{(D)} & =g^{\alpha \beta} R_{\alpha \beta} \\
& =\left(\epsilon n^\alpha n^\beta+h^{a b} e_a^\alpha e_b^\beta\right)\left(\epsilon n^\mu n^\nu R_{\mu \alpha \nu \beta} +h^{m n} e_m^\mu e_n^\nu R_{\mu \alpha \nu \beta} \right) \\
& =2 \epsilon h^{a b} n^\mu e_a^\alpha n^\nu e_b^\beta R_{\mu \alpha \nu \beta} +h^{a b} h^{m n} e_m^\mu e_a^\alpha e_n^\nu e_b^\beta R_{\mu \alpha \nu \beta} \,.
    \end{split}
\end{equation}
It is rather useful to apply \eqref{eq: extrinsic_curvature} and \eqref{eq: Riemann_tensor_cov} to further simplify the Ricci scalar expressed in (\ref{eq: Ricci_split}). Some algebra and patience yields 
\begin{equation}
    \label{eq: Ricci_split_final}
    R^{(D)} = R^{(D-1)} + \epsilon \left(K^{2} - K^{ab}K_{ab}\right) + 2 \epsilon \nabla_{\alpha}\, \left(n^{\beta}\nabla_{\beta} n^{\alpha} - n^{\alpha}\nabla_{\beta} n^{\beta} \right)\,.
\end{equation}
That is, we have evaluated the $D$-dimensional bulk Ricci scalar in terms of intrinsic and extrinsic data associated with the hypersurface. The result is incredibly convenient in the context of branes and hypersurfaces, when the action governing their dynamics needs to be decomposed. We will see this in practice later when studying the Dark Bubble geometry.

\subsubsection{Junction conditions}
The discussion so far has mostly been devoted to studying how the embedding of a codimension one hypersurface $\Sigma$ splits the geometry of the host manifold $\mathcal{M}$ into tangential and normal components. For the purpose of studying the Dark Bubble, consider moreover the scenario where the hypersurface $\Sigma$ partitions $\mathcal{M}$ into two regions (think left/right or inside/outside), denoted $\mathcal{M}^-$ and $\mathcal{M}^+$. Each spacetime region may be equipped with different metrics $g_{\alpha\beta}^\pm$, which solve their respective bulk Einstein field equations. The question is now the following: what conditions should be put on the metrics to ensure that both spaces join smoothly at $\Sigma$? We shall see that the answer comes down to demanding a set of so-called \textbf{junction conditions} \cite{Lanczos:1922aa,Darmois:1927aa,Israel:1966rt}.

Let us consider two $D$-dimensional manifolds $\mathcal{M}^\pm$ described in sets of coordinates $\{x_{\pm}^{\alpha}\}$ together with their respective metrics $g_{\alpha \beta}^{\pm}$. Suppose that they share a common boundary $\Sigma$; a codimension one hypersurface with intrinsic coordinates $\{y^{a}\}$.

\begin{figure}[h!]
	\centering
	\includegraphics[width = 0.6\textwidth]{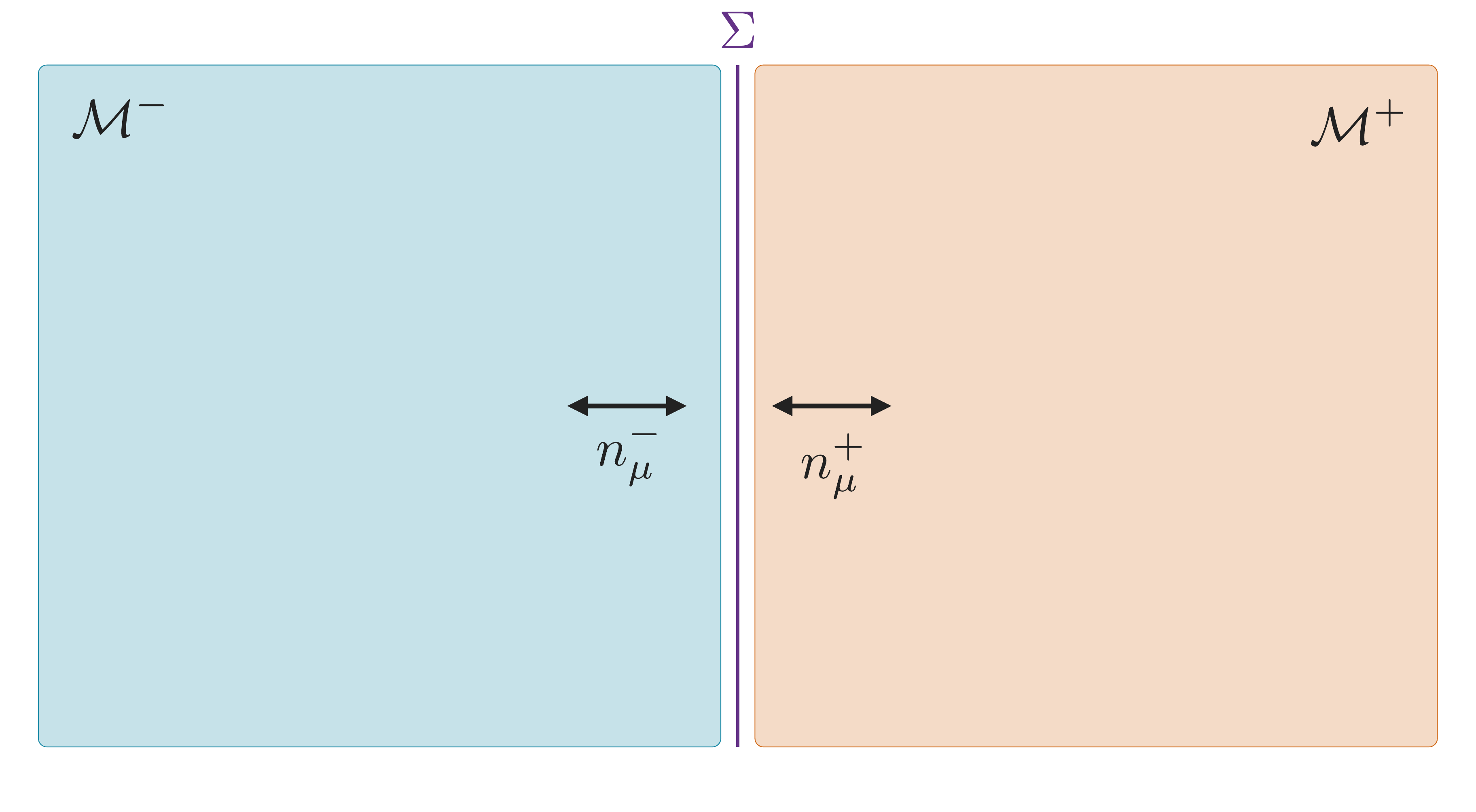}
	\caption{Pictorial representation of the composite space under study: Two different regions $\mathcal{M}^{-}$ and $\mathcal{M}^{+}$, with \textcolor{paper_Purple}{$\Sigma$} as their common boundary. Note the choice of orientation of the normal vectors $n_{\mu}^{\pm}$. Different choices of normal orientation can be seen in figures \ref{fig: braneworld_warp} and \ref{fig: inside_inside}. In this work, \textcolor{paper_Blue}{blue} will be associated to the \textcolor{paper_Blue}{inside/inside} construction of Randall-Sundrum model in section \ref{subsec: braneworlds}, while \textcolor{paper_Orange}{orange} will represent the \textcolor{paper_Orange!100!}{inside}/\textcolor{paper_Orange!60!}{outside} construction of the Dark Bubble model in the following lectures.}
	\label{fig: two_manifolds}
\end{figure}

It is then possible to define a metric that interpolates between the two $D$-dimensional spaces.
\begin{equation}\label{eq: distribution_metric}
    g_{\alpha\beta} = \Theta(\lambda)g_{\alpha\beta}^{+} + \Theta(-\lambda)g_{\alpha\beta}^{-}
\end{equation}
Here $\Theta(\lambda)$ is the Heaviside distribution function and $\lambda$ is an affine parameter along geodesics that cross through $\Sigma$. In this sense, $\lambda>0$ corresponds to points in $\mathcal{M}^+$, $\lambda <0$ to points in $\mathcal{M}^-$, and $\lambda=0$ to the hypersurface itself. Note however that more complicated objects like the Christoffel symbols and Riemann tensor involve derivatives of the metric, and differentiating Eq.~\eqref{eq: distribution_metric} produces delta functions.
\begin{equation} \label{eq: distribution_derivative}
    \partial_{\gamma}g_{\alpha \beta} = \Theta(\lambda)\, \partial_{\gamma}g_{\alpha\beta}^{+} +\Theta(-\lambda)\, \partial_{\gamma}g_{\alpha\beta}^{-} + \epsilon \delta(\lambda) \, n_{\gamma} \left[g_{\alpha\beta}^{+} -g_{\alpha\beta}^{-}\right]
\end{equation}
The last term here arises from $\partial_{\lambda}\Theta(\lambda) = \delta(\lambda)$.\footnote{The required change of variables follows from the fact that displacements away from the hypersurface along the transverse geodesics satisfy $\dpar x^{\alpha} = n^{\alpha}\dpar\lambda$.} If the metric itself were discontinuous across $\Sigma$, these terms would lead to ill-defined connection and curvature tensors. To avoid this, we must impose continuity of the metric at $\Sigma$,
\begin{equation}\label{eq: continuity_metric}
    g_{\alpha\beta}^{+} |_{\Sigma} = g_{\alpha\beta}^{-}|_{\Sigma}\,.
\end{equation}
Using the completeness relation \eqref{eq: completeness}, we may split this expression into its tangential and normal components. As the intrinsic coordinates $y^a$ are the same on both sides of $\Sigma$, this implies that tangent vectors are uniquely defined on it. One can thus rewrite Eq.~(\ref{eq: continuity_metric}) as
\begin{discussionbox}[discussion display]
\begin{equation}\label{eq: first_junction_condition}
    h_{ab}^{+} = h_{ab}^{-}\,.
\end{equation}
\end{discussionbox}
This is the \textbf{first junction condition}, which forces the \textit{induced} metric $h_{ab}$ to be the same on both sides of $\Sigma$, and is an essential requirement for having a well-defined geometry.

Having a first junction condition indeed invites for a second; inspired by \cite{Aviles:2020aa}, we shall take a more physical approach to motivate and derive it.\footnote{This route makes the physics more transparent from a Dark Bubble perspective. A more mathematical approach can be found in \cite{Poisson:2004aa}.} To begin, consider a single manifold $\mathcal{M}$ with boundary $\partial\mathcal{M}$ and induced metric $h_{ab}$ on that boundary. The total action reads
\begin{equation}\label{eq: total_action}
    S_{\text{Total}} = S_{\mathcal{M}} + S_{\partial\mathcal{M}} + S_{\mathcal{L}_{\Sigma}}\,,
\end{equation}
where $S_{\mathcal{M}}$ is the usual Einstein-Hilbert action
\begin{equation}\label{}
    S_{\mathcal{M}} = \int_{\mathcal{M}} \dpar^D x \sqrt{\abs{g}} \left(\frac{1}{2\kappa_D}R^{(D)} + \mathcal{L}_{\mathcal{M}}\right)
\end{equation}
and $\mathcal{L}_{\mathcal{M}}$ is the Lagrangian density for any kind of matter living in the bulk. Similarly, $S_{\mathcal{L}_{\Sigma}}$ describes any matter localised on the boundary itself. 

The term $S_{\partial\mathcal{M}}$ in \eqref{eq: total_action} is the Gibbons-Hawking-York boundary term \cite{Gibbons:1977aa,York:1972aa}. It is needed for a well-posed variational principle because the Ricci scalar contains second derivatives of the metric. In the present language it is naturally written in terms of the extrinsic geometry of the boundary
\begin{equation}\label{eq: GHY_term}
    S_{\partial\mathcal{M}} = \frac{\epsilon}{\kappa_D} \int_{\partial \mathcal{M}} \dpar^{D-1} y \sqrt{\abs{h}} K\,,
\end{equation}
with $h_{ab}$ the induced metric and $K$ the trace of the extrinsic curvature defined earlier in \eqref{eq: def_induced} and \eqref{eq: extrinsic_curvature_trace}. Note the factor of $\epsilon$ which depends on the causal nature of the normal vector $n^{\alpha}$.

For the problem at hand, however, the hypersurface $\Sigma$ is not the boundary of a single region but the common boundary of two regions, $\mathcal{M}^+$ and $\mathcal{M}^-$. We must therefore take one copy of this action for each side and glue them across $\Sigma$, which we assume to be the only boundary relevant for the construction. 

Varying the bulk action with respect to $g_{\mu\nu}$ yields, for each region $\mathcal{M}^\pm$,
\begin{equation}\label{eq: partial_1}
    \begin{split}
        \delta S_{\mathcal{M}^{\pm}}= \tfrac{1}{2\kappa_{D}} \int_{\mathcal{M}_{\pm}} \mathrm{d}^D x \sqrt{|g|}\bigg[&\left(G_{\mu \nu}^{\pm} - \kappa_{D} T^{\pm}_{\mu\nu}\right) \delta g^{\mu\nu}\\
        &+ \nabla_{\mu}\left(g_{\alpha \beta}\, \nabla^{\mu} \delta g^{\alpha \beta} - \nabla_{\alpha}\delta g^{\alpha \mu}\right)\bigg]\,,
    \end{split}
\end{equation}
where the bulk energy-momentum tensor is
\begin{equation}\label{eq: EM_tensor}
    T_{\mu\nu}^\pm = \mathcal{L}_{\mathcal{M}^\pm}\: g_{\mu\nu}^\pm - 2 \frac{\delta \mathcal{L}_{\mathcal{M}^\pm}}{\delta g^{\mu\nu}_\pm}\,.
\end{equation}
The variation of the boundary term gives
\begin{equation}\label{eq: partial_2}
    \begin{split}
        \delta S_{\partial \mathcal{M}^{\pm}} = \frac{\epsilon}{2 \kappa_{D}} \int_{\partial \mathcal{M}^{\pm}} \mathrm{d}^{D-1} y \sqrt{\abs{h}}\bigg[  &\left(K^{\pm}_{\mu \nu}-K^{\pm} g_{\mu \nu}\right) \delta g^{\mu \nu}\\
        &+n_\mu^\pm \left(\nabla_{\alpha} \delta g^{\alpha \mu}-g_{\alpha \beta}\nabla^{\mu} \delta g^{\alpha \beta}\right)\bigg].
    \end{split}
\end{equation}
By the Gauss-Stokes theorem, the total-derivative terms in the second line of Eq.~\eqref{eq: partial_1} cancel the corresponding terms from the Gibbons-Hawking-York variation in the second line of Eq.~\eqref{eq: partial_2}. Together with Eq.~ $S_{\mathcal{L}_{\Sigma}}$ we thus obtain the complete variational principle that allows computing the dynamics of the entire composite spacetime.

At this point the role of normal orientation becomes important. The two normal vectors $n^\pm_\mu$, via the definition of extrinsic curvature \eqref{eq: extrinsic_curvature}, conventionally point ``out of'' the respective manifolds $\mathcal{M}^\pm$. While this does not raise any noteworthy ambiguity for a single manifold with boundary, it can spark unwarranted misunderstanding for interfaces gluing two boundaries; the two normals ``point towards each other'' implying that common notions such as `inside' and `outside' risk being rendered ambiguous. Moreover, note that the extrinsic curvature $K$ is odd under $n\mapsto -n$, which can lead to different signs in the resulting junction conditions depending on the normal orientation. Let us therefore carefully unpack these sign subtleties. In practice (or at least in the context of most braneworld models) one often imposes a set of bulk coordinates with a monotonous coordinate, transverse to the interface, that interpolates between $\mathcal{M}^-$ and $\mathcal{M}^+$, c.f.~Eq.~\eqref{eq: distribution_metric}. Suppose $\lambda$ denotes such a transverse coordinate which increases in the direction of cross-sectional area.\footnote{Think of this like the radial coordinate for a sphere. The fact that the cross-sectional area $A$ increases in the $\lambda$-direction implies a positive extrinsic curvature, since
\begin{equation}
    \dv{A}{\lambda} = \int_\Sigma\dpar^{D-1}y\,\sqrt{\abs{h}} K^\uparrow\,,
\end{equation}
where the normal $n^\uparrow$ used to define $K^\uparrow_{ab}=\frac{1}{2}\mathcal{L}_{n^\uparrow}h_{ab}$ also points towards increasing $\lambda$.} Then we can encode the orientation of the normal vectors $n^\pm$ in terms of
\begin{equation}
    n^\pm = \vartheta^\pm n^{\uparrow,\pm}\,.
\end{equation}
Here $\vartheta^\pm\in\{\pm 1\}$ are constants encoding which side of the geometry is glued to the interface. We have defined $n^{\uparrow,\pm}$ to always point in the direction of increasing $\lambda$. Note how this is different from $n^\pm$, which always points \emph{out} of $\mathcal{M}^\pm$ no matter the global coordinates, and is the one used to define $K^\pm$ in the Gibbons-Hawking-York terms $S_{\partial\mathcal{M}^\pm}$. Together these can encode all the different ways we may glue two bulks together on a common boundary, and are summarised in Table~\ref{tab:orientations}. For example, for an exterior region $\lambda>0$, `outward' means in the direction of \emph{decreasing} $\lambda$, so in this case $\vartheta = -1$.

\begin{table}[h!]
    \centering
    \begin{tabular}{|c|c|c|}
        \hline
        & $\vartheta^+=+1$ & $\vartheta^+=-1$ \\ \hline
        $\vartheta^-=+1$ & interior/interior & interior/exterior \\ \hline
        $\vartheta^-=-1$ & exterior/interior & exterior/exterior \\ \hline
    \end{tabular}
    \caption{A summary of different sign choices to encode the orientation of normal vectors and how this corresponds to gluing interior and exterior sides of the $\mathcal{M}^-$/$\mathcal{M}^+$ junction.}
    \label{tab:orientations}
\end{table}

As a result, the variation of the total action \eqref{eq: total_action} reads
\begin{equation}\label{eq: total_derivation_action}
    \begin{split}
        \delta S_{\text{Total}} = &\, \delta S_{\mathcal{M}_{+}} + \delta S_{\mathcal{M}_{-}} + \delta S_{\partial\mathcal{M}_{+}} + \delta S_{\partial\mathcal{M}_{-}} +  \delta S_{\mathcal{L}_{\Sigma}}\\
        = &\, \tfrac{1}{2\kappa_{D}} \int_{\mathcal{M}_{+}} \mathrm{d}^D x \sqrt{\abs{g}}\left(G_{\mu \nu}^{+} - \kappa_{D} T^{+}_{\mu\nu}\right) \delta g^{\mu\nu}\\
        +&\,\tfrac{1}{2\kappa_{D}} \int_{\mathcal{M}_{-}} \mathrm{d}^D x \sqrt{\abs{g}}\left(G_{\mu \nu}^{-} - \kappa_{D} T^{-}_{\mu\nu}\right) \delta g^{\mu\nu}\\
        +&\, \tfrac{\epsilon}{2 \kappa_{D}} \int_{\Sigma} \mathrm{d}^{D-1} y \sqrt{\abs{h}}\,\vartheta^+ \left(K^{+}_{\mu \nu}-K^{+} g_{\mu \nu}\right) \delta g^{\mu \nu}\\
        +&\, \tfrac{\epsilon}{2 \kappa_{D}} \int_{\Sigma} \mathrm{d}^{D-1} y \sqrt{\abs{h}}\,\vartheta^-\left(K^{-}_{\mu \nu}-K^{-} g_{\mu \nu}\right) \delta g^{\mu \nu}\\
        -&\, \tfrac{1}{2\kappa_D} \int_{\Sigma} \mathrm{d}^{D-1} y \sqrt{\abs{h}} \, \left( \kappa_D S_{\mu \nu}\right) \delta g^{\mu \nu}\,,
    \end{split}
\end{equation}
where $S_{\mu\nu}$ is the energy-momentum tensor, analogous to \eqref{eq: EM_tensor}, of matter localised on $\Sigma$. We can conveniently identify both bulk Einstein field equations imposed for $\mathcal{M}^\pm$ by the first two lines of \eqref{eq: total_derivation_action}. It remains taht the three boundary contributions must cancel, implying
\begin{equation}
   \kappa_{D}\, S_{\mu\nu} = \epsilon \left[\vartheta^+\left(K^{+}_{\mu \nu}-K^{+} g_{\mu \nu}\right) + \vartheta^-\left(K^{-}_{\mu \nu}-K^{-} g_{\mu \nu}\right)\right]\,.
\end{equation}
Note how the bottom row of Table~\ref{tab:orientations} can be achieved from the first by either interchanging $+\leftrightarrow -$ or by introducing an overall sign. So we shall focus on the case where we take the interior of $\mathcal{M}^-$, i.e.~$\vartheta^-=+1$. Define now
\begin{equation}
\begin{split}
    \langle \cdots \rangle^+_- &\equiv (\cdots)^+ + (\cdots)^-\,,\\
    [\cdots]^+_- &\equiv (\cdots)^+-(\cdots)^-\,.
\end{split}
\end{equation}
Projecting onto tangential components we then find the \textbf{second junction condition}.
\begin{discussionbox}[discussion display]
\begin{equation}\label{eq: second_junction_condition}
   \kappa_{D}\, S_{ab} = \begin{cases}
       +\epsilon \left(\langle K_{ab}\rangle^{+}_{-} -  \langle K\rangle^{+}_{-}h_{ab}\right)\,, & \text{$\vartheta^+=+1$ (inside/inside)}\\
       -\epsilon \left(\left[K_{ab}\right]^{+}_{-} - \left[K\right]^{+}_{-}h_{ab}\right) \,, & \text{$\vartheta^+=-1$ (inside/outside)}
   \end{cases}
\end{equation}
\end{discussionbox}
It is straightforward to interpret Eq.~\eqref{eq: second_junction_condition} as the statement that a localised energy-momentum tensor $S_{ab}$ present on the hypersurface sources a discontinuity in the extrinsic curvatures across it. Equivalently, if two bulk regions are to be glued across a codimension one wall while still solving the Einstein equations globally, then the wall must carry precisely the stress-energy required by the jump in extrinsic curvature. In the inside/inside case extrinsic curvatures conspire, whilst for inside/outside they compete. We will see that the Dark Bubble belongs to the second case, while Randall-Sundrum type models belong to the first. For the Dark Bubble, the domain wall tension and fields encoded in the junction conditions are necessary to make the full configuration a consistent solution of the Einstein field equations.

\subsection{Randall-Sundrum braneworlds}
\label{subsec: braneworlds}

The broad intuition that matter in our universe could be trapped on a brane in a higher-dimensional spacetime dates back to the work of Rubakov and Shaposhnikov \cite{Rubakov:1983aa} and in parallel Pav\v{s}i\v{c} \cite{Pavsic:1985aa}. While they were also motivated back then as an alternative to compactification models, gravitational effects and its backreaction on the ambient geometry that today receives significant emphasis in the braneworld literature, had not been taken into account. Some time later, Arkani-Hamed, Dimopoulos, and Dvali (ADD) put forward in \cite{Arkani:1998aa} the first braneworld model which aimed to include gravity (then motivated as a solution to the gauge hierarchy problem, i.e.~why the gap between the electroweak and Planck scale is so big). The ADD proposal consists of a three-dimensional brane on which all matter is confined, as well as a set of compact extra dimensions and a flat bulk geometry. These extra dimensions are required to be sub-millimeter, or else they would cause severe modifications to Newton's law in conflict with experiments. The detail of backreaction, however, still remained untouched. As we saw in section \ref{subsec: Junction}, any matter in the brane universe will ``warp'' the bulk geometry, which for ADD would spoil the assumption of a flat bulk. Randall and Sundrum \cite{Randall:1999aa, Randall:1999ab} took then a different route by acknowledging the warping of the extra dimension due to how the brane deforms it. The first Randall-Sundrum model \cite{Randall:1999aa}, now commonly referred to as RS-I, was also put forward as a solution to the hierarchy problem. It consists of two 3-branes of opposite tension sitting at fixed points of an $S^1\slash \mathbb{Z}_2$ orbifold, with a slice of five-dimensional AdS space sandwiched between them. In the original construction, the positive-tension brane sits at the `ultraviolet' end of the throat and the negative-tension brane at the `infrared' end; physical mass scales on the latter are exponentially redshifted relative to the fundamental five-dimensional Planck scale, so a modest proper separation between the branes can generate a large Planck/electroweak hierarchy. Unlike ADD, the extra dimension could be small or even non-compact, while the exponential warp factor would instead be responsible for generating hierarchies and for shaping the effective four-dimensional gravitational dynamics. In any realistic two-brane setup, however, the interbrane distance is a dynamical modulus (the radion) and must be stabilised, if one wants the hierarchy to be a prediction of the theory rather than an artificial choice of background. A popular proposal at the time was the Goldberger-Wise mechanism \cite{Goldberger:1999uk}, in which a bulk scalar field can generate a radion potential whose minimum fixes the brane separation without introducing an enormous hierarchy among the microscopic parameters. 

In a second paper \cite{Randall:1999ab}, Randall and Sundrum proposed another braneworld model, now known as RS-II.\footnote{Again, physicists display incredible imagination when it comes to naming things.} This version retains only the positive-tension brane, while the second brane is effectively sent infinitely far away in coordinate distance.\footnote{In fact, this is an artefact of the choice of Poincaré coordinates. As we will see later, the warp factor makes it so that the spacetime volume is finite.} At first sight this might seem disastrous, since the extra dimension need not be small and is no longer compact. Notwithstanding, the crucial point is that the warped geometry makes the effective four-dimensional Planck scale finite and produces a normalisable graviton mode. From the point of view of the effective gravitational equations, the positive-tension branch is thereby the physically healthy one that reproduces ordinary four-dimensional gravity localised on the brane at low energies \cite{Garriga:2000aa, Shiromizu:2000aa, Giddings:2000aa, Sasaki:1999mi}.

Following \cite{Kraus:1999aa} for the gravitational part of the action, let us work in a five-dimensional effective theory of Einstein gravity with matter as
\begin{equation}
    \label{eq: braneworld_action}
    S=\frac{1}{2 \kappa_5} \int \mathrm{d}^{5} x \sqrt{\abs{g_{(5)}}}\left(R_{(5)}-2 \Lambda_{5}+\mathcal{L}_{m}\right) + \frac{1}{\kappa_{5}}\int \dpar^{4} x \sqrt{\abs{h}} K,
\end{equation}
with a negative bulk cosmological constant $\Lambda_{5}<0$ and bulk matter Lagrangian $\mathcal{L}_m$. If we focus first on the bulk region away from the brane and set $\mathcal{L}_m=0$, it can be shown that an $\mathrm{AdS}_5$ metric ansatz that solves the equations of motion is
\begin{equation}\label{eq: RSbackground}
    \mathrm{d} s^2_{\text{AdS}_{5}}=e^{2 A(r)} \eta_{\mu \nu} \mathrm{d} x^\mu \mathrm{d} x^\nu+\mathrm{d} r^2,
\end{equation}
where the aforementioned warp factor appears as a conveniently chosen factor $e^{2A(r)}$, with $A(r) = -k\abs{r}$ and $k=\sqrt{-\Lambda_5/6}$ is the AdS curvature. The important physical point is that the warp factor is maximised at $r=0$ which is where the brane is taken to be; the overall scale factor decreases as one moves away from the brane in the bulk. 

Let us now suppose that the brane located at $r=0$ carries a tension $\sigma$. This shell of energy-momentum divides the five-dimensional space into two regions and therefore sources a jump in the extrinsic curvature $K_{\mu\nu}$ on both sides of the wall. We have
\begin{equation}
    A(r) = \epsilon_{+} k_{+}\, \Theta(r)\, r + \epsilon_{-} k_{-} \,\Theta(-r)\, r,
\end{equation}
where $\epsilon_\pm$ specify the orientation of the normals and $k_\pm$ the curvature scales of the two bulk regions. The most important key feature of the original RS-II model is that the brane has a $\mathbb{Z}_2$-symmetry across it; i.e.~it behaves a lot like a mirror that forces us to identify the two spacetimes on either side of the brane. In addition, RS-II makes a specific choice of normal where both sides of the junction are identified by a $\mathbb{Z}_2$ symmetry, so it is  and inside/inside configuration. Together, they imply the conditions
\begin{equation}
    \label{eq: braneworld_epsilon_choice}
    \epsilon_{-} = - \epsilon_{+} = 1 \qquad \text{and} \qquad k = k_{+} = k_{-}\,.
\end{equation}
\begin{figure}[h!]
	\centering
	\includegraphics[width = \textwidth]{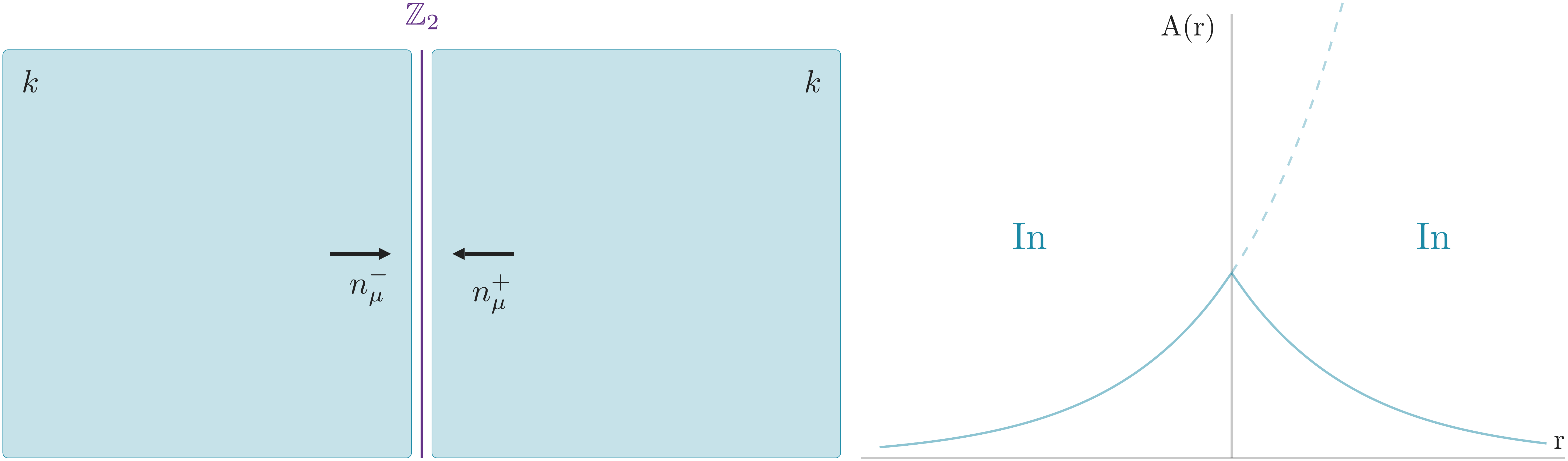}
	\caption{Left: A pictorial representation of the configuration under discussion (\textcolor{paper_Teal}{inside}/\textcolor{paper_Teal}{inside}). The presence of $\textcolor{paper_Purple}{\mathbb{Z}_{2}}$ and the choice of normal orientations will have important consequences for this construction.  Right: The presence of the "\textcolor{paper_Purple}{mirror}" will cause the warp factor $A(r)$ to peak on the brane and to fade to $0$ when $r\rightarrow \pm \infty$.}
	\label{fig: braneworld_warp}
\end{figure}
This identification is often referred to as \textit{inside}-\textit{inside} construction. This identification results in a matter Lagrangian of the form

\begin{equation}
    \label{eq: braneworld_content}
\mathcal{L}_{m} = \frac{3}{\kappa_{5}}\left(\epsilon_{+} k_{+}- \epsilon_{-} k_{-}\right)\, \delta(r) = \frac{6}{\kappa_5}\,k \,\delta(r) = \sigma \delta(r) \,.
\end{equation}
The tension required to support this geometry follows directly from the junction condition \eqref{eq: second_junction_condition}, it corresponds to a pure-tension brane $S_{ab}=-\sigma h_{ab}$. Using the common normal $n=\partial_r$ to evaluate the jump, the metric \eqref{eq: RSbackground} gives
\begin{equation}
    K^\pm_{ab}=\epsilon_\pm k_\pm h_{ab},
    \qquad
    K^\pm=4\epsilon_\pm k_\pm.
\end{equation}
so that
\begin{equation}
    -\kappa_5\sigma h_{ab}
    =3\left(\epsilon_+k_+-\epsilon_-k_-\right)h_{ab}, \quad     \sigma
    =\frac{3}{\kappa_5}\left(\epsilon_-k_--\epsilon_+k_+\right)
    =\frac{6k}{\kappa_5},
        \label{eq: braneworld_content2}
\end{equation}
where $\sigma$ is the tension along the flat RS-II brane. Allowing the four-dimensional slices to be maximally symmetric rather than flat, while retaining the $\mathbb{Z}_2$ symmetry and the inside-inside configuration, the junction condition instead gives
\begin{equation}
    \sqrt{k^2+\frac{\Lambda_4}{3}}=\frac{\kappa_5\sigma}{6},
    \qquad
    \Lambda_4=\frac{\kappa_5^2\sigma^2}{12}-3k^2.
\end{equation}
Note that the effective cosmological constant vanishes when the tension takes the value $\sigma= \tfrac{6}{\kappa_5}k$. This \emph{critical} tension corresponds exactly to that of the matter content defined in Eq.~\eqref{eq: braneworld_content}. For RS-II model, the presence of a positive cosmological constant --- consistent with late-time observations in our own cosmology --- therefore requires a \emph{supercritical} brane with tension greater than the aforementioned value. 

Although the Randall-Sundrum construction uses elements that can easily be provided from string theory, it is not yet clear whether a phenomenologically viable model can be obtained at all. Supercritical branes are after all not found in string theory \cite{Kraus:1999aa}, and various alternative attempts of assembling an effective RS-II geometry \cite{Duff:2000az} have therefore been riddled with consistency and stability challenges \cite{Cvetic:2000id}. Moreover, the proposal discussed above seems to be in contradiction with the Maldacena-Nuñez no-go theorem \cite{Maldacena:2001aa}.\footnote{The Maldacena-Nuñez no-go theorem states that de Sitter solutions are not allowed in regular warped compactifications at tree level, i.e.~de Sitter solutions would require from perturbative and/or non-perturbative corrections and/or the presence of $O_{3}$ planes, non-dynamical objects similar to branes, with mirror properties and negative tension.} Similarly, it was argued in \cite{Behrndt:2000aa,Kallosh:2000aa} that in SUGRA the spacetime transverse to a domain wall interpolating between two different vacuum values always approaches the boundary of AdS. This suggests that Randall-Sundrum four-dimensional de Sitter braneworld constructions are obstructed in string theory. A more modern interpretation which may circumvent these issues --- and is like the Dark Bubble motivated by Swampland conjectures --- is to think of the RS-II brane as an End-of-the-World bubble \cite{Muntz:2025ltu}. In any event, we will see later in Chapter \ref{sec: Basic Dark Bubble} that the Dark Bubble does not face such a challenge; a positive effective cosmological constant on the bubble will require a \emph{subcritical} brane tension, rather than a supercritical one.

This is precisely the regime envisaged in the non-supersymmetric AdS instability conjecture, as discussed earlier, since the charge of a subcritical brane exceeds its tension, allowing it to nucleate and mediate the decay of non-supersymmetric AdS vacua. In the Dark Bubble, a small positive cosmological constant can then be obtained from a tension slightly below its critical value. As we will see, the different geometry of the bulk also has important consequences for the behaviour of gravity on the brane. In particular, four-dimensional gravity will emerge without the normalisable graviton zero mode characteristic of the Randall-Sundrum construction.

A crucial aspect of the RS braneworlds is that gravity looks effectively four-dimensional at long distances to observers confined to the hypersurface. This is despite the fact that the graviton propagates in all five bulk dimensions. Suppose we perturb the background \eqref{eq: RSbackground} by a transverse-traceless spin-2 mode,
\begin{equation}
    \dd s^2 = e^{2A(r)}(g_{ab} + h_{ab}(x,r))\dd x^a\dd x^b + \dd r^2\,,
\end{equation}
with $h_{ra} = 0$, $\partial^ah_{ab}=0$, and $\tensor{h}{^a_a}=0$. Focusing on just the massless graviton zero-mode and extracting the radial dependence, we can write $h_{ab}=e^{-3A/2}\zeta(r)h^{(0)}_{ab}$ with a convenient rescaling factor following \cite{Alonso:2000aa, Karch:2000ct}. The bulk linearised Einstein equations reduce to
\begin{equation}\label{eq: RS_zeromode}
    -\dv[2]{\zeta}{\chi} + \left[\frac{9}{4}\left(\dv{A}{\chi}\right)^2 + \frac{3}{2}\dv[2]{A}{\chi}\right] \zeta = 0
\end{equation}
where
\begin{equation}
    \chi(r) = \int_0^r \d r'\ e^{-A(r')}
\end{equation}
is the radial coordinate measured in units adapted to the warp factor. The term inside the squared brackets acts as an effective potential $V(\chi)$ for the graviton zero-mode. Eq.~\eqref{eq: RS_zeromode} admits the solution $\zeta(r)\propto e^{3A/2}$; hence, since $A\to -\ln(k\abs{\chi})$ for large $\abs{\chi}$, when rewriting the radial profile in terms of the coordinate $\chi$, one finds $\zeta(\chi) \sim \abs{\chi}^{-3/2}$, whose norm is square-integrable, which demonstrates the existence of a normalisable four-dimensional graviton state bound to the brane.\footnote{\label{footnote:RSnormalisable} Indeed, the expansion of $h_{ab}$ that the radial profile is $e^{-3A/2}\zeta\sim \text{const.}$, so it may understandably appear confusing to the reader why the graviton zero-mode is normalisable. The bottom line is that the warping contributes to the weight appearing in the 4d kinetic term $\int \dd r\ e^{2A}\abs{e^{-3A/2}\zeta}^2 = \int \dd\chi\ \abs{\zeta}^2\,,$ so it is really the normalisability of $\zeta$  that matters.} It is the mode that reproduces four-dimensional gravity at long distances for observers living on the brane. Let us nevertheless be clear that gravity still exists in the bulk: the massive KK modes $h^{(m)}_{ab}$ that we omitted in the expansion of $h_{ab}$ will propagate in bulk and produce small corrections to Newton's law. However, the normalisable zero mode dominates the infrared behaviour.

The effective gravitational coupling in four dimensions is obtained by performing a simple dimensional reduction.
\begin{equation}
    \frac{1}{\kappa_4} = \frac{1}{\kappa_5}\int \dd r\ e^{2A(r)}
\end{equation}
For $A(r)=-k\abs{r}$ this yields $\kappa_4 = k\kappa_5$. Although the extra dimension is not compact, we still find a finite value for the effective gravitational coupling, as the volume along this direction is finite because of the warping as well as the $\mathbb{Z}_2$ symmetry across the brane.

Although more than two decades have passed since RS and ADD were proposed, these constructions remain relevant in the wider literature. Applications range from braneworld cosmology and modified gravity \cite{Maartens:2010aa} to warped string constructions \cite{Randall:2020aa}, holographic braneworlds \cite{Karch:2020aa}, and studies of black-hole evaporation and entanglement islands \cite{Rozali:2019day, Geng:2020qvw}. We therefore invite the curious reader to explore this broader literature. To summarise, what we have learned by studying the geometry of hypersurfaces, and from RS-II as a worked example, is how gravity in the bulk and on the brane talk to one another. Moreover, we saw how the warping plays a crucial part in making this picture consistent. But do not fret --- we will revisit and emphasise these lessons several times in the coming sections.

\newpage

%% file: contents/4_basic_db.tex
\section{Dark Energy on an Expanding Bubble}
\label{sec: Basic Dark Bubble}

\begin{tcolorbox}
    In this section you will learn:
    \outcomesdarkenergy
\end{tcolorbox}

It is well-known that dark energy plays a central role in the dynamics of the observable universe. A persistent objective is therefore to derive it from fundamental physics. In string theory, the question becomes how a four-dimensional accelerating cosmology can arise from a higher-dimensional theory. However, the apparent difficulties in constructing controlled dS vacua from string theory motivate the alternative route relying on braneworld scenarios: the observable universe may be realised on a hypersurface in a higher-dimensional spacetime. The \textbf{Dark Bubble} proposal applies this braneworld perspective to the construction of a four-dimensional accelerating cosmology. Rather than attempting to evade Swampland restrictions discussed in section \ref{subsec: Swampland}, the proposal incorporates several of them into its basic mechanism. Its principal ingredients are summarised as follows:

\begin{itemize}
    \item Unlike dS vacuum solutions, AdS vacua are common in string theory. For example, $\mathrm{AdS}_5\times S^5$ is one of the most extensively studied and best understood backgrounds \cite{Douglas:2007aa}. However, AdS vacua generally do not exhibit scale separation \cite{Gautason:2016aa}.
    \item If an AdS vacuum is non-supersymmetric and supported by fluxes, the non-supersymmetric AdS instability conjecture states that such $\mathrm{AdS}_5$ solutions are unstable and decay non-perturbatively through brane nucleation \cite{Ooguri:2017aa, Freivogel:2016aa}. The nucleated brane is a spherical codimension-one hypersurface that mediates the transition from the initial vacuum to a vacuum containing one less unit of flux.
    \item The nucleated brane can be described as a Brown-Teitelboim instanton \cite{Brown:1988kg}. In this decay channel, its electric gauge repulsion exceeds its gravitational attraction. I.e.~it is a brane with \textit{subcritical} tension. The imbalance provides the mechanism driving the expansion of the braneworld universe.
\end{itemize}

The Dark Bubble model thereby makes use of a non-supersymmetric five-dimensional AdS flux compactification in string theory. The vacuum is supported by at least one 5-form flux, and is responsible for fixing the compactification moduli potential to a minimum value $\Lambda_5$. According to the non-supersymmetric AdS instability conjecture, this configuration is unstable and eventually decays through the nucleation of a D3-brane. The brane mediates the transition between a new vacuum with a lower minimum. For the sake of argument we may denote the initial configuration the `false' vacuum, and the transitioned configuration the `true' vacuum. Because the brane is a non-saturated object ($Q>\sigma$), its gauge repulsion exceeds its gravitational attraction.\footnote{We will explain the relation between the tension $\sigma$ and the tension of the fundamental brane in section \ref{sec: Embedding}.} The resulting outward acceleration causes the brane to expand, replacing the false vacuum with the true vacuum enclosed by the growing interior.

To summarise:
\begin{discussionbox}
\begin{center}
    The Dark Bubble model proposes that a four-dimensional accelerating cosmology can be realised on the codimension-one boundary of a five-dimensional true-vacuum bubble that mediates the decay of a false $\text{AdS}$ vacuum.
\end{center}
\end{discussionbox}

The Dark Bubble scenario was introduced in \cite{Banerjee:2018aa, Banerjee:2019fzz}. See Table~\ref{tab:papers} for subsequent work. The aim of this section is to explain how a small positive dark-energy density $\rho_\Lambda$ is induced on the boundary of the expanding bubble. We will look at the relevant $\mathrm{AdS}_5$ geometry and derive the four-dimensional de Sitter cosmology on the bubble. Finally, we will examine the construction in greater detail and clarify the physical content of the effective cosmological description.

\subsection{Inside and outside}
\label{sec: first_chop}
Let us start with the usual Einstein-Hilbert action for a $D$-dimensional geometry,
\begin{equation}\label{eq: simple_action_EH}
	S[g_{MN}] = \frac{1}{2\kappa_{D}}\int \dd^{D} X \sqrt{\abs{g_{(D)}}} \left(R - 2 \Lambda_{D}\right)\,.
\end{equation}
Note that we are not yet accounting for any bulk matter, and the action therefore includes no matter Lagrangian.

AdS space is a maximally symmetric Lorentzian spacetime with negative Ricci scalar. It is convenient to parametrise the $D$-dimensional cosmological constant as
\begin{equation}\label{eq: simple_lambda}
	\Lambda_{D} = - \frac{(D-1)(D-2)}{2L_{\rm AdS}^{2}}.
\end{equation}
The parameter $L_{\rm AdS}$ has dimension of length and fixes the overall curvature scale of the spacetime. We will henceforth suppress the subscript `AdS' to simplify the notation. A general metric ansatz may then be written as\footnote{A more general parametrisation would introduce independent functions $A(r)$ and $B(r)$ in the two exponential factors. Maximal symmetry allows one to impose $A(r)=-B(r)$.}
\begin{equation}\label{eq: simple_Ansatz}
	\dd s_{D}^{2} = - e^{2 A(r)} \dd t^{2} +  e^{-2 A(r)} \dd r^{2} + r^{2} \dd \Omega_{D-2}^{2}\,,
\end{equation}
where $\dd \Omega_{D-2}^2$ is the line element of the $(D-2)$-sphere. Varying Eq.~\eqref{eq: simple_action_EH} with respect to $g_{MN}$ gives the Einstein equation where one can substitute the Ansatz \eqref{eq: simple_Ansatz}, to find a set of differential equations whose solution is
\begin{equation}\label{eq: simple_ads_global_function}
	e^{2A(r)} = 1 + \frac{r^{2}}{L^{2}}\,.
\end{equation}
This is the global-coordinate representation of $D$-dimensional AdS spacetime. The radial coordinate $r$ ranges over $0\leq r<\infty$, so these coordinates cover the entire geometry. The angular coordinates span the $(D-2)$-sphere,\footnote{From a five-dimensional viewpoint, this is the $S^3$ spatial section of the closed slicing.} while the time coordinate runs between $-\infty <t<\infty$.

For the bubble construction, it is occasionally useful to consider the regime of large radial coordinate $r$, for which $(r/L)^2\gg 1$. In this limit, sufficiently large slices of the spatial $S^{D-2}$ along the radial direction $r$ have negligible curvature and may be treated locally as flat. This brings the line element to the approximate form
\begin{equation}\label{eq: simple_poincare}
	\dd s^{2}_{D} = k^{2}r^{2}\, \eta_{MN} \dd X^{M} \dd X^{N} + \frac{1}{k^{2} r^{2}} \dd r^{2}\,,
\end{equation}
where $\eta_{MN}$ is the Minkowski metric representing locally flat patches of the large $S^{D-2}$. For convenience we have defined the inverse AdS length $k=L^{-1}$. Although these Poincaré coordinates only cover a patch of the full AdS$_D$ geometry, sometimes they prove to be more convenient than the global AdS coordinates used throughout these notes.

We now introduce the brane that separates the two vacuum regions. The nucleated D$p$-brane is an $O(D)$-symmetric Coleman-de Luccia instanton and expands radially. Its position is parametrised by $r=a(t)$, dividing the bulk into the \textit{inside}, filling $r\in (0,a(t))$, and the \textit{outside}, filling $r\in (a(t),\infty)$. We follow the convention presented in Section \ref{subsec: braneworlds}, where $-$ and $+$ distinguish respectively the inside and outside. With this notation, the two regions can be combined into a single bulk metric.
\begin{equation}\label{eq: simple_line_invariant_Heaviside}
\dd s^{2} = g_{MN} \dd X^{M} \dd X^{N} =  -f(r) dt^{2} + f^{-1}(r) dr^{2} + r^{2} \dd\Omega_{D-2}^{2}\,.
\end{equation}
Here we have defined
\begin{equation}\label{eq: simple_vacuum_func}
	f(r) = 1 + k_{-}^{2} r^{2} + \Theta \left(r- a(t)\right)\left(k_{+}^{2} - k^{2}_{-}\right)r^{2}\,.
\end{equation}
The Heaviside function ensures a jump in the AdS curvature scale $k_\pm$ across the wall, as well as the extrinsic curvature. The next step is to study this geometry and the physics it induces on the hypersurface.

\subsection{Inducing dark energy on a bubble}
\label{sec: first_recipe}
The aim of this section is to discuss the simplest possible Dark Bubble construction to explain four-dimensional cosmology, and in view of the discussion in section \ref{subsec: Junction} about co-dimension one hypersurfaces, we will fix $D=5$. This implies that the boundary of the nucleated bubble will have $d = D-1 = 4$ dimensions. 

As a reminder, we will use Greek indices $\{\alpha,\beta,\dots\}$ to denote the five-dimensional bulk coordinates, while Latin ones $\{a,b,\dots\}$ are used to describe coordinates associated with the \textit{induced} geometry on the four-dimensional boundary.\footnote{See also appendix \ref{sec: app_useful} for further notation and conventions.} In this dimensionality, the line invariant \eqref{eq: simple_line_invariant_Heaviside} takes an identical form on either side of the bubble
\begin{equation}\label{eq: basic_global_bubble}
	\text{ds}_{\pm}^{2} = g^{\pm}_{\mu\nu} dx^{\mu} dx^{\nu} =  -f_{\pm}(r) dt_{\pm}^{2} + f^{-1}_{\pm}(r) dr^{2} + r^{2} d\Omega_{3}^{2}\,,
\end{equation}
where
\begin{equation}\label{eq: vacuum_func}
	f_{\pm}(r) = e^{2A_{\pm}(r)} = 1 + k_{\pm}^{2} r^{2} + \chi(r, t, k_{\pm}, q_{1},\dots, q_{m}).
\end{equation}
The model function $\chi(r, t, k_{\pm}, \dots)$ in \eqref{eq: vacuum_func} encodes additional terms from the bulk, e.g.~due to the presence of any bulk mass or charge. As these will mainly be important in the future sections, we set here $\chi =0$.
\begin{figure}[!ht]
	\centering
	\includegraphics[width = \textwidth]{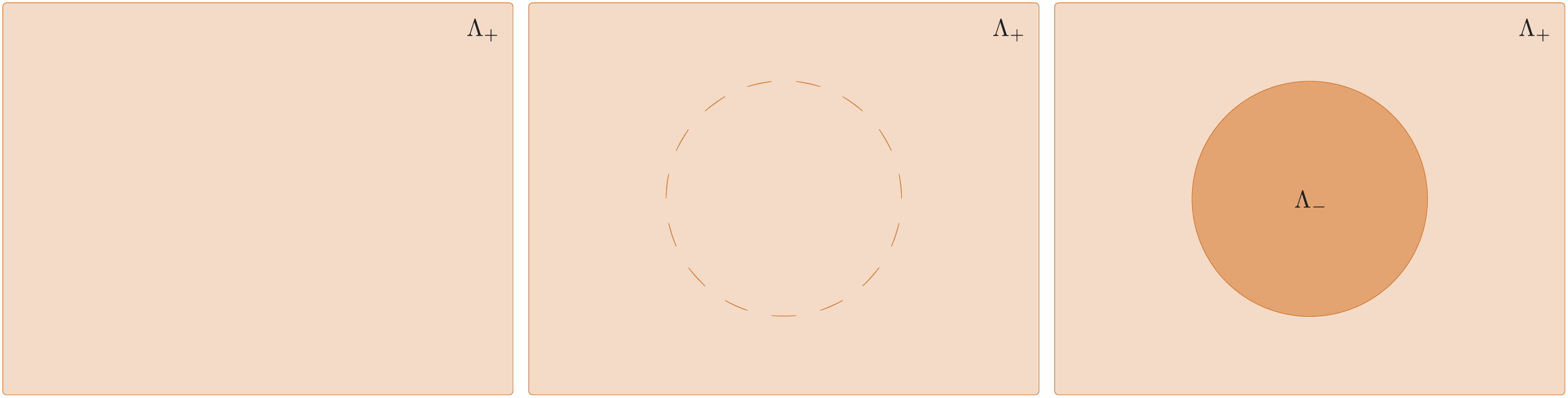}
	\caption{Sketch of the spacetime before and after the nucleation of the bubble mediating between two AdS vacua. \textbf{Left:} An $\text{AdS}_{5}$ space with a given $\Lambda_{+}<0$. \textbf{Center:} At a given moment, such metastable configuration could satisfactorily decay to another AdS vacuum with lower vacuum energy, if the instanton action is minimised. \textbf{Right:} The nucleated bubble, which encloses a lower five-dimensional cosmological constant $\Lambda_{-}<\Lambda_{+}$ will start expanding if its tension $\sigma$ is subcritical.
    }
	\label{fig: db_nucleation}
\end{figure}

As described in section \ref{subsec: Instantons}, the nucleated bubble is a Coleman-de Luccia instanton \cite{Coleman:1980aa}, which has an $O(5)$-symmetry.
The choice of coordinates to describe the bulk geometry and the induced one are
\begin{equation}\label{eq: coordinates}
	x^{\mu} = \{t(\tau), r(\tau), \alpha, \beta, \gamma \}\,, \qquad \qquad  y^{a} = \{\tau, \alpha, \beta, \gamma\}\,.
\end{equation}
The location of the bubble in global time $t$ and in the radial coordinate $r$ will be functions of the proper time $\tau$ experienced by any observer living on the boundary. The first junction condition \eqref{eq: first_junction_condition} requires a common induced line element, which we readily find to be
\begin{equation}\label{eq: induced_FRW}
	\text{ds}^{2}_{\text{ind}} = h_{ab} \dd y^{a} \dd y^{b} =  -N(\tau)^{2}d\tau^{2} + a^{2}(\tau) \dd \Omega_{3}^{2}\,,
\end{equation}
where
\begin{equation}\label{eq: lapse_func}
	N(\tau)^{2} = f(a(\tau)) \dot{t}^{2} - \frac{\dot{a}(\tau)^{2}}{f(a(\tau))}\,.
\end{equation}
A dot denotes differentiation with respect to $\tau$. The lapse function $N(\tau)$ has been introduced to manifest the invariance of the reparametrisation of time. One can always choose the right parametrical relation between $f(a(\tau)), \dot{t}(\tau)$ and $a(\tau)$ such that $N(\tau)=1$. Moreover, one can define the four-dimensional Hubble parameter 
\begin{equation}\label{eq: Hubble_tension}
    H=\frac{\dot{a}}{Na}
\end{equation}
and take $N>0$ and future-directed embeddings, $\dot{t}_\pm>0$, such that Eq.~\eqref{eq: induced_FRW} describes an expanding four-dimensional cosmology, characterised by a Friedmann-Robertson-Lemaître-Walker metric with closed spatial sections.

As discussed previously, the presence of the expanding bubble forces a non-zero induced energy-momentum tensor on the brane, so that the whole configuration remains a solution to the bulk Einstein field equations, and is determined by the second Israel junction condition \eqref{eq: second_junction_condition}. To start, let us assume there are no localised dynamical fields on the brane. This implies that its energy-momentum tensor $S_{ab}$ only receives contributions from its tension $\sigma$.\footnote{For reference, recall that the tension of a D3-brane is $T_{\mathrm{D3}} \propto \ell_{s}^{-4}$, with $\ell_{s}$ the string length. So its dimensionality is $[\text{Length}]^{-4}$.} 
\begin{equation}\label{eq: simple_second_junc}
	S_{ab} = - \sigma h_{ab}
\end{equation}
The second junction condition instructs that this has to match the discontinuity in the extrinsic curvature between the inside and the outside geometries separated by the brane. The wall can be defined implicitly by the level function
\begin{equation}
    \Phi(t,r)=r-a(t)=0\,.
\end{equation}
Since both coordinates are functions of the single variable $\tau$, we can use that $\dv{a}{t}=\dot{a}/\dot{t}$ as well as Eqs. \eqref{eq: def_normal} and \eqref{eq: tangent_vector} to determine the normal and tangent vectors
\begin{equation}
    n^\mu = \left(\frac{\dot{a}}{Nf},\frac{f\dot{t}}{N},0,0,0\right)\,,\qquad e^\mu_a = \begin{pmatrix}
        \dot{t} & 0 & 0 & 0\\
        \dot{a} & 0 & 0 & 0\\
        0 & 1 & 0 & 0\\
        0 & 0 & 1 & 0\\
        0 & 0 & 0 & 1
    \end{pmatrix}\,.
\end{equation}
One can readily check that the norm is $n_\mu n^\mu=1$ as well as the orthogonality relation $n_\mu e^\mu_a = 0$.

The next sensible computation is that of the extrinsic curvature $K_{ab}$ (\ref{eq: extrinsic_curvature}). Basic algebra and careful tracking of the powers yields,
\begin{equation}
	\begin{split}
		K_{\tau\tau} & =\frac{N(\tau)^{2}}{\dot{a}^{2}} \frac{\dd}{\dd \tau}\left[\frac{1}{N(\tau)}\sqrt{f(a) N(\tau)^{2} + \dot{a}^{2}}\right],\\
		K_{ij} & =  -\frac{a}{N(\tau)}\, \gamma_{ij} \sqrt{f(a) N(\tau)^{2} + \dot{a}^{2}},
	\end{split}
\end{equation}
with $\gamma_{ij}$ as the metric on the sphere $S^{3}$. It is then straightforward to compute the second junction condition (\ref{eq: second_junction_condition}). Assuming a pure constant tension brane (\ref{eq: simple_second_junc}), the following expression can be derived
\begin{equation}\label{eq: squared_tension}
	\sigma=\frac{3}{\kappa_5}\left(\sqrt{\frac{f_{-}(a)}{a^2}+\frac{\dot{a}^2}{N(\tau)^2 a^2}}-\sqrt{\frac{f_{+}(a)}{a^2}+\frac{\dot{a}^2}{N(\tau)^2 a^2}}\,\right),
\end{equation}
where $\kappa_{5} = 8 \pi G_{5}$ and $\sigma$ corresponds to the tension of the bubble wall. Note how the tension of the shell is governed by the four-dimensional Hubble parameter $H = \dot{a}/\left(N(\tau)a\right)$ and the difference in the $\text{AdS}_{5}$ scales of the five-dimensional bulk. 

A little bit of algebra and patience reveals a Friedmann-like equation in the form:
\begin{equation}\label{eq: simple_general_friedmann_junction}
	H^{2} = -\frac{1}{a^{2}} + \frac{1}{3}\underbrace{\left(\frac{\kappa_{5}^{2}\sigma^{2}}{12} - \frac{3}{2}\left(k^{2}_{+}+k^{2}_{-}\right) + \frac{27}{4} \left(\frac{k^{2}_{-}-k^{2}_{+}}{\kappa_{5}\sigma}\right)^{2}\right)}_{\Lambda_{4}},
\end{equation}
where we have identified the second term with a four-dimensional cosmological constant $\Lambda_{4}$. Dimensional analysis can easily demonstrate that: $[k_{\pm}] = [\text{Length}]^{-1}$, while $\kappa_{5} = 8 \pi G_{5} = \ell_{5}^{3}$, where $\ell_{5}$ is the five-dimensional Planck length. So $[\kappa_{5}] = [\text{Length}]^{3}$. We also know that $[\sigma] = [\text{Length}]^{-4}$, since it corresponds to an energy density in four dimensions. It is then easy to conclude that the dimensionality of that piece is that of a four-dimensional cosmological constant. What values can it take?
\begin{figure}[h!]
	\centering
	\includegraphics[width = \textwidth]{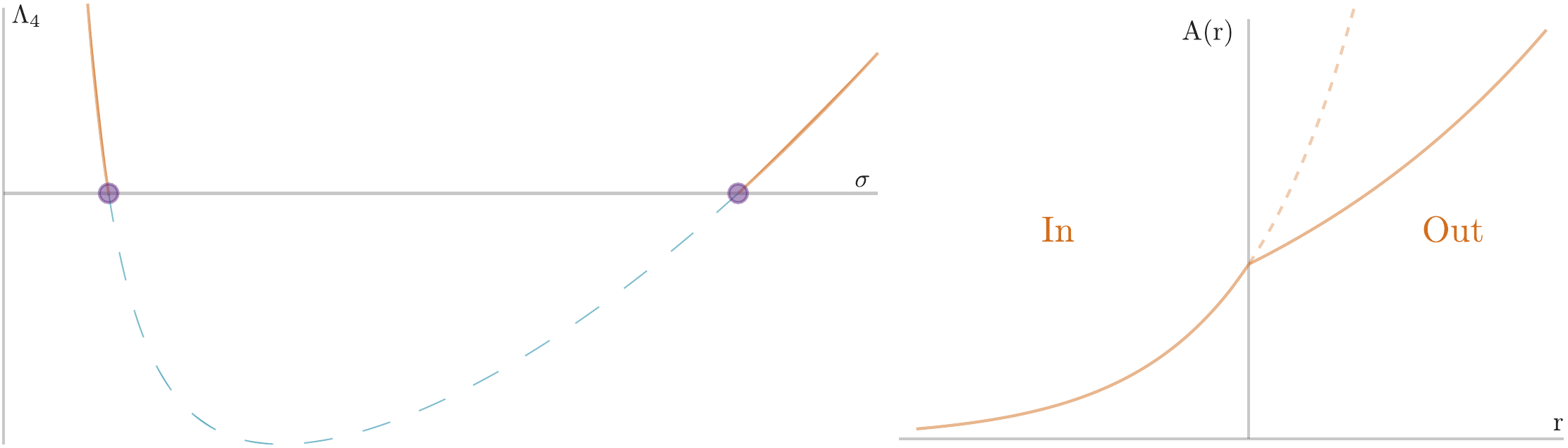}
	\caption{\textbf{Left:} Parametric dependence of $\Lambda_{4}$ on the tension $\sigma$. Since only subcritical branes can nucleate, only the solid lines are valid. The \textcolor{paper_Orange}{orange solid lines} are the values for the Dark Bubble construction, while the \textcolor{paper_Blue}{blue dashed line} are the supercritical values required by the Randall-Sundrum model discussed in section \ref{subsec: braneworlds}. \textbf{Right}: A change of coordinates $r \rightarrow \tfrac{1}{k} \log(kr)$ in the Poincaré patch (\ref{eq: simple_poincare}) reveals the change in the transverse direction warping, which will be reflected in the extrinsic curvature $K_{ab}$. The brane is located at $r=0$, and the spatial sections grow monotonically throughout the AdS throat.}
	\label{fig: zeros_warp}
\end{figure}

Note that the non-linear expression for $\Lambda_{4}$ in Eq. (\ref{eq: simple_general_friedmann_junction}) has two zeros\footnote{Negative values of the tension $\sigma$ have no physical meaning for this construction.} at:
\begin{equation}\label{eq: simple_critical_tension}
	\sigma_{\text{cr}} = \frac{3}{\kappa_{5}} \left(k_{-} \pm k_{+} \right).
\end{equation}
These correspond to the value of the \textit{critical} tension.\footnote{Note that the choice of the solution with the plus sign corresponds to that of the Randall-Sundrum construction discussed in section \ref{subsec: braneworlds}.} Based only in observational evidence, our objective is to find solutions with a small and positive $\Lambda_{4}$, then the lower half of the plot can be omitted. In addition, recall that any nucleated brane according to the \textit{non-susy AdS} conjecture is a non-saturated object, so its tension must be subcritical. This restricts the set of valid solutions with $\Lambda_{4}>0$ to be in the regime:
\begin{equation}\label{eq: simple_restriction_sigma}
	\sigma < \sigma_{\text{cr}} = \frac{3}{\kappa_{5}} \left(k_{-} - k_{+} \right).
\end{equation}
The Friedmann Eq. (\ref{eq: simple_general_friedmann_junction}) can be further simplified, such that the cosmological constant $\Lambda_{4}$ becomes a linear expression of $k_{\pm}$ and $\sigma$. In fact, our main phenomenological target in this chapter is to provide late-time cosmological descriptions, where a \textbf{small} dark energy density $\rho_{\Lambda}$ dominates the dynamics of the induced cosmos. This phenomenological regime can be reproduced when:
\begin{equation}
	k_{\pm}\, a \gg 1, \qquad \qquad \qquad \sigma = (1- \varepsilon) \, \sigma_{\text{\text{cr}}}.
\end{equation}
The first requirement implies that the \textit{scaled} scale factor $a$ is large enough, so that observers living on the hypersurface do not infer any spatial curvature. The second condition adjusts the brane to a tension which is nearly subcritical. Expanding Eq. (\ref{eq: simple_general_friedmann_junction}) for small $\varepsilon$, we can find:
\begin{equation}\label{eq: friedmann_from_junc}
	H^{2} = \left(\frac{\dot{a}}{a}\right)^2=-\frac{1}{a^2}+\frac{8 \pi}{3} \, \frac{ 2 \, k_{-}k_{+}}{k_{-} - k_{+}} G_5\,\left(\sigma_{\text{cr}}-\sigma\right)+\mathcal{O}\left(\epsilon^2\right).
\end{equation}
We can then perform a similar dimensional analysis as above to conclude that $\left[G_{5} \tfrac{k_{-}k_{+}}{k_{-} - k_{+}}\right] = [\text{Length}]^{2}$. This matches four-dimensional Newton's constant $G_{4}$ dimensionality. This will allow us to make the following identifications:
\begin{equation}\label{eq: identifications_dark_energy}
	\kappa_{4} = 2 \frac{k_{-}k_{+}}{k_{-} - k_{+}} \kappa_{5}, \qquad \qquad \qquad \rho_{\Lambda} = \sigma_{\text{cr}} - \sigma.
\end{equation}
We can see that this regime allows us to relate the induced dark energy $\rho_{\Lambda}$ to the "subcriticality" of the nucleated bubble. This requires a tuning of $\varepsilon \sim 10^{-120}$ (in Planck units) to make contact with its observed value. We will see that this somewhat \textit{ad hoc} parameter $\varepsilon$ can find a stringy interpretation in section \ref{sec: energy_scale}. It is also important to note the unique relationship between four and five-dimensional Newton's constant in this model. The difference between the AdS vacuum scales in the denominator of Eq. (\ref{eq: identifications_dark_energy}) already points to an inversion of the common scheme of scales discussed in section \ref{subsec: Swampland}. In fact, when $k_{+}\sim k_{-} \sim k$, one finds that gravity will be a stronger force in four dimensions than five. Although concerns about divergence may make our legs tremble, we will see in section \ref{sec: energy_scale} how this hierarchy is under control when the bubble is embedded in a ten-dimensional description.
\begin{figure}[!ht]
	\centering
	\includegraphics[width = 0.6\textwidth]{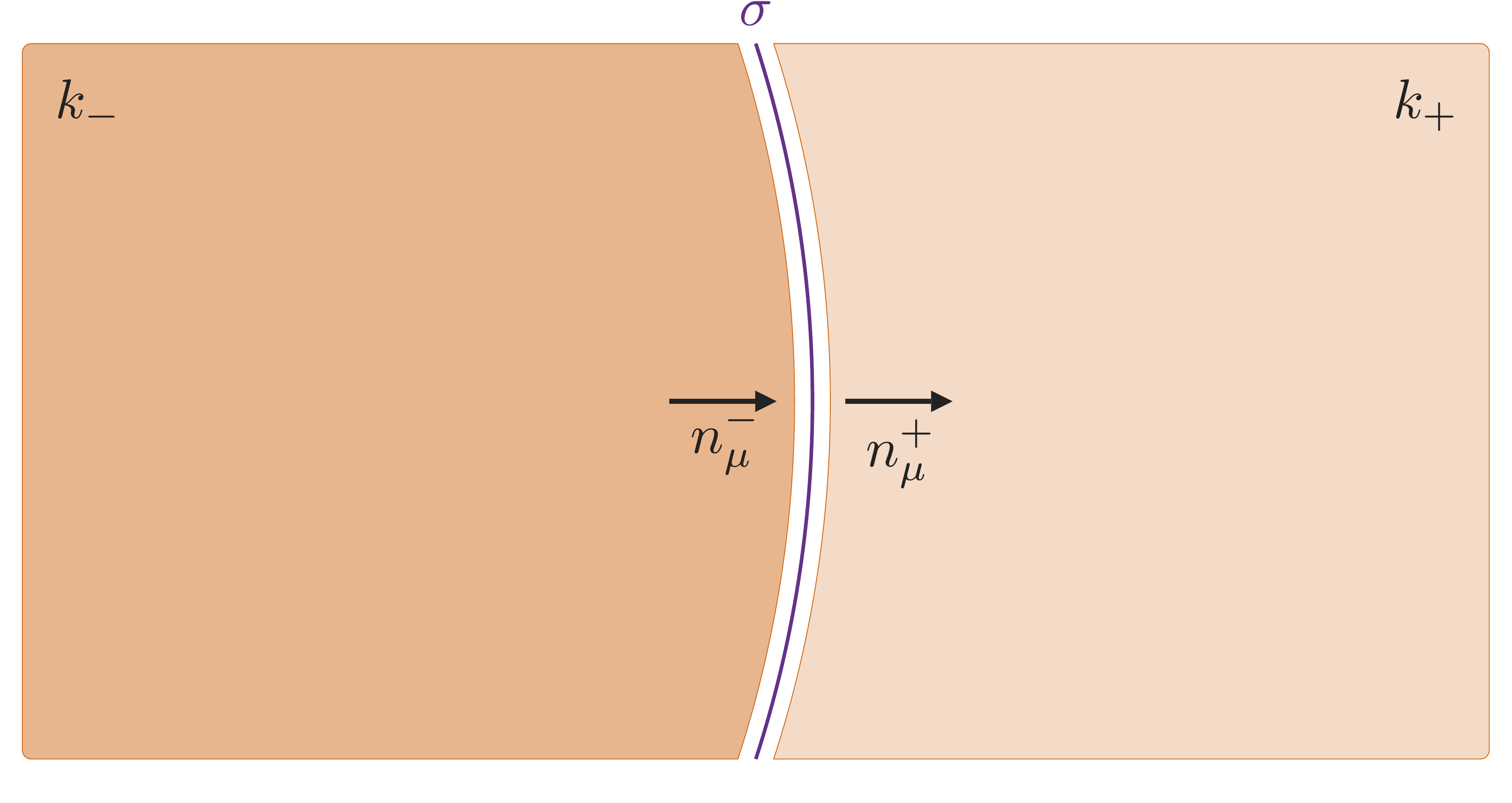}
	\caption{Pictorial representation of the \textcolor{paper_Orange!100!}{inside}/\textcolor{paper_Orange!50!}{outside} distribution of AdS-vacua and the bubble wall with tension $\sigma$ mediating between them. Note the orientation of the normals $n_{\mu}^{\pm}$, which will always point in the direction of increasing volume of spatial sections, contrary to the \textcolor{paper_Blue}{Randall-Sundrum} case in figure \ref{fig: braneworld_warp}. The "bending" of the brane symbolises its dynamical nature, expanding towards the AdS-boundary.}
	\label{fig: inside_inside}
\end{figure}

A comparison between the Dark Bubble and other braneworld constructions is deferred to section \ref{sec: challenges}. The main differences are the asymmetric inside--outside gluing of the bulk geometries and the subcritical tension of the brane entering the junction conditions. In the next section we study how 4d gravity can be embedded in the bubble.
\newpage

%% file: contents/5_gravity_strings.tex
\section{The Dark Bubble's Gravity}
\label{sec: gravity_and_strings}
\begin{tcolorbox}
    In this section you will learn:
    \outcomesgravity
\end{tcolorbox}
In section \ref{sec: Basic Dark Bubble}, we focused on obtaining a positive and small cosmological constant $\Lambda_{4}$ for the induced cosmology living on the $\mathrm{D3}$-brane mediating the decay of two $\text{AdS}_{5}$-vacua. While this is a great innovative way to explain four-dimensional dark energy from a higher-dimensional point of view, it is for sure not enough to properly address cosmological phenomenology in this framework. At the end of the day, nothing has been said so far about any other induced energy densities, such as matter or radiation, other than that of dark energy $\rho_{\Lambda}$. In order to match the observational evidence of our cosmos, we need to extend this phenomenological bubbly-construction, so that it can predict the existence and host familiar four-dimensional energy densities $\rho_i$ on the expanding brane.

Naively, one would be tempted to just place any content \textbf{on} the mediating hypersurface and treat that as a localised source within the induced four-dimensional cosmos. However, our elementary intuition on general relativity would cry if we stopped caring after placing the content. We should infer that the presence of any energy density on the brane will somehow ``distort'' the brane curvature, which simultaneously will force the bulk where it is embedded to change (\textit{to backreact}) and accommodate the new set-up. Similarly, any content decorating the bulk geometry will generate changes on the hypersurface extrinsic curvature, which can give rise to new terms to be interpreted as localised energy densities on the brane. In summary, neither the bulk nor the brane passively lives in a fixed geometry. However, accounting for this dynamical behaviour does not necessarily require us to introduce any additional matter in the bulk. Sources localised on the brane generate a higher-dimensional gravitational response, whose form depends on the chosen boundary conditions. The question is then not only what content we place \textbf{on} the bubble, but \textbf{also} how we can complete the gravitational problem beyond it.

This can be easily seen in the recent holographic-regulator construction, which gives us a clean understanding of the aforementioned interplay: its mixed boundary condition completes the bulk response, clarifies the sign of induced gravity, and predicts a weakening of the force around the AdS scale \cite{Danielsson:2025ffk}. 

However, any impatient reader willing to decorate the induced cosmology as fast as possible is gently invited to take a shortcut and visit section \ref{sec: Decorating}. Although, learning to run without having developed a steady and solid walk may not be the best idea... Therefore this section, inspired by \cite{Banerjee:2020ab, Banerjee:2020aa, Danielsson:2025ffk}, aims to explore a more primitive question underlying that of induced energy densities:
\begin{discussionbox}
\begin{center}
How does \textbf{gravity} behave across dimensions, and how do matter and its bulk-brane backreaction give rise to the gravitational response experienced by an observer on the bubble?
\end{center}
\end{discussionbox}

Let us elaborate on the structure of this section: Subsection \ref{sec: brane_bending} is devoted to showing how a naive treatment of matter on the brane makes the bubble bend downward and produces an apparently pathological negative contribution to the localised four-dimensional energy density. Subsection \ref{sec: recovering_4d_gravity} will explore how hanging strings and their bulk response recover four-dimensional gravity. This familiar gravitational description will be further discussed in subsection \ref{sec: reversed_gc}, where we will explore the geometrical view of how the bulk and brane contributions combine into the effective four-dimensional source. Finally, in subsection \ref{sec: holoregulator}, we will introduce the recently proposed \textit{holographic regulator} \cite{Danielsson:2025ffk}. This second approach will provide a cleaner understanding on how the boundary conditions control the response and its behaviour across scales.

\subsection{Why does \textit{just} matter on the brane seems to fail?}
\label{sec: brane_bending}

\subsubsection{An infamous sign}
\label{sec: sign_anomaly}
Let us start our study on brane localised matter by tackling a simple everyday experience: if one places an object on a stretched-out sheet, the sheet will sag down in response to the presence of such an object, will it not? Given an accurate interpretation of curvature change due to the presence of localised matter, should a higher dimensional situation not be ``similar'' in concept? Could this somehow be related to the sign of the induced energy density?

For simplicity in further computations and concept development along this section, we will assume the following points:
\begin{itemize}
    \item First, the bulk where the brane is embedded will be empty, i.e. it is regular AdS.
    \item In addition to this, we are interested in presenting results for late-time cosmologies, in such a way that the bubble's patch of interest looks flat along the throat direction. This can be easily seen by changing the variables to Poincaré coordinates with conformally flat slices along the radial direction, giving\footnote{Starting from a Poincaré line invariant (\ref{eq: simple_poincare}), the required change of variables is $r = \tfrac{1}{k} \log \left(k \zeta\right)$. Notice that the throat direction is always represented by the letter $r$, although the warping associated with this direction may vary from chapter to chapter.}
    \begin{equation}\label{eq: strings_flat_metric}
        \dpar s_{5}^{2} = \dpar r^{2} + a(r)^{2}\eta_{ab}\dpar x^{a}\dpar x^{b},
    \end{equation}
    with the scale factor $a(r) = e^{kr}$.
    \item Let us freeze the expansion of the bubble and assume that it is located at $r=r_{0}$. Note that in this set of coordinates, the Poincaré horizon sits at $r\rightarrow -\infty$, while the boundary to $\text{AdS}_{5}$ is at $r\rightarrow \infty$.
\end{itemize}

The situation described above is our starting point to understand the concept of the \textbf{backreaction}. The line invariant (\ref{eq: strings_flat_metric}) represents a five-dimensional empty space with conformally flat slices along the throat direction $r$. Any kind of source settling there, not only on the bubble, but in the whole ambient space, will cause a deformation of the bulk. The new geometry, which contains information about the presence of the source, is called \textbf{backreacted} geometry. This is something you have already faced in your general relativity training; take a Minkowski metric, encode a localised matter source through the energy-momentum tensor and solve for the Ansatz of a new geometry that takes into account the presence of this mass.\footnote{Spoiler alert: Schwarzschild line-invariant.}

However, this specific brane-bending case could be a little bit more convoluted than the previously described. Therefore, let us then consider perturbations of the bulk metric in the presence of induced matter sitting on the brane. These would be described by two different perturbation parameters on the brane:
\begin{enumerate}
    \item The strength of the source, with perturbation parameter $\chi_0/\xi$, where $\chi_0$ is a geometrical source amplitude with dimensions of length.
    \item The large-distance expansion along the brane, controlled by $(ka\xi)^{-1}$, where $a\xi$ is the proper radial distance.
\end{enumerate}

These aforementioned changes only apply to the geometry \textbf{on} the brane. We should also take into account how this deformation takes place along the AdS-direction $r$. This change is correlated with how ``big'' the adjustment is in the $\xi$ coordinate. The position of the brane along the $\text{AdS}_{5}$ direction, taking into account the bending, is given by $r=\tilde{r}+f(\xi)$. Up to leading order in large proper radius, all these changes can be captured by the following line invariant:
\begin{equation}\label{eq: strings_backreact}
    \dpar s_{\rm back}^{2} = \dpar \tilde{r}^{2} + a(\tilde{r})^{2} \left[-\left(1 - \frac{4\chi_0}{\xi} + 2 F(\xi)  \right)\dpar t^{2} + \left(1 + \frac{2\chi_0}{\xi} + 2 F(\xi)  \right)\dpar \xi^{2} + \xi^{2} \dpar \Omega_{2}^{2}\right],
\end{equation}
where $\d \Omega_{2}^{2}$ is the line invariant of the two-sphere in the usual spatial sections and $F(\xi)$ is a function on $\xi$ which can be written as
\begin{equation}\label{eq: strings_gauge}
    F(\xi) = k\, f(\xi) = \frac{\chi_0}{2\xi},
\end{equation}
so that the metric (\ref{eq: strings_backreact}) is a solution of Einstein's equation, up to linear order in the perturbation expansion commented above.\footnote{A more detailed discussion on how to reach this line invariant can be found in \cite{Banerjee:2020ab}.}

The next step is to compute Israel's junction condition (\ref{eq: simple_second_junc}). However, one has to be careful in this case; the induced energy-momentum tensor will not only be that of a brane (with $\rho=-p$), but will also have contributions coming from the induced matter on top. This implies $S_{ab}=T_{ab}^{\text{brane}}-\sigma h_{ab}$. This yields
\begin{equation}\label{eq: strings_junction_case_1}
    \frac{1}{2\kappa_5}\left[\partial_{r} h_{ab}\right]_{-}^{+}+\frac{\sigma}{3} h_{ab}=-\left(T_{ab}-\frac{1}{3} T h_{ab}\right),
\end{equation}
where we have exploited the fact that $K_{ab}=\tfrac{1}{2}\partial_{r}h_{ab}$ in the coordinates (\ref{eq: strings_flat_metric}) and $\left[K\right]_{+}^{-}=\tfrac{\kappa_{5}}{3}\left(4\sigma-T\right)$, with $T=h^{ab}T_{ab}$, with the dropped superscript ``brane'' for neater notation.

There is a problem in our previous line of reasoning; although Eq. (\ref{eq: strings_junction_case_1}) accounts for the presence of induced matter on the brane, the induced metric $h_{ab}$ does not completely reflect any deformations of the bulk geometry. In other words, Eq. (\ref{eq: strings_junction_case_1}) is aware of the matter density $\rho$ but not of the deformation induced on the brane. Any Gaussian normal\footnote{Normal as we also demand that no perturbation is present along the radial direction $r$, i.e. $\delta g_{\mu r}=\delta g_{rr}=0$.} perturbation on the bulk geometry of the form $g_{\alpha\beta}\rightarrow g_{\alpha\beta}+\delta g_{\alpha\beta}$ will induce a metric $a(r)^{2}\eta_{ab}\rightarrow a(r)^{2}\eta_{ab}+\hat{\gamma}_{ab}$, where $\hat{\gamma}_{ab}$ is the induced perturbation piece, caused by the matter density $\rho$ and its three-dimensional radial $\xi$ deformation. This implies that the correct junction condition to consider should be:
\begin{equation}\label{eq: strings_junction_case_2}
    \frac{1}{2\kappa_5}\left[\partial_{r} \hat{\gamma}_{ab}\right]_{-}^{+}+\frac{\sigma}{3} \hat{\gamma}_{ab}=-\left(T_{ab}-\frac{1}{3} T \eta_{ab}\right).
\end{equation}

We are not done yet: due to the presence of matter $\rho$, in a similar way to the aforementioned sheet bending under the weight of the mass above, the bending of the brane in the $\text{AdS}_{5}$ radial direction will make the junction conditions hard to apply. The position of the brane will be given in terms of two different functions $r=f_{\pm}(\xi)$, depending on which side, i.e. inside/outside, you look from. This requires us to apply two diffeomorphisms on the outside and inside to bring the brane back to $r=0$, as it has been deformed due to the presence of the mass. This implies that $f(\xi)<0$ represents the brane bending ``down'', towards the Poincaré horizon. Conversely, $f(\xi)>0$ means that the brane bends ``upwards'', towards the AdS boundary. Requiring the brane to sit at $r=r_{0}=0$ in the new coordinates from both sides, one finds the following:\cite{Padilla:2005aa}
\begin{equation}
    r \rightarrow r-f(\xi), \quad \xi^a \rightarrow \xi^a+\frac{1}{2k}\left(1-a^{-2}\right)\partial^a f(\xi)+w^a(\xi),
\end{equation}
where $w^a(\xi)$ is an arbitrary function of the transverse coordinates. In these new coordinates, the induced metric perturbation piece $\gamma_{ab}$ becomes:
\begin{equation}\label{eq: string_deformation_metric}
\hat{\gamma}_{ab}=\gamma_{ab}+\frac{1}{k}\left(1-a^2\right)\partial_a \partial_b f+2kf\,h_{ab}-2a^2\,w_{[a,b]},
\end{equation}
where $w_{[a,b]}=\tfrac12\left(\partial_{a}w_{b}+\partial_{b}w_{a}\right)$. Introducing Eq. (\ref{eq: string_deformation_metric}) into the junction condition (\ref{eq: strings_junction_case_2}) evaluated at $r=r_{0}$ and imposing continuity of the induced metric one finally obtains:\cite{Banerjee:2020aa}
\begin{equation}
    \frac{1}{2 \kappa_5}\left[\partial_{r} \gamma_{ab}\right]_{-}^{+}+\frac{\sigma}{3} \gamma_{ab}=-\Sigma_{ab}\,,
\end{equation}
where the tensor $\Sigma_{ab}$ is given by:
\begin{equation}\label{eq: strings_sigma_tensor}
\Sigma_{ab}=\underbrace{\left(T_{ab}-\frac{1}{3} T \eta_{ab}\right)}_{\text{matter content}}-\underbrace{\frac{1}{\kappa_5}\left(\frac{1}{k_{+}}-\frac{1}{k_{-}}\right) \partial_a \partial_b F(\xi)}_{\text{bending contribution}}.
\end{equation}
The \textit{effective} four-dimensional energy-momentum tensor $\Sigma_{ab}$ carries information on how much the brane bending contributes on the brane's energy-stress tensor. The first term on the right hand side of equation (\ref{eq: strings_sigma_tensor}) remains the same, but the second term is a result of the deformation (\ref{eq: string_deformation_metric}). This part contains the bending sample $F(\xi)$ of the backreaction (\ref{eq: strings_backreact}). This diffeomorphism freedom allows us to choose a bending gauge $F(\xi)$ such that $\Sigma_{ab}$ becomes traceless, which yields:\cite{Padilla:2005aa}
\begin{equation}\label{eq: strings_bending}
    T=-\frac{3}{\kappa_5}\left(\frac{1}{k_{+}}-\frac{1}{k_{-}}\right) \partial^{a}\partial_{a} F(\xi),
\end{equation}
with $T=h_{ab}T^{ab}$ as the trace of the energy-momentum tensor on the brane. Recall that $F(\xi)\sim f(\xi)$, which was defined above as the ``gauge'' that identifies how much the brane bends in response to the presence of matter. In this sense, Eq. (\ref{eq: strings_bending}) can be used to determine how much and in which \textbf{direction} the brane bends with a non-zero energy-stress tensor $T_{ab}$.

Let us now connect this to our daily-life intuition on bending sheets. From a geometrical point of view, when the brane \textbf{sags down}, this means that $r_{\text{brane}}<0$ from a flat gauge perspective. This is then encoded in the gauge factor $f(\xi)<0$. As $k=L_{\text{AdS}}^{-1}>0$, this means $F(\xi)<0$. For a static point source, the solution that vanishes far from the source has $F(\xi)\propto-1/\xi$, so that $\partial^{a}\partial_{a}F\propto\delta^{(3)}(\boldsymbol{\xi})$. Keeping in mind the negative sign in the RHS of Eq. (\ref{eq: strings_bending}), we see that $T=T^{0}{}_{0}=-\rho<0$. This negative trace is consistent with a positive physical density; it is not, by itself, the negative effective contribution discussed below. 

\begin{figure}[h!]
    \centering
    \includegraphics[width=\textwidth]{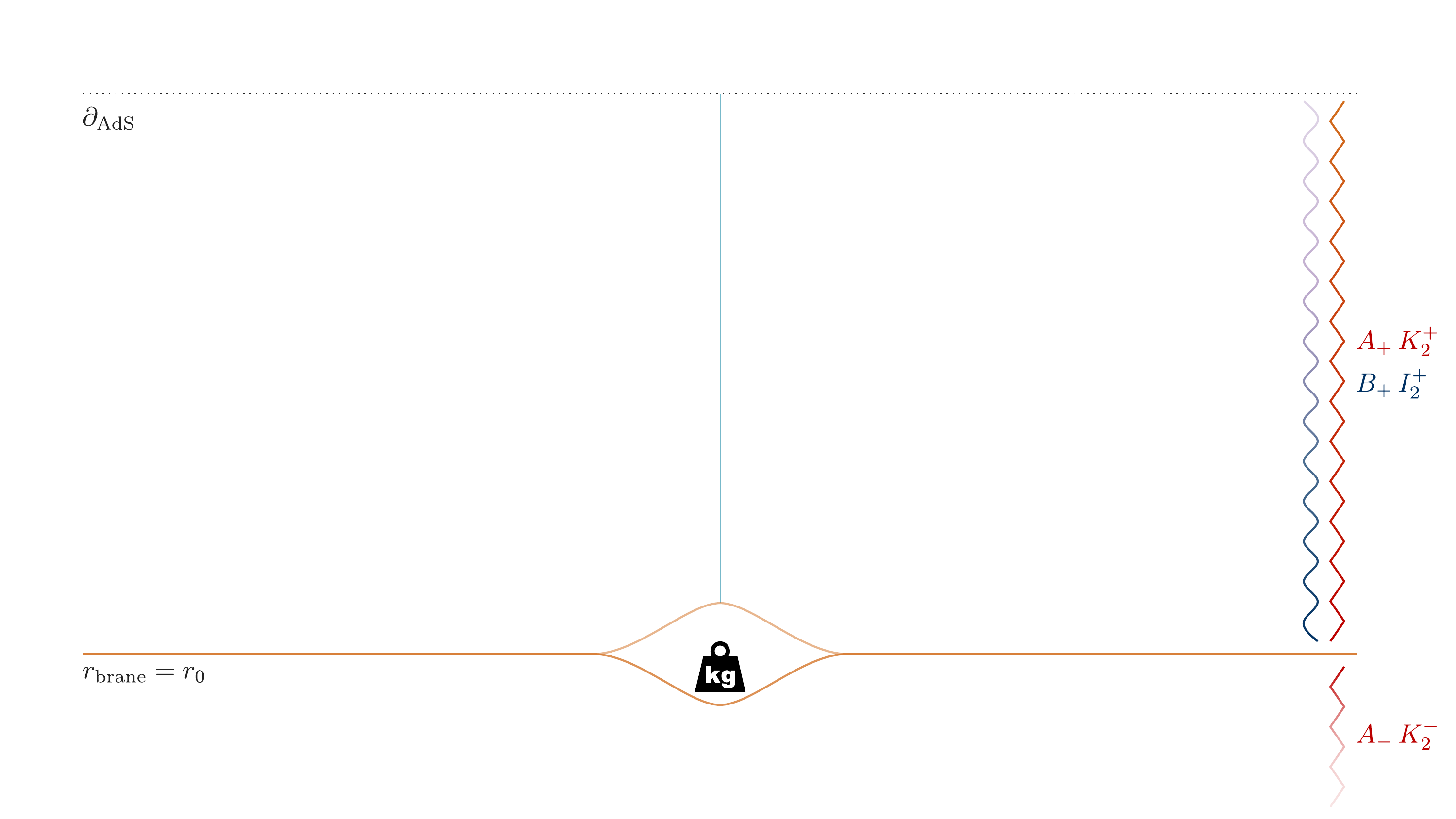}
    \caption{Sketch  of the bubble, whose boundary responds to the presence of sources. Strings with end point on the brane will deform the conformally flat geometry and pull up from the brane. The opposite case would be generated by masses \textbf{on} the brane, which will sag down the brane, yielding a negative contribution to the four-dimensional energy-momentum tensor. When four-dimensional point particles are understood as the end points of radial stretching strings, one can describe the brane at a fixed coordinate position, while its induced metric remains perturbed. Those strings will source non-normalisable modes $K_{2}^{\pm}$ in the bulk, required to have a healthy four-dimensional graviton propagator.}
 \label{fig: string_pull}
\end{figure}

But what can make the brane bend upwards? Turning back (again) to our sheet example, we can easily infer how to bend the brane upwards: by pinching it up. Probably, if the pinch is very local, we may break some of the surface threads and we could pull a perpendicular stretched thread that would bend upwards its surrounding area, like the sketch in Fig \ref{fig: string_pull}.

This naive perspective could easily be translated to our higher-dimensional braneworld approach in the form of \textbf{hanging} radially stretched strings. The end points of such strings will be placed \textbf{on} the brane and they will extend all the way to the AdS boundary.

At this stage, it is important not to over-interpret the minus sign issue. The conclusion is not that the Dark Bubble predicts \textit{negative} energy density matter on the brane. We should rather think of it as an incomplete description in which one places matter directly on the brane while ignoring the accompanying bulk gravitational response. The apparent wrong sign is therefore best understood as a clue pointing to the bulk's role in restoring a consistent four-dimensional interpretation.

\subsubsection{Strings to the rescue}
\label{sec: strings_to_rescue}

As we have seen in the previous section, we are motivated to understand a point particle living \textit{on} the brane as the end point of a semi-infinite stretching string in the AdS-bulk. In this way, we will recover a healthy positive four-dimensional energy density interpretation. Let us then study how the presence of such strings decorates the five-dimensional geometry and has relevant implications in the bulk-brane gravity interplay.

The dynamics of these proposed strings are controlled by the Polyakov action \cite{Polchinski:1998aa},
\begin{equation}\label{eq: strings_polyakov}
    S_{\rm string}= -\frac{1}{2} T_{s} \int d^2 \xi \sqrt{|\omega_{\alpha \beta}|}\,\omega^{\alpha \beta} \partial_\alpha X^\mu \partial_\beta X^\nu g_{\mu \nu}.
\end{equation}
Note that $\omega_{\alpha \beta}$ represents the world-sheet's metric, with the indices $\{\alpha,\beta\}$ representing its coordinates, while the usual indices $\{\mu,\nu\}$ refer to the coordinates of the target space (i.e. our bulk space). $T_{s}$ is the fundamental tension of the string, given by:
\begin{equation}
    T_{s} = \frac{1}{2 \pi \alpha'}.
\end{equation}
The associated energy-momentum tensor of one of these strings can be computed by varying the action (\ref{eq: strings_polyakov}) with respect to $g_{\mu\nu}$. This gives:
\begin{equation}\label{eq: strings_tensor_string}
    T^{\mu\nu} = -T_{s}\int \dpar^{2}\xi \tfrac{1}{\sqrt{|g_{\mu\nu}|}}\sqrt{|\omega_{\alpha \beta}|}\,\omega^{\alpha \beta} \partial_{\alpha}X^{\mu}\partial_{\beta}X^{\nu} \delta^{5}\left(X-x\right),
\end{equation}
where the $\delta$-function represents the source divergences due to the presence of the string, i.e. the position at which it is localised. In order to simplify our computations, we will use the \textit{static} gauge of the string. This is $\xi^{0}=t$ and $\xi^{1}=r$. It is then easy to see that the only non-vanishing components of the energy-momentum tensor are given by \cite{Banerjee:2020ab}:
\begin{equation}
    T^{t}{}_{t} = T^{r}{}_{r} = -\frac{T_{s}}{a(r)^{3}}\, \delta\left(x^{a}-x^{a}_{0}\right),
\end{equation}
where $x^{a}$ describes the three spatial directions tangent to the wall of the bubble and $x^{a}_{0}$ the exact position of the string on it. However, there is a catch here. This energy-momentum tensor corresponds to an equation of state $p_r=-\rho$ along the throat direction $r$ and $p_\perp=0$ in the transverse directions. With our metric signature, $T^t{}_t=-\rho$, so the negative mixed components describe a positive density and a longitudinal tension. This is consistent with what to expect from a string stretched \textit{infinitely} in the radial direction. But this is not what we assumed in the third point stated above. In this sense, we need to ``cut'' the string to end at the brane. This implies that the pressure component of the energy-momentum tensor should also be cut in the radial direction. This can be done by a Heaviside function $\Theta(r)$, such as that:
\begin{equation}\label{eq: strings_pressure}
    T^{r}{}_{r} = -\frac{T_{s}}{a(r)^{3}}\, \delta\left(x^{a}-x^{a}_{0}\right)\, \Theta(r-r_{0}).
\end{equation}
One can then obtain the new associated energy density of a string ending on the brane by imposing the covariant conservation\footnote{This is the analogous Bianchi identity to the right-hand side of Einstein's equation so that the whole construction remains consistent.} $\nabla_{\alpha} T^{\alpha}{}_{\beta}=0$, which requires $T^{t}{}_{t}$ to be:
\begin{equation}\label{eq: strings_energy_density}
    T^{t}{}_{t} = -\frac{T_{s}}{a(r)^{3}}\, \delta\left(x^{a}-x^{a}_{0}\right)\,\Theta(r-r_{0})
    - \frac{T_{s}}{k}\frac{1}{a(r)^{3}}\, \delta\left(x^{a}-x^{a}_{0}\right)\, \delta\left(r-r_{0}\right).
\end{equation}
The physical density is $\rho=-T^t{}_t$, so both terms contribute positively. The first term of the previous expression is already known: it corresponds to the string stretching along the bulk, down to the position of the ``frozen'' brane. The second term is the interesting one; in fact, such scaling for the energy density localised on the brane $r=r_{0}$ should not be new to those familiar with classical cosmology. As is well-known, non-relativistic matter decays as $\rho_{\rm matter}\sim a^{-3}$. This implies that the endpoint on the brane acts as a point particle in the induced expanding cosmology, with mass given by \cite{Banerjee:2020ab}:
\begin{equation}\label{eq: strings_mass_particle}
    M_{\rm particle} = \frac{T_{s}}{k}.
\end{equation}
This is our very first proposal to decorate the induced cosmos. Radially stretching strings in the bulk will induce massive particles on the bubble's wall.\footnote{Note that expression (\ref{eq: strings_mass_particle}) may be of concern to the reader; current estimates of $T_s$ and $L_{\text{AdS}}$ would easily bring the mass of induced particles to be of $M_{\rm Pl}$ order. To induce ordinary particles, one would need non-fundamental strings with one endpoint on the brane and stretching up to the AdS boundary. An interesting possibility could be to have $n$ coincident $\mathrm{D3}$-branes along the radial direction $r$ but at different positions in the compact dimensions $S^5$ in the string theory embeddings discussed in section \ref{sec: Embedding}. Strings stretching between different branes would have the potential to induce standard model-like particles \cite{Polchinski:1998aa,Blumenhagen:2013aa}.}
This can be thought of as a point mass suspended by a string in the gravitational well of the $\text{AdS}_{5}$ space. As the universe expands and the brane moves upwards, the string pulls the point mass so that it can move along the brane, ensuring the aforementioned covariant conservation.

It is relevant to notice that this extension along the radial direction is not incidental. The stretched strings supply the bulk profile required for effective four-dimensional gravity at long wavelengths \cite{Banerjee:2020aa}. This is a feature of this construction, rather than a general obstruction to brane-localised sources in a non-compact bulk. We will return to this point in the next section, where the graviton perturbation will be decomposed into its bulk modes. In this construction, the endpoint must therefore be attached to a string stretching into the bulk, so that the source is extended in the same direction along which gravity propagates.

Beyond providing massive yet useful defects on the wall, we will see that hanging strings also play a central role in shaping how gravity is felt along the bubble. Their presence adds extra matter and it also changes how the higher-dimensional gravitational field behaves close to the brane. Further information on their dynamics and related topics can be found in \cite{Banerjee:2020ab}. In the next section we will show that this string backreaction provides a natural bulk input needed to recover a sensible four-dimensional graviton propagator on the brane.

To conclude this section, it is interesting to highlight that the constancy of eq. \eqref{eq: strings_mass_particle} is intimately related to the fact that the bulk geometry is $\text{AdS}$. To see this, one can follow the strategy of \cite{Basile:2020ab} and consider a more general metric of the form
\begin{equation}\label{eq:generalized_AdS_lanza}
    ds^2 = d\xi^2 + \Omega(\xi)^2 \gamma_{\mu \nu}(x) \, dx^\mu dx^\nu \, ,
\end{equation}
where $\xi$ plays the role of the $z$ coordinate of the Poincaré slicing of $\text{AdS}$. The $\text{AdS}$ case corresponds to picking $\Omega(\xi) = e^{-\xi/L_\text{AdS}}$. In order to describe the endpoint of a string moving on the brane, \cite{Basile:2020ab} evaluated the Nambu-Goto action for string embedding coordinates $X^\mu(\tau,\sigma)$ and $\xi(\sigma)$ such that $X^\mu(\tau,\sigma_\text{brane})=x^\mu(\tau)$ yields the worldline of the particle at the endpoint of the string where $\sigma = \sigma_\text{brane}$. Notice that the radial embedding coordinate $\xi$ does not depend on $\tau$: the string is taken to be ``straight''. The on-shell variation of this Nambu-Goto action then matches the variation of the particle action
\begin{equation}\label{eq:induced_particle_action_lanza}
    S_\text{particle} = - M_\text{particle} \int d\tau \, \Omega(\xi(\sigma_\text{brane})) \sqrt{-\dot{x}^2} \, ,
\end{equation}
where the warp factor $\Omega$ matches the metric determinant for the worldline, and
\begin{equation}\label{eq:induced_particle_mass_lanza}
    M_\text{particle} = T_s \int_{\xi_{\rm brane}}^{\xi_f} d\xi \,\frac{\Omega(\xi)}{\Omega(\xi(\sigma_\text{brane}))}
\end{equation}
is an integral over the string. Holding $\xi_f$ fixed, we see that the constancy of the mass as a function of $\xi_\text{brane} \equiv \xi(\sigma_\text{brane})$ requires
\begin{equation}\label{eq:mass_constancy}
    \Omega'(\xi) = - \, \frac{T_s}{M_\text{particle}} \, \Omega(\xi) \, ,
\end{equation}
which recovers an $\text{AdS}$ geometry.

\subsection{Recovering four-dimensional gravity with hanging strings}
\label{sec: recovering_4d_gravity}

Let us now turn to one of the mechanisms that resolve the aforementioned sign issue discussed in the previous section. The key point is that this ``pathology'' arose because matter was treated as if it lived only \textbf{on} the brane, without specifying the appropriate bulk response and its boundary conditions. However, recovering a healthy four-dimensional description requires understanding how gravity propagates in the full Dark Bubble's boundary-bulk-brane system. In AdS language, this will amount to determining how the normalisable and non-normalisable modes enter the bulk solution.

As the idea of this \textit{invitational} lecture notes is to be self-contained, we will now present an extremely short and concise description of AdS modes, but we recommend the curious reader to check the rich literature to get deeper insights on this topic \cite{Witten:1998aa, Nastase:2007aa, Klebanov:1999tk, Maldacena:2024qlf}.
When we solve the bulk equations of motion near the AdS boundary, fields (including the graviton) admit two independent solutions:
\begin{itemize}
    \item \textit{normalisable modes}: The more rapidly decaying solution is called normalisable and it has finite norm with respect to the natural inner product in AdS. From a holographic dictionary perspective, it can be interpreted as energy changes in the dual theory on the boundary, i.e. the expectation value of an operator in the dual theory.
    \item \textit{Non-normalisable modes}: The more slowly decaying solution is called non-normalisable. It is not square-integrable in the bulk, and it plays the role of a source or deformation of the boundary theory.
\end{itemize}

In the Dark Bubble picture, hanging strings provide precisely such latter sources \cite{Banerjee:2020ab}. Their presence in the bulk turns on non-normalisable metric modes, which we can think of as fixing the ``background'' gravitational field seen on the brane. By contrast, fluctuations of operators localised on the bubble (i.e. fluctuations of the stress tensor or other operators built from brane fields) are encoded in the normalisable part of the bulk solution. The interplay between these two types of modes, and the way strings populate the non-normalisable sector while brane operators populate the normalisable one, will be central to our derivation of a healthy four-dimensional graviton propagator on the Dark Bubble.

\subsubsection{String sourcing non-normalisable modes}
\label{sec: hanging_strings}

In order to compute the four-dimensional graviton propagator on the bubble's boundary, let us start again from our well-known geometry (\ref{eq: strings_flat_metric}), but this time we add a small perturbation parallel to the boundary directions,
\begin{equation}\label{eq: perturbed_metric}
    \mathrm{d}s^2 = \mathrm{d}r^2 
    + a^2(r)\,\bigl(\eta_{ab} + h_{ab}(r, x^{c})\bigr)\,\mathrm{d}x^a\,\mathrm{d}x^b.
\end{equation}
For simplicity, it is convenient to work with the trace-reversed combination
\begin{equation}\label{eq:trace_reversed}
    \bar{h}_{ab} = h_{ab} - \frac{1}{2}\,\eta_{ab}\,h,
    \qquad h = \eta^{ab}h_{ab}.
\end{equation}
We further decompose $\bar{h}_{ab}$ into its trace and a transverse traceless part,
\begin{equation}\label{eq:decomposition}
    \bar{h}_{ab} = \chi_{ab} + \frac{1}{4}\,\eta_{ab}\,\bar{h}, 
    \qquad \eta^{ab}\chi_{ab} = 0, 
    \qquad \partial^a\chi_{ab} = 0.
\end{equation}
The tensor $\chi_{ab}$ is the transverse traceless (TT) perturbation that carries the physical, propagating graviton degrees of freedom along the wall. It is often useful to absorb the scale factor into the fluctuation, so that the radial dependence appears with a simpler kinetic term. We therefore define
\begin{equation}\label{eq:chi_rescaled}
    \gamma_{ab}(r,x^c) = a^2(r)\,h_{ab}(r,x^c),
\end{equation}
and we will work with the TT part of $\gamma_{ab}$, which we keep denoting by $\chi_{ab}$ for notational simplicity. With this rescaling, all explicit factors of $a(r)$ are moved into the effective potential for the fluctuation. If we now compute the five-dimensional Einstein equations at leading order in the metric perturbation $h_{ab}(r, x^c)$ and take its \textbf{trace}, we find:
\begin{equation}\label{eq: trace_linear_eq}
    a(r)^{-2}\,\partial_c^2\,\bar{\gamma} 
    + 3\, \bigl(\partial_r^2 - 4k^2\bigr)\bar{\gamma} 
    = -2\kappa_5^2\,\Sigma,
\end{equation}
where $\bar{\gamma}$ is the trace of the trace-reversed rescaled metric $\gamma_{ab}$ and $\Sigma$ is the TT part of the brane stress tensor's trace. We now need to subtract Eq. (\ref{eq: trace_linear_eq}) from the non-traced linearised Einstein equations, so that we properly account for the traceless graviton mode. This yields:
\begin{equation}\label{eq: tensor_eq}
    \Box\chi_{ab} 
    + \bigl(\partial_r^2 - 4k^2\bigr)\chi_{ab} 
    = -2\kappa_5^2\,\Sigma_{ab},
\end{equation}
Eq. \eqref{eq: tensor_eq} has exactly the same form as the equation of motion for a minimally coupled massless scalar in AdS$_5$, so all the standard machinery of AdS mode analysis can be applied directly to $\chi_{ab}$. It will be quite convenient to work in momentum space to easily address propagation dynamics. A transverse Fourier transform on Eq. (\ref{eq: tensor_eq}) results in:
\begin{equation}\label{eq:ode}
    \left(\partial_r^2 - 4k^2 - \frac{p^2}{a^2(r)}\right)
    \hat{\chi}_{ab}(r, p) = -2\kappa_5^2\,\hat{\Sigma}_{ab}(p),
\end{equation}
where $\{\hat{\chi}_{ab}, \hat{\Sigma}_{ab}\}$ represent the transverse Fourier transforms of the trace-removed metric and stress tensor, respectively.

Observe that previous computations are valid for a general $\text{AdS}_{5}$ empty bulk. However, we have to mind the presence of the brane, whose expansion will be assumed again frozen. This implies the brane to sit at a fixed scaled factor $a_s=a_{+}=a_{-}$. As we have been discussing along this chapter, the presence of the brane and its backreaction to the bulk geometry will have relevant consequences on how gravity behaves and propagates on the four-dimensional induced geometry. In order to understand this, it will be instructive to first solve for a massless minimally coupled scalar propagator in $\text{AdS}_{5}$. This will satisfy the same EOM as Eq. (\ref{eq:ode}). One can then later reinstate the indices to write down the explicit solution.\footnote{Note that we are abusing notation and using $\chi$ for such scalar. Do not mistake with the trace of $\chi_{ab}$.}

Let us start then with the most general solution of a Green's function for each region, away from the brane (i.e. the RHS of Eq. (\ref{eq:ode}) becomes 0), which is described as a linear combination of modified Bessel functions,
\begin{equation}\label{eq: piecewise_solution}
    \hat{\chi}(r,p) =
    \begin{cases}
      A_{+}(p)\,K_2\!\left(\frac{p}{k_{+}\,a_{+}(r)}\right)
      + B_{+}(p)\,I_2\!\left(\frac{p}{k_{+}\,a_{+}(r)}\right), & r>0,\\[4pt]
      A_{-}(p)\,K_2\!\left(\frac{p}{k_{-}\,a_{-}(r)}\right)
      + B_{-}(p)\,I_2\!\left(\frac{p}{k_{-}\,a_{-}(r)}\right), & r<0,
    \end{cases}
\end{equation}
where $\{A_{\pm}, B_{\pm}\}$ stand for the in/out amplitude coefficients to be fixed given our set of boundary conditions. In order to have a well-defined behaviour of the solution in the interior of the bubble ($r\to -\infty$, $a\to 0$), we should exclude the exponentially growing $I_2$ solution for $r<0$, so we set $B_{-}=0$. See figure (\ref{fig: string_pull}) for a graphical reference.

In order to fix the remaining $\{A_{\pm}, B_{\pm}\}$ coefficients, we will just use the junction conditions on the bubble wall. As expected from the first and second junction equations in (\ref{eq: first_junction_condition}, \ref{eq: second_junction_condition}), we will find that they respectively match the propagator function and its derivatives as:
\begin{equation}\label{eq: propagator_juncs}
    \begin{aligned}
    \hat{\chi}^{-}\left(r, p\right)\bigg|_{r=r_{0}}&=\hat{\chi}^{+}\left(r, p\right)\bigg|_{r=r_{0}}\,,\\
    \frac{1}{2\kappa_{5}}\left[\left.\partial_{r_i} \hat{\chi}^i\left(r, p\right)\right|_{r_i=r_0}\right]_{-}^{+}+\frac{\sigma}{3} \hat{\chi}^{+}\left(r_0,p\right)&=\frac{1}{2\kappa_{5}}\,.
    \end{aligned}
\end{equation}
After some simple, yet tedious and careful algebra, these two expressions (\ref{eq: propagator_juncs}) will allow us to write $A_{\pm}$ coefficients in terms of $B_{+}$
\begin{equation}\label{eq: propagator_written_B}
    \hat{\chi}^{+}\left(r, p\right)= -\left[\frac{1}{g_K\left(a_s, p\right)}+B\left(a_{-}, p\right) \frac{g_I\left(a_s, p\right)}{g_K\left(a_s, p\right)}\right] K_2\left(\frac{p}{k_{+}a_{+}(r)}\right)+B\left(a_{-}, p\right) I_2\left(\frac{p}{k_{+}a_{+}(r)}\right)\,,
\end{equation}
with $\{g_I,g_K\}$ as combinations of products of both Bessel functions $\{K_{2}, I_{2}\}$ and its derivatives $\{K_{1}, I_{1}\}$
\begin{equation}
    \begin{aligned}
    g_K\left(p, a_s\right) &= \frac{q}{K_2\left(\frac{q}{k_{-}}\right)}\left[
    K_1\left(\frac{q}{k_{-}}\right) K_2\left(\frac{q}{k_{+}}\right)
    - K_1\left(\frac{q}{k_{+}}\right) \,K_2\left(\frac{q}{k_{-}}\right)
    \right]\,, \\
    g_I\left(p, a_s\right) &= \frac{q}{K_2\left(\frac{q}{k_{-}}\right)}\left[
    K_1\left(\frac{q}{k_{-}}\right) \,\,\, I_2\left(\frac{q}{k_{+}}\right)
    + \,\,I_1\left(\frac{q}{k_{+}}\right) \,K_2\left(\frac{q}{k_{-}}\right)
    \right]\,,
\end{aligned}
\end{equation}
where $q=\frac{p}{a_s}$. In order to fix the latter, we need to evaluate the behaviour of the modes $\hat{\chi}$ near the boundary, i.e. for $a\rightarrow\infty$. In this limit one can expand the Bessel functions appearing in the bulk propagator (\ref{eq: piecewise_solution})
\begin{equation}
    \begin{aligned}
    \lim_{a\rightarrow\infty} K_2\left(\frac{p}{k\,a}\right) &= \frac{2a^2k^2}{p^2}-\frac{1}{2}+\frac{4p^2\log(a)-4p^2\log\left(\frac{p}{2k}\right)-4\gamma p^2+3p^2}{32a^2k^2}+\cdots\,, \\
    \lim_{a\rightarrow\infty} I_2\left(\frac{p}{k\,a}\right) &= \frac{1}{8}\frac{p^2}{a^2k^2}+\cdots\,,
    \end{aligned}
\end{equation}
where $\gamma$ is the Euler--Mascheroni constant.\footnote{As a reminder, the logarithmic terms arise because we are working in odd bulk dimension and are related to the Weyl anomaly. They can be ignored as long as the boundary metric is flat \cite{Banerjee:2020aa}.} In the earlier construction described in \cite{Banerjee:2020ab}, where no boundary energy injection is assumed, the normalisable piece of the graviton solution (and also in our scalar-like computation) must be excluded. This boundary condition ultimately preserves a massless four-dimensional graviton on the bubble.

In $\text{AdS}_5$, this means discarding the terms that fall off as $a^{-2}$ in Bessel expansions (\ref{eq: piecewise_solution}), which in turn requires choosing $B(a_{-},p)$ so that these pieces cancel. This yields
\begin{equation}\label{eq: B_choice}
    B\left(a_{-},p \right)=-\frac{\eta}{\eta g_I\left(a_s, p\right)-4\, g_K\left(a_s, p\right)}\,, \quad \text { where } \quad \eta=3-4 \gamma+4 \ln 2\,.
\end{equation}
With this $B$-coefficient, we are ready to evaluate the propagator (\ref{eq: propagator_written_B}) \textbf{on} the bubble wall. Let us first focus on the long-wavelength regime $p\ll a_s k_{\pm}$, where the leading response takes a four-dimensional form. Restoring the tensor indices and multiplying the Green's function by its source $-2\kappa_5\hat{\Sigma}_{ab}$ gives
\begin{equation}\label{eq: graviton_propagator}
    \hat{\chi}_{ab}(a_s,p) \simeq \circled[paper_Orange]{$-$}\,\frac{a_s^2}{p^2}\underbrace{2\kappa_5\left(\frac{2k_-k_+}{k_--k_+}\right)}_{2\kappa_4}\hat{\Sigma}_{ab},
\end{equation}
However, this is not yet the metric perturbation experienced by an observer on the bubble. We must also account for the brane bending through Eqs.~(\ref{eq: string_deformation_metric}, \ref{eq: strings_bending}). In the wall normalisation $a_s=1$, and after removing longitudinal gauge terms, this gives
\begin{equation}\label{eq: bending_trace_step}
    \tilde h_{ab} \simeq \underbrace{-\frac{2\kappa_4}{p^2}\left(\tilde T_{ab}-\frac13\tilde T\eta_{ab}\right)}_{\text{tensor response}} + \underbrace{\frac{\kappa_4}{3p^2}\tilde T\, \eta_{ab}}_{\text{brane bending}} = \circled[paper_Orange]{$-$}\,\frac{2\kappa_4}{p^2}\left(\tilde T_{ab}-\frac12\tilde T\eta_{ab}\right).
\end{equation}
Let us pause for a moment and interpret what this result actually tells us:
\begin{itemize}
    \item The $p^{-2}$ pole gives the long-distance behaviour of a massless field, while the trace coefficient $1/2$ supplies the expected four-dimensional Einstein tensor structure.
    \item Brane bending is essential to recover this tensor structure: it changes the trace coefficient from $1/3$ to $1/2$, but leaves the overall minus sign untouched.
    \item This response follows from interior regularity, the wall junction conditions and the chosen exterior boundary prescription. Recovering four-dimensional behaviour on the wall does not, by itself, establish localisation of the graviton.
\end{itemize}
However, the most \textbf{critical} remark is encoded in the \textcolor{paper_Orange}{circled} minus sign of expression (\ref{eq: graviton_propagator}), which remains in (\ref{eq: bending_trace_step}). Recall that we have kept the brane at a fixed coordinate position, although matter generally makes it bend. This negative effective contribution, which is associated with downward bending, compensates this minus sign in the flat-brane gauge \cite{Banerjee:2020ab}. But it is important to recall what happens with our hanging strings: An exterior string pulls the brane \textbf{upwards}, opposite to matter placed directly on it. Bringing this configuration back to the flat-brane gauge gives a positive effective mass $m=\tau/k$ at the string endpoint and recovers the expected four-dimensional gravity \cite{Banerjee:2020aa}. The gauge choice helps us describe this response, but it does not change the physical sign of the particle's mass.

The very crucial point in this stringy-construction is that neither the source nor the propagator's sign should be considered alone. We must account for the full bulk-brane response. So far, our strings have supplied an explicit bulk source supporting the required non-normalisable modes. In order to convince the reader of this bulk-brane interplay, let us then step back and see how this response enters the four-dimensional Einstein equations from a geometrical point of view.

\subsection{Reversed Gauss--Codazzi equation and the effective source}
\label{sec: reversed_gc}

Having recovered the four-dimensional response in the string construction, we can now revisit the original sign puzzle with a better perspective. What we want to understand now is how matter on the brane and its bulk response combine into the source seen by a four-dimensional observer. For this task, our starting point is the Gauss--Codazzi equation (\ref{eq: gc_equations}), whose contraction gives

\begin{equation}\label{eq: deco_gc_trace}
    \mathcal{J}_{ab} = R_{\alpha \beta \gamma \delta}^{(5)} e_c^\alpha e_a^\beta e_d^\gamma e_b^\delta h^{cd}
    = R_{ab}^{(4)} + \left(K_{ac} K_b^{c} - K_c^{c} K_{ab}\right),
\end{equation}
where $\mathcal{J}_{ab}$ stands for the bulk curvature projected along the brane. Let us now put physics to work for us. Expanding the extrinsic curvature as $K_{ab}=k h_{ab}+\varsigma_{ab}$, keeping terms linear in $\varsigma_{ab}$ and using the junction conditions, we can isolate the induced four-dimensional Einstein tensor \cite{Banerjee:2019fzz}. This yields
\begin{equation}\label{eq: deco_reversed_gc_final}
    \begin{split}
        G_{ab}^{(4)} \simeq \left(\frac{k_{+}k_{-}}{k_{-}-k_{+}}\right)\bigg[
        &\left(\frac{\mathcal{J}_{ab}^{+}}{k_{+}} - \frac{\mathcal{J}_{ab}^{-}}{k_{-}}\right)
        - \frac{1}{2} h_{ab}\left(\frac{\mathcal{J}^{+}}{k_{+}} - \frac{\mathcal{J}^{-}}{k_{-}}\right) \\
        &- 3\left(k_{-}-k_{+}\right) h_{ab}
        - 2\underbrace{\left[\left(K_{ab}^{-}-K_{ab}^{+}\right) - \left(K^{-}-K^{+}\right)h_{ab}\right]}_{\kappa_{5}\, S_{ab}}
        \bigg].
    \end{split}
    \normalsize
\end{equation}
\normalsize
As we physicists are not very creative with naming conventions, let us simply call this the \textit{reversed} Gauss--Codazzi equation. Its structure becomes clearer once we separate the AdS vacuum contribution from $\mathcal{J}_{ab}$ and write the brane source as $S_{ab}=-\sigma h_{ab}+T_{ab}$. The vacuum terms give the cosmological constant, while the remaining terms can be written as

\begin{equation}\label{eq: strings_gc_full_glory}
    G_{ab}^{(4)}+\Lambda_4\,h_{ab}\simeq\kappa_4\left(T_{ab}^{\rm ext}-T_{ab}^{\rm brane}\right)\equiv\kappa_4\,T_{ab}^{\rm eff}.
\end{equation}

Here $T_{ab}^{\rm brane}$ is the physical stress tensor of matter on the brane, while $\kappa_4T_{ab}^{\rm ext}$ is the vacuum-subtracted, trace-reversed projected bulk-curvature contribution in Eq.~(\ref{eq: deco_reversed_gc_final}). Although we call this contribution \textit{extrinsic}, it is determined by the bulk geometry and should not be treated as an independent matter source.

Let us take a break at this point to understand what this expression actually tells us. We have previously seen that matter on the brane enters with a \textcolor{paper_Orange}{minus} sign, but this is only one contribution to the \textit{effective} source. The bulk's \textit{extrinsic} response to the presence of this brane-localised matter must also be included. Recovering the usual coupling to brane matter requires $T_{ab}^{\rm eff}\simeq T_{ab}^{\rm brane}$ in the appropriate infrared regime. Or equivalently $T_{ab}^{\rm ext}\,\simeq\,2\,T_{ab}^{\rm brane}$. The geometrical projection shows how these contributions combine. However, it does not, by itself, impose this relation.

The Bianchi identity requires conservation of the total effective source, consistently with the order retained. However, conservation alone does not guarantee that an initial equality between the effective and brane sources will remain true. Their subsequent relation must follow from the bulk dynamics and especially, its boundary conditions.

This brings us back to our hanging strings. They provide one concrete way of supplying the required bulk response, but we have not yet discussed how their other endpoint is treated. If they stretch all the way up to the AdS boundary, it is natural to ask which boundary conditions complete this description. This question does not, by itself, imply a problem with the string construction. It motivates us to examine whether a different boundary prescription can supply the required response.

\begin{discussionbox}
\begin{center}
Are strings truly essential for recovering healthy four-dimensional gravity and realising matter on the brane, or can a different boundary choice provide the required bulk-brane response?
\end{center}
\end{discussionbox}
Let us now explore this second possibility.

\subsection{Holographic regulator at finite distance}
\label{sec: holoregulator}

The previous geometrical analysis tells us what the bulk response must achieve... but it says nothing about what boundary conditions we should choose to accomplish such goal. The construction discussed in \cite{Danielsson:2025ffk} gives us a concrete way to supply it. Instead of introducing explicit strings, it uses a \textit{holographic regulator}, i.e. a non-dynamical cut-off hypersurface placed at finite distance $r_{\rm c}$ between the bubble and the AdS boundary, equipped with appropriate counterterms. Unlike the earlier construction, its mixed boundary condition retains and relates both exterior modes. As we will see, this will help us recover attractive four-dimensional gravity in the infrared and allows us to follow how the gravitational response changes around the AdS scale.

In order to understand the underlying logic of this proposal, let us recall the standard $\text{AdS}/\text{CFT}$ boundary setup and see how it is generalised here:

\begin{itemize}
    \item In standard $\text{AdS}/\text{CFT}$, Dirichlet boundary conditions are imposed at the conformal boundary $r\rightarrow\infty$. As discussed above, non-normalisable modes parametrise different \textit{theories} on the boundary, while normalisable ones parametrise different \textit{expectation values} within the same theory.
    \item When the regulator is placed at a finite distance $r_{\rm brane}< r_{\rm c}< r_{\partial \text{AdS}}$, the theory induced on this hypersurface acquires the usual extrinsic-curvature contribution from the GHY term (\ref{eq: GHY_term}). Then counterterms should be chosen so that the renormalised boundary theory has the expected CFT-like form. In the Dark Bubble this is not enough, due to the non-normalisable modes must remain dynamical. Therefore this requires mixed boundary conditions rather than pure Dirichlet ones \cite{Banerjee:2023aa}.
    \item The counterterms are not arbitrary. The condition proposed in \cite{Danielsson:2025ffk} is that gravity at the holographic screen at $r=r_{\rm c}$ should be a \textit{rescaled mirror} of the theory on the Dark Bubble:\footnote{Non-renormalisable gravity remains predictive as an effective theory at a specified order. The analogy here concerns sensitivity to additional ultraviolet input; it does not identify boundary matching with renormalisation.}
    \begin{equation}\label{eq: holoregulator_condition}
        G_{mn}^{(4\mathrm{d})}\bigg|_{r_c} = \ell_4^2\, \tau_{\rm reg}\!\left(\frac{r_c^{2}}{r_0^{2}}\right)\, T_{mn}^{\rm reg}\bigg|_{r_c},
    \end{equation}
    where $\tau_{\rm reg}[\cdots]$ is a proportionality constant fixed so that Newton's constant in the hologram is enhanced by a factor $\left(r_c/r_0\right)^2$ relative to that on the bubble.
\end{itemize}

\begin{figure}[htbp!]
    \centering
    \includegraphics[width=\textwidth]{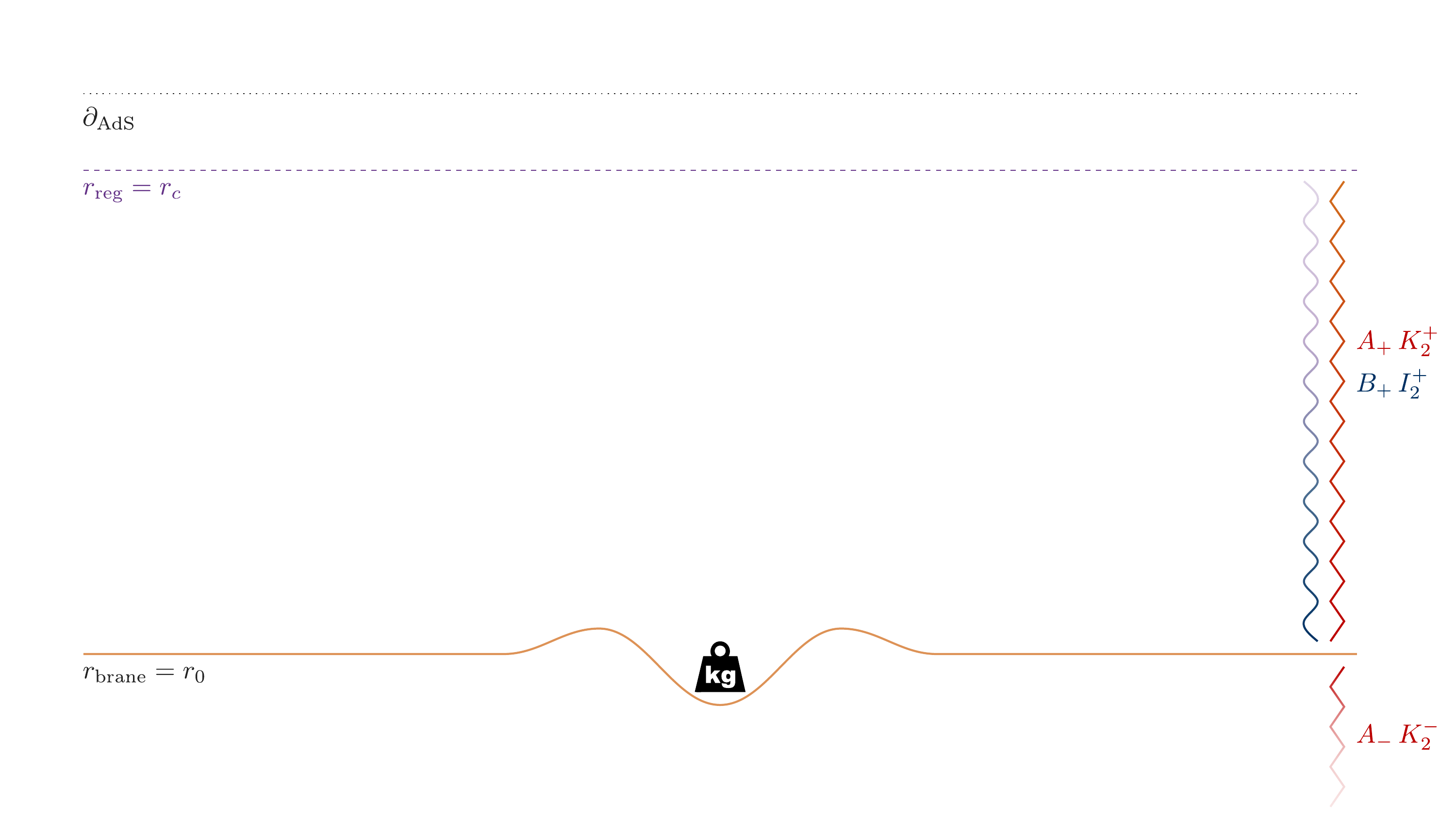}
    \caption{Sketch representation of the regulator-bulk-brane's geometry proposed in \cite{Danielsson:2025ffk}. Note that if strict volume conservation of the bubble's inside is imposed, that implies that any volume displaced by any \textbf{localised} four-dimensional mass will press it up in a region further out. This will act as a self-lift, that together with the right choice of mixed boundary conditions at the \textcolor{paper_Purple}{holographic regulator}, will yield the expected four-dimensional energy density and graviton propagator.}
 \label{fig: holo_pull}
\end{figure}

In fact, the aforementioned rescaled mirror condition grants us an extra constraint for the regulator. Let us now see how it fixes the exterior gravitational response. Recall that regularity inside the bubble sets $B_-=0$, leaving three coefficients, $A_+$, $A_-$ and $B_+$ to be fixed. The two junction conditions and the regulator's mixed boundary condition will provide enough information to fix all three coefficients.

We first evaluate the regulator's renormalised stress tensor by adding local counterterms to the extrinsic-curvature contribution. Following \cite{Danielsson:2025ffk}, these contributions combine as
\begin{equation}\label{eq: holoregulator_counterterms}
    \begin{aligned}
        T_{ab}^{\rm reg} &= T_{ab}^{\rm cft}+T_{ab}^{\rm ct},\\
        T_{ab}^{\rm ct} &= \kappa_1G_{ab}+\kappa_2\gamma^{(\rm c)}_{ab},
    \end{aligned}
\end{equation}
where $T_{ab}^{\rm cft}$ is the extrinsic curvature contribution evaluated at the cutoff, $\gamma^{(\rm c)}_{ab}$ is its induced metric and $G_{ab}$ is the corresponding Einstein tensor. The counterterm coefficients $\{\kappa_1, \kappa_{2}\}$ must be chosen so that the regulator reproduces the demanded rescaled theory on the bubble.

For a traceless source, we can expand the exterior solution at large $r_{\rm c}$ while keeping momentum fixed. Neglecting the small four-dimensional cosmological constant, we can cancel the background AdS contribution by choosing $\kappa_2=3k_+/\kappa_5$. The remaining terms depend on the exterior coefficients $A_+$ and $B_+$. In particular, the extrinsic curvature contribution supplies a term proportional to $-A_+/(2\kappa_5k_+)$, while the Einstein counterterm contributes $-\kappa_1A_+$. To cancel the leading Einstein contribution associated with $A_+$, we then require:
\begin{equation}\label{eq: holoregulator_einstein_coefficient}
    \kappa_1^{\rm crit}=-\frac{1}{2\kappa_5k_+}.
\end{equation}
In this case, the critical choice $\kappa_1^{\rm crit}=-1/(2\kappa_5k_+)$ cancels the leading Einstein contribution associated with $A_+$. However, our aim is to reproduce gravity on the bubble through a rescaled description on the holographic regulator, rather than just cancel this contribution completely. Recall that the rescaled mirror condition enhances the Newton's constant on the regulator by a factor of $r_{\rm c}^2/r_0^2$. Since the Einstein term carries the inverse gravitational coupling, its remaining coefficient must instead scale as $r_0^2/(\kappa_4r_{\rm c}^2)$. This motivates the choice of $\kappa_{1}$ to be: 
\begin{equation}\label{eq: holoregulator_kappa1}
    \kappa_1=\kappa_{1}^{\rm crit}+\frac{\Delta\kappa_1r_0^2}{\kappa_4r_{\rm c}^2}\,,
\end{equation}
where the term $\Delta\kappa_1$ will control the strength of the remaining Einstein term. In order to reproduce the same gravitational coupling on the holographic regulator, we then require $\Delta\kappa_1=1$.

We then plug in this choice of $\kappa_{1}$ into the large cutoff stress tensor and impose the rescaled mirror condition to relate the normalisable contribution to the remaining Einstein term. Cancelling the common Fourier and cut-off factors and using the proper four-dimensional momentum $q=p/(k_+r_0)$ and rearranging terms, we find:

\begin{equation}\label{eq: holoregulator_relation}
    B_+(q)=\frac{4k_+^3\kappa_5}{\kappa_4}\frac{\Delta\kappa_1+1}{q^2}\,A_+(q)=\frac{\eta}{q^2}\,A_+(q),
\end{equation}
where $\eta=4k_+^3(\kappa_5/\kappa_4)(\Delta\kappa_1+1)$. Note that our previous choice for $\Delta\kappa_1=1$ also makes the normalisable contribution \textbf{twice} the opposing Einstein term. Their sum then has the opposite sign to that Einstein term alone. This is the sign balance underlying the attractive infrared response obtained below: it follows from the boundary matching, without changing the particle's physical energy density.

This relation between both modes $A_{+}$ and $B_{+}$ in the previous expression has strong consequences for two central results found in \cite{Danielsson:2025ffk}:

\begin{itemize}
    \item \textbf{A running effective Planck scale on the hologram:} The factor $r_c^2/r_0^2$ appearing in $\tau_{\rm reg}$ in Eq. (\ref{eq: holoregulator_condition}) implies that Newton's constant in the hologram theory is rescaled relative to the one measured on the bubble. While previous discussions have focused on a static brane located at $r_{0}$, an expanding brane requires a time-dependent conformal ratio $r_c/r_0(t)$ if the regulator is kept at a fixed position. This will cause the \textit{mirror} hologram representation of the induced universe to look like a static universe with $\ell_{4}$ decreasing with time.

    \item \textbf{Interpolation between 4D and 5D gravity:} However, the most striking finding of \cite{Danielsson:2025ffk} lies in the interpolating nature of gravity across scales. Following the steps that led to expression (\ref{eq: graviton_propagator}) in the previous section, but now imposing the regulator's mixed boundary condition, one finds the four-dimensional metric perturbation
    \begin{equation}\label{eq: graviton_propagator_holo}
        \tilde{h}_{ab}=\circled[paper_Orange]{$+$}\,2\frac{\kappa_4}{q^2}\,\mathcal G(q)\left(\tilde T_{ab}-\frac{\tilde T}{2}\eta_{ab}\right),
    \end{equation}
    where $\mathcal G(q)$ contains the scale dependence of the bulk response and is given by
    \begin{equation}\label{eq: holoregulator_form_factor}
        \mathcal G(q)=q\,\frac{\kappa_5}{\kappa_4}\,
        \frac{\left(8k_+^3\frac{\kappa_5}{\kappa_4}I_2+q^2K_2^+\right)K_2^-}
        {8k_+^3\frac{\kappa_5}{\kappa_4}\left(I_2K_1^-+I_1K_2^-\right)+q^2\left(K_1^-K_2^+-K_1^+K_2^-\right)}\,,
    \end{equation}
    with $K_i^\pm=K_i(q/k_\pm)$ and $I_i=I_i(q/k_+)$.
\end{itemize}

The interpolating behaviour of Newton's constant and its consequences are profound enough to stop and reflect for a moment. For starters, let us focus on the \textcolor{paper_Orange}{circled} plus sign in Eq. (\ref{eq: graviton_propagator_holo}). While the brane bending in the stringy case supplied the four-dimensional tensor structure in Eq. (\ref{eq: bending_trace_step}), it left an overall minus sign that required to be compensated with a pulling string from above. However, this is not the case at hand. We must therefore understand how the bulk response changes in this specific case. Recall that the regulator's mixed boundary condition relates the normalisable mode $B_+$, which encodes the gravitational backreaction, to the non-normalisable mode $A_+$, responsible for four-dimensional gravity (see Eq. (\ref{eq: holoregulator_relation})). When we choose $\Delta\kappa_1=1$, the $B_+$ contribution in the matching equation becomes twice as large as the opposing Einstein term. This choice compensates the sum of the modes, which ends up reversing the sign of the propagator. 

But, why do we choose $\Delta\kappa_1=1$? As we previously saw, cancelling the leading Einstein contribution does not fix the strength of the finite term that remains. We then can fix this by requiring the regulator to reproduce the rescaled gravitational coupling of Eq. (\ref{eq: holoregulator_condition}). Such a choice make expression (\ref{eq: holoregulator_form_factor}) behave asymptotically $\mathcal G(q)\to 1$ when $q\to 0$, which help us recover both the familiar sign and strength of ordinary attractive four-dimensional gravity. Therefore, the relation between the exterior modes is essential, as this completes the bulk response needed to recover the expected gravitational behaviour on the bubble.

Our dear reader may now be wondering what happens when we move away from the infrared regime ($q\rightarrow0$) and explore shorter distances on the bubble. Taking large momenta $q$ in Eq. (\ref{eq: holoregulator_form_factor}), we see that $\mathcal G(q)\sim q\kappa_5/\kappa_4$. This implies that the metric response changes from a $q^{-2}$ to a $q^{-1}$ dependence, which is a characteristic property of five-dimensional gravity. However, this change of dimensionality alone does not tell us whether gravity becomes stronger or weaker.

This brings us back to the hierarchy we first found in section \ref{sec: Basic Dark Bubble}. There, the junction conditions already pointed to an inversion of the usual gravitational hierarchy:
\begin{equation}
    \kappa_4=2\,\frac{k_-k_+}{k_{-}-k_+}\,\kappa_5\,.
\end{equation}
For nearby AdS vacua, we have $k_-\simeq k_+\equiv k$, which implies
\begin{equation}
    \frac{\kappa_5}{\kappa_4\,L_{\rm AdS}}\simeq\frac{k_{-}-k_+}{2k}\ll 1\,.
\end{equation}
We can now see the physical consequence of this relation: the residual five-dimensional interaction is much \textbf{weaker} than the four-dimensional Newtonian extrapolation near the AdS scale $L_{\rm AdS}$. The full position-space calculation shows how this transition occurs: the potential flattens around $L_{\rm AdS}$ and the gravitational force is reduced \cite{Danielsson:2025ffk}. What remains to be determined is the scale at which we should expect this departure from regular Newtonian gravity. As we will later see in section \ref{sec: Embedding}, the proposed stringy embeddings suggest that $L_{\rm AdS}\sim10^{-5}\,\mathrm m$, opening the door to laboratory tests in next-generation experiments \cite{Danielsson:2023alz, Basile:2025lek, Lee:2020aa}.

But let us come back to the qualitative behaviour of this ``interpolating'' Newton's constant. To understand what changes for matter, we need to distinguish how it \textit{sources} gravity from how it \textit{responds} to gravity. Within the static linear response considered here, the effective source in Eq. (\ref{eq: strings_gc_full_glory}) includes the bulk contribution and can be written as $\tilde T^{(a)}_{ab}=\mathcal G(q)\,\tilde T_{ab}$, where the superscript $(a)$ identifies the \textbf{active} gravitational source. The \textbf{inertial} matter distribution $\tilde T_{ab}$ remains localised, while its effective gravitational source is spread over the AdS scale. In this sense, one could say that  gravity sees a ``blurred" source rather than a sharply localised particle.\footnote{This is the \textit{fat-graviton} picture: gravity behaves as if the graviton had an effective size of order $L_{\rm AdS}$, becoming less sensitive to the particle's short-distance structure without spreading out the particle itself. A weak five-dimensional interaction remains; gravity does not disappear completely \cite{Sundrum:2003jq}.} However, the particle's integrated masses agree because $\mathcal G(0)=1$. Meanwhile, matter still follows geodesics of the induced geometry, which implies that \textbf{passive} gravitational mass remains equal to inertial mass \cite{Danielsson:2025ffk}.

It is important to notice that the results of \cite{Danielsson:2025ffk} about gravity behaviour across different dimensionalities do not only pave the ground to thoroughly study embeddings of different sectors of the Standard Model, but they also provide a framework to research phenomenological implications for both early- and late-time cosmologies. However, just recovering the expected infrared response is necessary but not sufficient. It remains to be understood how these mixed boundary conditions may arise from the underlying ten-dimensional theory (if they do), and if the resulting dynamics is stable and couples universally to the different matter sectors. These are important questions towards establishing the microscopic origin and consistency of gravity's behaviour discussed in the paragraphs above.

Let us wrap-up this section by returning to the initial question that motivated this chapter: 

\begin{discussionbox}
\begin{center}
How does matter gravitate on the bubble? 
\end{center}
\end{discussionbox}

As we have seen, both constructions teach us that placing matter on the brane is just one part of the story. We can only reveal the other by accounting for how the bulk responds and specify the boundary conditions that complete the gravitational problem. In the stringy picture discussed in section \ref{sec: hanging_strings}, hanging strings supply the bulk response, while the holographic regulator of section \ref{sec: holoregulator} instead relates the exterior modes through a mixed boundary condition. Additionally, the reversed Gauss-Codazzi equation in section \ref{sec: reversed_gc} tells us how the brane and bulk contributions should combine in the effective four-dimensional description. In summary: both approaches recover four-dimensional gravity at large distances, while the holographic regulator approach also reveals how the gravitational interaction weakens around the AdS scale. With these results (and especially, with their remaining open questions in mind), we can now turn to decorating our expanding bubble with matter, radiation and waves.
\newpage

%% file: contents/6_decoration.tex
\section{Decorating the Induced Expanding Cosmos}
\label{sec: Decorating}

\begin{tcolorbox}
    In this section you will learn:
    \outcomesdecorating
\end{tcolorbox}
As we have previously seen in section \ref{sec: gravity_and_strings}, any attempt to embed matter content \textbf{onto} the brane without taking into account the corresponding response of the bulk-brane system will miserably fail and yield pathological energy densities. However, we also learnt the basic techniques to properly capture the geometrical effects of adding contents on the brane/bulk and interpret these from a four-dimensional observer's point of view.

In particular, we studied how massive point particles living on the brane can be interpreted as the end points of radially stretching strings extending all the way to the boundary of $\text{AdS}_{5}$. These were our first sketches of decorating the four-dimensional universe with more than just dark energy $\rho_{\Lambda}$. Although the holographic-regulator description presented in section \ref{sec: holoregulator} also allows us to place matter and radiation directly on the brane (provided their bulk response is properly accounted for), here we will mainly follow the earlier approach, where explicit bulk sources and their backreaction will give us a concrete picture of how familiar energy densities arise in the induced cosmology.

In this section we will go one step further and try to ``paint'' the bubble wall with contents well known from our usual four-dimensional description: matter, radiation, and waves. This will be achieved through the \textbf{backreaction} process studied in section \ref{sec: gravity_and_strings}. In this way, when the bulk features are accurately encoded within the bulk geometry, so that the \textit{extrinsic} curvature accounts for the deformation produced by them, the \textit{reversed} Gauss--Codazzi equation (\ref{eq: deco_reversed_gc_final}) will give the induced \textit{effective} four-dimensional energy-momentum tensor $T_{ab}^{\rm eff}$.

The organisation of this section is as follows: inspired by the single string discussed in section \ref{sec: strings_to_rescue}, we will start by populating the bulk geometry with radially stretching strings and matter in the bulk, along the lines of \cite{Banerjee:2019fzz}. We will then see that the distribution of strings induces ``dust'' on the four-dimensional cosmos, while matter in the bulk will contribute a radiation-like density. Section \ref{subsec: decorate_gw} will be devoted to reviewing the main results obtained in \cite{Danielsson:2022aa}. The aim will be to induce five-dimensional gravitational perturbations $(\delta\,g_{\mu\nu})$ propagating in the bulk and evaluate what they correspond to when projecting down to the induced four-dimensional cosmology. Equivalently, in section \ref{subsec: decorate_em}, we will study how higher-dimensional gauge fields $\{B_{2}, C_{2}\}$ in the bulk will be responsible for decorating the induced expanding cosmos with the electromagnetic radiation.

\subsection{Radiation and dust}
\label{subsec: decorate_rad_mat}
Inspired by the results of \cite{Kraus:1999aa}, where it was realised that placing matter \textbf{in} the bulk gives rise to a four-dimensional radiation component in the Friedmann equation of the induced universe, the same configuration was explored in \cite{Banerjee:2019fzz} for the Dark Bubble. The presence of five-dimensional matter in the bulk can be captured by a Schwarzschild-$\text{AdS}_{5}$ solution where the metric argument is given by
\begin{equation}
    f_{\pm}(r) = 1 + k_{\pm}^{2} r^{2} - \frac{2 \kappa_{5} M_{\pm}}{r^{2}}. 
\end{equation}
Inserting this geometry into Eq. (\ref{eq: deco_reversed_gc_final}), imposing a pure brane with $S_{ab} = -\sigma h_{ab}$ expanding in the radial direction ($r=a(\tau)$) and raising one index to the whole expression, we obtain:
\begin{equation}\label{eq: deco_rad_induction}
    \begin{split}
        G^{a\,\,(4)}_{\:\:b} = -\frac{6\kappa_{5}}{a(\tau)^{4}} \left(\frac{M_{+}k_{-}-M_{-}k_{+}}{k_{-}-k_{+}}\right)\bigg(\delta^{a}_{0}\delta^{0}_{b} &- \tfrac{1}{3}\sum_{i=1}^{3} \delta^{a}_{i}\delta^{i}_{b}\bigg)\\
        &-\underbrace{2\,k_{+}k_{-}\left(3 - \frac{\kappa_{5}}{k_{-}-k_{+}}\sigma\right)}_{\equiv \kappa_{4}\rho_{\Lambda}}\delta^{a}_{b},
    \end{split}
\end{equation}
where the second line has been rewritten using the Dark Bubble identifications (\ref{eq: identifications_dark_energy}). Note that one can directly identify the induced energy-momentum tensor on the brane on the right hand side of the expression (\ref{eq: deco_rad_induction}). The second line corresponds to the presence of dark energy ($p= -\rho$), while the first line represents a homogeneous distribution of radiation with equation of state $p = \rho/3$, with energy density
\begin{equation}\label{eq: deco_read_rad}
    \rho_{\text{rad}} = \frac{3}{a^4}\left(\frac{M_+}{k_+}-\frac{M_-}{k_-}\right) = \frac{3M(k_--k_+)}{a^4 k_+k_-},
\end{equation}
where in the last equality we have taken $M_+=M_-=M$. Note that this is only an \textit{effective} form of radiation; the expansion of the bubble will be slowed down by the matter in the bulk in the same way as a normal four–dimensional cosmology would be slowed down by the presence of radiation. It is important to note that the presence of this matter does not imply a true form of radiation on the bubble cosmology, such as regular gravitational or electromagnetic radiation, as it is yet unclear if electromagnetic degrees of freedom can be found in such setup \cite{Banerjee:2019fzz}. However, more realistic approaches to radiation will be discussed in sections \ref{subsec: decorate_gw} and \ref{subsec: decorate_em} respectively.
\begin{figure}[!ht]
    \centering
    \includegraphics[width = \textwidth]{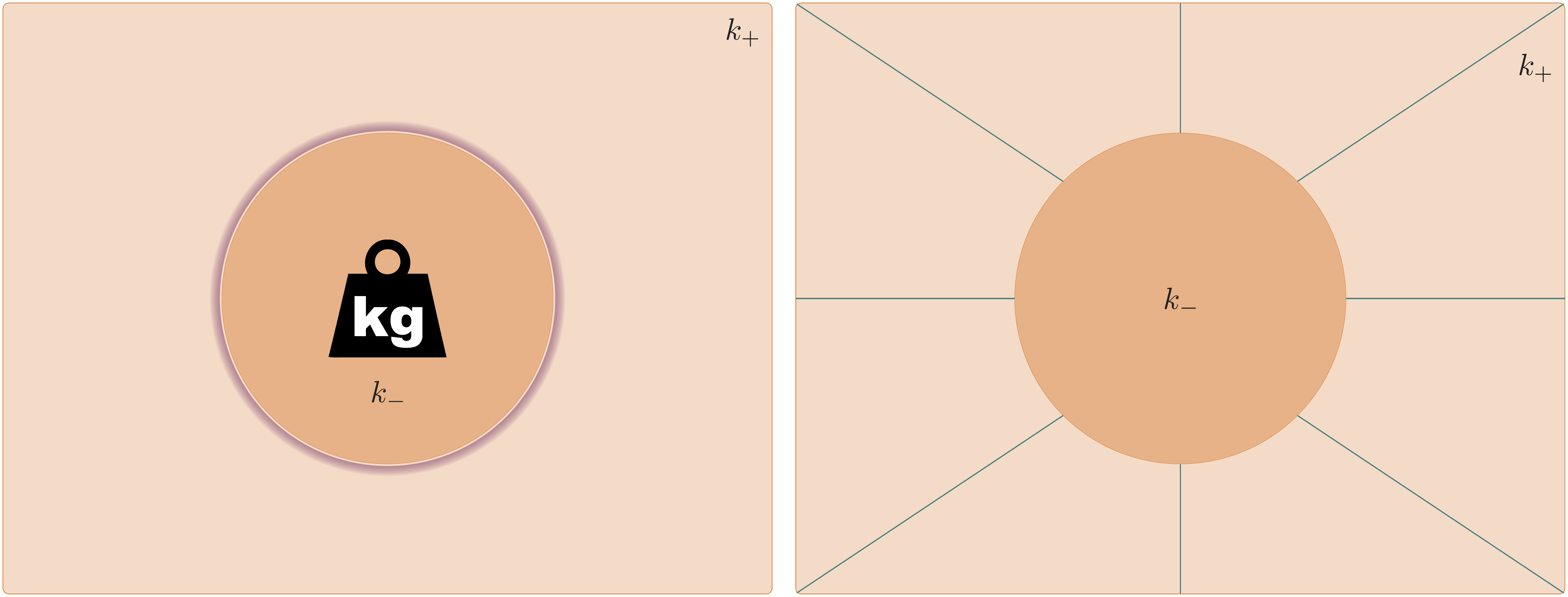}
    \caption{\textbf{Left:} A mass \textbf{in} the bulk, i.e. a black hole, will induce \textcolor{paper_Purple}{radiation} in the induced cosmology living \textbf{on} bubble wall. \textbf{Right:} A homogeneous cloud of semi-infinite \textcolor{paper_Teal}{strings}, extending radially towards the bulk's boundary, with end points on the brane, will induce a uniform non-relativistic matter density \textbf{on} the expanding cosmology.}
 \label{fig: deco_mass_strings}
\end{figure}

Let us now investigate how to induce non relativistic matter on the brane. This task is slightly more subtle, but we have already seen an introduction in section \ref{sec: strings_to_rescue}. A string stretched along the throat direction $r$, with its end point on the brane, will induce a positive mass $M_{\rm particle} = T L$ on the wall of the bubble. It is then natural to think that a homogeneous distribution of such strings ending on the brane will hence induce a uniform distribution of non-relativistic masses on the brane. If we take the action (\ref{eq: strings_polyakov}) for $N_{s}$ strings stretching along the throat direction of an empty $\text{AdS}_{5}$ geometry, we can see that the associated energy-stress tensor is:
\begin{equation}\label{eq: deco_T_strings}
    T^{\mu\nu} = - \kappa_{5}\, T_{s}\sum_{i}^{N_{s}}\int \, \dpar^{2} \xi \tfrac{1}{\sqrt{|g_{\mu\nu}|}}\sqrt{|\omega_{\alpha \beta}|}\,\omega^{\alpha \beta} \partial_{\alpha}X^{\mu}\partial_{\beta}X^{\nu}\, \delta^{5}_{i}\left(X - x_{i}\right).
\end{equation}
Again, we can take the static gauge for all the strings (i.e. $\xi^{0} = t$ and $\xi^{1} = r$) and smear their energy-momentum tensor which would yield:
\begin{equation}\label{eq: deco_smeared_T}
    \mathcal{T}^{\mu}_{\:\:\:\:\nu} = \kappa_{5}\, \int T^{\mu}_{\nu} \dpar^{3}\alpha = - \kappa_{5}\, \frac{T_{s} N_{s}}{V_{3}}\frac{1}{r^{3}} \delta^{\mu}_{\nu},
\end{equation}
with non vanishing components $\mathcal{T}^{t}_{t}$ and $\mathcal{T}^{r}_{r}$. How do we encode this bulk information so that the \textit{reversed} Gauss Codazzi equation (\ref{eq: deco_reversed_gc_final}) ends up projecting its features down to four dimensions? As we saw in section \ref{sec: reversed_gc}, it is through the bulk geometric information that we can gain insight into the induced four-dimensional geometry. This requires us to "cook up" a geometry that accounts for the presence of such a \textit{cloud of strings}.\footnote{This metric was already constructed a long time ago. We will present the main derivation steps as a pedagogical resource. See \cite{Letelier:1979aa,Stachel:1980aa,Chakrabortty:2011aa,Dey:2018aa} for further information.} In other words: We need to find out how the geometry \textit{reacts} to the presence of these strings. This is the \textbf{backreaction}\footnote{The curious reader may be pondering why we are not talking about the backreaction of matter in the bulk. Recall that the Schwarzschild metric is \textbf{already} a backreacted metric!} of the original metric to the changes of the energy-momentum tensor sourcing it. The stretching strings will now be the source of the new geometry that we need to describe.

\subsubsection{Backreaction}

Let us start by parametrising a backreacted Ansatz for this new geometry of the form:
\begin{equation}
    \dpar s^{2}_{\rm back} = -f_{s}(r) \dpar t^{2} + f_{s}(r)^{-1} \dpar r^{2} + r^{2} \dpar \Omega_{3}^{2},
\end{equation}
where $f_{s}(r)$ is the metric function accounting for the "cloud". This metric should yield an energy-momentum tensor such that its non-zero $T^{\mu}_{\nu}$ components are given by those discussed in Eq. (\ref{eq: deco_smeared_T}) plus the five-dimensional dark energy density ones. Solving Einstein's equation one then finds:
\begin{equation}\label{eq: deco_strings_metric}
    f_{s}(r) = 1 + k^{2} r^{2} - \frac{2 B}{r^{2}} - \frac{2 \kappa_{5}\, \alpha}{3 r},
\end{equation}
where $B$ is a constant and $\alpha = T_{s} N_{s}/ V_{3}$. $B$ would be related to the ADM mass \cite{Arnowitt:1959aa,Arnowitt:2008aa} in the bulk space, if it existed. For the case in question, where only strings are present in the bulk, let $B=0$.

One can now go back to the \textit{reversed} Gauss-Codazzi equation (\ref{eq: deco_reversed_gc_final}) and insert this cloud of strings to obtain the induced energy-momentum tensor on the brane. This yields:
\begin{equation}\label{eq: deco_matter_induction}
        G^{a\,\,(4)}_{\:\:b} = -\frac{2\kappa_{5}}{a(\tau)^{3}} \left(\frac{\alpha_{+}k_{-}-\alpha_{-}k_{+}}{k_{-}-k_{+}}\right)\delta^{a}_{0}\delta^{0}_{b} -\underbrace{2\,k_{+}k_{-}\left(3 - \frac{\kappa_{5}}{k_{-}-k_{+}}\sigma\right)}_{\equiv \kappa_{4}\rho_{\Lambda}}\delta^{a}_{b},
\end{equation}
where again, the second piece corresponds to the dark energy induced on the brane, while the first part represents an energy density $\rho$ that dilutes as $\sim a^{-3}$ and pressureless. This corresponds to non-relativistic matter or dust in four-dimensional Friedmann equations.

Furthermore, the results shown in Eq. (\ref{eq: strings_mass_particle}) can be recovered. Similarly to what it was done above for matter in the bulk, one can approximate $\alpha$ and $k$ to read off:
\begin{equation}
    \rho_{\rm matter} \sim \underbrace{\frac{T_{s}}{k}}_{M_{\rm part}} \frac{N_{s}}{V_{3}} \frac{1}{a^{3}},
\end{equation}
which corresponds to the energy density distribution produced by $N_{s}$ massive point particles distributed homogeneously and isotropically through the four-dimensional cosmos.

There are a few physical notes to be made before the end of this section. Our dear reader has surely noticed the minus sign in front of the four-dimensional contributions $M_{-}$ and $\alpha_{-}$ for both the bulk black hole and the string cloud. In fact, this is the same contribution with negative sign as any field placed \textbf{on} the brane. To understand why this is the physically correct sign, let us start again with the AdS-Schwarzschild background example described above. If we assume the same mass parameter $M$ on both sides of the brane, we have shown that the induced cosmology is decorated with radiation, with the energy density $\rho_{\rm rad}$ positive and proportional to $M/k_{+} - M/k_{-} > 0$. Now, as a thought experiment, let us imagine that the black hole is replaced by a shell with the same mass $M$. The metric outside of the spherically symmetric shell remains the same, as does the induced four-dimensional physics. If we increase the radius of the shell so that it touches the brane, then the bulk matter can be deposited on the braneworld with no change in the physics. Eventually, all the mass would have been placed on the brane. Therefore, the interior of the brane will be pure AdS. The term $-M/k_{-}$ should then be removed and replaced by the extra energy density on the brane, i.e. $\rho_{\rm brane}$. As we have shown in Eq. (\ref{eq: strings_gc_full_glory}), it will contribute with the negative sign noted earlier. This shows what is going on. It is a mistake to conclude that adding matter to the brane will result in a negative energy density in four dimensions without any other consequences. What happens is that the added matter necessarily back reacts on the five-dimensional spacetime, yielding a contribution to the extrinsic curvature that provides for an overall positive four-dimensional energy density $\rho_{i}$ \cite{Banerjee:2022aa}.

\subsection{Gravitational waves}
\label{subsec: decorate_gw}

Having induced two possible candidates of the main pillars of the standard cosmological content in previous section, it is natural to ask whether the bubble of true vacuum can also be dressed with more subtle forms of energy, like gravitational waves. From a Dark Bubble phenomenological point of view, gravitational waves are of extreme importance, as their presence in the early universe is a robust prediction of inflationary models \cite{Guzzetti:2016mkm, Teuscher:2025xke}.

We already explored static geometrical perturbations when exploring deformations to the presence of matter on the brane in section \ref{sec: sign_anomaly}. In this section we will take one step further and study propagating perturbations in the bulk and unravel how these project and receive interpretation in the four-dimensional induced cosmology.

Before turning to the five-dimensional setup, let us present a \textit{crash} course on the four-dimensional picture that the bulk discussion must reproduce.\footnote{A more elaborated discussion can be found in \cite{Danielsson:2022aa} and references therein.} Gravitational waves are described as transverse-traceless tensor perturbations of the FLRW background,
\begin{equation}\label{eq: grav_perturbation}
    g_{ab} = g^{(0)}_{ab} + \varepsilon\, g^{(1)}_{ab} + \varepsilon^{2}\, g^{(2)}_{ab} + \mathcal{O}(\varepsilon^{3}),
\end{equation}
with \(|\varepsilon|\ll 1\). Inserting this expansion into Einstein's equation, one finds that the zeroth order simply yields the background geometry \(g^{(0)}_{ab}\), while at first order one obtains the linearised Einstein equation
\begin{equation}
    G^{(1)}_{ab}[g^{(1)}] + \Lambda g^{(1)}_{ab} = 0,
\end{equation}
which governs the propagation of the metric perturbation. We will consider transverse-traceless (TT) perturbations $p_{ij}$ in a closed universe geometry, which can be decomposed into spherical harmonics on the closed spatial sections $(S^{3})$ as (see appendix \ref{sec: app_useful} for further information on spherical harmonic decomposition)
\begin{equation}
    p_{ij}(\eta,\{\theta\}) = \zeta(\eta)\,Y^{n}_{ij}(\{\theta\}),
\end{equation}
with \(n\) is a discrete wave number, $\eta$ the conformal time and $\{\theta\}$ the space coordinates. After several steps of convenient manipulation, one can describe the wave dynamics by a hypergeometric differential equation of the form \cite{Danielsson:2022aa}:
\begin{equation}\label{eq: gw_4d_cosmos}
    \left(1-v^2\right)\frac{\dpar^2\zeta}{\dpar v^2}+ v\frac{\dpar \zeta}{\dpar v}+(n^2-1)\zeta = 0\,, \quad\quad\quad v = \cos\eta,\,\text{with }\:v\:\in\: [0,1).
\end{equation}
While the solution to this equation can be expressed in terms of Chebyshev polynomials (\ref{eq: app_chevy_1}), the physical relevance of this setup lives at second order in the expansion \ref{eq: grav_perturbation}. At this order, the quadratic piece $G^{(2)}_{ab}[g^{(1)}]$ constructed from the first-order perturbation can be moved to the right-hand side of Einstein's equation,
\begin{equation}\label{eq: Einstein_tensor_2nd_order}
    G^{(1)}_{ab}[g^{(2)}] + \Lambda \,g^{(2)}_{ab} = -G^{(2)}_{ab}[g^{(1)}] \equiv \kappa_{4}\,T^{(2)}_{ab},
\end{equation}
and interpreted as the effective energy-momentum tensor sourced by the gravitational waves themselves. After averaging over all phases and directions of propagation (see appendix \ref{sec: app_useful}), a homogeneous and \textbf{isotropic} bath of gravitational waves contributes
\begin{equation}\label{eq: cosmo_gmunu_tensor}
    \langle T{^a_{\:\:\:\:b}}\rangle_{\rm iso} = \frac{7}{8\kappa_4}\frac{1}{a^2}\begin{pmatrix}1&0&0&0\\0&\frac{1}{3}&0&0\\0&0&\frac{1}{3}&0\\0&0&0&\frac{1}{3} \end{pmatrix}+\frac{n^2}{4\kappa_4H^2}\frac{1}{a^4}\begin{pmatrix}-1&0&0&0\\0&\frac{1}{3}&0&0\\0&0&\frac{1}{3}&0\\0&0&0&\frac{1}{3}\end{pmatrix}\,.
\end{equation}
The first term of Eq. (\ref{eq: cosmo_gmunu_tensor}) carries contents corresponding to an equation of state $p = -\rho/3$ and diluting as \(a^{-2}\), mimicking spatial curvature. The second term represents the relevant piece for this discussion, as it has $p = \rho/3$ and dilutes as $a^{-4}$, contributing as radiation. 

After our \textit{very} brief recap on how to study gravitational perturbation in four dimensions, we are now left with the main task of this section: How can we induce such waves from the higher-dimensional embedding that the bubble represents? The most logical approach to this puzzle is to start by studying geometrical fluctuations in the $\text{AdS}_{5}$ bulk space. We will consider the most general possible perturbation: in addition to a time-dependent piece, one can also find variations along the throat-direction $r$ \cite{Danielsson:2022aa}. These will later be required to behave in such a way that they evolve with the bubble, i.e. one can recover the four dimensional description (\ref{eq: gw_4d_cosmos}) when "slicing" the five-dimensional ones to the top of brane, located at $r = a(\tau)$.

Let us start by studying the tranverse and traceless perturbations that propagates in the $\text{AdS}_5$ bulk. The line invariant describing this geometry is given by:\footnote{Note that in our conventions the coordinates $t$ and $r$ have the dimension of length and the coordinates $\alpha^i$ are dimensionless.}
\begin{equation}\label{eq: deco_5D_background_gw}
    \dpar s^2 = -f(r)\dpar t^2 + \frac{\dpar r^2}{f(r)} + r^2\left(\gamma_{ij} + \varepsilon P_{ij}(t,r,\{\alpha\})\right)\dpar \Omega_{3}^{2},
\end{equation}
where $\dpar \Omega_{3}^{2}$ represents the three spatial directions of $S_{3}$, $\gamma_{ij}$ is the unit matrix for the three spatial directions and $P_{ij}(t,r,\{\alpha\})$ is the transverse and traceless tensorial perturbation in five dimensions.

As we did for the four-dimensional case, the transverse and traceless perturbations can be decomposed into $S^3$ harmonics (see appendix \ref{sec: app_useful}).  Inspired by the four-dimensional case, we will first solve for a single mode (i.e. a single wave with wave number $n$) $P_{ij}=\zeta_{\rm 5D}(\eta,r) Y_{ij}$. The resulting gravitational wave equation in this geometry is \cite{Danielsson:2022aa}:
\begin{equation}\label{eq: deco_5D_gw_equation}
        \frac{\partial^2\zeta_{\rm 5D}}{\partial t^2}-f^2\frac{\partial^2\zeta_{\rm 5D}}{\partial r^2}-\frac{f}{r}\left(2+4k^2r^2+f\right)\frac{\partial \zeta_{\rm 5D}}{\partial r} + \frac{n^2-1}{r^2}f\zeta_{\rm 5D}=0, 
\end{equation}
where we assume empty $\text{AdS}_5$ with $f(r)=1+k^2 r^2$ and $\zeta_{5D}(\eta, r)$ represents the time and radial dependence of the wave. This determines the evolution of a gravitational wave throughout the $\text{AdS}_5$ bulk. 

In order to make contact with the four-dimensional conformal time $\eta$ in the low-dimensional case, it will be useful to work with coordinates that provide a simple five-dimensional uplift of Eq. (\ref{eq: gw_4d_cosmos}). These are:
\begin{equation}\label{eq: deco_w}
    w = \cos(k t) = \frac{\cos\eta}{\sqrt{1+\left(\frac{H}{k}\right)^2\sin^2\eta}} = \cos\eta + \mathcal{O}\left(\left(\tfrac{H}{k}\right)^2\sin^2\eta\right)
\end{equation}
where the relation between bulk time and conformal time on the brane  (\ref{eq: lapse_func}) has been used. If we want to connect back to the four-dimensional description, that is, $t\rightarrow \eta$, the relevant limit approximation implies $H/k\ll1$, where one has $w\approx v$. In particular,
\begin{equation}
    kt=\eta + \mathcal{O}\left(\left(\tfrac{H}{k}\right)^2\sin(2\eta)\right).
\end{equation}

Inserting Eq. (\ref{eq: deco_w}) into the five-dimensional gravitational wave equation in the bulk (\ref{eq: deco_5D_gw_equation}) yields:
\begin{equation}\label{eq: deco_5D_GW_equation_w}
    \begin{split}
        k^2\left[(1-w^2)\frac{\partial^2 \zeta_{\rm 5D}}{\partial w^2}-w\frac{\partial \zeta_{\rm 5D}}{\partial w}\right]-f^2\frac{\partial^2 \zeta_{\rm 5D}}{\partial r^2} &-\frac{f}{r}\left(2+4k^2r^2+f\right)\frac{\partial \zeta_{\rm 5D}}{\partial r}\\ 
        &+ \frac{n^2-1}{r^2}f\zeta_{\rm 5D}=0. 
    \end{split}
\end{equation}
This previous equation will control the dynamics of the bulk gravitational perturbations both inside and outside the bubble. And also those of the induced gravitational waves on the brane. In fact, this equation needs to be complemented by suitable boundary conditions \cite{Danielsson:2022aa}. These are:
\begin{enumerate}
    \item when $\zeta_{\rm 5D}$ is restricted to the brane (i.e. the to-be "induced wave" $\zeta_{\rm ind}$), we require that $\zeta_{\rm ind}$ coincides with the four-dimensional wave $\zeta$ (\ref{eq: gw_4d_cosmos}), up to leading order in $H/k$. This requires to impose the boundary conditions at the location of the bubble $r=a(w)$, assuming $ka\gg1$, i.e.
    \begin{equation}\label{eq: deco_boundary_1}
        \zeta_{\rm ind}(w) \equiv \zeta_{\rm 5D}\left(w,\tfrac{1}{H\sqrt{1-w^2}}\right) = \zeta(v) + \mathcal{O}\left(\left(\tfrac{H}{k}\right)^2\right).
    \end{equation}
    \item Furthermore, as we did in the four-dimensional case, we require the waves to be sourceless. This means that the wave should fade out when approaching the centre of the bubble, i.e.
    \begin{equation}\label{eq: deco_boundary_2}
        \lim_{r\to0}\zeta_{\rm 5D}(w,r) = 0.
    \end{equation} 
\end{enumerate}
Note that, although we are talking about boundary conditions for a wave, there are \textbf{two} different waves: inside and outside the bubble. So it seems natural to insist that \textit{only} the inside wave decays and \textit{only} the outside wave does not blow up as $r\to\infty$. Note however that their evolution is governed by the same wave equation (\ref{eq: deco_5D_GW_equation_w}), up to a difference in $k$. The first  boundary condition at the location of the brane must be imposed for \textbf{both} of them. This boundary condition uniquely fixes the inside \textit{and} the outside waves \cite{Danielsson:2022aa}. This means that if the outside wave were extrapolated in the supposed limit $r\to0$, it would still vanish.
\begin{figure}[!ht]
    \centering
    \includegraphics[width = \textwidth]{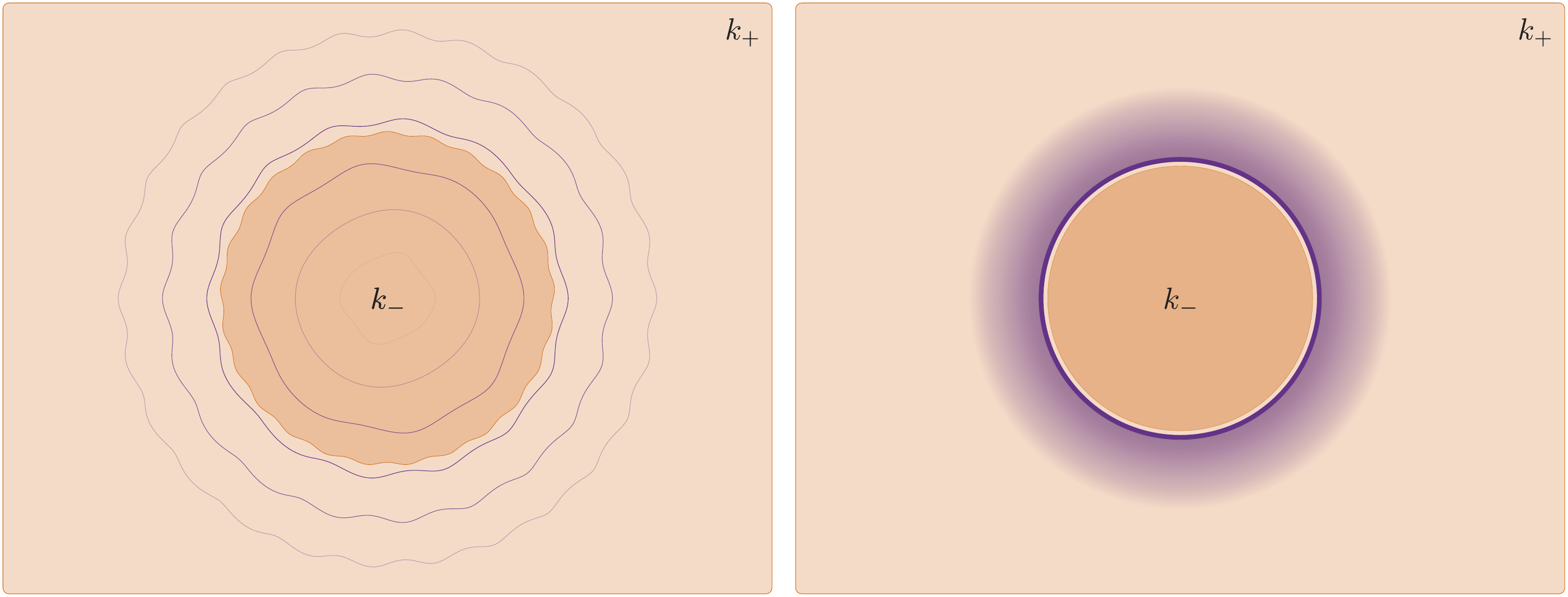}
    \caption{\textbf{Left:} \textcolor{paper_Purple}{Gravitational waves} in the bulk are sourceless, i.e. they vanish at the centre of the bubble. They "freeze out" at large $r$ and behave like the \textcolor{paper_Purple}{induced wave} when $r = \left(H \sqrt{1-w^{2}}\right)^{-1}$. \textbf{Right :} \textcolor{paper_Purple}{Electromagnetic-like field strengths}, as $\{H_{3}, F_{3}\}$ are sourced by the \textcolor{paper_Purple}{gauge fields} $\{B_{2}, C_{2}\}$ living \textbf{on} the brane. When these field strengths are accounted through backreaction, they yield the expected electromagnetic energy densities on the induced cosmology.}
 \label{fig: deco_gw}
\end{figure}

Solving for Eq. (\ref{eq: deco_5D_GW_equation_w}) and considering both boundary conditions (\ref{eq: deco_boundary_1}, \ref{eq: deco_boundary_2}), re-inserting the global time $t$ through Eq. (\ref{eq: deco_w}) and massaging the resulting hypergeometric functions in terms of Chebyshev polynomials (\ref{eq: app_chevy_1}, \ref{eq: app_chevy_2}), we can write: 
\begin{equation}
    \begin{split}
        &\zeta_{\rm 5D}(t,r) = D(r, n)\left[ C(r,n) \,\cos\left((n+1)kt\right)+\sin(kt)\sin(nkt)\right],\\
    &\tilde{\zeta}_{\rm 5D}(t,r) = D(r,n) \left[C(r,n)\, \sin\left((n+1)kt\right)-\sin(kt)\cos(nkt)\right],
    \end{split}
\end{equation}
where
\begin{equation}
        D(r,n) =\frac{(k r)^{n-1}}{\left(1+k^2r^2\right)^{\frac{n-1}{2}}},\qquad
        C(r,n)=\frac{\frac{1}{2}(1+n)(2-n)+k^2r^2}{(n+1)\left(1+k^2r^2\right)}.
\end{equation}
Just as in the case of four-dimensional gravitational waves, one might also be tempted to use the large $n$, late time ($t\to\infty$) limit to find an uplift of the gravitational waves in a flat universe. However, one must also take into account that, to reach this flat limit, the wave must be considered close to the bubble. This implies an additional condition: the limit in which $kr$ is large
\begin{equation}\label{eq: deco_5D_flat_waves}
    \begin{split}
        &\zeta_{\rm 5D}(t,r) = \frac{-\frac{1}{2}n^2+k^2r^2}{nk^2r^2}\cos\left(nkt\right) + kt\sin(knt),\\
        &\tilde{\zeta}_{\rm 5D}(t,r) = \frac{-\frac{1}{2}n^2+k^2r^2}{nk^2r^2}\sin\left(nkt\right) - kt\cos(knt).
    \end{split}
\end{equation}
Note that, when $n$ is large, there are corrections beyond the four dimensional wave at high momentum (or energy carried by the wave) $p = n/r$. For example, at a fixed position in the throat, i.e. $kr$, there is a competition between $n$ and $k$ in the first term. The induced four-dimensional wave receives a modification when $kr\sim n$, which translates to a momentum $p$ of the same order of magnitude than the $\text{AdS}_{5}$ scale, i.e. $p \sim n/r \sim k$. In this way, one can therefore conclude that the AdS-scale $k$ represents a UV-scale where new physics appears on the four-dimensional cosmology \cite{Danielsson:2022aa}. This is agreement with the results that we previously discussed in section \ref{sec: energy_scale}.

In the same spirit as we did for four-dimensional gravitational waves, we can compose a uniform background of waves that fills in the five-dimensional bulk. Following the usual average over all phases and all possible propagation directions, we find an isotropic stress tensor consisting of three pieces; curvature, radiation, and flux:\footnote{Note that the asymmetry in the indices is caused the choice of covariant-contravariant. The tensor is symmetric when both are of the same type.}
\begin{equation}\label{eq: deco_em_tensor_no_back}
    \langle T^\mu_{\:\:\:\:\nu} \rangle_{\rm iso} =  \langle T^\mu_{\:\:\:\:\nu} \rangle_{\rm c}+ \langle T^\mu_{\:\:\:\:\nu} \rangle_{\rm r}+ \langle T^\mu_{\:\:\:\:\nu} \rangle_{\rm f},
\end{equation}
where each component is given by
\small
\begin{equation}\label{eq: Einstein_tensor_gw_5d}
    \begin{split}
        \langle T^\mu_{\:\:\:\:\nu}& \rangle_{\rm c} =   \tfrac{1}{8\kappa_5r^2}\left(7-\tfrac{n^4}{2k^4r^4}\right)\begin{pmatrix}1&0&0&0&0\\0&\frac{1}{3}&0&0&0\\0&0&\frac{1}{3}&0&0\\0&0&0&\frac{1}{3}&0\\0&0&0&0&1 \end{pmatrix} + \mathbb{I}_{5\times5} \, \mathcal{O}\left(\tfrac{n^2}{k^2r^2}\right),\\
        \langle T^\mu_{\:\:\:\:\nu} \rangle_{\rm r} =  \tfrac{k^2n^2t^2}{4\kappa_5r^2}&\begin{pmatrix}-1&0&0&0&0\\0&\frac{1}{3}&0&0&0\\0&0&\frac{1}{3}&0&0\\0&0&0&\frac{1}{3}&0\\0&0&0&0&0 \end{pmatrix}, \qquad \langle T^\mu_{\:\:\:\:\nu} \rangle_{\rm f} =  \tfrac{n^2}{8\kappa_5r^2}\begin{pmatrix}0&0&0&0&-\tfrac{2t}{k^2r^3}\\0&0&0&0&0\\0&0&0&0&0\\0&0&0&0&0\\2k^2tr&0&0&0&0 \end{pmatrix},
    \end{split}
\end{equation}
\normalsize
Note that the momentum of the wave is $p\sim n/r$, appears as a correction in the curvature contribution, but not in the radiation piece. The flux contribution shows how these gravitational waves represent a net flow of energy in the positive $r$ bulk's direction. 

\subsubsection{Backreaction}\label{subsec: deco_backreaction}
We have previously reviewed how the geometry can be modified when you go up to first order in the gravitational perturbation expansion (\ref{eq: grav_perturbation}). We had a geometry at leading order and on top of it, we put a small perturbation of this, representing a propagating wave (\ref{eq: gw_4d_cosmos}). One can then ask how the whole geometry will be deformed by the presence of these waves, similar to what we did the strings in section \ref{subsec: decorate_rad_mat}. Had we not thought of the possible changes in the geometry caused by the energy density of gravitational waves, we would have said that they were \textit{probe}. However, let us explore how the geometry \textit{backreacts} to its presence. For example, an isotropic and homogeneous background of gravitational waves (\ref{eq: deco_em_tensor_no_back}) can be captured by a backreacted geometry with Ansatz \cite{Danielsson:2022aa}:
\begin{equation}\label{eq: deco_Ansatz_back_gmunu}
        \dpar s^2_{\rm back} = \left(g_{\mu\nu}^{(0)}+ \varepsilon^{2}\:g_{\mu\nu}^{(2)}\right)\dpar x^\mu\dpar x^\nu  \approx -f_{1}(t,r)\dpar t^2 + \frac{\dpar r^2}{f_{2}(t,r)}+r^2\dpar\Omega_3^2\,,
\end{equation}

with
\begin{equation}
    \begin{split}
        f_{1}(t,r) &=1+k^2r^2+\varepsilon^2\left(q_1-q_2k^2t^2\right),\\
        f_{2}(t,r) &= 1+k^2r^2+\varepsilon^{2}\left(q_1-q_3k^2t^2\right).
    \end{split}
\end{equation}
The set of coefficients $\{q_i\} \in \mathbb{Z}$ will be determined later. Note that when the expansion parameter $\varepsilon\to 0$, we recover an empty $\text{AdS}_5$ background. The \textit{backreaction} piece $g_{\mu\nu}^{(2)}$ is given by the $\varepsilon^2$ coefficient in the small $\varepsilon$ expansion, in particular
\begin{align}
    g_{tt}^{(2)} = q_1-q_2k^2t^2, && g_{rr}^{(2)} = \frac{q_3k^2t^2 -q_{1}}{(1+k^2r^2)^2}.
\end{align}
How do you fix the $q_{i}$-coefficients? As we want the Ansatz (\ref{eq: deco_Ansatz_back_gmunu}) to capture the gravitational waves  energy-momentum tensor (\ref{eq: deco_em_tensor_no_back}), one then has to compute the second order Einstein tensor (\ref{eq: Einstein_tensor_2nd_order}) and compare to Eq. (\ref{eq: Einstein_tensor_gw_5d}). This yields
\begin{equation}\label{eq: deco_q_values}
    q_{1} = -\frac{7}{24},\quad \quad q_{2} = -\frac{n^{2}}{6},\quad \quad q_{3} = \frac{q_{2}}{2} = -\frac{n^{2}}{12}.
\end{equation}
The change in the bulk geometry described by the Ansatz (\ref{eq: deco_Ansatz_back_gmunu}) will affect the dynamics of the expanding bubble. In fact, as this backreacted geometry captures the presence of the gravitational waves (\ref{eq: deco_5D_flat_waves}), the junction condition \ref{eq: simple_second_junc} will be sensitive to this and reflect these changes through the projection of the induced energy-momentum tensor $T_{ab}$. By computing the extrinsic curvature (\ref{eq: extrinsic_curvature}), inserting this in the junction condition (\ref{eq: simple_second_junc}) and massaging the terms to left and right, one then finds (in the large $k$ limit) that the induced Friedmann-like equation on the brane is:
\begin{equation}
    \begin{aligned}
  \delta^{a}_{b}\left(3 H^{2} + \frac{1}{a^{2}}\right) + &\frac{2}{a^{2}}\delta^{a}_{0}\delta^{0}_{b}  = \Lambda_{4} \delta^{a}_{b} + 
\kappa_{4}\sigma+\\ 
+&\varepsilon^2 \underbrace{\left(\frac{7}{24 \kappa_{4}a^{2}} (3\delta^{a}_{0}\delta^{0}_{b}+ \delta^{a}_{i}\delta^{i}_{b}) - \frac{n^{2}}{4 \kappa_{4} H^{2}a^{4}}\left(\delta^{a}_{0}\delta^{0}_{b}- \frac{1}{3}\delta^{a}_{i}\delta^{i}_{b}\right)\right)}_{= T^{a}_{b}} ,
\end{aligned}\label{eq: deco_gmunu_bulk_projection}
\end{equation}
where $\sigma$ corresponds to the tension of the brane. Note that the second line is the induced four-dimensional energy-momentum tensor $T^{a}_{b}$ which we found in Eq. (\ref{eq: cosmo_gmunu_tensor}). Alternatively, one can use the Gauss-Codazzi equation (\ref{eq: deco_reversed_gc_final}) to obtain the same result in the form \cite{Danielsson:2022aa}
\begin{equation}\label{eq: deco_gmunu_GC_eq}
    \begin{split}
G^{(4)\,a}_{b}=&-\Lambda_4 \delta^{a}_{b}-\\
&-\varepsilon^2 \left(\frac{7}{24 \kappa_{4}a^{2}} (3\delta^{a}_{0}\delta^{0}_{b}+ \delta^{a}_{i}\delta^{i}_{b}) - \frac{n^{2}}{4 \kappa_{4} H^{2}a^{4}}\left(\delta^{a}_{0}\delta^{0}_{b}- \frac{1}{3}\delta^{a}_{i}\delta^{i}_{b}\right)\right).
    \end{split}
\end{equation}
This already shows the power of the junction condition: First, it is aware of changes in the bulk geometry, i.e. the Ansatz to capture the backreaction of the five-dimensional spacetime to the presence of an uniform background of gravitational perturbations. This translates to changes in the extrinsic curvature of the brane $K_{ab}$, which are reflected in the projection of bulk features onto the brane surface, i.e. the induced expanding cosmology. This implies that the junction conditions take care of gravitational perturbations in the bulk, providing a clear connection between the cosmological features of the bulk and and the boundary bubble. But as we will see in the next section, gravitational waves bulk-boundary dynamics are not the only feature controlled by the Gauss-Codazzi equation. Any feature, living on the brane or in the bulk, will pass through the Gauss-Codazzi toll, modifying the bubble dynamics and hence, the induced geometry on its boundary.

\subsection{Electromagnetic waves}
\label{subsec: decorate_em}

Let us now discuss how $U(1)$ gauge fields can be consistently embedded on the brane. In the same spirit as with gravitational waves, let us first warm up with our four-dimensional gauge field knowledge in cosmology, as this will exactly be the target that the bulk gauge fields must reproduce. Electromagnetism in curved spacetime is described by the Einstein--Hilbert--Maxwell action
\begin{equation}
    S[g_{ab}, A_{a}] = \int \dpar^4 x \sqrt{|g|} \left( R - 2\Lambda - \frac{1}{4g^{2}} F_{ab} F^{ab} \right)\,,
\end{equation}
where $F_{ab} = 2\nabla_{[a}A_{b]}$ is the field strength of the $U(1)$ gauge field $A_a$. We will then consider a sourceless field permeating the spacetime, with Maxwell equations
\begin{equation}
    \nabla_b F^{ab} = 0, \qquad \nabla_{[a} F_{bc]} = 0.
\end{equation}
For a homogeneous and isotropic universe, it is convenient to work in a conformally flat FLRW background with line element
\begin{equation}
    \dpar s^{2}= a(\eta)^{2}\left(-\dpar\eta^2 + \dpar x_{i}\dpar x^{i}\right),
\end{equation}
where $d\eta=\frac{dt}{a}$ is the conformal time and $a(\eta) = -1/(H\eta)$ is the scale factor for late-time cosmology. Solving Maxwell's equations for a monochromatic plane wave travelling in the $z$-direction with wave number $n$, one finds that the field strength takes the form
\begin{equation}\label{eq: sol_wave_frw}
    F^{ab} = \frac{e^{i\,nz}}{a^4} \Bigl[ \cos(n\,\eta)\, \mathcal{C}^{ab} + \sin(n\,\eta)\, \mathcal{S}^{ab} \Bigr],
\end{equation}
where $\{\mathcal{C}^{ab} ,\mathcal{S}^{ab}\}$ are constant antisymmetric tensors encoding the amplitude and polarisation (with components fixed by the constants $c_i$).

Following the same procedure as for gravitational waves, we will average over all phases, directions, and polarisations to obtain an isotropic and homogeneous background of electromagnetic radiation. The Energy-Momentum tensor of such configuration is
\begin{equation}\label{eq: cosmo_avg_em_tensor}
   \langle T^a{}_b\rangle_{\rm iso} = \frac{\mathcal{E}^{2}}{2 a^4}
    \begin{pmatrix}
    -1&0&0&0\\
    0&\frac{1}{3}&0&0\\
    0&0&\frac{1}{3}&0\\
    0&0&0&\frac{1}{3}\\
    \end{pmatrix},
\end{equation}
where $\mathcal{E}$ encodes the overall amplitude of the wave through the constants \(c_i\). As expected, electromagnetic waves contribute purely as radiation with energy density diluting as $\rho \sim a^{-4}$ and equation of state $p = \rho/3$. Unlike the gravitational case, there is no curvature-like component and no mechanism for freezing out: electromagnetic waves always propagate and redshift as radiation, regardless of their wavelength.

We may now discuss how gauge fields in the $\text{AdS}_{5}$ bulk, which also enjoy a ten-dimensional supergravity interpretation, can give rise to their four dimensional counterparts (\ref{eq: sol_wave_frw}) on the boundary of the bubble \cite{Basile:2023aa}.

There are two candidates for generating gauge fields on the brane \footnote{An alternative description of electromagnetic waves using a holographic regulator was studied in \cite{Danielsson:2026emdb}, where mixed boundary conditions at a finite cutoff replace the non-normalisable modes sourced by extended strings. While this reproduces the expected four-dimensional behaviour, its UV interpretation remains unclear.}: Ramond-Ramond fields and the gauge field $\mathfrak{F}_{\mu\nu}$, represented in the DBI-piece of the $\mathrm{D3}$-brane action (\ref{eq: D3_action})
\begin{equation}\label{eq: deco_dbi_gauge}
    S_{\text{DBI}} = -T_3\int \dpar^4\xi \sqrt{|\left(P[G + 2\pi\alpha'\mathfrak{F}]\right)|}.
\end{equation}
Let's consider the latter first. If we explicitly expand (\ref{eq: deco_dbi_gauge}) up to second order for small $\alpha'$, we obtain:\footnote{Note that we will be using Greek indices even though we refer to the four usual coordinates to describe the expanding cosmos, normally represented by Latin indices. This is because we will study the $\mathrm{D3}$-brane and its contents from a five-dimensional point of view in this section.}
\begin{equation}\label{eq: deco_dbi_expand}
   S_{\text{DBI}} = - \int \dpar^4 x \sqrt{|g_{(4)}|} \left(T_3 + \underbrace{T_3 \,\tfrac{(2\pi\alpha')^{2}}{4}}_{1/\left(4 g^{2}\right)} \mathfrak{F}_{\mu\nu} \mathfrak{F}^{\mu\nu}+ \mathcal{O}\left(\mathfrak{F}\mathfrak{F}\right)^{2}\right),
\end{equation}
where $g^{2} = 2 \pi g_{s}$ is the gauge coupling. The second piece in Eq. (\ref{eq: deco_dbi_expand}) can be identified with the action of electromagnetism in four dimensions. In turn, the gauge field on the brane can be written as
\begin{equation} \label{eq: deco_gauge_field_split}
2\pi\alpha' \: \mathfrak{F}_{\mu \nu}= 2\pi\alpha' \: F_{\mu \nu}+ \mathfrak{B}_{\mu \nu},
\end{equation}
where $F_{\mu\nu}$ is the usual Maxwell field strength and $\mathfrak{B}_{\mu\nu}$ is the antisymmetric two-form under which extended objects in string theory can be charged. Note that any possible change in the gauge of this field $\mathfrak{B}_{\mu\nu}$ should be accordingly compensated for a shift in $F_{\mu\nu}$. In this way, $\mathfrak{F}$ remains gauge invariant. The bulk field strength $\mathfrak{H}=\dpar \mathfrak{B}$ is of course also gauge invariant. 

For RR fields coupling to the brane, instead, the relevant action is
\begin{equation}
S_{CS}=\mu_p\int_{W_{p+1}}\left(\sum_nC_n\right)\wedge\sqrt{\frac{\hat A(TW)}{\hat A(NW)}}\wedge e^{(\tau \mathfrak{F})},
\end{equation}
where the relevant fields coupling to $\mathfrak{F}$ in our case are $C_2$ and $C_4$ (with field strengths $F_{(3)}=dC_2$ and $F_{(5)}=dC_4$, respectively).

With this description in hand, the total action describing the dynamics of the tandem bulk-brane in the presence of the source field strength $\mathfrak{F}$ and the bulk fluxes $\mathfrak{H}, F_{(3)}$ and $F_{(5)}$ is given by
\begin{equation}\label{eq: deco_em_bulk_action}
        S_5[g_{\mu\nu}, \mathfrak{F}_{\mu\nu}, \mathfrak{H}_{\mu\nu\rho},F_{(3)},F_{(5)}] = S_{\text{bulk}}[g_{\mu\nu}, \mathfrak{H}_{\mu\nu\rho}, F_{(3)},F_{(5)}] + S_{\rm DBI}[P[G_{\mu\nu}, \mathfrak{F}_{\mu\nu}]]+S_{CS},\\ 
\end{equation}
with
\begin{equation}\label{eq: deco_em_pieces}
    \begin{split}
    S_{\text{bulk}}&=\frac{1}{2\kappa_5}\int d^5x\sqrt{-g_5}\left(R-\frac{1}{12g_s}\mathfrak{H}^2-\frac{1}{12g_s}F_{(3)}^2 -\frac{1}{480g_s}F_{(5)}^2\right),\\
        S_{\rm DBI} &= -T_{3} \int \dpar^{5}x \:\delta(r-a[\eta])\: \sqrt{|\left(g_{(4)} + 2\pi\alpha' \mathfrak{F}\right)|}, \\
        S_{CS}&=\mu_3\int_{W_{4}}(C_4+\tau \mathfrak{F}\wedge C_2).
    \end{split}
\end{equation}
Here we denote with $W_{p+1}$ the brane worldvolume and with $\mu_p$ the brane coupling, which is related to the charge of the brane as
\begin{equation}
\mu_p=\frac{(\alpha')^{-(p+1)/2}}{(2\pi)^p}.
\end{equation}
The last term in the second piece of the action can be expanded as follows
\begin{equation}
    e^{\tau \mathfrak{F}}=1+\tau \mathfrak{F}+\frac{\tau^2}{2}\mathfrak{F}\wedge\mathfrak{F}+...  .
\end{equation}
We will work in the five-dimensional Einstein frame, with fixed dilaton coupling $e^{-\phi} = g_s^{-1}$. The compact dimension moduli are assumed to be stabilised. Furthermore, note that the $\mathrm{D3}$-brane will be localised at $r = a(\eta)$, where $\eta$ the conformal time on the brane. The line invariant describing the $\text{AdS}_{5}$ geometry is that of the Poincaré patch (\ref{eq: simple_poincare}).\footnote{The computations in this section are performed for large $ka$-limit, which means late-time induced cosmologies. This implies that the curvature of the bubble, therefore that of the bulk space, is neglegible.} This implies the following relationship of the metric determinants
\begin{equation}\label{eq: deco_determinant_relation}
    \sqrt{|g_{(5)}|}= \tfrac{1}{kr} \sqrt{|g_{(4)}|}
\end{equation}

If we now perform a variation of the DBI-action (\ref{eq: deco_dbi_expand}) with respect to $\mathfrak{B}$ and $C_2$, we then obtain a source term for the field strengths $\mathfrak{H}$ and $F_{(3)}$ given simply by $\mathfrak{F}$. This can be understood as follows: the expanding $\mathrm{D3}$-brane is equipped with the gauge invariant $\mathfrak{F}$ field strength. This will be the source of the field strengths in the bulk. To make our computations easier, we can make two simplifications \cite{Basile:2023aa}:
\begin{enumerate}
    \item There is no $\mathfrak{H}_{\mu\nu\rho}$ or $F_{(3)}$ flux inside the space enclosed by the $\mathrm{D3}$-brane.
    \item The outer $\mathfrak{H}_{\mu\nu\rho}$ or $F_{(3)}$ flux is purely due to the presence of the electromagnetic field $\mathfrak{F}$ on the brane.
\end{enumerate}

If we expand for small $\alpha'$, as we did in expression (\ref{eq: deco_dbi_expand}) and then vary the action with respect to $\mathfrak{B}$ and $C_2$, we find the equations of motion

\begin{align}
\partial_r\mathfrak{H}^{r\mu\nu}&=\frac{\kappa_5kr}{8\pi^3\alpha'^2}\left[\epsilon^{\mu\nu\rho\sigma}C_{\rho\sigma}+2\tau\mathfrak{F}^{\mu\nu}\right]\delta(r-a[\eta]), \nonumber\\
&= \frac{\kappa_5kr}{8\pi^3\alpha'^2}\left[\tilde C^{\mu\nu}+2\tau\mathfrak{F}^{\mu\nu}\right]\delta(r-a[\eta]),
\end{align}
and
\begin{align}\label{eq: EM_eom}
\partial_rF^{r\rho\sigma}&=\frac{\kappa_5kr}{4\pi^2\alpha'}\mathfrak{F}_{\mu\nu}\epsilon^{\mu\nu\rho\sigma}\delta(r-a[\eta]),  \nonumber \\
&= \frac{\kappa_5kr}{4\pi^2\alpha'}\mathfrak{\tilde F}^{\rho\sigma}\delta(r-a[\eta]).
\end{align}
Now, assuming $\tilde C$ vanishes on the brane, and integrating across the brane at $r=a(\eta)$, we recover this nice pair of equations
\begin{equation}
\label{eq:deco_eom}
\Delta \mathfrak{H}^{r\mu\nu}\big|_{r=a}=\mathfrak{H}^{r\mu\nu} \big|_{r=a}=\frac{\kappa_5ka}{2\pi^2\alpha'}\mathfrak{F}^{\mu\nu}\big|_{r=a},
\end{equation}
\begin{equation}
\Delta F^{r\rho\sigma}\big|_{r=a}=F^{r\rho\sigma}\big|_{r=a}=\frac{\kappa_5ka}{4\pi^2\alpha'}\mathfrak{\tilde F}^{\rho\sigma}\big|_{r=a}. \label{eq:dual}
\end{equation}
All in all, if $B$ and $C$ vanish on the brane, the big picture is  
\begin{equation}
    \Delta \mathfrak{H}\propto F, \hspace{1 cm}
    \Delta F_{(3)}\propto\tilde F,
\end{equation}
which means that $H$ in the bulk is sourced by the electromagnetic field-strength on the brane, while $F_{(3)}$ in the bulk is sourced by the dual electromagnetic tensor. 

The $\mathrm{D3}$-brane is therefore equipped with the invariant gauge field strength $\mathfrak{F}_{\mu\nu}$ and mediates the decay of the two $\text{AdS}_{5}$ vacua. Furthermore, it is also responsible of sourcing the field strengths $\mathfrak{H}_{\mu\nu\rho}$ and $F_{(3)}$ located \textit{outside} the bubble. 

And how do we identify the field strength (\ref{eq: deco_gauge_field_split}) with the usual Maxwell action? They are just the same with different coordinate parametrisations, i.e. conformal in the four-dimensional case and global in the five-dimensional spacetime, related by expression (\ref{eq: deco_w}).

\begin{figure}[!ht]
    \centering
    \includegraphics[width=\textwidth]{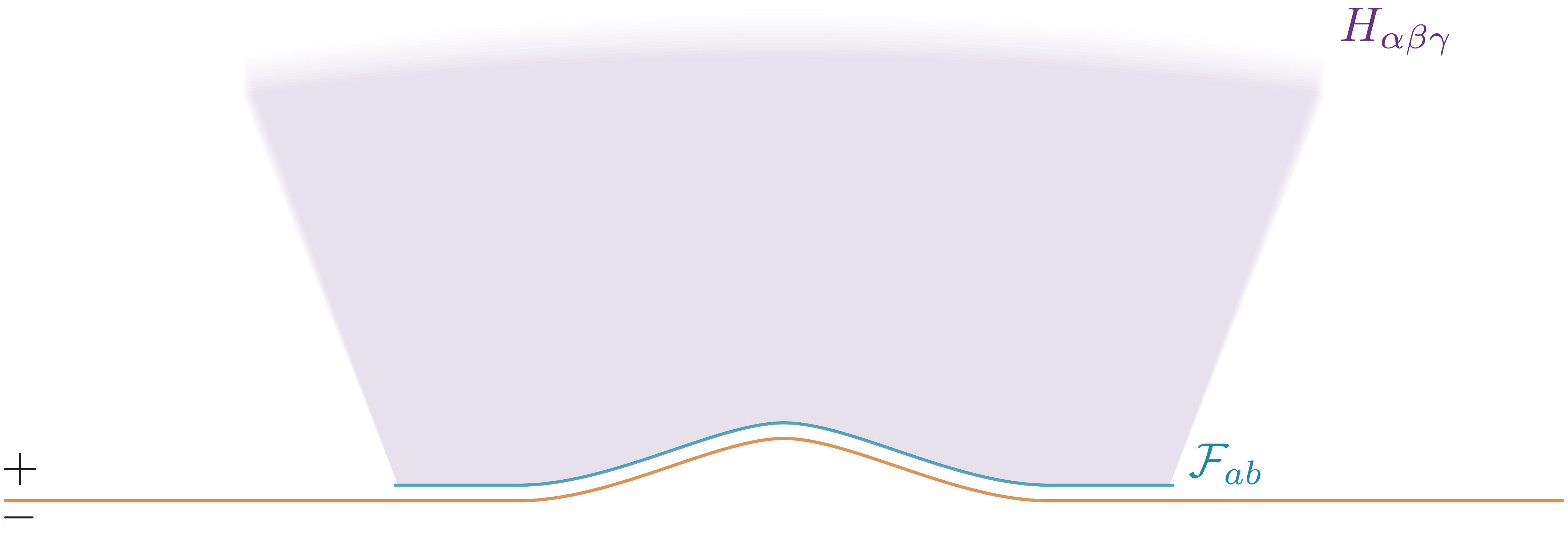}
    \caption{A sketch of a portion of the \textcolor{paper_Orange}{Dark Bubble} carrying an electromagnetic field strength \textcolor{paper_Teal}{$\mathfrak{F}$}, which sources the field strength \textcolor{paper_Purple}{$\mathfrak{H}$} in the bulk. The junction conditions imply a jump in the \textcolor{paper_Purple}{$\mathfrak{H}$}-field encoded in Eq. \eqref{eq : deco_H_to_F}. The bending is caused by the backreaction of the \textcolor{paper_Purple}{$\mathfrak{H}$}-field.}
 \label{fig:B-field_bubble}
\end{figure}

For the sake of simplicity, we consider only the $\mathfrak{H}$ field strength sourced by the $\mathfrak{B}$ field. The following results can be straightforwardly generalised to the presence of $F_{(3)}$. 
We focus on electromagnetic waves propagating along the $z$ direction, with the electric field polarised along $x$, and the magnetic field polarised along $y$. Given a wave propagating along $z$, and $\mathbf{E,B}$ respectively polarised along $\{x,y\}$ directions, we have
\begin{equation}\label{eq: deco_F_ansatz}
    \mathfrak{F}^{t x} = \frac{{\cal E}(t,z)}{k^2 a^4}, \quad  \mathfrak{F}^{x z} =  \frac{{\cal E}(t,z)}{k^2 a^4} , 
\end{equation}
where $\cal E$ is a dimensional function that determines the amplitude of the wave. These waves act as sources for the $\mathfrak{H}_{\mu\nu\rho}$ field strength in the bulk. In fact, imposing the absence of this inside of the bubble, the equation of motion (\ref{eq:deco_eom}) yields \cite{Basile:2023aa}:
\begin{equation}\label{eq : deco_H_to_F}
    \begin{aligned}
        \mathfrak{H}^{rtx}\big|_{r=a} &\equiv \mathfrak{h}_{1} (t,a,z) = \frac{2 \kappa_{5} \:ka}{\alpha'\: \pi^{2} } \mathfrak{F}^{tx} = \frac{2 \kappa_{5}}{\alpha'\: \pi^{2} k}\frac{{\cal E}(t,z)}{a^3},\\
        \mathfrak{H}^{rxz}\big|_{r=a} &\equiv \mathfrak{h}_{2} (t,a,z) = \frac{2 \kappa_{5} \:ka}{\alpha'\: \pi^{2} } \mathfrak{F}^{xz} = \frac{2 \kappa_{5}}{\alpha'\: \pi^{2} k}\frac{{\cal E}(t,z)}{a^3},
    \end{aligned}
\end{equation}
In figure \ref{fig:B-field_bubble} we can see how the electromagnetic waves (hence the $\mathfrak{F}$ field strength) on the brane source the $\mathfrak{H}$-field in the bulk above the brane. 
The $\mathfrak{H}$-field must solve the equation of motion (\ref{eq : deco_H_to_F}) \textbf{and} the Bianchi identities associated with such a gauge field, away from the brane.\footnote{Again, for simplicity, we assume that the dilaton as well as any other moduli of the background are fixed.} The Bianchi identities imply:
\begin{equation}\label{eq: deco_eom_bianchi}
    \begin{aligned}
       \star \dpar \star \mathfrak{H} = 0 & \rightarrow \nabla_{\alpha}\mathfrak{H}^{\alpha \beta \gamma} = 0\,,\\
      \star \dpar \mathfrak{H}=0 &\rightarrow \epsilon^{\alpha\mu\nu\lambda}_{\quad\quad  \kappa} \partial_{\alpha}\mathfrak{H}_{\mu\nu\lambda} = 0\,,
    \end{aligned}
\end{equation}
where $\star$ is the five-dimensional Hodge star and $\dpar$ the usual exterior derivative. In order to make the presentation of the results as smooth as possible to spare our dear reader pain and tears, we introduce a non-trivial time dependence\footnote{Science is trial and error. In the early stages of this research, we observed that the absence of such a non-trivial dependence would cause the four-dimensional observer to detect an unphysical change in the energy density of the brane. As the aim of the Dark Bubble model is to make contact with reality, we rejected this possibility. See \cite{Basile:2023aa} for further information.} in the bulk field strength $\mathfrak{H}$. This can be done by adding an extra "leg" to this field, in the form of:
\begin{equation}\label{eq: deco_extra_h}
    \mathfrak{H}^{txz} \equiv \mathfrak{h}_{3} (t,r,z)
\end{equation}
Inserting Eq. (\ref{eq: deco_extra_h}), together with Eq. (\ref{eq: deco_F_ansatz}) into the equation of motion (\ref{eq: EM_eom}) yields
\begin{equation}\label{eq: deco_eom_wave}
    \begin{aligned}
        \left( \partial_r+\frac{3}{r} \right) \mathfrak{h}_1+\partial_z \mathfrak{h}_3&=0,\\
        \left( \partial_r+\frac{3}{r} \right) \mathfrak{h}_2+\partial_t \mathfrak{h}_3&=0,\\
        \partial_z \mathfrak{h}_2-\partial_t \mathfrak{h}_1&=0,
    \end{aligned}
\end{equation}
while the Bianchi identity (\ref{eq: deco_eom_bianchi}) becomes 
\begin{equation}\label{eq: Bianchi}
    r^2(\partial _t \mathfrak{h}_2 - \partial _z \mathfrak{h}_1) +\: k^{4}\:\partial_r \left(r^6 \mathfrak{h}_3\right)=0
\end{equation}
For the $\mathfrak{H}$-field strength we make the ansatz
\begin{equation}\label{eq: deco_H_ansatz}
        \mathfrak{h}_1 = \frac{f_1 (t, \Xi, z)}{k^{2}r^{3}},\, \qquad
        \mathfrak{h}_2 = \frac{f_2 (t, \Xi, z)}{k^{2}r^{3}},\, \qquad 
        \mathfrak{h}_3 = \frac{f_3 (t, \Xi, z)}{k^{3}r^{4}},\,
\end{equation}
with $f_{i}(t,\Xi, z)$ functions 
\begin{equation}\label{eq: deco_f_func}
    f_{i} (t,\Xi, z) \equiv \alpha_{i}(t,\Xi)\, \sin\left(kn \left(t+z\right) \right) + \beta_{i}(t,\Xi)\, \cos\left(kn \left(t+z\right) \right),
\end{equation}
where the functions $\alpha_i$ and $\beta_i$ are dimensionless. The parameter $\Xi$ is given by:
\begin{equation}
    \Xi=\frac{n}{2k^{3}t r^{2}}.
\end{equation}
This whole massage of the coordinates and the Ansatz itself deserves a good explanation \cite{Basile:2023aa}:
\begin{enumerate}
    \item First, note that an observer on the brane, with conformal time $\eta = kt = -(H r)^{-1}$, will experience the following relation for the argument within the trigonometric pieces of Eq. (\ref{eq: deco_f_func}):
    \begin{equation}\label{eq: deco_relation_1}
        \frac{1}{knt} \sim \frac{r H}{n} \sim \frac{H}{p},
    \end{equation}
    where $p$ is the energy of the wave. Similar to gravitational waves (see section \ref{subsec: decorate_gw}), the momentum of the wave is greater than the Hubble horizon $p \gg H$, so $(knt)^{-1} \ll 1$ becomes a natural variable for expansion.
    \item Furthermore, the choice of the new variable $\Xi$ follows the same argument, as:
    \begin{equation}
        \Xi=\frac{n}{2 k^{3}tr^{2}} \sim \frac{nH}{k^{2}r} \sim \frac{pH}{k^{2}} \sim \frac{H}{k} \cdot \frac{p}{k} \sim \frac{p}{M_{pl}}\,,
    \end{equation}
    where in the last step, we have used the relations from section \ref{sec: energy_scale}, exactly Eq. (\ref{eq: Ldpendingl4}) and $H \sim \rho_{\Lambda}^{1/2}$ with $\rho_{\Lambda}$ as in Eq. (\ref{eq: rhotoL}). $M_{\text{pl}}$ is the Planck mass in four dimensions, restored to the correct dimensions in the previous expressions. This implies that $\Xi$ is a small parameter compared to the four-dimensional Planck mass, provided that $H \ll p \ll M_{\text{pl}}$. This is the regime that is relevant for our computations.
\end{enumerate}
In this regime, we consider the following trial profile \cite{Basile:2023aa} for the bulk field strength,
\small
\begin{equation}\label{eq: deco_em_solutions}
    \begin{split}
        \mathfrak{h}_1 (t,\Xi, z)=\frac{\alpha}{k^{2}r^3} \sin\left(\vartheta(t,z)\right) + \frac{2\beta}{k^{2}r^3}  \left[ \sin\left( \tfrac{\Xi}{2}+ \vartheta(t,z) \right) - \sin\left( \vartheta(t,z) \right)\right]&,\\
    \mathfrak{h}_2(t,\Xi, z)=\mathfrak{h}_1(t,\Xi, z) -\frac{\beta \,\Xi}{k^{3} n t r^3} \cos\left(\tfrac{\Xi}{2}\right)\sin\left(\vartheta(t,z)\right)&,\\
    \mathfrak{h}_3(t,\Xi,z)= \frac{2\beta \,\Xi}{n k^{3}r^4} \sin\left( \tfrac{\Xi}{2}+ \vartheta(t,z) \right)&,
    \end{split}
\end{equation}
\normalsize
where $\vartheta(t,z) = kn(t+z)$ and $\alpha$ and $\beta$ are now constants.\footnote{This follows from the expansion of $\{\alpha_{i}, \beta_{i}\}$-function for small $\varepsilon$ and $p$.} At fixed $\Xi$, the third equation in \eqref{eq: deco_eom_wave} has a non-vanishing residual at relative order $(knt)^{-1}$. A solution at this order must also satisfy the Bianchi identity \eqref{eq: Bianchi} and the junction conditions on the moving brane.

Using the profile \eqref{eq: deco_em_solutions}, we only need to perform one extra step to find the energy-momentum tensor associated with the $\mathfrak{H}_{\mu\nu\rho}$ field in the bulk. Varying the action (\ref{eq: deco_em_bulk_action}) with respect to $g_{\mu\nu}$ we find:
\begin{equation}\label{eq: deco_ em_tensor_derived}
    T_{\mu \nu} = \frac{1}{\kappa_5}\left(-\frac{1}{2} g_{\mu\nu} 
    \mathfrak{H}^{2} + 3\:\mathfrak{H}_{\mu \rho \omega}\mathfrak{H}_{\nu}^{\:\:\:\rho \omega}\right).
\end{equation}
Similar to what we have already done for all previous homogeneous backgrounds in sections \ref{subsec: decorate_gw} and \ref{subsec: decorate_em}, we must consider for all possible waves travelling in all directions, incoming and outgoing ones with any wavenumber $n$. Homogenising (\ref{eq: app_integrate_phases}) and isotropising (\ref{eq: app_integrate_phases}) yields:
\begin{equation}\label{eq: deco_em_em_background}
\langle T^\mu_\nu\rangle_{\rm EM} = \frac{3 \alpha^{2}}{\kappa_5 \, k^{2} r^{4}}
\begin{pmatrix}
-1&0&0&0&\frac{-\beta}{ \alpha \, t k^{4} r^3}\\
0&\frac{1}{3}&0&0&0\\
0&0&\frac{1}{3}&0&0\\
0&0&0&\frac{1}{3}&0\\
\frac{\beta \,r}{\alpha t}&0&0&0&0
\end{pmatrix}.
\end{equation}
It is really easy to see the similarities and the differences respect to that of the gravitational waves (\ref{eq: deco_em_tensor_no_back}). Contrary to that case, here we do not observe any contribution in the form of curvature. We do identify two main pieces: That of the diagonal, corresponding to the electromagnetic radiation, with an energy density diluting as $\rho_{\rm EM}\ \sim a^{-4}$ and an off-diagonal piece showing an energy flux. This flux represents how the expanding bubble, equipped with the $\mathfrak{F}_{\mu\nu}$ field strength that sources the $\mathfrak{H}_{\mu\nu\rho}$ \textbf{pushes} the latter, carrying it out in the expansion in the $\text{AdS}_{5}$-bulk \cite{Basile:2023aa}. 

\subsubsection{Backreaction}
In the eventuality that our dear reader has got lost conceptually in the previous paragraphs, we would like to remind them what the aim of this whole chapter is: We would like to decorate the induced expanding four dimensional cosmology by the action of bulk features "projected down" to the $\mathrm{D3}$-brane geometry. In this particular case, the aim is to reproduce the energy-momentum tensor associated with the homogeneous background radiation described in Eq. (\ref{eq: cosmo_avg_em_tensor}). 

So far, we have understood how the correspondence between the source field-strength $\mathfrak{F}_{\mu\nu}$ of the $\mathrm{D3}$-brane and the bulk field $\mathfrak{H}_{\mu\nu\rho}$ works, but we still need to induce the expected energy-momentum tensor $T_{ab}$ (\ref{eq: cosmo_avg_em_tensor}) on the brane. We will carry out the explicit calculation for $\mathfrak{H}$, as the same tensorial analysis applies also to $F_{(3)}$.  

According to section \ref{subsec: decorate_rad_mat}, we need to find a backreacted metric that takes into account the presence of the homogeneous and isotropic background of electromagnetic waves described in Eq. (\ref{eq: deco_em_em_background}).
The backreacted geometry Ansatz that captures the presence of the background radiation can be written as \cite{Basile:2023aa}:
\begin{equation}\label{eq: deco_em_backreact}
   \dpar s^2_{\rm back} \approx -j_1(t,r) \dpar t^{2} + j_2(t,r)^{-1} \dpar r^{2} +r^{2} \dpar \Omega_{3}^{2} ,
\end{equation}
where
\begin{equation}
    j_i(t,r) \equiv k^{2}r^{2}-\frac{\varepsilon^{2}\left(\log (-\varrho k^{2} t r)+q_i^{\rm EM}\right)}{k^{2}r^{2}}
\end{equation}
with $\left\{q_{i}^{\rm EM}\right\}$ as undetermined numbers and $\varrho$ as a free parameter. This line invariant yields an energy-momentum tensor of the form:
\begin{equation}\label{eq: deco_em_tensor_back}
\langle T^\mu_{\:\:\:\:\nu}\rangle_{\rm back} = \frac{3 \: \varepsilon^2}{2 \, \kappa_5 \, k^{2}\, r^4}
\begin{pmatrix}
-1&0&0&0&\frac{-1}{k^{4} r^3 t}\\
0&\frac{1}{3}&0&0&0\\
0&0&\frac{1}{3}&0&0\\
0&0&0&\frac{1}{3}&0\\
\frac{r}{t}&0&0&0&0 
\end{pmatrix},
\end{equation}
where $q_1^{\rm EM}-q_2^{\rm EM} =1/4$ has already been ``fixed''\footnote{We will definitely settle them to a certain value later on.} to resemble Eq.~(\ref{eq: deco_em_em_background}). Coefficients $\{\alpha, \beta\}$ in Eq.~\eqref{eq: deco_em_em_background} can also be related to the expansion parameter $\varepsilon$ and the amplitude $\mathcal{E}$ of the four-dimensional electromagnetic wave in Eq. (\ref{eq : deco_H_to_F}) as:
\begin{equation}\label{eq: deco_identification_epsilon}
    \alpha = \beta =\frac{\epsilon}{\sqrt{2}} = \frac{2\kappa_5 k}{\alpha ' \pi^2} \mathcal{E}.
\end{equation}
Note that $\varrho$ does not appear in (\ref{eq: deco_em_tensor_back}). However, this does not make it an irrelevant term; this parameter can activate an AdS-Schwarzschild background behaviour in the calculation of the induced four-dimensional cosmology, in the same way as in section \ref{subsec: decorate_rad_mat}. 

Finally, let us study how the backreaction of the bulk geometry (\ref{eq: deco_em_backreact}), due to the presence of the $\mathfrak{H}_{\mu\nu\rho}$ field-strength, changes the motion of the bubble wall, and hence the induced energy-momentum tensor $T_{ab}$. As in previous sections, one can equivalently arrive to the same result by applying Israel's second junction condition (\ref{eq: second_junction_condition}) or the reversed Gauss-Codazzi equation (\ref{eq: deco_reversed_gc_final}). However, one must be careful with the following computation; Whenever we explored how the bulk's content induces certain energy densities in the expanding cosmology, with the presence of strings and matter in section \ref{subsec: decorate_rad_mat} and gravitational waves in  section \ref{subsec: decorate_gw}, we assumed a \textbf{pure} brane, i.e. with nothing on top apart except the pure tension of the brane $\sigma$. This left the Israel's junction condition (\ref{eq: first_junction_condition}) to be as simple as in Eq. (\ref{eq: simple_second_junc}).
This is not the current case at hand, as we have initially equipped the brane with a gauge field strength $\mathfrak{F}_{\mu\nu}$. This requires us to account for an additional gauge field $\mathfrak{F}_{\mu\nu}$ contribution living \textbf{on} the brane. This can be written as:
\begin{equation}
    S_{ab} = -\sigma\,  h_{ab} + T_{ab}^{\rm EM}.
\end{equation}
In this way, the resulting energy-momentum tensor $T_{ab}$ induced on the brane will have two main contributions: 
\begin{enumerate}
    \item A {\it positive} contribution coming from the extrinsic curvature.
    \item A piece that comes from the gauge field \textbf{on} the brane, which \textbf{adds} to the tension and thus gives a {\it negative} contribution.
\end{enumerate}
This can be read off from the Friedmann-like equation governing the dynamics of the induced cosmology which the second Israel's condition (\ref{eq: second_junction_condition}) spits out as:
\small
\begin{equation}\label{eq: deco_em_induced_friedmann}
    \begin{split}
        \left(\frac{\dot{a}}{a}\right)^{2} \delta^{a}_{b} = \frac{\Lambda_{4}}{3}\delta^{a}_{b}
        &+\frac{\kappa_{4}}{3}\left( \mathfrak{F}^{ac}\mathfrak{F}_{bc}-\frac{1}{4}\,\delta^{a}_{b}\mathfrak{F}_{ij}\mathfrak{F}^{ij} \right)\\
        &+ \:\varepsilon^{2} \, \frac{\kappa_{4}}{6 \kappa_{5} k_{+}^{3} a^{4}} \left(3 \delta^{a}_{0}\delta^{0}_{b} - \delta^{a}_{i} \delta^{i}_{b}\right) \left(q_{2}^{\rm EM} + \log\left[- \varrho \frac{k_{+}}{H}\right]\right).
    \end{split}
\end{equation}
\normalsize
The left-hand side represents the usual geometrical evolution of the scale factor for late time cosmologies (i.e. there is no contribution from the curvature term) in the Friedmann equations. The two contributions on the right-hand side correspond to the energy-momentum tensor associated with the induced cosmology. Note that by setting $a=b=0$, we recover the first Friedmann equation. It is crucial to note that the gauge field on the brane, in the first line, gives a \textbf{negative} contribution to the energy density, as does the brane tension. This needs to be corrected to a positive contribution by the second term due to the extrinsic curvature. In other words, this is the gravitational backreaction of the bulk.

We can do this by properly adjusting the free parameters $\varrho$ and $q_{2}^{\rm EM}$, which are degenerate and can be shifted into each other. First, the parameter $\varrho$ can be chosen such that there is no logarithmic contribution in Eq. (\ref{eq: deco_em_induced_friedmann}), i.e. $-\varrho\, k/H=1$. Furthermore, if we impose that the aforementioned combination of contributions to the energy-momentum tensor must be \textbf{that} of the electromagnetic tensor (\ref{eq: cosmo_avg_em_tensor}), we would find \cite{Basile:2023aa}:
\begin{equation}\label{eq: deco_imposition_T}
    \varepsilon^{2}\overbrace{\left( \frac{q_{2}^{\rm EM}}{2 a^{4} k_{+}^{3} \kappa_{5}}\right) \left(3 \delta^{a}_{0}\delta^{0}_{b} - \delta^{a}_{i} \delta^{i}_{b}\right)}^{\text{backreaction piece}} + \underbrace{\left(\mathfrak{F}^{ac}\mathfrak{F}_{bc}-\tfrac{1}{4}\,\delta^{a}_{b}\mathfrak{F}_{ij}\mathfrak{F}^{ij}\right)}_{\langle T^{a}_{\:\: b}\rangle_{\rm iso}}\equiv - \langle T^{a}_{\:\: b}\rangle_{\rm iso}.
\end{equation}
\subsection{Electromagnetic waves with a holographic regulator}\label{subsec: decorate_holoregulator}

So far, we have just studied how gravitational and electromagnetic waves decorate the expanding bubble through their averaged backreaction. While this allowed us to recover familiar radiation backgrounds, we have consciously left uncommented how the gravitational field responds to individual wave profiles. This section will summarise and highlight the findings discussed in \cite{Danielsson:2026emdb}. The aim is now to follow the wave, its bulk response and the induced geometry together.

For the purpose of co-moving with the wave, we will consider five-dimensional \textit{plane-fronted waves with parallel rays}, better known as \textit{pp-waves} \cite{Roche:2022ppwaves,Behrndt:1999AdSwaves}:
\begin{equation}\label{eq: decorator_ads_pp_wave}
    \mathrm ds_5^2=\frac{1}{k^2z^2}\left[-2\,\mathrm du\,\mathrm dv-w(u,x,y,z)\,\mathrm du^2+\mathrm dx^2+\mathrm dy^2+\mathrm dz^2\right]\,,
\end{equation}
where $x,y$ are transverse coordinates and $z$ is the bulk coordinate, with the AdS boundary at $z=0$. 
Note that this special geometry makes the gravitational equation linear in the profile $w$, allowing us to describe an \textbf{exact} solution without expanding in the wave's amplitude.

We can now follow our usual recipe from previous sections, join two such geometries across the brane and study the corresponding junction conditions. Again, the electromagnetic field $\mathfrak{F}$ on the brane sources the bulk two-form $\mathfrak{B}$, while both the bulk field's energy and the energy on the brane contribute to the metric response. Solving for this response brings back our familiar normalisable and non-normalisable modes, whose radial dependence is
\begin{equation}\label{eq: decorator_pp_modes}
    z^2\left[A_\pm K_2(\lambda_\pm z)+B_\pm I_2(\lambda_\pm z)\right],
\end{equation}
with $\lambda_\pm$ as transverse momenta. As before, interior regularity sets $B_-=0$. The junction conditions must then be complemented by the regulator's mixed boundary condition, Eq. (\ref{eq: holoregulator_condition}), to find what the remaining coefficients are.

However, the counterterms on the holographic regulator now require a little bit more of attention. Besides the Einstein and metric terms discussed in section \ref{sec: holoregulator}, we must include two extra counterterms: one quadratic in the intrinsic curvature $R$ and another one built from the pullback of the five-dimensional dual of $\mathfrak{H}$ \cite{Balasubramanian:1999re, Papadimitriou:2004rz, Bernamonti:2007bu}. Together, these enter the regulator action as
\begin{equation}\label{eq: decorator_holo_counterterms}
    \begin{aligned}
        S_{\rm ct}=\frac{1}{\kappa_5}\int\mathrm d^4x\,\sqrt{-\gamma_{\rm c}}\bigg\{
        &\tilde\kappa_1 R-\tilde\kappa_2\\
        &+\log(z_{\rm c})\left[
        \tilde\kappa_3\left(R_{ab}R^{ab}-\frac13R^2\right)
        +\tilde\kappa_4(F_H)_{ab}(F_H)^{ab}
        \right]\bigg\},
    \end{aligned}
\end{equation}
where all curvature terms are evaluated on the regulator and $F_H$ represents the pullback of $\star_5\mathfrak{H}$ to this surface. The last term removes the additional logarithmic divergence associated with the bulk two-form. This implies that we have four counterterm coefficients to fix. They need to cancel the divergent contributions while retaining the finite gravitational coupling required by the rescaled-mirror condition \cite{Danielsson:2026emdb}.

After fixing all the counterterms, we then solve the two junction conditions together with the regulator's mixed boundary condition to determine the mode coefficients $\{A_{\pm}, B_{+}\}$. We can then distinguish how the different pieces contribute to the backreacted geometry. On the one hand, the electromagnetic energy \textbf{on} the brane produces a bulk metric response that is enhanced for AdS vacua, following the same gravitational hierarchy discussed in section \ref{sec: holoregulator}. On the other, the bulk two-form also carries energy and therefore, it changes the geometry. However, its contribution does not receive the same enhancement and remains subleading. Additionally, it is important to note that this pp-wave construction also admits independent gravitational waves, which are distinct from the response sourced by the electromagnetic field and can remain when that field is turned off \cite{Danielsson:2026emdb}.

To summarise: Combining the holographic regulator description and pp-wave geometries can be used to understand the bubble with individual electromagnetic (or gravitational) waves and their correspoding backreaction. This approach also opens the door to exploring how gravity responds to localised radiation across different scales, and to extending the analysis to other matter sectors \cite{Danielsson:2025ffk}. This fine-grained description complements the averaged radiation backgrounds studied in previous sections and reinforces the main lesson of this whole section:

\begin{discussionbox}
\begin{center}
Any contents of the expanding bubble must always be considered together with their bulk response.
\end{center}
\end{discussionbox}

\newpage

%% file: contents/7_stringy_embedding.tex
\section{Stringy Embeddings of the Dark Bubble \& Phenomenology}
\label{sec: Embedding}

\begin{tcolorbox}
    In this section you will learn:
    \outcomesstringy
\end{tcolorbox}

As we have been emphasising along previous sections, the Dark Bubble proposal represents an alternative construction to regular compactifications, where a four-dimensional expanding cosmology equipped with a positive vacuum energy $\rho_{\Lambda}$ rides on the boundary of five-dimensional bubble of decaying $\text{AdS}_{5}$ vacuum. Although this idea already provides an intriguing different perspective on de Sitter-like cosmology derived from higher-dimensional constructions, its ultraviolet completion has probably remained uncommented in previous sections. In particular, while the effective braneworld description captures the relevant cosmological dynamics and, to some extent, matter contents of our observed universe, it does not by itself explain how such a setup should arise from a consistent microscopic theory of quantum gravity.

Therefore, this section \textit{gravitates} around one, yet crucial task:
\begin{discussionbox}
\begin{center}
To embed the Dark Bubble model in string theory.
\end{center}
\end{discussionbox}

No single construction presently realises all of the desired ingredients with full control. It is therefore useful to compare the available embeddings according to three questions: what breaks supersymmetry, what makes the nucleated brane subcritical, and which four-dimensional cosmology and hierarchy of scales follow. Rather than focusing on a single model, we will treat this section as a compendium of Dark Bubble stringy embeddings proposed over the years. Our purpose is to compare different realisations, identify their common structural ingredients, and emphasise how their microscopic origin constrains the resulting four-dimensional cosmology.

Among the current \footnote{The earlier proposal \cite{Banerjee:2018aa} considered the decay of the non-supersymmetric Romans vacuum of type IIB through nucleation of a spherical $(p,q)$ five-brane, however this does not enjoy scale separation between the 4d Hubble and 5d AdS scales, and we do not discuss it in this review.} we have:

\begin{itemize}
    \item \textbf{$\mathrm{D}1$-brane and $\mathrm{NS}5$-brane embeddings \cite{Basile:2020ab}:} 
    The simplest explicit realisation of the Dark Bubble in ten-dimensional non-supersymmetric strings. The three non-tachyonic models (Sugimoto orientifold, 0'B orientifold and heterotic) feature a runaway potential for the dilaton in ten dimensions, whose effect can be balanced by fluxes. The two orientifold models contain a three-form Ramond-Ramond field strength, whose electric flux leads to $\text{AdS}_3 \times S^7$ solutions\footnote{More generally, the $S^7$ can be replaced with any compact Einstein manifold.}, while the heterotic three-form leads to $\text{AdS}_7 \times S^3$ solutions via its magnetic flux \cite{Mourad:2016xbk}. The second option is somewhat more appealing, since there is an explicit replacement of $S^3$ by $S^3/\mathbb{Z}_2$ that removes tachyonic instabilities \cite{Basile:2018irz}. As a result, a Dark Bubble scenario arises from brane nucleation \cite{Antonelli:2019nar}, although the induced cosmology is not scale separated \cite{Basile:2020ab}.
    \item \textbf{$\mathrm{D}3$-brane embedding in 0'B:} the next-to-simplest solution, which leads to scale separation, is obtained by turning on the self-dual five-form flux of the type 0'B orientifold \cite{Sagnotti:1995ga, Sagnotti:1997aa}. Due to the supersymmetry-breaking potential, the result is not the familiar $\text{AdS}_5 \times S^5$ solution of type IIB; rather, for a large number $N\gg 1$ of flux quanta, it resembles this geometry locally \cite{Angelantonj:1999qg, Angelantonj:2000kh, Dudas:2001aa}, while the global geometry is unknown. Still, one can study $\mathrm{D}3$-brane nucleation in this picture, finding a quasi-$\text{dS}_4$ cosmology whose dark energy runs logarithmically in time \cite{Basile:2025lek}. Despite its attractive features, this model is however ultimately unrealistic both for early- and late-time cosmology \cite{Basile:2025lek}.
    \item \textbf{Rotating \(\mathrm{D3}\)-brane embedding:}
One of the most complete and explicit stringy realisations of the Dark Bubble is obtained in Type IIB theory from the near-horizon region of a stack of rotating black \(\mathrm{D3}\)-branes \cite{Danielsson:2023aa, Danielsson:2023alz}. The ten-dimensional solution may be viewed as a rotating deformation of the usual \(\mathrm{AdS}_{5}\times S^{5}\) background, where angular momentum in the internal compact directions produces a Kerr-like geometry.\footnote{For a related construction asymptotic to $\mathrm{AdS}_5\times T^{1,1}$, see \cite{CaoHNam:2025rnu}.} After compactification on \(S^{5}\), the system admits an effective five-dimensional description in terms of an \(R\)-charged asymptotically \(\mathrm{AdS}_{5}\) black hole, whose exterior supports the nucleation and expansion of probe branes that realise the Dark Bubble braneworld.

Its dual field-theory interpretation is decorated by \(\mathcal{N}=4\) \(SU(N)\) super Yang--Mills theory at finite temperature and finite \(R\)-charge chemical potentials. In this description, the relevant scalar eigenvalues parameterise the moduli space associated with the transverse \(\mathbb{R}^{6}\). The rotating configuration of the brane stack is mapped to an \(R\)-charged state of the gauge theory. Above a critical regime for the chemical potentials, the theory develops a Higgsing instability,
\begin{equation}
    SU(N)\rightarrow SU(N-\Delta N)\times U(\Delta N)\,,
\end{equation}
which corresponds, on the gravitational side, to the emission of \(\Delta N\) probe branes from the background stack. These branes carry part of the original angular momentum and constitute the microscopic origin of the expanding bubble. A central caveat is that the induced de Sitter spacetime on the brane is obtained from a selected higher-derivative correction, while the rotational parameter that controls supersymmetry breaking does not appear explicitly in the resulting shift of the brane tension. Competing corrections could in principle restore the criticality of the brane and modify even the qualitative cosmological conclusions. This is discussed further in section \ref{sec: challenges}.

\item \textbf{M-theoretic embedding:} Most recently, \cite{Menet:2026mle} proposed a construction in M-theory, by studying brane nucleation in eleven-dimensional flux solutions. The bulk geometry is $\mathrm{AdS}_5 \times F_6$, where $F_6$ denotes the flag manifold $F_6 \equiv SU(3)/U(1) \times U(1)$. This setup has the advantage of controlling the degree of brane-to-bulk scale separation geometrically: the required three-brane is obtained by wrapping the usual M5-branes of M-theory on a two-cycle in the flag manifold. The situation is controlled by two quantised fluxes $n_1, n_2$ of the M-theory four-form $G_4$, and the four-dimensional cosmological constant can be tuned by approximating a particular irrational number by the ratio $n_1/n_2$ of the fluxes. While the full perturbative stability of this setup has not been checked yet, there are encouraging signs from the analysis of the dimensionally reduced scalar potential \cite{Menet:2026mle}. Overall, this construction has the advantage of introducing a simpler cocktail of ingredients, possibly lending more control on corrections. On the other hand, explicitly computing the dynamics on the brane is subtler, since M5-branes are more mysterious than their Dirichlet counterparts in perturbative string theory.
\end{itemize}

If our dear reader has read this work from the very beginning and/or is a seasoned explorer of the bewitched lands of our journey, they should already be aware of the difficulty in finding metastable vacuum solutions in string theory that are equipped with a positive cosmological $\Lambda$. The mechanism of flux compactification has always led the string phenomenology community to challenging (yet illuminating) situations, giving them a hard time when aiming to stabilise all moduli arising from the compactification \cite{Danielsson:2018aa,Berglund:2023aa,Cicoli:2019aa} or unleashing intractable instabilities when breaking supersymmetry. In the following, we provide a detailed exposition of the type IIB and type 0'B constructions, whose DBI brane dynamics is better understood and can be used to attempt contact with particle physics. Nevertheless, our dear reader should keep in mind that this research line is actively producing more constructions at the time of writing these (inevitably incomplete) notes.

\subsection{Type IIB construction}\label{sec: type_IIB_construction}

We will now turn our attention to the embedding proposed in \cite{Danielsson:2023aa, Danielsson:2023alz} and its phenomenological consequences for the associated energy hierarchy to the embedding. Contrary to our previously discussed constructions, this embedding lives in conventional type IIB supergravity, with asymptotic geometry of $\text{AdS}_{5} \times \text{S}^{5}$ perturbed by angular momentum $L$ in the compact directions. This internal motion, caused by the presence of a high chemical potential $\mu_{i}$ in the dual field theory interpretation \cite{Henriksson:2019aa, Henriksson:2022aa}, breaks supersymmetry in the system, even in the extremal case. This will render the construction unstable, causing the system to decay through bubble nucleation. The new born brane(s) will then start to expand, in order to reach an energy mininum, carrying with them a portion of the total angular momentum $J$ associated with the rotational motion of the background in the compact directions. However, only when $\alpha$-prime corrections to the DBI and Wess--Zumino brane contributions are considered, the induced cosmology on the brane will be that of an expanding four-dimensional universe equipped with $\Lambda_{4}>0$.

This will be a voluminous section, worthy of presenting its content for easier navigation:

We will start by visiting the near horizon geometry sourced by a stack of $\mathrm{D3}$-branes in section \ref{sec: db_the_pit} and then follow all the path of the brane that (almost) escaped from it in section \ref{sec: D3_dynamics}. Similarities between two explored approaches (five-dimensional junction conditions vs ten-dimensional Hamiltonian dynamics) in describing the brane's motion will be commented in section \ref{sec: comparing}. We will then discover that the brane will eventually fall down in section \ref{sec: collapsing}; This will cause the induced cosmology to bounce back, failing on reproducing a cosmological era of accelerated expansion. This will force us to explore stringy corrections that can support the escaping brane providing the final boost to make the right jump in \ref{sec: higher_curvature}. Out of the well in section \ref{sec: energy_scale}, we will realise how the higher-dimensional parameters control all phenomenological energy scales, providing the construction with a novel scale hierarchy.

\subsubsection{The ten-dimensional black brane side}
\label{sec: db_the_pit}
Let us start by defining the parametric coordinates\footnote{Remember that Latin indices will represent the usual four-dimensional coordinates. Greek indices denote bulk coordinates and in this section, we will introduce capital Latin indices $\{M,N\}$ for the ten-dimensional coordinates. For more information, see appendix \ref{sec: app_useful}.} that will be used to describe the ten dimensional rotating background:

\begin{equation}\label{eq: 10D_coordinates}
	X^{M} = \{t, \alpha, \beta, \gamma, z, \theta, \psi, \phi_{1},\phi_{2},\phi_{3}\},
\end{equation}
where $t$ represents the ten-dimensional ambient space time while $\{\alpha, \beta, \gamma\}$ represent the three non-compact usual dimensions. The coordinate $z$ refers to the $\text{AdS}_{5}$-throat. Directions in the compact $S^{5}$ are $\{ \theta, \psi, \phi_{1},\phi_{2},\phi_{3}\}$. The line invariant of this ten-dimensional geometry is given by following expression:
\begin{equation}\label{eq: 10Dmetric}
  \text{ds}_{10}^2= \text{ds}_5^2 + L^2 \sum_{i=1}^3 \left\{ \dpar\sigma_i^2 + \sigma_i^2 \left( \dpar\phi_i + \tfrac{1}{L} A(z) \right)^2 \right\},
\end{equation}
where $A(z)$ is a ten-dimensional one-form that will be later discussed and the $\sigma_i$-functions are combinations of trigonometric functions of two angles of the $S^{5}$ as:
\begin{equation}
 \sigma_1 = \sin\theta \ , \qquad \sigma_2 = \cos\theta \sin\psi \ , \qquad \sigma_3 = \cos\theta \cos\psi \ .
\end{equation}
$L$ represents the $\text{AdS}_{5}$ radius in Eq. (\ref{eq: 10Dmetric}). It is important to note that this radius also determines the scale of the extra compact dimensions of $S^{5}$. This could be seen as a problematic feature, as it points to lack of scale separation. However, this will be a key characteristic of the Dark Bubble embedding into supergravity, as this model achieves the aforementioned scale separation via tension-to-charge ratio instead \cite{Danielsson:2023aa, Danielsson:2023alz, Basile:2025lek}. We will further examine this feature in section \ref{sec: energy_scale}. 

Refocusing our attention on the line invariant (\ref{eq: 10Dmetric}), we can define the five-dimensional asymptotically-AdS metric $\text{ds}_{5}$ as follows:
\begin{equation}\label{eq: 5DmetricQ}
  \text{ds}_{5}^{2} = - j(z)^{-2} s(z) \dpar t^{2}
        + j(z) \big[ s(z)^{-1} \dpar z^{2} + z^{2} \dpar \Omega_{3}^{2} \big] \ ,
\end{equation}
where $d\Omega_{3}^2$ is the usual unit metric of the 3-sphere. The radial functions $j(z)$ and $s(z)$ are expressed as
\begin{equation}\label{eq: h_and_f_bh}
        j(z)=1+\frac{q^{2}}{z^{2}}\,, \qquad \qquad 
        s(z) = 1 - \frac{m}{z^{2}} + \frac{z^{2}}{L^{2}} j(z)^{3},
\end{equation}
where $m$ and $q$ are representing respectively the mass and charge of a five-dimensional Reisser-Nordström black hole. Let us now rewrite Eqs.~\eqref{eq: 5DmetricQ} and~\eqref{eq: h_and_f_bh} in the familiar Reissner--Nordström form \cite{Freedman:2012aa}. To begin this task, one can perform a straightforward change of coordinates by defining a new radial coordinate $r$ as:
\begin{equation}\label{eq: change_coordinates}
    r^{2} = z^{2}j(z) = q^{2} + z^{2} .
\end{equation}
This change of coordinates will substantially transform Eq. (\ref{eq: 5DmetricQ}), resulting in:
\begin{equation}\label{eq: metricargument}
    \begin{split}
        \text{ds}_{5}^{2} &= -g(r) \dpar t^{2} + g(r)^{-1} \dpar r^{2}+r^{2} \dpar \Omega_{3}^{2},\\
        g(r) &= \underbrace{1 + k^{2}r^{2}}_{f(r)}- \frac{2\kappa_{5} M}{r^{2}} + \frac{\kappa_{5} Q^{2}}{r^{4}}, 
    \end{split}
\end{equation}
with 
\begin{align}\label{eq: identifications_MQ}
    M = \frac{1}{2\kappa_5}\left(m + 2q^2\right), &&  Q^2 = \frac{1}{\kappa_5^2}q^2(m+q^2),
\end{align}
where $\kappa_5 = 8\pi G_5$. It is now easy to see that the change of variables as  described in Eq. (\ref{eq: change_coordinates}) transforms the line invariant (\ref{eq: 5DmetricQ}) into the familiar form\footnote{The patch described by the metric (\ref{eq: 5DmetricQ}) corresponds to the requirement $r\geqslant q$. This is actually not an issue since the  horizon $r_{H}$ will be covered by the patch.} of a five-dimensional Reissner-Nordström black hole living in an $\text{AdS}$ vacuum. It should be noted that, for a small black hole, with $r_{H} \ll L$, we recover a flat space description and we need $Q<M$ to get a horizon and no naked singularity. However, if we want to study a horizon larger that the $\text{AdS}_{5}$ radius, this immediately implies $Q\ll M$.

Now let us review the interpretation of both ten and-five dimensional geometries. In the ten-dimensional approach, we will observe a Kerr black hole rotating in three of the compact directions of $S^{5}$ (i.e. $\{\phi_{i}\}$). When we zoom out and the five-dimensional sphere is no longer resolved, the black hole no longer rotates. It becomes "static" from the point of view of a five-dimensional observer, but it acquires a charge $q$ due to its motion in the compact directions (further explaination will be provide later). This charge becomes effective (i.e. charge $Q$) when the change of coordinates (\ref{eq: change_coordinates}) is performed to recover the more familiar description of a Reissner-Nordström black hole living in $\text{AdS}$ \cite{Freedman:2012aa}.

As it is well known, this type of black hole has two different horizons \cite{Carroll:2019aa}: The \textit{outer} horizon (i.e. event horizon) and the \textit{inner} one (i.e. the Cauchy horizon). When these two horizons become degenerate (i.e. $r_{H} = r_{h}$), this corresponds to a description of an extremal black hole.\footnote{Extremal black holes saturate mass-to-charge bound ($M = Q$ in natural units), having zero Hawking temperature. In Swampland conjectures, particularly the Weak Gravity Conjecture (WGC), extremal black holes must be able to decay (unless supersymmetric), requiring particles with $q/m > 1$ to ensure gravity is the weakest force in consistent quantum gravity \cite{Arkani-Hamed:2007aa}.} For computational purposes in the incoming sections, we find more convenient to express (\ref{eq: metricargument}) in terms of the two aforementioned horizons: $\left\{r_{h}, r_{H}\right\}$ as the inner and outer horizons \cite{Danielsson:2023aa}. In this way, we can express $g(r)$ in Eq. (\ref{eq: metricargument}) with the following Ansatz:
\begin{equation}\label{eq: horizon_ansatz}
    g(r) = \frac{k^{2}}{r^{4}}\left(r^{2} + c\right)\:\left(r^{2} -r_{h}^{2}\right)\:\left(r^{2} - r_{H}^{2}\right),
\end{equation}
with $c \in \mathbb{R}$. A simple match between Eqs. (\ref{eq: metricargument}, \ref{eq: horizon_ansatz}) shows that:
\begin{equation}\label{eq: MQhorizons}
    \begin{split}
        &M= \frac{1}{2 \kappa_{5}}\left[r_h^{2} + r_H^{2} +k^{2} \left( r_{h}^{4}  + r_h^{2} r_H^{2}  + r_H^4 \right)\right],  \\
    &Q^2 =\frac{r_{h}^{2}\:r_{H}^{2}}{\kappa_5^2} \:\left[1 + k^{2}\left(r^{2}_{h}+ r_{H}^{2}\right)\right],\\
    &c = r_{h}^{2} + r_{H}^{2} + \tfrac{1}{k^{2}}.
    \end{split}
\end{equation}
which simplifies when the black hole is extremal. Let us keep in mind these identifications for future sections and return our attention back to the one-form potential $A(z)$ in Eq. (\ref{eq: 10Dmetric}). This form acts as a gauge field from the five-dimensional point of view. In term of the old coordinates (i.e. $\{t, \alpha, \beta, \gamma, z\}$) it can be written as:
\begin{equation}\label{eq: gaugepot_A}
 A(z) = \frac{q}{z_H^2+q^2}\sqrt{ \left(q^2+z_H^2 \right) + \frac{z_H^4}{L^2} j(z_{H})^3} \left(1-\frac{z_H^2+q^2}{z^2+q^2}\right) \dpar t.
\end{equation}
Note that gauge freedom has been used to add a constant that sets $A(z_H) = 0$. This is required as $A(z)$ is a temporal gauge potential, and must vanish at the horizon. This potential can be expressed in a more handable way in two steps:
\begin{enumerate}
    \item Part of the argument of the root in Eq. (\ref{eq: gaugepot_A}) is the mass $m$ of the black hole.\footnote{This can be easily obtained by computing the outer horizon in Eq. (\ref{eq: 5DmetricQ}).} This is:
    \begin{equation}
        m = z_{H}^{2}\left(1 + \frac{z_{H}^{2}}{L^{2}}j(z_{H})^{3}\right).
    \end{equation}
    \item Furthermore, performing the change of variables (\ref{eq: change_coordinates}) and making use of the identifications (\ref{eq: identifications_MQ}) to further simplify in the new coodinate system, one obtains:
    \begin{equation}\label{eq: gaugepot_A_new_coordinates}
        A(r) = \kappa_{5} Q \left(\frac{1}{r_{H}^{2}} - \frac{1}{r^{2}}\right).
    \end{equation}
\end{enumerate}
The self-dual $\mathfrak{F}_{5}$ Ramond-Ramond (RR) field strength is sourced by the stack of rotating $\mathrm{D3}$-branes in the ten-dimensional background, which can be expressed in terms of the radial function $j(z)$ and the one-form $A(z)$. However, what we will need for future computations is the corresponding four-form potential $\mathfrak{C}_{4}$, with $\dpar \mathfrak{C}_{4}=\mathfrak{F}_{5}$. This is:
\begin{equation}\label{eq: C4_pot_old}
    \begin{split}
        \mathfrak{C}_{4} (z, z_{H}, q) = \frac{1}{L}\left[(z^2+q^2)^2- (z_H^2+q^2)^2\right] \dpar t \wedge \epsilon_3 \\
        &\hspace{-3cm} + L^2 q \: \sqrt{ z_H^2 + q^2 + \frac{z_H^4}{L^2} j(z_{H})^3}\ \sum_i \sigma_i^2\, \dpar \phi_i \wedge \epsilon_3 ,
    \end{split}
\end{equation}
where $\epsilon_{3}$ corresponds to the volume-form associated with $\dpar \Omega_{3}$ in Eq. (\ref{eq: 5DmetricQ}). Following the recipe describe above, one cast the four-form $\mathfrak{C}_{4}$ in terms of the new variables as:
\begin{equation}\label{eq: C4_pot_new}
    \mathfrak{C}_{4} (r, r_{H}, Q) = \underbrace{\frac{1}{L}\left[r^4 - r_{H}^{4}\right]}_{(\mathfrak{C}_{4})_{t}} \dpar t \wedge \epsilon_3 + \underbrace{L^2 \: \frac{Q}{\kappa_{5}} \sum_i \sigma_i^2\, \dpar \phi_i}_{(\mathfrak{C}_{4})_{\phi}=\sum_i(\mathfrak{C}_{4})_{\phi_i}} \wedge \epsilon_3.
\end{equation}
Note that we have split the four-form $\mathfrak{C}_{4}$ into its time-dependent and $\phi_{i}$-dependent pieces. This notation will simplify further computations. 

\subsubsection{$\mathrm{D3}$-brane dynamics around the ten-dimensional black branes}
\label{sec: D3_dynamics}
Let us now move on and study the motion of a nucleated $\mathrm{D3}$-brane.\footnote{Note that we will denote the tension of the brane with $T_{3}$ and not $T_{\mathrm{D3}}$. This will be explained later in the section.} Our starting point is the action governing its dynamics (\cite{Blumenhagen:2013aa}):
\begin{equation}\label{eq: D3_action}
  S_{\mathrm{D3}} = S_{\text{DBI}} +S_{\text{WZ}} =  -T_3\int \dpar^4\xi \sqrt{| \left(P[G + 2\pi\alpha'\mathfrak{F}]\right)|}+T_3\int P[\mathfrak{C}_{4}].
\end{equation}
The Dirac-Born-Infeld (DBI) term describes both the geometrical features of the embedding and the coupling of the brane to Neveu-Schwarz (NS) gauge fields living in the bulk,\footnote{The construction described in this section does not include NS gauge fields, meaning that $\mathfrak{F} = \mathfrak{F}_{MN} = 0$  in the bulk.} while the Wess-Zumino (WZ) term with $\mathfrak{C}_{4}$ captures the non-gravitational forces on the brane due to fields external to it. $P[\dots]$ denotes the pullback of fields to the spacetime worldvolume of the brane. This is no more than the projection of ten-dimensional coordinates onto the three-dimensional geometry of the $\mathrm{D3}$-brane, with tension $T_{3}$. These, the embedding functions of the brane will be denoted by capital and $\mathfrak{gothic}$ versions of the coordinates of spacetime $\mathfrak{X}^M(\xi)$. For simplicity, we will set the dilaton $\phi$ constant.

The dynamical description is as follows: The stack of $\mathrm{D3}$-branes, and hence the nucleated one, wrap the three-sphere $\dpar {\Omega_{3}}$ inside the $\text{AdS}_5$ piece of the metric, with the radial $r$-coordinate (hence $\mathfrak{R}$) depending only on the time component. The black hole in the background has ten dimensions and rotates in the azimuthal $\phi_i$-directions on $S^{5}$. This implies that a $\mathrm{D3}$-brane escaping from the stack will preserve a portion of the angular momentum of this. Therefore, it will also move in those directions. For the sake of simplicity in the construction of this model, set the three angular momenta associated with each $\phi_i$-directions equal in the background. This implies that the brane will rotate with the same angular velocity in all $\phi_i$ directions. Finally, we will assume a constant position in the remaining coordinates of the compact $S^{5}$, i.e. $\{\Psi = \psi_{0}, \, \Theta = \theta_{0}\}$. The embedding functions of the brane are then given by:
\begin{equation}
        \mathfrak{T}=\mathfrak{T}(\tau) \, , \qquad \mathfrak{R}=\mathfrak{R}(\tau) \, , \qquad \Theta = \theta_0, \, \qquad \Psi = \psi_0 \,,\qquad \Phi_1 = \Phi_2 = \Phi_3 = \Phi(\tau) \ .
\end{equation}
Here, although $\tau$ is used as a time parameter on the induced geometry, we do not yet specify whether it denotes its proper time. We will later see that this is case. From the point of view of an observer living in $\text{AdS}_5$, the rotation translates into an effective charge $Q$ under the gauge field $A$. When a brane nucleates, carrying a portion of the charge, it will also effectively reduce the charge of the remaining black hole.
\begin{figure}[h!]
    \centering
    \includegraphics[width=\textwidth]{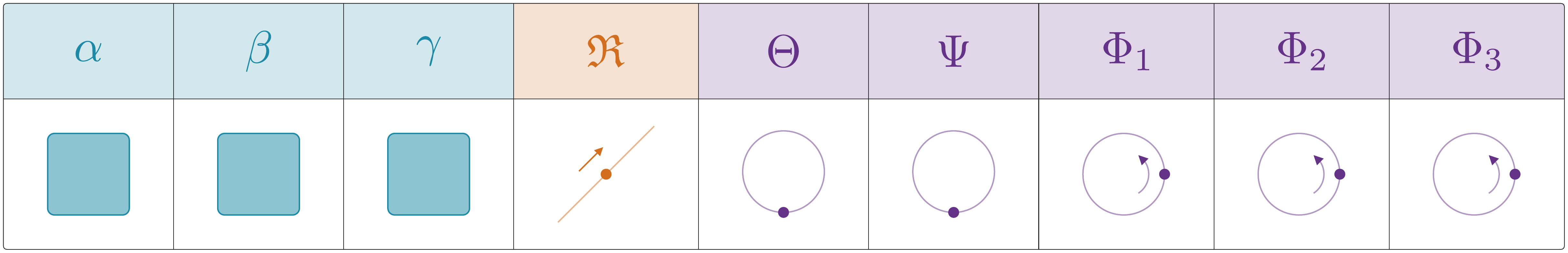}
    \caption{Schematic table to describe the position of the nucleated $\mathrm{D3}$-brane. The brane wraps around the three standard spatial directions, given by coordinates \textcolor{paper_Teal}{$\{\alpha, \beta, \gamma\}$}. It will move radially along the \textcolor{paper_Orange}{$\mathfrak{R}$} direction of the throat. \textcolor{paper_Purple}{$\{\Theta,\Psi,\Phi_i\}$} coordinates represent the compact directions of $S^{5}$. The brane is assumed to be fixed at \textcolor{paper_Purple}{$\{\Theta, \Psi\}$}, while moving with the same angular momentum $J_{i}$ along the three other directions \textcolor{paper_Purple}{$\{\Phi_{i}\}$}.}
 \label{fig: brane_position}
\end{figure}

Before analysing the action (\ref{eq: D3_action}), we need some more practical notation. Derivatives with respect to $\tau$ will be denoted by a dot. The components of the ten-dimensional metric (\ref{eq: 10D_coordinates}) will be denoted by $G_{MN}$. It will also be useful to define the combination of the azimuthal-time and azimuthal-azimuthal components in the compact piece of Eq. (\ref{eq: 10D_coordinates}) as $G_{t\phi}=\sum_i G_{t\phi_i}$ and $G_{\phi\phi}=\sum_i G_{\phi_i\phi_i}$ respectively.

Let us start the analysis of Eq. (\ref{eq: D3_action}). The pullback $P[G]$ is no more than the induced $g_{\tau\tau}$-metric entry of the expanding $\mathrm{D3}$-brane. This is:
\begin{equation}\label{eq: pullback_G}
    P[G] = g_{\tau\tau} = G_{tt} \dot \T^2 + G_{rr} \dot \R^2 + 2G_{t\phi} \dot \Phi \dot \T + G_{\phi\phi} \dot\Phi^2.
\end{equation}
This is also the square of the velocity that a comoving observer living on the brane will experience,
\begin{equation}\label{eq: 10velocity}
 \dot X^2 = \dot X_M \dot X^M = G_{tt} \dot \T^2 + G_{rr} \dot \R^2 + 2G_{t\phi} \dot \Phi \dot \T + G_{\phi\phi} \dot\Phi^2 \ ,
\end{equation}
with
\begin{equation}
    \dot X \equiv \frac{\partial X^M}{\partial\tau}\partial_M = \dot \T \partial_t + \dot \R\, \partial_r + \dot \Phi\sum_{i=1}^{3} \,\partial_{\phi_i} \ .
    \end{equation}
The induced line element on the brane worldvolume is:
\begin{equation}
 \dpar s^2_4 = \dot X^2 \dpar \tau^2 + \R(\tau)^2 \dpar \Omega_{3}^2 \ .
\end{equation}
Now one can see that picking $\tau$ to be the proper time of an observer living on the brane would set $\dot{X}^2=-1$, and the induced metric takes the usual FLRW-form \ref{eq: induced_FRW}, with $\R(\tau)$ acting as the scale factor.

Similarly, the pullback of the four-form $\mathfrak{C}_{4}$ is:
\begin{equation}\label{eq: pullback_C4}
    P[\mathfrak{C}_{4}] = \left((\mathfrak{C}_{4})_{t} \frac{\partial \T}{\partial\tau} + \sum_{i} (\mathfrak{C}_{4})_{\phi} \frac{\partial \Phi_{i}}{\partial\tau}\right)\dpar \tau \wedge \epsilon_{3}.
\end{equation}

Finally, the action (\ref{eq: D3_action}) can be rewritten as:
\begin{equation}\label{eq: Lag_density_action}
    S_{\mathrm{D3}} \equiv \int d\tau \,\mathcal{L}_{\mathrm{D3}}  = -2\pi^2 T_3 \int d\tau \left\{ \R^3 \sqrt{ -\dot X^2 } - (\mathfrak{C}_{4})_t \dot\T - (\mathfrak{C}_{4})_{\phi} \dot\Phi \right\},
\end{equation}
where $\mathcal{L}_{\mathrm{D3}}$ represents the Lagrangian of the $\mathrm{D3}$-brane. Note that integration over the $S^3$ has already been taken into account. As can be observed, the Lagrangian does not depend on the time component $\T$ or the angular coordinates $\Phi_{i}$, only their derivatives. This points to conserved quantities within the system. To make our computations as simple as possible, let us define the conserved angular momentum
\begin{equation}
 J \equiv \frac{1}{2\pi^2 T_3}\frac{\dpar\mathcal{L}_{\mathrm{D3}}}{\dpar \dot\Phi} = \frac{\R^3 }{\sqrt{ -\dot X^2 }} \left(G_{t\phi} \dot\T + G_{\phi\phi} \dot\Phi \right) + (\mathfrak{C}_{4})_\phi.
\end{equation}
Using Legendre transformation, we can substitute $\dot\Phi$ for $J$, which automatically satisfies $\Phi$'s EoM. Additionaly, let's define $J_C = J-(\mathfrak{C}_{4})_\phi$, which will be given a physical interpretation later. Selecting the positive root of $\dot\Phi$, so that the gauge force can compensate the tension, we then obtain:
\small
\begin{equation}\label{eq: Lag_Legendre}
\begin{split}
    \mathcal{L}_{\mathrm{D3}}^J &= \mathcal{L}_{\mathrm{D3}} - \dot\Phi J \\
    &= -2\pi^2 T_3 \dot\T \left\{-(\mathfrak{C}_{4})_t  - \frac{G_{t\phi}}{G_{\phi\phi}}J_C  + \sqrt{-\left(\R^6 + \frac{J_C^2}{G_{\phi\phi}}\right) \left( \underbrace{G_{tt}-\frac{G_{t\phi}^2}{G_{\phi\phi}}}_{B} + G_{rr} \R'^2 \right) } \right\},
 \end{split}
\end{equation}
\normalsize
Note that the derivative is now represented by a prime instead of a dot. For computational convenience, one may choose to write $\tfrac{\partial R}{\partial \tau} = \dot{\T} \tfrac{\partial R}{\partial \T}$, which implies that prime is a derivative with respect to the time-coordinate of spacetime. Introducing the components of the ten-dimensional line invariant (\ref{eq: 10Dmetric}), Eq.(\ref{eq: Lag_Legendre}) can be expressed as
\small
\begin{equation}\label{eq: Lag_J}
    \mathcal{L}_{\mathrm{D3}}^J = -2\pi^2 T_3 \dot\T \left\{-(\mathfrak{C}_{4})_t  - \frac{J_C}{L}A_t  + \sqrt{-\left(\R^6 + \frac{J_C^2}{L^2}\right) \left(\underbrace{g_{tt}}_{B}+g_{rr} \R'^2 \right) } \right\},
\end{equation}
\normalsize
where $B = g_{tt}$ results after simplification of the metric entries. The linear term $J_C$ in (\ref{eq: Lag_J}) shows that the brane carries charge and couples to the bulk gauge field. Note that $J_C$ rather than $J$ measures the charge \cite{Danielsson:2023aa}. This relative shift can be explained by frame dragging caused by the rotation in the extra dimensions.\footnote{The right angular momentum of the expanding bubble is obtained when its rotation in the compact direction is measured with respect to a "static" reference system of the background. Hence the relative shift.}

Let us elaborate on the conceptual picture that the square root term in Eq. (\ref{eq: Lag_J}) represents: In the absence of $J_C$, This is simply an effective five-dimensional DBI-term. The presence of $J_C$ can be understood as an additional flux representing an uniform density of charged particles over the $\mathrm{D}3$-brane. This dissolved particle density spread over the brane can be interpreted as the charge $Q$ from a five-dimensional point of view.\footnote{One can formally collapse the brane to a point (i.e. set $\mathfrak{R} = 0$), to see Eq. (\ref{eq: Lag_J}) become:
\begin{equation}
    -\frac{2\pi^2 T_3 J_C}{ L}\dot\T  \sqrt{- \left(g_{tt}+g_{rr} \R'^2 \right)}.
\end{equation}
In the absence of the dissolved particles, the total mass of the $\mathrm{D3}$ approaches zero in this limit. In this case the mass converges to $\frac{2\pi^2 T_3 J_C}{L}$. This can be interpreted as the total mass of the dissolved particles.} 

Lastly, the $(\mathfrak{C}_{4})_t$-term can be studied as a five-dimensional WZ-term; One can always define an effective five-dimensional flux $F_5^{\text{eff}}=d\big[(\mathfrak{C}_{4})_t \dpar t\wedge\epsilon_3\big]$ with $F_5^{\text{eff}}$ proportional to the volume form of the line invariant $\text{ds}_5^2$.

Our $\mathrm{D3}$-dynamics equation (\ref{eq: Lag_J}) can be written in a simpler expression in terms of the Hamiltonian
\begin{equation}\label{eq: Hamiltonian}
    H=2\pi^2 T_3 \dot\T \left( \frac{-g_{tt} \sqrt{\R^6 + \frac{J_C^2}{L^2}}}{\sqrt{ -\left(g_{tt}+g_{rr} \R'^2 \right)}} -(\mathfrak{C}_{4})_t  - \frac{J_C}{L}A_t \right),
\end{equation}
given in terms of the proper time of the brane. It is of extreme importance to realise that this is \textbf{not} the time variable relevant for a four-dimensional observer like our dear reader \cite{Danielsson:2023aa}. Such a witness moves along with the nucleated brane in AdS$_5$, but does not move together with the brane in its compact dimensions motion. This is a similar argument to that Kaluza-Klein (KK) compactifications to four dimensions. Any observer, made out of KK particles, is governed by a time component which does \textbf{not} involve the internal momenta or velocities of their particles. We will refer to the relevant four-dimensional proper time as $\tilde{\tau}$, which is computed as
\begin{equation}\label{eq: true_proper_time}
    \dpar \tilde{\tau} = \dpar t \,\sqrt{ -\left(g_{tt}+g_{rr} \R'^2 \right) }.
\end{equation}
This allows us to rewrite the Hamiltonian (\ref{eq: Hamiltonian}) in terms of the proper time of the four-dimensional observer as:
\begin{equation} \label{eq: rewritten_hamiltonian}
    \begin{split}
        H= 2\pi^2 T_3 \frac{d\T}{d \tilde{\tau}} &\Bigg[ \sqrt{\left(\R^6 + \frac{J_C^2}{L^2}\right) }\sqrt{ g(\R )+\dot\R^2  }\\
        &-\frac{1}{L} \left(\R^4-r_H^4\right) - \frac{\kappa_{5}\:J_C \:Q}{L}\left(\frac{1}{r_H^2}-\frac{1}{\R^2} \right)\Bigg],
    \end{split}
\end{equation}
where Eq. (\ref{eq: true_proper_time}) has been used to rewrite the first term in the Hamiltonian (\ref{eq: Hamiltonian}), while its second and third pieces correspond to expressions (\ref{eq: C4_pot_new}) and (\ref{eq: gaugepot_A_new_coordinates}) respectively. Recall that $g(\R)$ is the function to describe the $\text{AdS}_{5}$-Reissner-Nordström geometry (\ref{eq: metricargument}).

This Hamiltonian can be equated to a conserved energy $E$,\footnote{Although we did not derive this conserved quantity, we saw that the Lagrangian density (\ref{eq: Lag_density_action}) does not depend on the coordinate $\T$. This implies $E$ to be conserved.} while the constant in $(\mathfrak{C}_{4})_t$ can be considered a gauge choice that also shifts $E$ \cite{Danielsson:2023aa}. In order to fix such conserved energy, it is important to know that the bubble, acting as a Coleman-de Luccia instanton, will nucleate at \textit{rest}. This results into zero total energy in the approximately extremal background.\footnote{As described in the introduction of this section, the ten-dimensional ambient space has broken supersymmetry, due to the presence of close-to-zero temperature $T$ and chemical potential $\mu$.} Imposing $E=0$, one can then solve Eq. (\ref{eq: rewritten_hamiltonian}) to find the equation of motion controlling the dynamics of the brane as:
\begin{equation}\label{eq: potentialfromH}
    \dot{\R}^{2} = -f(\R) -k^2 \R^2 +  \frac{k^{2}\:\left(\R^{4}-r^{4}_{H}+\textcolor{paper_Orange}{\frac{Q \: \kappa_{5}\:J_{c}}{r_{H}^{2}}}\left(1-\frac{r_{H}^2}{\R^2}\right)\right)^2}{\textcolor{paper_Teal}{k^{2}\:J_{c}^{2}+\R^{6}}},
 \end{equation}
 where $f(\R) = g(\R) - k^{2} \R^{2}$ and terms in \textcolor{paper_Orange}{orange} and \textcolor{paper_Teal}{teal} will be discussed in the next section. Eq. (\ref{eq: potentialfromH}) still contains both geometrical information, through its first DBI term (i.e. $g(\R)$) and WZ information (i.e the last term). This equation of motion is the furthest we can go simplifying the action of the $\mathrm{D3}$-brane (\ref{eq: D3_action}) into the ten-dimensional background. In order to understand why the embedding of the Dark Bubble into string \textbf{works}, we will compare Eq. (\ref{eq: potentialfromH}) to the equation governing a four-dimensional expanding cosmology derived from the junction conditions, as shown in Eq. (\ref{eq: friedmann_from_junc}).  This will be the aim of the next section.

\subsubsection{Israel junction conditions VS Hamiltonian}
\label{sec: comparing}

As stated above, the five-dimensional picture is given by an $\text{AdS}_{5}$-Reissner-Nordström geometry. The black hole (i.e. the stack of $\mathrm{D3}$-branes), is unstable due to the presence of the large chemical potential $\mu$ and one or several can escape (i.e. nucleate) from the outer horizon $r_{H}$. Let's begin our comparison by considering one single nucleated brane. It has tunneled from the outer horizon $r_{H}$ at radius $r > r_{H}$ and starts to expand. Similarly to the simplest example described in section \ref{sec: Basic Dark Bubble}, this shell will mediate the decay between two different vacua: The \textit{outside}, which has no idea yet that neither vacuum scale $k$, nor the black hole charge $Q$ and $M$ have changed and the \textit{inside}, where this information has already been taken into account, resulting in a change in the geometry. Therefore, the inner and outer metric argument $g(r)$ can be written as:
\begin{equation}
     g_{\pm}(r)=k_{\pm}^2 r^2 + \underbrace{1-\frac{2\kappa_5 M_{\pm}}{r^2}+\frac{\kappa_5^2 Q_{\pm}^2}{r^4}}_{f_{\pm}(r)},
\end{equation}
the junction condition (\ref{eq: squared_tension}) becomes:
\begin{equation} \label{eq: junction_embedding}
    T_3 = \frac{3}{\kappa_{5}}\left(\sqrt{\frac{g_-(a)}{a^2}+\frac{\dot{a}^2}{a^2}}-\sqrt{\frac{g_+(a)}{a^2}+\frac{\dot{a}^2}{a^2}}\right).
\end{equation}
Here $T_{3}$ represents the tension of the brane (we will later see why $T_{3}$ and not $\sigma$). The location of the brane along the $\text{AdS}_{5}$-throat is $r=a(\tau)$.\footnote{This $\tau$ is the \textbf{real} proper time discussed in Eq. (\ref{eq: true_proper_time}). The tilde was dropped to obtain a cleaner notation.}

In order to obtain a similar equation to (\ref{eq: potentialfromH}) to compare with, one can solve exactly for $\dot{a}^{2}$ to obtain a Friedmann-like equation:
\begin{equation}\label{eq: FriedmannfromJC}
    \begin{split}
        \dot{a}^2= \frac{1}{4 \sigma^{2} a^{2}} &\left[\left(k_{-}^{2}-k_{+}^{2}\right)a^{2} 
        +\left(f_{-}(a) - f_{+}(a)\right)\right]^{2} +\\
        & +\frac{\sigma^{2}}{4}a^{2} -\frac{1}{2}\left[\left(f_{-}(a) + f_{+}(a)\right) + \left(k_{-}^{2}+k_{+}^{2}\right)a^{2} \right],
    \end{split}
\end{equation}
As a handy notation, let us refer to the \textit{critical} tension of this brane (\ref{eq: simple_critical_tension}) as $\sigma =T_3 \frac{\kappa_5}{3} = (k_- -k_+) = \Delta k$. In order to compare with (\ref{eq: potentialfromH}), it is important to ensure that we are in the correct regime, i.e. that of the probe approximation. This means that we must work at linear order in the perturbations when making expansions of the form:
\begin{equation}\label{eq: approximations_bh}
    k_{\pm}=k\mp \tfrac{1}{2} \Delta k, \quad\quad\quad\quad Q_{\pm}=Q\mp \tfrac{1}{2} \Delta Q, \quad\quad\quad\quad M_{\pm}=M\mp \tfrac{1}{2} \Delta M.
\end{equation}
Note that  $\Delta Q= Q _- - Q_+<0$. This means that when the brane leaves the stack, it carries mass (i.e. tension) and a little bit of charge (the angular momentum $J_{c}$ from the ten-dimensional perspective) with it. In this way, one ensures that the physical picture is respected by the approximation.

With approximations (\ref{eq: approximations_bh}) at hand, let us substitute them in Eq. (\ref{eq: FriedmannfromJC}) to read:
\begin{equation}\label{eq: FriedmannlinearJC}
    \dot{a}^2 = -f(a)-k^2 a^2+\frac{k^2}{a^6}\left( a^4 +\frac{a^2}{2k\Delta k}\left( f_{-}(a)-f_{+}(a)\right)\right)^2,
\end{equation}
where only linear order terms have been considered. Here $f(a)$ condenses zeroth order information about the mass $M$ and charge $Q$, while $f_{-}(a)-f_{+}(a)$ encodes linear terms in $\Delta Q$ and $\Delta M$. The structure of Eq. (\ref{eq: FriedmannlinearJC}) starts to resemble that of the embedding potential (\ref{eq: potentialfromH}). But we aim for a closer match. Notice that this expression can be simplified even further. If one evaluates order by order the junction condition (\ref{eq: first_junction_condition}) and $g(r)$ at the horizon $r_{H}$, accounting that $g_{\pm}(r)$ must vanish at the horizon $r_{H}$, it results in the following constraints at the zeroth and first order:
\begin{equation}\label{eq: JCuptolinear}
\begin{split}
    \textbf{$0^{\text{th}}$}&: \quad k^2 a^2 +g(a)=0, \\
    \textbf{$1^{\text{st}}$}&: \quad k \, \Delta k \, a_H^2-\frac{\kappa_5 \Delta M}{a_H^2}+\frac{\kappa_5 Q \Delta Q}{ a_H^4}=0.
\end{split}
\end{equation}
Substituting (\ref{eq: JCuptolinear}) in Eq. (\ref{eq: FriedmannlinearJC}) results in:
\begin{equation}\label{eq: FinalfriedmannfromJC}
    \dot{a}^2= -f(a)-k^2 a^2+\frac{k^2}{\textcolor{paper_Teal}{a^6}}\left( a^4-a_H^4 - \textcolor{paper_Orange}{\frac{\kappa_{5}Q \Delta Q}{a_{H}^{2}\:k \Delta k }} \left(1-\frac{a_H^2}{a^2} \right) \right) ^2.
\end{equation}
Overall, the whole structure of Eq. (\ref{eq: FinalfriedmannfromJC}) is identical to that of expression (\ref{eq: potentialfromH}). Recall that, although we had chosen capital letters $\mathfrak{X}$ to denote the embedding functions of the brane, the five-dimensional picture uses lowercase letters. In any case, both represent the same coordinates. Let us discuss the terms highlighted in colours:

\begin{itemize}
    \item \textcolor{paper_Orange}{fraction}: The comparison of both terms easily yields:
    \begin{equation}
        J_{C} = -\frac{\kappa_{5} \Delta Q}{ k \, \Delta k}. 
    \end{equation}
    This has already been discussed; It is the realisation that the brane's effective angular momentum in the compact directions is equivalent to an effective charge $\Delta Q$ carried by the brane when observing the system from a five-dimensional perspective.
    \item \textcolor{paper_Teal}{denominator}: At first glance, one can observe the absence of a $J_{C}^{2}$ term in Eq. (\ref{eq: FinalfriedmannfromJC}). This is because one important character, present in the string theory brane action, but not in the junction conditions, was not taken into account; The flux related to the dissolved charge density discussed above. Opposite to the DBI $+$ WZ action, the junction condition (\ref{eq: junction_embedding}) did not account for the presence of this dissolved flux. In fact, this can be used to enhance the junction conditions. Replacing $T_{3}$ in expression (\ref{eq: junction_embedding}) by $T_{3}\sqrt{1 + k^{2}\, J_{C}^{2} a^{-6}}$ the result is the same as in Eq. (\ref{eq: potentialfromH}).
\end{itemize}
After having related the two problematic terms, the match is complete. One can easily see that, the equation of motion for the $\mathrm{D3}$-brane given by Eq. (\ref{eq: D3_action}) and the junction conditions across the brane (\ref{eq: junction_embedding}) are the \textbf{same} expression. This just tells us that the construction from the DBI$+$WZ action (\ref{eq: D3_action}) in the ten-dimensional stringy ambient space description produces the same dynamics as the junction condition for the co-dimension one shell in the five-dimensional $\text{AdS}_{5}$ bulk.

\subsubsection{An induced collapsing cosmology}
\label{sec: collapsing} 
There is one little detail we have not commented on yet: This embedding of the Dark Bubble model within string theory is not able to reproduce a late time cosmology dominated by a cosmological constant (yet). This implies that the curvature of the universe will eventually become dominant, reaching a maximum value for the scale factor $a(\tau)$ and collapsing back, in the form of a bouncing cosmology. To realise this, one simply needs to check the behaviour of the Friedmann-like expression (\ref{eq: potentialfromH}) for late-time cosmologies (i.e. $k\, \mathfrak{R} \rightarrow \infty$). In this regime, the $k^{2}\, \mathfrak{R}(\tau)^{2}$ cancels, indicating that the brane's tension is equal to the critical one, as discussed in section \ref{sec: Basic Dark Bubble}. But let us examine this issue from the perspective of the brane tension $T_{3}$.

Junction conditions are formulated from a general relativity perspective; If both vacua (inside and outside) are standing-alone solutions to Einstein equation, what induced energy momentum tensor (\ref{eq: simple_second_junc}) should the brane be equipped with such that the whole spacetime is a solution of the Einstein equation? This implies that Newton's constant $G_{5}$ is \textbf{constant} from this perspective. This does not imply that any other combination of variables to describe this constant cannot change, as long as the resulting Newton's variable $G_{5}$ remains constant.

Given the AdS/CFT dictionary \cite{Maldacena:1998aa}, one finds that:
\begin{equation}\label{eq: G5_to_L_N}
    G_{5} = \frac{\pi L^{3}}{2 N^{2}},
\end{equation}
imposing the Newton's constant to be constant across the brane (i.e. $\Delta G_5=0$), we get:
\begin{equation}\label{eq: relation_L_to_N}
    \frac{\Delta L}{L} = \frac{2}{3} \frac{\Delta N}{N} ,
\end{equation}
where $\Delta L$ represent the difference in the curvature radius across the brane and $\Delta N$ encodes how many $\mathrm{D3}$-branes have nucleated together, mediating the decay. This relation (\ref{eq: relation_L_to_N}) can be used to rewrite the critical tension of the brane as:
\begin{equation}\label{eq: initial_tension_transform}
    \begin{split}
        T_3 &=\frac{3\Delta k}{8 \pi G_5} \rightarrow -\frac{3}{8 \pi G_5} \frac{\Delta L}{L^2} = -\frac{1}{4 \pi G_5 L}\frac{\Delta N}{N} =  -\frac{1}{2 \pi^{2} L^{4}} N \, \Delta N\\
        & = - \frac{\Delta N}{(2\pi)^{3} g_{s} \,\alpha'^{2}} = -\Delta N \, T_{\mathrm{D3}}.
    \end{split}
\end{equation}
Note that relation (\ref{eq: relation_L_to_N}) has been used to reach the third step. The fourth equality is obtained using Eq. (\ref{eq: G5_to_L_N}), and the final expression just requires us to use:
\begin{equation}\label{eq: db_L_to_N}
    T_{\mathrm{D3}} = ((2\pi)^{3}\,g_{s}\,\alpha'^{2})^{-1}\,,\qquad \qquad L^{4} = 4 \pi \,g_{s}\, N\, \alpha'^{2}.
\end{equation}
When $\Delta N = N_{\rm final} - N_{\rm initial}=  -1$ (i.e. just one nucleated brane), Eq. (\ref{eq: initial_tension_transform}) states that the critical tension is exactly that of a $\mathrm{D3}$-brane. This means that the induced cosmological constant will be zero \cite{Danielsson:2023aa}. Before we decide to delve into the intricacies of inducing an effective positive, yet small four-dimensional dark energy density $\rho_{\Lambda}$ in the model, let us first analyse how the induced four-dimensional cosmology, driven to the failure by the absence of a late-time cosmological constant dominance, behaves under the parameters controlling its dynamics.

\begin{figure}[!ht]
    \centering
    \includegraphics[width=0.8\textwidth]{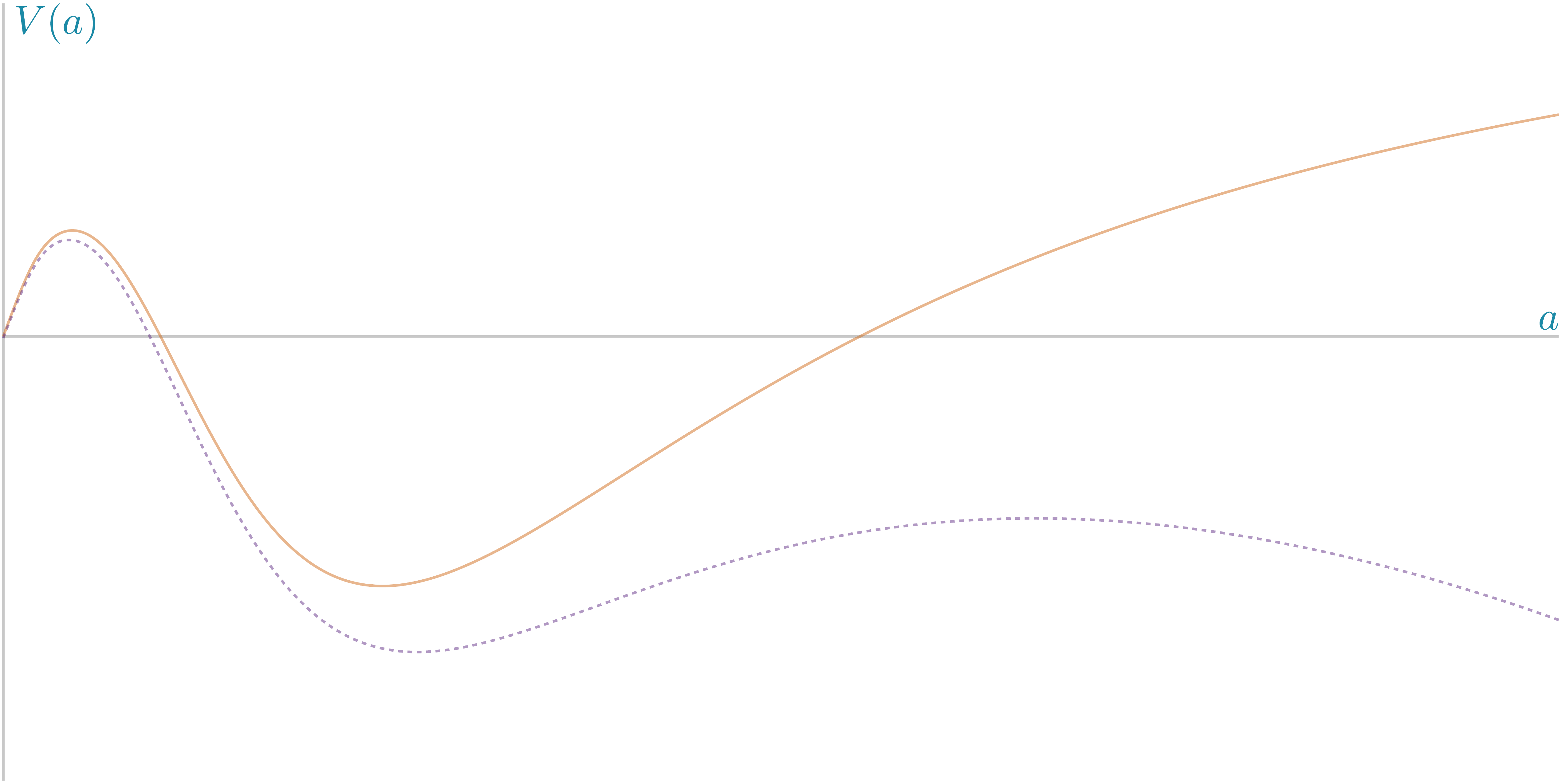}
    \caption{The \textcolor{paper_Orange}{potential} controlling the dynamics of the four-dimensional cosmology riding on the $\mathrm{D3}$-brane described in Eq. (\ref{eq: potential_extremal_subs}) will ultimately bounce back due to the absence of an effective positive cosmological constant. When the brane has induced dark energy (see section \ref{sec: higher_curvature}), the \textcolor{paper_Purple}{(dashed) potential} will dictate a never-ending expansion of the four-dimensional cosmos.\footnote{Very similar cosmological dynamics were also found in \cite{Danielsson:2025ffk}. In that case, is not the presence of a ten-dimensional black hole, but the interpolating behaviour of gravity across dimensions what causes a reduction of active energy density at early times.}}
    \label{fig: db_potential_induced}
\end{figure}

For starters, let us express Eq. (\ref{eq: FinalfriedmannfromJC}) in terms of the horizons $\{a_{h}, a_{H}\}$ (recall that from a four-dimensional perspective $\R(\tau) = r(\tau) = a(\tau)$) by substituting Eq. (\ref{eq: MQhorizons}). This gives:
\begin{equation}\label{eq: potential_extremal_subs}
\begin{split}
    \dot{a}^{2} = &-\frac{k^{2} (a_H^2 - a^2) (a_h^2 - a^2) \left(a_h^2 + a_H^2 + \tfrac{1}{k^2} + a^2\right)}{a^4}+ \\
    &+\frac{k^{2}\:\left(a^4-a_{H}^{4}+ \frac{a_{h}\: J_{c}\sqrt{1+ \left(k^2 a_{H}^2 + a_{h}^{2}\right)}}{a_{H}} \left(1-\frac{a_{H}^2}{a^2}\right)\right)^2}{k^{2} J_{c}^2+a^6}.
\end{split}
\end{equation}
The first property to note is that $\dot{a} = 0$ when $a$ is equal to any of the horizons. As mentioned above, the brane nucleates at rest, which not only the junction condition, but also the DBI action from string theory remark in this construction. When both horizons coincide (i.e. $r_{h}= r_{H}$), one recovers the extremal description of the Reissner-Nordström black hole living in the $\text{AdS}_{5}$ bulk. Figure \ref{fig: db_potential_induced} will allow us to further explore other critical points of this construction.

There are three (four) particular points to consider in Expression (\ref{eq: potential_extremal_subs}):\footnote{Recall that the classical cosmological potential can be obtained from Friedmann equation as $\dot{a}^{2} + V(a) = 0$.}
\begin{itemize}
    \item Both horizons $\{a_{h}, a_{H}\}$: They correspond to the inner and outer horizons of the Reisser-Nordström black hole respectively. In Fig. (\ref{fig: db_potential_induced}), both horizons coincide, which corresponds to the origin. 
    \item The nucleation point $\{a_{\text{nuc}}\}$: This is the value of $a$ at which the $\mathrm{D3}$-brane (i.e. the four-dimensional universe) will nucleate. The region between $a_{H}$ and $a_{\text{nuc}}$ is the classical forbidden region through which the brane must tunnel through.
    \item The maximum size $\{a_{b}\}$ of the \textcolor{paper_Orange}{collapsing} universe:  This is given by the last root of the potential $V(a)$. At this point, the size of the bubble is maximal, and the four-dimensional universe, without positive \textcolor{paper_Purple}{dark energy} density, but equipped with positive curvature, will reach its maximum size and start contracting, in the form of a bouncing cosmology.
\end{itemize}

Of course, this is not the desired fate for the Dark Bubble model in its stringy embedding. Our goal is to find a low-dimensional model capable of describing dark energy derived from string theory.\footnote{It would be interesting to explore how the weakening of gravity at high densities discussed in \cite{Danielsson:2025ffk} can be realised within the cosmological dynamics of this stringy embedding, and whether it can give rise to a similar phase of early accelerated expansion.} Note that all stringy computations so far have been performed assuming that the brane is a BPS one, although the ten-dimensional ambient space hosting it has broken supersymmetry.

\subsubsection{Curvature corrections to induce $\Lambda_{4}$}
\label{sec: higher_curvature}

Looking carefully at  Eqs. (\ref{eq: initial_tension_transform}) and (\ref{eq: potential_extremal_subs}), it is easy to see the absence of an induced dark energy density $\rho_{\Lambda}$, at least, at leading order in the brane action. At the beginning of this section, we argued that the angular momentum of the stack of branes\footnote{The high chemical potential $\mu$ and the non-zero temperature $T$ in the dual field theory.} breaks supersymmetry. We can now ask whether corrections to the D$p$-brane action render its tension subcritical. In the dual field theory description of this embedding, the nucleation of a $\mathrm{D}3$-brane can be understood as if some of the $\mathcal{N}= 4$ SYM scalar fields obtained a non-vanishing expectation value. This process can be described as corrections of the order $1/N$, where $N$ is the number of $\mathrm{D3}$-branes in the stack.\footnote{One could argue that the expected corrections should be of order $1/N^{2}$, because all fields would belong to the adjoint representation. However, the relevant description of the group is \textbf{after} nucleation, hence the fundamental representation of $SU(N-1)$, with the expected correction translation to $1/N$.}

If this is the case, What are the options for correcting the action? There are two types of corrections (up to a power of the string coupling $g_{s}$) that can contribute roughly at the same order of magnitude $\tfrac{1}{N}$.

\begin{itemize}
    \item \textbf{Stringy corrections}: These corrections at $\mathcal{O}(\alpha'^{2})$ can be obtained for both relevant parts of the D$p$-brane action. On the one hand, curvature corrections for the DBI action were found in \cite{Bachas:1999aa}. On simple grounds, each term in the effective action is required to be consistent with those terms of order $\mathcal{O}(\alpha'^{2})$ of the corresponding disk-level scattering amplitude \cite{Garousi:1996aa}. On the other hand, the WZ curvature corrections can be found by imposing that the chiral anomaly on the world volume of intersecting D-branes cancels with the anomalous variation of the WZ action \cite{Green:1997aa}. These additional terms would schematically represent a correction to the tension $\delta \sigma$ of the form:
        \begin{equation}\label{eq: higher_cur_1}
            \delta \sigma \sim T_{\mathrm{D}3}\,\frac{\alpha'^{2}}{L^4}\sim T_{\mathrm{D}3}\,\frac{1}{g_s N} \sim \frac{1}{g_s L\,G_5\,N^2} \sim \frac{1}{g_s L^4},
        \end{equation}
    where we have used same set of relations as in Eq. (\ref{eq: initial_tension_transform}). Note that, since the length scale $\ell_{s}^{2} = \alpha'$ is a classical scale set by the tension of the string, these contributions can be interpreted as a tree level effect.
    
    \item \textbf{Quantum loop corrections}: Quantum loop corrections can be written as:
        \begin{equation}
            T_{\mathrm{D}3}\,\frac{\ell_{10}^{4}}{L^4}\sim \frac{1}{g_s \ell_{s}^{4}}\,\frac{g_{s} \ell_{s}^{4}}{L^{4}} \sim \frac{1}{L^{4}},
        \end{equation}
    with $\ell_{10}$ as the ten-dimensional Planck length. The Planck length is obtained from the classical Newton's constant by introducing Planck's constant, showing that this correction comes from quantum loops \cite{Danielsson:2023alz}. A renormalised one-loop calculation for a massive field of mass $m$, leads to a contribution to the vacuum energy of order $m^4$. Hence, we see that the loops above would be generated by fields with $m\sim 1/L$, which are present in the theory. \footnote{Note that this also is the mass-scale of the neutrino.}
\end{itemize}
So we have two possible candidates. It is not hard to see that the most prominent correction is that of higher curvature corrections (\ref{eq: higher_cur_1}), since we want to obtain results for vacua that are weakly coupled (i.e. $g_{s} \ll 1$). Let us then dissect the individual contributions to the D$p$-brane action.

\paragraph{Corrections to the DBI term.}

As discussed before, string theory corrections to the DBI-action at order $\alpha '^2$ due to curvature were found in \cite{Bachas:1999aa}:
\begin{equation}\label{eq: correction_DBI}
\begin{aligned}
     S_{\rm DBI}^{\alpha'^{2}} =  &+T_{\mathrm{D3}} \frac{\pi^2 \alpha '^2}{48} \int d^4 \xi\, \sqrt{|g|} \big [ \, (R_T)_{abcd} (R_T)^{abcd}\\
     &-2(R_T)_{ab} (R_T)^{ab}-(R_N)_{abij} (R_N)^{abij}+2(\bar{R})_{ij} (\bar{R})^{ij}\, \big].
\end{aligned}
\end{equation}
Note that $(R_T)_{abcd}=R^{(4)}_{abcd}$ is the induced curvature on the brane. The curvature of the normal bundle is given by $(R_N)_{abij}$. Both are related\footnote{Note that $\{i,j\}$ indices represent directions that are co-dimensions of the embedding space. We will later drop these indices as we are dealing with a co-dimension one hypersurface.} to the bulk and extrinsic curvatures through the Gauss-Codazzi equation (\ref{eq: gc_equations}). However, not all terms can be found through regular Gauss-Codazzi technology. In particular $(\bar{R})_{ij}$, which can be defined as:
\begin{equation}\label{eq: Rij}
 \bar{R}^{ij}= h^{ab} R^{(4+d) \: ij}_{ab}+ h^{ab} h^{cd} \left(K^i _{ac} K^j _{bd} - \chi K^i _{ab} K^j _{cd}\right).
\end{equation}
Contrary to other corrections to the action, Eq. (\ref{eq: Rij}) has no clear geometrical interpretation. Let us focus our attention on its two terms containing extrinsic curvature pieces. There is an important story here.

The first one, $K^i _{ac} K^{ac \, |j}$, was derived for the first time in \cite{Bachas:1999aa}. The second term, $K^{a\: i} _{a} K^{b\,|j}_b$, has an undetermined coefficient $\chi$, which could not be determined from the scattering amplitudes in \cite{Bachas:1999aa}. How do we then fix its value? In fact, this term seems to be the responsible for contributing in a non-trivial way to the correction of the DBI piece of the Dark Bubble's action (\ref{eq: D3_action}). In short: T and S-dualities of string theory can be used in order to fix $\chi = 1$, as was done in \cite{Jalali:2015aa}. One has to be careful with terms that can be mixed up by the action of S-duality, but fortunately, none of them are mixed up in the computation.\footnote{We refer the reader to \cite{Danielsson:2023alz}, in order to discover the subtle details of such derivation.} Therefore the result $\chi = 1$ from \cite{Jalali:2015aa} can be trusted.

Let us now use this non-trivial correction to shift the tension of the brane in the DBI piece (\ref{eq: correction_DBI}). As the cosmological constant we would like to induce will only be relevant at late-time descriptions of the expanding cosmology, it will be enough to study a pure $\text{AdS}_5$-background. Any matter component induced by the Reissner-Nordström piece of the metric (\ref{eq: 10Dmetric}) can be ignored. Furthermore, as the cosmological constant is small compared to all other scales in the model, we can ignore the expansion of the Dark Bubble itself when calculating its value.\footnote{Correction coming from induced curvature itself will be sub-sub-leading and irrelevant for the computations to be shown.} With this in mind, let us assume that the brane sits at a fixed position along the $\text{AdS}_{5}$-throat, (i.e. $r=r_0$) and on the $S^5$. With $AdS_5 \times S^5$ as a direct product, and the brane positioned within the $\text{AdS}_5$, all contributions to the extrinsic curvature $K_{ab}^{|i}$ with $i\neq r$ vanish. With such single extra dimension, one can start to simplify the terms.  By definition, $(R_N)_{ab}^{\quad rr}=0$, as it is anti-symmetric. $R_T$ will also vanish, as the brane is flat in the late-time cosmological approximation that has been taken. Hence, the only surviving term in (\ref{eq: correction_DBI}) is $ \bar{R}^{ij}$. Trusting $\chi=1$ in Eq. (\ref{eq: Rij}), as derived in \cite{Jalali:2015aa}, it gives:
\begin{equation}
    \bar{R}^{rr} = -16 k^2 g^{rr} .
\end{equation}
Substituting this result back into Eq. (\ref{eq: correction_DBI}), and simplifying factors, it is easy to see:
\begin{equation}\label{eq: tension_shift}
    T_{\mathrm{D3}} \rightarrow T_{\mathrm{D3}} \left(1-\frac{32}{3} \pi^2 \alpha '^2 \, k^4 \right).
\end{equation}
One should bear in mind that this calculation is performed in the supersymmetric $\mathrm{AdS}_5\times S^5$ background, where the full set of $\alpha'$-corrections is expected to preserve the BPS condition of the D3-brane. A conclusive determination of the departure from extremality would therefore require performing the calculation in the rotating, non-supersymmetric background. Nonetheless, let us now turn our attention back to the Wess-Zumino piece of the action.

\paragraph{Corrections to the WZ term.}

To discuss the possible correction contributions to the Wess-Zumino piece of the $\mathrm{D3}$-action (\ref{eq: D3_action}), let us first examine its most general expression. It describes the coupling of the brane to Ramond-Ramond fields of different dimensions (represented by $\mathfrak{C}$). It is given by:
\begin{equation}
    S_{\rm WZ}= T_{\mathrm{D}p} \int \dpar^{p+1} x \, \mathfrak{C} \wedge\sqrt{\frac{\mathfrak{A}(4\pi^2 \alpha  '^{2} R_T)}{\mathfrak{A}(4\pi^2 \alpha'^{2} R_N)}}.
\end{equation}
Here $\mathfrak{A}$ represents the amplitude computation that contains tangential or normal terms. In our specific case, since $R_T$ and $R_N$ vanish, there are no relevant corrections from this expression. However, there is a potential contribution related to the above, as it was shown in \cite{Jalali:2016aa}. This is:
\begin{equation} \label{eq: WZ corr}
    S_{WZ} \supset -\frac{\pi^2 \alpha'^{2}}{12} \int d^4 x e^{-\Phi} \sqrt{|g|}\epsilon^{a_0 a_1 a_2 a_3}
    \tfrac{1}{(p+1)!}\partial _r \mathfrak{F}^{(5)}_{r a_0 a_1 a_2 a_3} \bar{R}^{rr},
\end{equation}
where $\mathfrak{F}^{(5)}$ is the flux sourced by the presence of the $\mathrm{D3}$-brane along the non-compact directions and $\epsilon$ is the Levi-Civita symbol. This is the only relevant term of all those derived in \cite{Jalali:2016aa} for the case studied. Note the presence of $\bar{R}^{rr}$, which contains the trace of the extrinsic curvature discussed above. Unfortunately, it is not possible to fully trust the results derived in\cite{Jalali:2016aa}.

However, one can argue the following: Eq. (\ref{eq: WZ corr}) is equipped with a term of the form
\begin{equation}
    \partial _r \mathfrak{F}^{(5)}_{r a_0 a_1 a_2 a_3}.
\end{equation}
In the analysis of \cite{Jalali:2016aa}, assuming that the trace of the extrinsic curvature vanishes, there is no difference between $\partial$ and the full covariant derivative $\nabla =\partial +...$. One could therefore argue that the correct expression should be (\ref{eq: WZ corr}) with a {\it covariant} derivative. Then the correction to the WZ will simply vanish as a result of the equations of motion for $\mathfrak{F}$ \cite{Danielsson:2023alz}! However, an explicit scattering calculation is needed to confirm these results.

Surprisingly, the previous argument only leaves the correction as the simple term derived in Eq. (\ref{eq: tension_shift}). What consequences can this have for the embedding of the Dark Bubble? Let us explore them.

\subsubsection{Novel Energy hierarchy in the Dark Bubble model}\label{sec: energy_scale}

The ten-dimensional rotating background where we have embedded the Dark Bubble, sourced by the presence of the $\mathrm{D3}$-brane stack, is equipped with a ten-dimensional Planck length $\ell_{10}$ described as: \footnote{From now on and until we say otherwise, we will work in natural units $\hslash =c=1$. We will restore them later to talk about the energy scales.} 
\begin{equation}\label{eq: l10_and_ls}
    \ell_{10}^8  = 2^{6} \pi^{7} g_s^2 \alpha'^{4}, \qquad \qquad \text{with} \quad \alpha' = \ell_{s}^{2}\,.
\end{equation}
Let us now go down to five dimensions: As we have previously discussed, our rotating black hole is no longer moving along the compact dimensions of $S^{5}$ from this five-dimensional point of view. It is a regular Reissner-Nordström black hole and the secret information about its hidden angular momentum is encoded in its charge Q. A simple compactifaction over the $S^{5}$ geometry yields a five-dimensional Planck length
\begin{equation}\label{eq: comp_10_5}
    \ell_5^3 = \frac{\ell_{10}^{8}}{\text{Vol}\left(S^{5}\right)} = 2^{6} \pi^{4} g_{s}^{2} \frac{\alpha'^{4}}{L^{5}} \,.
\end{equation}
This can be rewritten in terms of the number of branes located in the $\mathrm{D3}$-stack. Using Eq. (\ref{eq: db_L_to_N}), Eq. (\ref{eq: comp_10_5}) becomes: 
\begin{equation}\label{eq: G5_and_L}
    L^3 = \frac{N^{2} \ell_{5}^{3}}{4 \pi^{2}} \, .
\end{equation}
If you have a basic understanding of the correspondence discussed in \cite{Maldacena:1998aa}, you may be concerned that this model has neither a low coupling nor a high number of branes $N$. We will see later that the number of branes in the stack is large enough for the correspondence to hold. For the moment, let us take a leap of faith and assume that $g_{s} N \gg 1$. This implies the following hierarchy of scales:
\begin{equation}\label{eq: first_hierarchy}
    \underbrace{\left(N/2 \pi \right)^{2/3} \ell_5}_{L} \gg\underbrace{\pi^{3/8} \left(N/2\pi\right)^{5/12} \ell_{5}}_{\ell_{10}}\gg \ell_{5},
\end{equation}
Down to this point, there is nothing new. A regular compactification of a ten-dimensional space down to a five-dimensional one. All the energy scales are the expected ones. But now we have an important step ahead: the junction conditions. As discussed in section \ref{sec: Foundations}, the presence of the brane which mediates the decay between the vacua imposes a jump in the extrinsic curvature. This leads to an induced energy-momentum tensor $S_{ab}$, so that the whole system remains a solution of the Einstein equation. 

Making use of Eq. (\ref{eq: relation_L_to_N}) to rewrite Eq. (\ref{eq: identifications_dark_energy}), it yields:
\begin{equation} \label{eq: G4G5}
\kappa_4=2\frac{k_- k_+}{k_- - k_+} \kappa_5 =\frac{3 k^2}{-\Delta N k}N \kappa_5 =3\frac{N}{L} \kappa_5 \, , 
\end{equation}
where we have written $k_{-} \simeq k_{+}$ (recall the relevant regime described in Eq. (\ref{eq: approximations_bh})) and $\Delta N = -1$. Again, we can play the game and rewrite the AdS-length (\ref{eq: G5_and_L}) in terms of $\ell_{4} = \sqrt{\kappa_{4}}$ as:
\begin{equation}\label{eq: Ldpendingl4}
    L = \frac{N^{1/2}}{2\sqrt{3} \pi} \ell_4,
\end{equation}
which allow us to massage the hierarchy (\ref{eq: first_hierarchy}) in terms of $\ell_4$ instead:
\begin{equation}\label{eq: second_hierarchy}
    \underbrace{\frac{N^{1/2}}{2 \sqrt{3}\, \pi} \,\ell_4}_{L} \:\gg\: \underbrace{\frac{N^{1/4}}{2^{3/4} \sqrt{3} \,\pi^{3/8}} \, \ell_{4}} _{\ell_{10}} \:\gg\: \ell_4 \:\gg\: \underbrace{\frac{N^{-1/6}}{\sqrt{3} (2\pi)^{1/3}} \, \ell_{4}}_{\ell_{5}}. 
\end{equation}
And it is at this point when surprises come in. It is of crucial importance to notice how unusual the hierarchy $\ell_{5} \ll \ell_{4}$ is. In regular compactifications, $L \gg \ell_{5}$ immediately leads to $\ell_{5} \gg \ell_{4}$. In this way, gravity is stronger in the compact dimensions and hence the upper bound on the volume of those closed directions to avoid conflict with observations. But this is not the case for our bubbly construction \cite{Danielsson:2023alz}. This can be already deduced from Eq. (\ref{eq: G4G5}). The presence of the large factor $N$ is the term responsible for this inversion in the hierarchy. With a weaker gravity in the extra dimensions, there is no strict upper bound to be imposed. In this way, the Dark Bubble scenario acquires its own energy hierarchy not through the usual scale separation as in regular compactifications, but through charge-to-tension ratio (i.e. the sub-extremality of the bubble).

Let us now find the explicit value for the dark energy density and the energy scale associated with this embedding. From Eqs. (\ref{eq: tension_shift}) and (\ref{eq: identifications_dark_energy}), we see that:
\begin{equation}\label{eq: rhotoL}
    \rho_{\Lambda} = \frac{32}{3} \frac{\pi^{2} \alpha'^{2}}{L^{4}} \, T_{\mathrm{D}3}  \quad \rightarrow \quad \rho_{\Lambda} = \frac{4}{3\pi g_{s}\, L^{4}}  ,
\end{equation}
where Eq. (\ref{eq: db_L_to_N}) has been used. Rewriting expression (\ref{eq: Ldpendingl4}), by using (\ref{eq: G5_and_L}) and (\ref{eq: G4G5}) we find:
\begin{equation}\label{eq: LtoN}
    L^2=\frac{2}{3\pi} N G_4.
\end{equation}
Finally, Eq. (\ref{eq: LtoN}) can be used in Eq. (\ref{eq: rhotoL}) to write:
\begin{equation}\label{eq: number_N}
    N = \frac{\sqrt{3 \pi}}{ G_4 \sqrt{g_{s} \rho_\Lambda}}.
\end{equation}
The total number of branes $N$ sitting in the stack which source the ten-dimensional geometry (\ref{eq: 10Dmetric}) can then be determined by the observed dark energy density in the low-dimensional geometry, its Newton's constant and the string coupling $g_{s}$. In order to find the low-energy value of the string coupling, recall our previous discussion about four-dimensional particles represented by the end point of fundamental strings, with mass given by Eq. (\ref{eq: strings_mass_particle}). In this case, the string has charge $e$ and tension $T_{s} = 1/2\pi \alpha'$ and it is attached to the $\mathrm{D3}$-brane \cite{Banerjee:2019fzz}. Therefore, the end point mass will induce a four-dimensional Reisser-Nordström geometry with line invariant:
\begin{equation}
    \dpar_{\rm RN_{4D}}^{2} = - g(r)_{\rm RN} \dpar t^{2} + g(r)_{\rm RN}^{-1} \dpar r^{2} + r^{2} \dpar \Omega_{2}^{2}, 
\end{equation}
where
\begin{equation}
    g(r)_{\rm RN} = 1 - \frac{2 c M_{\rm RN} }{8 \pi \hslash r } \ell_{4}^{2}  + \underbrace{\frac{e^{2}}{4\pi\epsilon_{0} c \hslash}}_{\alpha_{\rm EM}} \frac{\ell_{4}^{2}}{8 \pi r^{2}},
\end{equation}
with $\alpha_{\rm EM} \simeq \tfrac{1}{137}$, is the fine structure constant. Since the string is fundamental (i.e. a BPS object saturating the WGC, $q = m$), the induced geometry will be that of an extremal Reisser-Nordström geometry. With this in mind, one can obtain the following relationship between the string coupling $g_{s}$ and the fine-structure constant $\alpha_{\rm EM}$:
\begin{equation}\label{eq: gs_to_alpha}
    M_{\text{particle}} = M_{{\rm RN}} \quad \rightarrow \quad  g_{s} = \frac{2}{3} \alpha_{\rm EM}.
\end{equation}
Electromagnetism is the only long-range force, apart from gravity, and it is therefore natural that the low energy value of the string coupling is determine by it.

\begin{figure}
     \centering
     \includegraphics[width=0.7\linewidth]{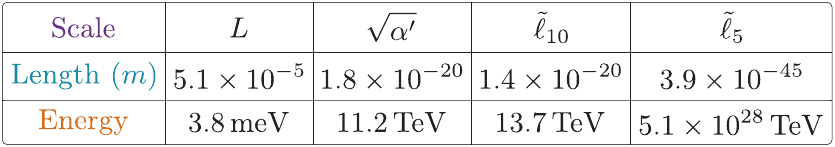}
     \caption{New hierarchy of scales associated to the embedding of the phenomenological Dark Bubble in string theory.}
     \label{tab: energy_scales}
 \end{figure}

With relation (\ref{eq: gs_to_alpha}), we have all the relevant ingredients to obtain the explicit energy hierarchy of the Dark Bubble. Introducing this result in expression (\ref{eq: number_N}), together with $\rho_\Lambda \simeq 6.8 \times 10^{-27} {\rm kg/m^3}$ \cite{Planck:2018vyg}, we obtain (\textbf{now} with $\hslash$ and $c$ reinserted):
\begin{equation}
    N = 1.2 \times 10^{63},
\end{equation}
which fixes the hierarchy of scales (\ref{eq: second_hierarchy}) of the Dark Bubble construction as described in Figure (\ref{tab: energy_scales}). All the scales previously discussed are unambiguously fixed. Throughout the calculations, we have used the reduced Planck scale for convenience. In the table we have chosen instead to use $G_d=\tilde{\ell}_d^{d-2}$.

Let us look at some of the implications of these results:

\begin{itemize}
    \item As shown above, the Dark Bubble model does not enjoy the usual scale separation required in regular compactifications. It is not the size $L$ of these extra dimensions (including the curvature of the AdS-throat), but the charge-to-tension ratio, controlled by $N$, the key feature to obtain the hierarchy presented in table (\ref{tab: energy_scales}). It is noteworthy that, even though any value of $L$ could have been possible, the model predicts modifications of gravity slightly beyond our current observations \cite{Lee:2020aa}. Furthermore, although this order of magnitude is not new in the literature \cite{Montero:2022aa} as it reproduces the characteristic scales of the Dark Dimension scenario, it is obtained by computations based on first principles and from a completely different approach.
    \item Also surprising are the resulting values for both the string and the ten-dimensional scales $\{\sqrt{\alpha'}, \tilde{\ell}_{10}\}$. They are also marginally above our current observations. These new scales could be detected in the form of string excitations related to photons or any other light known particles.\footnote{It is important to emphasise that the conditions for such a test of the like may be more complicated than just a threshold of energy. The luminosity of each beam and the pair-production bounds may also affect to the detection of such excitations, pushing back the testability of the predictions in time.}
\end{itemize}
We finish this section with these promising results. Let us summarise how we did got to this point:
 
We started with a well-defined ten-dimensional ambient space, with its geometry sourced as a near horizon limit to the rotating stack of $\mathrm{D3}$-branes. From a five-dimensional point of view, the geometry is that of an Reisser-Nordström black hole living in an AdS space. Due to the presence of a high chemical potential $\mu$ and non-zero temperature $T$ in the dual field theory of the model, supersymmetry is broken. This implies an unstable configuration of the stack, allowing branes to escape through the horizon $r_{H}$ of the black hole and start to expand. At leading order, these escape branes are BPS objects, which translate in the absence of an induced dark energy density in the expanding four-dimensional cosmology they accomodate. However, this fact was changed when considered for higher curvature corrections to the $\mathrm{D3}$-action. This lowered the tension of the exiled brane, causing it to be non-critical, hence decorating the construction with the sought-after cosmological constant. Furthermore, feeding in our observational dark energy density to the model, resulted in a novel energy hierarchy, with precise new scales marginally beyond our sharpest observations. Is it not monumental that such a simple string theory construction yields an explicit and novel hierarchy of scales, just around the corner from our current observations?

\subsection{Non-SUSY Type 0'B construction}\label{sec: 0'B_construction}
We have so far seen one possibility to embed the Dark Bubble construction in string theory, which relies on the presence of rotating $\mathrm{D}3$-branes. Let us now go through a full non-supersymmetric construction of the Dark Bubble, which is implemented in type $0'B$ string theory \cite{Sagnotti:1995ga,Sagnotti:1997aa}. We will see how this construction automatically entails a dynamical dark energy on the brane \cite{Basile:2025lek}.

\subsubsection{Non-supersymmetric strings and the type 0'B model} \label{sec:non-susy_strings}

Spacetime SUSY plays an important role in string theory and related subjects, but whether it is ultimately required for consistency remains unclear. The lack of experimental evidence at accessible energy scales ($\approx 13$ TeV) suggests that, if present, SUSY must be broken at some higher scale. This motivates the study of string constructions where SUSY is either broken at the string scale or absent altogether at the perturbative level.

Such settings arise in ten-dimensional Ramond-Neveu-Schwarz (RNS) string theory and include a restricted class of non-supersymmetric vacua that are nonetheless free of tachyons. Among these, a particularly interesting example is the type 0'B model, also known as the Sagnotti model.

The type 0'B model contains charged D$p$-branes with odd $p$, mirroring the structure of type IIB string theory. In particular, it includes $\mathrm{D}3$-branes, which will play a distinguished role in what follows.
At low energies and for weakly curved backgrounds, the dynamics is captured by an effective action of the form

\begin{equation}
S=\frac{1}{2\kappa_D^2}\int d^Dx\sqrt{-g}\left(R-\frac{4}{D-2}(\partial \phi)^2-V(\phi)-\frac{e^{\frac{3-p}{2}\phi}}{2(p+2)!}H_{p+2}^2\right),
\end{equation}

where $D=10$, $\phi$ is the dilaton, and $H_{p+2}$ denotes a $(p+2)$-form field strength. Its coupling to the dilaton is determined by the fact that, in the orientifold model at hand, $H$ is a Ramond-Ramond field. Similarly, the dilaton potential arises from the residual SUSY-breaking tension, and takes the exponential form

\begin{equation}
V(\phi)=Te^{\gamma\phi} \, , \qquad \gamma = \frac{3}{2}\, .
\end{equation}
 A distinctive feature of the type 0'B model is the presence of a self-dual five-form field strength, analogous to that of type IIB supergravity.

The dynamics of probe branes is governed by the Einstein-frame worldvolume action

\begin{equation}
S_p=-T_p\int d^{p+1}\zeta\sqrt{-j^*g_E}e^{\left(\frac{2(p+1)}{D-2}-\sigma\right)\phi}+\mu_p\int B_{p+1} \, .
\end{equation}

For $p=1$, there exist backgrounds generated by large stacks of branes, whose near-horizon geometry takes the form of an $AdS_{p+2} \times S^q$ throat \cite{Antonelli:2019nar},

\begin{equation}
ds^2=\frac{L^2}{z^2}(dz^2+dx^2_{1,p})+R^2d\Omega_q^2 \, .
\end{equation}

For rigid probe branes located at radial position $Z$, the resulting potential reads

\begin{equation}
V_\text{probe}(Z)=\tau_p\left(\frac{L}{Z}\right)^{p+1}\left[1-v_0\,\frac{\mu_p}{T_p}\right] \, .
\end{equation}

The extremality factor $v_0>1$ implies repulsion between like-charged branes, in agreement with expectations from the weak gravity conjecture in non-supersymmetric settings. This eventually leads to explicit stringy constructions of dark bubble models, as discussed in \cite{Basile:2020ab}. However, achieving a hierarchy between the bulk and brane scales requires configurations that are effectively extremal at leading order, so that deviations $v_0-1 \ll 1$ arise only through quantum corrections. This cannot be achieved in these backgrounds, and we need $p=3$.

Within this class of constructions, $\mathrm{D}3$-branes in the type 0'B model provide a particularly favourable setup, as they allow for near-extremal configurations and the emergence of a four-dimensional quasi-dS dynamics on their worldvolume. The perturbative stability of this setup has not been established, but if tachyons are present it might be possible to project them out of the spectrum as in \cite{Basile:2018irz, Basile:2026lyc}.

We can now present a concrete construction based on $\mathrm{D}3$-branes in the type 0'B model, akin to the Dark Bubble model. As discussed in \ref{sec:non-susy_strings}, within the class of simple non-supersymmetric string vacua this setup provides the only viable option for realising a scale-separated braneworld. This distinctive feature is accompanied by non-trivial cosmological implications, including a dynamical dark energy component.

\subsubsection{Realising the Dark Bubble in 0'B}\label{sec:D3_0'B}

The near-horizon geometry sourced by $\mathrm{D}3$-branes in the type 0'B model was studied in~\cite{Angelantonj:1999qg, Angelantonj:2000kh,Dudas:2001aa}. The construction in~\cite{Angelantonj:1999qg, Angelantonj:2000kh} includes an O3-plane, whose contribution becomes sub-leading at large flux, so that the distinction between $\mathbb{RP}^5$ and $S^5$ can be neglected in this regime.

The resulting background exhibits non-homogeneous deviations from $AdS_5 \times S^5$, which are suppressed at large flux, albeit not uniformly. Following \cite{Basile:2021mkd, Basile:2025lek}, the string-frame metric takes the form
\begin{equation}\label{eq:d3-branes_metric}
    ds^2 = R^2(U) \, \frac{dU^2}{U^2} + \frac{\alpha'^2 \, U^2}{R^2(U)} \, dx^2_{1,3} + \widetilde{R}^2(U) \, d\Omega_5^2 \, ,
\end{equation}
where both curvature radii and the dilaton acquire a dependence on the energy scale $U$. For large $N$, one finds
\begin{align}\label{eq:d3-branes_correction}
    \frac{R^2(U)}{R^2_{\infty}} & \sim 1 - \frac{3}{16} \, g_s \, \alpha' T \, \log \left(\frac{U}{u_0}\right) \, , \\
    \frac{\widetilde{R}^2(U)}{R^2_{\infty}} & \sim 1 - \frac{3}{16 \sqrt[4]{8}} \, g_s^2 \, N \, \alpha' T \, \log \left(\frac{U}{u_0}\right) \, , \\
    \frac{1}{N} \, e^{-\phi} & \sim \frac{1}{g_s \, N} + \frac{3}{8 \sqrt[4]{8}} \, g_s \, \alpha' T \, \log \left(\frac{U}{u_0}\right) \, .
\end{align}
Here $R^2_\infty = \sqrt{4\pi g_s N}\alpha'$ corresponds to the supersymmetric value. The effective description requires $g_s N \gg 1$, while the perturbative control of the corrections demands $g_s^2 N \ll 1$, so that the regime of validity is $g_s^2 N \ll 1 \ll g_s N$.

The R-R five-form field strength is self-dual and closed, and takes the form
\begin{align}\label{eq:d3_f5}
    F_5 & = \left(1 + \star\right) f_5 \, N \, \text{vol}_{S^5} \\
    & = f_5 \, N \, \text{vol}_{S^5} + \frac{f_5 \, N}{\widetilde{R}(U)^5} \left( \frac{\alpha' \, U}{R(U)}\right)^3 \, d(\alpha' U) \wedge d^4 x \, .
\end{align}
Flux quantisation,
\begin{equation}\label{eq:f_5_flux_quantization}
    \frac{1}{2\kappa_{10}^2} \int_{S^5} F_5 = \mu_3 \, N \, ,
\end{equation}
determines $f_5$ and fixes the potential $C_4 = c_4(U)\, d^4x + \dots$, with
\begin{equation}
    \frac{c_4'(U)}{\alpha'} = \frac{f_5 \, N}{\widetilde{R}(U)^5} \left( \frac{\alpha' \, U}{R(U)}\right)^3 \, .
\end{equation}

The resulting probe potential for a stack of $\mathrm{D}3$-branes is
\begin{equation}\label{eq:d3_probe_potential}
    V_{\text{probe}}^{\text{D}3}(U) = N_3 T_3 \left( \frac{\alpha' \, U}{R(U)} \right)^4 e^{-\phi(U)} - N_3 \mu_3 \, c_4(U) \, ,
\end{equation}
which simplifies to
\begin{equation}\label{eq:d3_probe_sub-leading}
    V_{\text{sub-leading}}^{\text{D}3}(U) \propto U^4 \left[5 - 4 \, \log \left(\frac{U}{u_0}\right) \right] \, .
\end{equation}

Including numerical coefficients, the effective Lagrangian governing the dynamics of a rigid probe reads
\begin{align}\label{eq:eff_Dark BubbleI_action}
    \mathcal{L}_\text{NLO} & = \frac{N_3 N U^4}{2\pi^2 \lambda^2} \bigg[- \left(1 + \frac{3 \lambda^2 \alpha' T}{128 \sqrt[4]{8} \pi^2 N} \, \log\frac{U}{u_0}\right) \sqrt{1 - \frac{\lambda \dot{U}^2}{U^4}} \nonumber \\
    & + 1 - \frac{15 \lambda^2 \alpha' T}{2048 \sqrt[4]{8} \pi^2 N} \left(1 - 4 \, \log\frac{U}{u_0} \right) \bigg] \, ,
\end{align}
where $\lambda = 4\pi g_s N$ and $\alpha' T = 8/\pi^2$.

Although the geometry is affected by non-uniform corrections, it remains amenable to controlled analysis in the large-$N$ regime. Higher-derivative corrections are suppressed by powers of $N$, and derivative corrections are not expected to contribute at leading order.

\subsubsection{Dynamical Dark Energy in 0'B Braneworlds} \label{sec:0'B_Dark Bubblec}

The induced metric on the brane can be written in cosmological form as
\begin{equation}
    ds^2_\text{brane} = - d\tau^2 + a(\tau)^2 d\mathbf{x}^2 \, ,
\end{equation}
with scale factor
\begin{equation}\label{eq:cosmfactorrel}
    a(\tau) = \frac{\alpha' U(\tau)}{R(U(\tau))} \, .
\end{equation}

From the probe action one obtains a conserved Hamiltonian,
\begin{equation}\label{eq:NLO_hamiltonian_eps}
    \mathcal{H} \sim \frac{N_3 N U^4}{2 \pi^2 \lambda^2} \left[\frac{1}{\sqrt{1 - \, \frac{\lambda \dot{U}^2}{U^4}}} - \, 1 + \frac{\epsilon}{2} \left(\frac{5}{4} - \log \frac{U}{u_0} \right)\right] \, ,
\end{equation}
where
\begin{equation}
    \epsilon \equiv \frac{3}{2^{7/4} \pi^2} \, g_s^2 N \, .
\end{equation}

Imposing energy conservation at late times yields the Friedmann equation
\begin{equation}\label{eq:friedmann_eqs}
    H^2 = \epsilon M^2 \log\left( \frac{a}{a_*} \right) \, ,
\end{equation}
with $M = R_\infty^{-1}$. Fixing initial conditions, the expanding branch of the solution reads
\begin{equation}\label{eq:scale_factor}
    a(\tau) = a_0 \, \exp\left(H_0 \, \tau + \frac{\epsilon M^2 \tau^2}{4}\right) \, .
\end{equation}

A distinctive feature of this construction is that the logarithmic running of the dark energy component originates from the running of the classically dimensionless gauge coupling on the $\mathrm{D}3$-brane worldvolume. This behavior is tied to the special role of $\mathrm{D}3$-branes and is expected to persist across realisations of this mechanism in non-supersymmetric string settings. The $0'B$ construction is in principle very interesting for phenomenological predictions, since it features dynamical dark energy in a phantom regime. However, the recent indications coming from DESI results favour a milder departure from a cosmological constant $\Lambda$.

\subsection{Summary of string constructions}\label{sec: summary_string_constructions}

In this section we have presented the gory details of how to construct Dark Bubble cosmology in string theory, which is essential if this scenario is to be consistent with UV-completion. Since the brane hosting the cosmological universe cannot preserve supersymmetry, two main approaches are available. The first is to break supersymmetry in a soft manner, such as via temperature, rotation or suitable compactifications. The second is to start with a non-supersymmetric model from the outset, so that supersymmetry is broken at the string scale or absent altogether. The first approach was followed in \cite{Danielsson:2023aa, Danielsson:2023alz}, while the second was followed in \cite{Basile:2020ab, Basile:2025lek}. Once again, we remark that during the completion of these notes another approach was pursued in \cite{Menet:2026mle}; this is a novel M-theoretic embedding that involves wrapped M5-branes nucleating in $\mathrm{AdS}_5 \times F_6$, where $F_6$ is a flag manifold. The perks of this construction are that the control of the cosmological aspects is essentially completely geometrised into questions about (co)homology and flux numbers. On the other hand, the aspects pertaining to particle physics might be obscured by the non-perturbative nature of M5-branes. The features of the various approaches are summarised in Figure (\ref{tab: summary_embeddings}).

\begin{figure}
     \centering
     \resizebox{0.95\textwidth}{!}{%
\begin{tikzpicture}[
  x=1pt,y=-1pt,
  every node/.style={
    font=\fontsize{24}{29}\selectfont,
    text=tableText,inner sep=0pt,outer sep=0pt,
    align=center
  },
  rule/.style={draw=tableText,line width=0.4pt},
  heading/.style={text=tablePurple}
]
  \begin{scope}
    \clip[rounded corners=4pt] (0,0) rectangle (878,306);
    \fill[white] (0,0) rectangle (878,306);
    \fill[tableBlue!20!white] (440,206) rectangle (878,306);
  \end{scope}

  \draw[rule,rounded corners=4pt] (0,0) rectangle (878,306);
  \foreach \x in {243,440,634}
    \draw[rule] (\x,0) -- (\x,306);
  \draw[rule] (0,48.5) -- (878,48.5);

  \node[text=black] at (121.5,24.25) {Model};
  \node[heading] at (341.5,24.25) {Geometry};
  \node[heading] at (537,24.25) {Scale separation};
  \node[heading] at (756,24.25) {Approx.\ constant $\Lambda_4$};

  \node at (121.5,75) {$U$\hspace{-0.4mm}$Sp(32)$ \cite{Basile:2020ab}};
  \node at (341.5,75) {$\mathrm{AdS}_3\times S^7$};
  \node at (537,75) {No};
  \node at (756,75) {Yes};

  \node at (121.5,128) {$SO(16)$\hspace{-0.2mm}$\times$\hspace{-0.2mm}$SO(16)$ \cite{Basile:2020ab}};
  \node at (341.5,128) {$\mathrm{AdS}_7\times\mathbb{RP}^{3}$};
  \node at (537,128) {No};
  \node at (756,128) {Yes};

  \node at (121.5,181) {$0'\mathrm{B}$\cite{Basile:2025lek}};
  \node at (341.5,181) {quasi-$\mathrm{AdS}_5\times S^5$};
  \node at (537,181) {Yes};
  \node at (756,181) {No};

  \node at (121.5,233) {IIB \cite{Danielsson:2023aa, Danielsson:2023alz}};
  \node at (341.5,233) {$\mathrm{AdS}_5\times S^5$};
  \node at (537,233) {Yes};
  \node at (756,233) {Yes};

  \node at (121.5,282) {M-theory \cite{Menet:2026mle}};
  \node at (341.5,282) {$\mathrm{AdS}_5\times F_6$};
  \node at (537,282) {Yes};
  \node at (756,282) {Yes};
\end{tikzpicture}
}
\caption{A summary of the most prominent proposals for constructing dark bubble cosmology within string/M-theory.}
     \label{tab: summary_embeddings}
 \end{figure}

Concretely, the idea of both the approaches we discussed in more detail above is to mirror the well-known supersymmetric $\text{AdS}_5 \times S^5$ solution of Type IIB supergravity as closely as possible. In the first approach, this very solution is modified by making the $\mathrm{D}3$-branes rotate in the internal dimension, breaking supersymmetry softly. As a result, the deviation of $\mathrm{D}3$-branes from extremality is controlled by higher-derivative corrections. This effect was estimated by considering a particular such correction to the DBI-WZ action, resulting in a scale-separated four-dimensional de Sitter cosmology to leading order \cite{Danielsson:2023aa} which can be fit to some observational data \cite{Danielsson:2023alz}. In the second approach, $\mathrm{D}3$-branes in Type 0'B string theory produce a near-horizon geometry that looks like a deformation of $\text{AdS}_5 \times S^5$, and as a result the four-dimensional cosmology is not de Sitter even at leading order in the supersymmetry-breaking parameter. In fact, in this model dark energy is dynamical already at leading order, and runs logarithmically \cite{Basile:2025lek} as the nucleating $\mathrm{D}3$-brane moves along the quasi-$AdS$ throat. This particular kind of dynamical dark energy turns out to be incompatible with observations. However, as pointed out in \cite{Basile:2025lwx}, all dark-bubble constructions of the type we discuss in these notes seem to be affected by a severe issue when it comes to describing non-abelian gauge fields, specifically the strong sector of the standard model.

\subsection{A note on bubble nucleation}\label{sec: nucleation}

Throughout this section we have taken the existence of the escaping brane for granted, and studied its subsequent motion in the throat. Let us close by commenting, succinctly, on how such a brane comes into being in the first place, since the microscopic answer depends on which of the above constructions one has in mind.

In the rotating $\mathrm{D3}$-brane embedding of \cite{Danielsson:2023aa, Danielsson:2023alz}, the nucleation admits a transparent dual-field-theory reading. As anticipated at the beginning of this section, the supersymmetry-breaking chemical potential $\mu$ drives one of the $\mathcal{N}=4$ super Yang--Mills scalars to a non-vanishing expectation value, Higgsing the gauge group as $SU(N)\rightarrow SU(N-\Delta N)\times U(\Delta N)$. On the gravity side, this Higgsing \textit{is} the emission of $\Delta N$ probe branes from the rotating stack: the single eigenvalue leaving the moduli-space cluster is precisely the $\mathrm{D3}$-brane escaping the near-horizon geometry, carrying with it a portion of the angular momentum $J$ and, from the five-dimensional viewpoint, of the charge $Q$. This decay is exponentially suppressed, $\sim e^{-N}$ \cite{Hollowood:2008aa}, and it is the microscopic origin of the expanding bubble whose dynamics occupied the bulk of this section.

For the non-supersymmetric $0'B$ construction \cite{Basile:2020ab, Basile:2025lek}, no such dual Higgsing picture is available, since the near-horizon geometry is a deformation of $\text{AdS}_{5}\times S^{5}$. Here the escape is more naturally understood on the gravitational side, as the decay of the non-supersymmetric vacuum: the nucleated brane is a Brown--Teitelboim instanton \cite{Brown:1988kg} mediating the transition between the two vacua across its wall, in the same spirit as the simplest example of section \ref{sec: Basic Dark Bubble}. In this language the nucleation probability takes the form $P = e^{-B}$, with $B$ the Euclidean bounce, and reduces in the four-dimensional description to
\begin{equation}\label{eq: nucleation_probability}
    B = \frac{24 \pi^{2}}{\kappa_{4}^{2}\, \rho_{\Lambda_{4}}}\,,
\end{equation}
so that the more finely tuned the induced dark energy density $\rho_{\Lambda_{4}}$,the lower the nucleation probability \cite{Danielsson:2021aa}.  It has also been argued that this low-dimensional ``tunnelling into existence'', read as the decay of a higher-dimensional false vacuum, may be the only way to realise bubble nucleation in string theory \cite{Basile:2020ab}. From the four-dimensional perspective it corresponds to a tunnelling from nothing in the sense of Vilenkin's tunnelling proposal \cite{Vilenkin:1982aa, Vilenkin:1984aa, Vilenkin:1988aa}, with the fiducial zero size of the bubble playing the role of the initial state, and no early-time singularity to be accounted for. A similar idea underlies the no-boundary proposal \cite{Hartle:1983aa, Hawking:1984aa}, which also lacks an initial boundary, albeit with a different prescription for the wave function of the universe.

\newpage

%% file: contents/8_challenges.tex
\section{Legacy Braneworlds Comparison \& Dark Bubble's Challenges}
\label{sec: challenges}

\begin{tcolorbox}
    In this section you will learn:
    \outcomeschallenges
\end{tcolorbox}

\subsection{Legacy Braneworlds vs Dark Bubble: Similarities and Differences}
\label{sec: comparison}
Comparison between the Dark Bubble and other string theoretic braneworld scenarios is natural, as they share many conceptual and technical similarities. Many lessons from previous proposals, however, do not carry over, at least not straightforwardly. The purpose of this subsection is to put the Dark Bubble side by side with these other braneworld constructions in order to make the similarities and differences evident, and to disperse possible confusions that can arise in discussions with both experts and newcomers. The main distinctions can be seen in some specific features that cleanly separate the constructions, such as the brane content, the localisation of the graviton zero-mode, the tuning of the brane tensions, scale separation between 4$\,$d and 5$\,$d gravity, and the symmetries imposed.

The first Randall--Sundrum model (RS--I)\cite{Randall:1999aa} places two 3-branes of opposite tension at the endpoints of a $S^1/\mathbb{Z}_2$ orbifold, and the resulting bulk is an slice of $\text{AdS}_5$. Due to the $\mathbb{Z}_2$ symmetry at the endpoints this can also be intrepreted as gluing slices of $\text{AdS}_5$ with their interfaces at the 3-branes. This model was first proposed as a solution to the hierarchy problem, given the metric
\begin{equation}
    ds^2 = e^{-k|y|\,L(x)}\,g_{\mu\nu}(x)\,dx^\mu dx^\nu + L^2(x)\,dy^2, \quad y\simeq y+1
\end{equation}
physical scales at the $y=0$ endpoint (the SM brane) will be blue-shifted with respect to those of the $y=1$ endpoint (i.e. the Planck brane), providing an explanation for the electro-weak hierarchy problem. The main challenges for RS--I are the presence of a negative-tension brane, whose natural counterpart in string theory would be an orientifold plane \cite{Polchinski:1998aa,Giddings:2002aa}, and the fact that the interval length $L(x)$ is a dynamical modulus, which is not stabilised in the original construction. The latter issue can be addressed through the Goldberger--Wise mechanism \cite{Goldberger:1999uk}, where a bulk scalar generates a potential for the radion, or through its supersymmetric extensions \cite{Luty:1999cz}. The induced geometry on both branes is Minkowski, while the effective four-dimensional gravitational coupling is determined by the warped extra dimension. For a sufficiently large interbrane separation, one finds $G_4^{-1}\simeq (kG_5)^{-1}$. In contrast, RS--II \cite{Randall:1999ab} model has the Planck brane taken to infinity, so that there are no compact directions, these are often refered to as models with large extra dimensions. With a 3-brane set at $y=0$ the metric is
\begin{equation}
        ds^2 = e^{-k|y|}\,g_{\mu\nu}(x)\,dx^\mu dx^\nu +\,dy^2,
\end{equation}
where the presence of the $\mathbb{Z}_2$ symmetry at the brane can be interpreted as if two copies of the same $\text{AdS}_5$ bulk were glued with opposite orientations\footnote{It is important to emphasise that opposite orientations make reference to the orientation of the normal vector with respect to the brane. However, if we were to think in terms of growing spatial sections (as discussed in section \ref{sec: Foundations}), this would imply that "inside" normal vector of RS--II is pointing towards \textit{increasing} spatial sections, while the outside one points to \textit{decreasing} sections. One can remove the $\mathbb{Z}_2$, yet the behaviour of these normal vectors would remain, as it is inherent to the construction of the model.}, as such it is an inside-inside configuration. 

Although there are no compact directions, the warping acts as a potential barrier, such that only the graviton 0-mode acts unsupressed on the brane and $G_4^{-1}\simeq G_5^{-1}\,k$. The main challenge for RS--II is that a positive cosmological constant, $\Lambda_4 > 0$, requires a brane with supercritical tension, $\sigma > \sigma_{\mathrm{cr}}=k/G_5$. However, supercritical branes at least stable ones are absent in  supersymmetric string theory \cite{Kraus:1999aa}. Moreover, the Maldacena-Nuñez no-go theorem \cite{Maldacena:2001aa},  forbids de Sitter in warped compactifications in two-derivative supergravity in the absence of orientifold planes.

Karch-Randall (KR) \cite{Karch:2000ct} is a slight generalisation of RS, where the brane tension is taken to be subcritical, such that $\Lambda_{cc}<0$ and the braneworld is effectively $\text{AdS}_4$. Due to subcriticality, the graviton acquires a mass that depends on the scale separation between 4$\,$d and 5$\,$d physics $m_{g}^2\simeq \Lambda_4^4/\Lambda_5^2$, and gravity is only quasi-localised. Although KR is not a phenomenological model of our universe, a sufficiently light graviton is not automatically excluded and can have interesting experimental signatures \cite{deRham:2016nuf}, and the model has been used as a laboratory to study double holography \cite{Rozali:2019day} and entanglement islands \cite{Geng:2020qvw}.

\begin{figure}
     \centering
     \includegraphics[width=\linewidth]{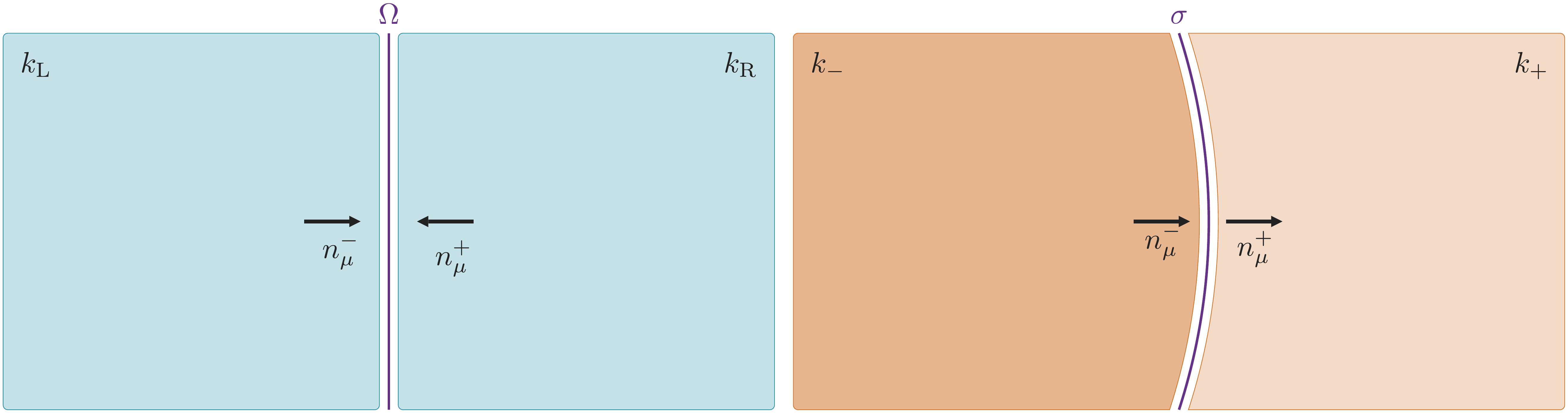}
     \caption{\textbf{Left}: Inside-inside braneworlds. Here $k_{L}=k_{R}$ with $\Omega=\mathbb{Z}_2$ corresponds to Randall-Sundrum II and Karch-Randall, while $k_{L}\neq k_{R}$ together with the absence of symmetry across the interface captures asymmetric braneworlds. In any case, the choice of normal orientation across the hypersurface (i.e. increasing spatial sections towards the brane) is the same. \textbf{Right}: The Dark Bubble model takes asymmetric braneworld different vacua, yet it chooses a natural orientation of the normal, gluing both AdS vacua such that spatial sections continue growing towards the AdS-boundary.}
     \label{fig:rs_vs_db}
 \end{figure}

If we were to drop the $\mathbb{Z}_2$ symmetry across the brane, we would then have a broader class of \textbf{asymmetric} brane models, where the two sides of the brane are allowed to have different bulk data. One of the most known model of this style is the DGP model \cite{Dvali:2000hr}, which corresponds to the limit in which the bulk is flat 5$\,$d Minkowski space with an infinite extra dimension. In this construction, four-dimensional gravity is not fundamental but generated by loops of brane-localised matter, rather than by bulk geometry. The gravitational sector of this construction can be described by
\begin{equation}
    S = M_5^3 \int d^5x\,\sqrt{-G}\,\mathcal{R}^{(5)} + M_4^2 \int d^4x\,\sqrt{-g}\,R^{(4)}\,,
\end{equation}
where the two Einstein-Hilbert terms compete, so gravity is effectively four-dimensional just below a crossover scale $r_c = M_4^2/2M_5^3$ and it becomes five-dimensional above this threshold. The induced 4d cosmological constant is vanishing, but the junction conditions give as modified Friedmann equation
\begin{equation}
    H^2 - \frac{H}{r_c} = \frac{8\pi G}{3}\,\rho,
\end{equation}
 with the $H/r_c$ term coming from the $5d$ bulk. At small $1/r_c$ this term induces an effective cosmological constant as the universe accelerates with $H^2\simeq 1/r_c^2$ . The main challenges for the model are that from the 4d perspective the model carries a ghost and is unstable, as well as the fact that it is purely bottom-up and lacks a string-theoretic embedding. 
 Related are the models in \cite{Padilla:2005aa, Padilla:2005ab}, where two AdS regions of different curvature $k_+ \neq k_-$ are glued across the brane. The junction conditions now carry a term  $\sqrt{H^2 + k_\pm}$ from each side, and it is the difference between the two which drives the brane dynamics, so the curvature mismatch plays the role $r_c$ plays in DGP, namely, it modifies gravity in the infra-red and allows acceleration with no fundamental $\Lambda_4$ in the 4$\,$d action, the late-time de Sitter-like phase being sourced gequations of motionetrically by $k_+-k_-$.   The braneworlds summarised thus far are schematically depicted in Fig. \ref{fig:rs_vs_db}.
 A closely related asymmetric construction is the End-of-the-World (ETW) brane proposed in \cite{Muntz:2025ltu}, in which a compact region of $\text{AdS}_5$ nucleates from nothing as motivated by the Cobordism Conjecture. The induced equations of motion on the boundary is then $\text{dS}_4$ geometry, similar to the Dark Bubble. Here ``nothing'' is understood as the limit $\ell_+ \to 0$ of an exterior $\text{AdS}_5^+$, so the setup can be understood as an up-tunnelling $\text{AdS}_5^+ \to \text{AdS}_{5}^{-}$ with $\Lambda_+ \to -\infty$. This naively demands a brane of infinite negative tension, but holographic renormalisation renders the effective tension finite and positive, and the ETW brane becomes a finite energy boundary of spacetime. The configuration is then a one-sided, Randall-Sundrum-like braneworld with a normalisable graviton zero-mode. It shares the inside-outside, non-$\mathbb{Z}_2$, nucleating character of the Dark Bubble discussed next, but with the exterior removed altogether.

The Dark Bubble, depicted in Fig \ref{fig:rs_vs_db} differs from all of these  by several features. The two sides of the brane carry different cosmological constants, $\text{AdS}_5^+ \to \text{AdS}_{5}^{-}$, with no $\mathbb{Z}_2$ symmetry between them, the vectors normal to the branes both point outward, from the (more) stable vacuum inside to the unstable vacuum outside, so it is an inside-outside configuration rather than inside-inside as the previous braneworlds. The tension of the brane is subcritical, $\sigma < \sigma_{\mathrm{cr}}$, which in turn induces a positive cosmological constant $\Lambda_4 > 0$. The smallness of the cosmological constant can then be traced to a slight departure from criticality $\sigma_{\mathrm{cr}}-\sigma$ \cite{Basile:2020ab}.  As reviewed in Section \ref{sec: gravity_and_strings}, the Dark Bubble inverts the usual hierarchy to $G_4 \gg G_5$, and in contrast to the other models there is no localised graviton 0 mode, which is a current issue with some proposed solutions. Perhaps the biggest difference is the Dark Bubble is not a brane on a static background but rather is the interface mediating a dynamical nucleation between vacua, which can be technically natural from the point of view of string theory.

 \begin{figure}
     \centering
     \includegraphics[width=\linewidth]{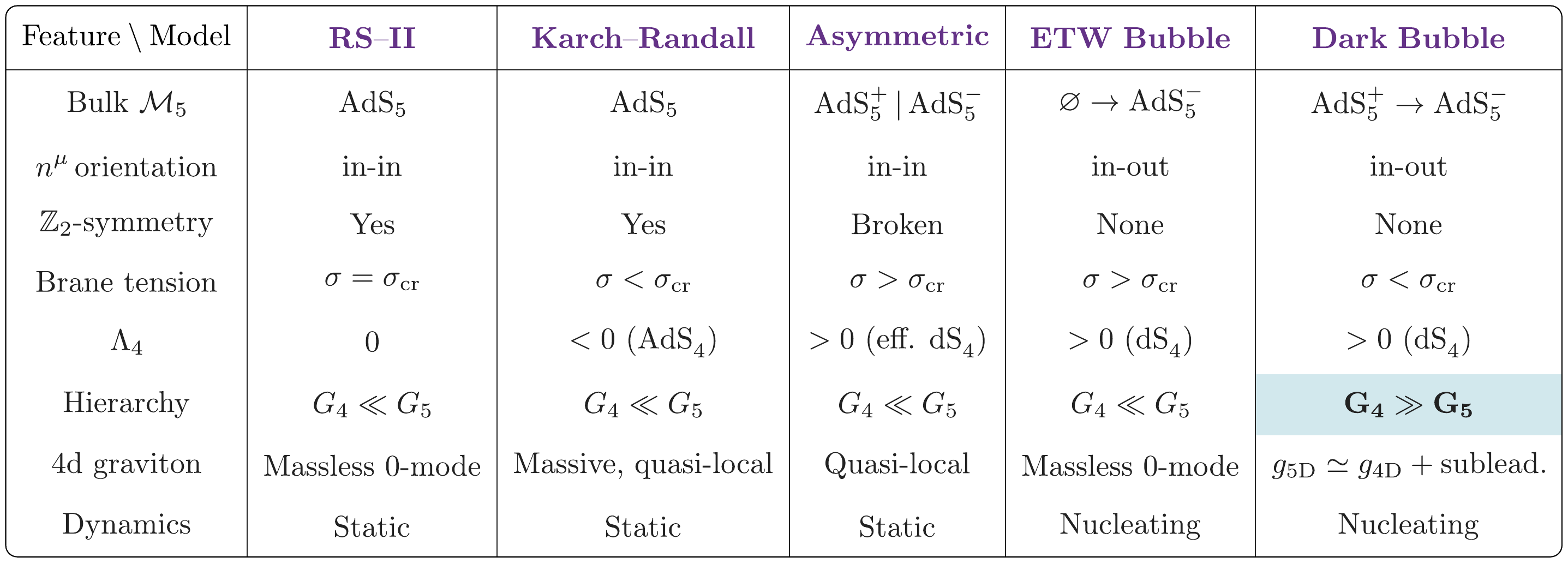}
     \caption{Summary of main properties of several braneworld constructions.}
     \label{tab: braneworld_comparison}
 \end{figure}

\subsection{Current Issues and Future Work}
\label{sec: issues}
The Dark Bubble is a relatively new proposal, and not unlike Type IIB/Heterotic model building, it is not yet fully under control. We collect the main open problems below, along with directions currently in progress. 
These fall in two groups
\begin{itemize}
    \item \textbf{Consistency of the string-theoretic embeddings:} Possible issues with the codimensionality of the nucleating brane, and the control of supersymmetry breaking.
    \item \textbf{How gravity and matter sit on the brane:} the localisation of 4$\,$d gravity, and the coupling of non-abelian gauge fields.
\end{itemize}

\subsection*{Co-dimensionality}
The Israel junction conditions used to obtain the induced equations of motion on the brane are formulated for a codimension-one hypersurface, with a well-defined normal and a single extrinsic curvature on either side. The nucleating object in both the type 0$'$B and type IIB embeddings is a $\mathrm{D}3$-brane, and in the full ten-dimensional geometry $\simeq AdS_5\times X^5$, it is not codimension one but localised in the compact directions as well, so applying the junction conditions to it is, strictly, not fully justified. What makes the approximation tenable, as argued in section~IV of \cite{Danielsson:2023aa}, is that in the near-critical regime $k_-\simeq k_+$ the $5d$ equations of motion obtained from the junction conditions coincide, under the appropriate identifications, with those obtained from the pullback of the DBI${}+{}$WZ action of the brane. The codimension-one description is therefore reliable only when the induced $4d$ cosmology is probed at distances larger than the curvature radius of the compact dimensions. Below that scale the internal structure of the brane is resolved and the setup breaks down.

There are two ways to amend this:
\begin{itemize}
    \item \textbf{Spread the brane over the internal directions by smearing}, so that the smeared object is genuinely codimension one. Whether this generates sizeable corrections to the naive smeared picture is not known, and supersymmetry breaking introduces dynamical instabilities that would have to be controlled. Without SUSY branes become superextremal objects~\cite{Basile:2021mkd, Basile:2021ab}, and could render the smeared configuration stable, but this has not been checked quantitatively. 
    \item \textbf{Shrinking the compact $X^5$} in order to avoid the issue altogether. The simplest fully controlled scale-separated examples are perturbatively unstable (see eg. \cite{Aparici:2025kjj}), so it is an open question whether more elaborate ones can be stable enough for brane nucleation to remain the dominant decay channel.
\end{itemize}
 In any case, a systematic computation would require generalised junction conditions of \cite{Charmousis:2005ey}, which hold at arbitrary codimension. In remains future work to fully justify the codimension-one approximation and compute possible corrections to the induced $4d$ gravity near the characteristic energy scales of the compact manifold.
\subsection*{Supersymmetry breaking}
The non-supersymmetric AdS conjecture is in some sense the conceptual backbone of the Dark Bubble, since it is the instability of the non-susy vacuum that forces the brane to nucleate and expand. The construction therefore relies on supersymmetry being genuinely broken, by a controlled amount, in a way that survives quantum corrections, and none of this is fully settled for the type IIB embedding. The relevant order parameter is the extremality of the brane, the departure of its charge-to-tension ratio $Q/\sigma$ from the BPS value of unity, which is also what decides whether the tension is subcritical and hence whether the brane expands at all. It happens that this ratio is the quantity most sensitive to $\alpha'$-corrections, so a configuration that looks non-supersymmetric and subcritical at leading order can have its breaking shifted, or removed altogether, once the corrections are included consistently.
 
These corrections are not under full control. The complete set of $\alpha'$-corrections to the brane action has not been computed, and one currently relies on results that can be argued from S and T duality \cite{Garousi:2010aa}. The single coefficient that contributes in our embedding, multiplying the quadratic extrinsic-curvature terms, rests on properties of these dualities rather than on a direct amplitude computation (Eq.~23 onwards of \cite{Danielsson:2023alz}), and the promotion of the partial derivative to a covariant one in the discussion following Eq.~(30) of the same reference stands on similarly heuristic footing. A genuine string-amplitude computation of the WZ corrections is needed before these steps can be trusted. 

Two further questions remain open even granting the correction to the tension. 
\begin{itemize}
    \item \textbf{How is the brane charge corrected as compared to the tension?} This is in principle the cleanest to address through a dual field theory, where the AdS/CFT dictionary translates the brane charge into data of the gauge theory.
    \item\textbf{Does the 10$\,$d background itself receive corrections?} The nucleation picture rests on a supersymmetry-breaking chemical potential that breaks the conformal symmetry of the dual theory. This drives a field to a non-zero vacuum expectation value, and Higgses the gauge group, with the escape of a single brane from the stack being the gravity-side image of this Higgsing. A clean gravity-side account of how the breaking is realised, and of its $\alpha'$-corrections, would also bear directly on why the tension comes out subcritical. There is reason to expect things to be consistent.
\end{itemize}

  With the breaking switched off the type IIB configuration is supersymmetric and should persist to all orders, so the bulk and brane corrections ought to conspire to cancel in the effective extremality parameter, leaving its deviation from unity fixed by the breaking parameter alone, in this case the angular frequency of the rotation. This is what happens in the constructions of \cite{Basile:2020ab, Basile:2025lek}, whereas the breaking parameter does not appear in the corrections employed in \cite{Danielsson:2023aa, Danielsson:2023alz}, and reconciling the two remains future work.
\subsection*{Localising gravity}
In RS--II the warp factor produces a normalisable graviton zero-mode, and four-dimensional gravity on the brane is simply the dynamics of that mode. The Dark Bubble has no such mode, since the brane is subcritical and expanding, the bulk on the two sides is different, and there is no massless braneworld mode to play the role of the 4$\,$d graviton. Four-dimensional gravity instead has to be induced on the brane at the level of the equations of motion (Section \ref{sec: gravity_and_strings}).

The would be 4$\,$d graviton requires bulk non normalisable modes, such that they give the correct long-distance behaviour and the correct coupling to the brane. There are two proposed ways to obtain such modes:
\begin{itemize}
    \item \textbf{Radially stretched strings.} Strings stretching radially along the AdS direction. These strings can  supply the non-normalisable modes the $4d$ graviton propagator needs in order to have the correct long-distance behaviour, and from the Einstein side they are also what makes the energy density of a massive particle on the brane enter with the right sign. A string stretched along the non-compact AdS direction, however, has a mass of order $L\tau$, which for string-scale tension is of order the Planck mass, so the strings can only represent Planckian objects and not light matter one would want for realistic spectra, e.g. the Standard Model.
    \item There is, however, another way to obtain the same modes. In \cite{Danielsson:2025ffk} it was argued that these can arise instead from imposing \textbf{non-standard boundary conditions} on the bulk fields at a holographic cutoff surface. Rather than the Dirichlet boundary conditions of ordinary AdS/CFT, one imposes mixed conditions at a cutoff boundary, which keep the non-normalisable modes dynamical and tie them to the normalisable ones through a fixed relation. The cutoff here is not a physical brane but only a device for controlling the boundary conditions. With this relation in place, gravity behaves four-dimensionally at scales $\ell > L_{\mathrm{AdS}}$ and crosses over to much weaker, five-dimensional behaviour at $\ell \sim L_{\mathrm{AdS}}$, following the scalings already found in both embeddings. This holds not only for the homogeneous, isotropic radiation and traceless matter studied first \cite{Danielsson:2025ffk}, but also for generic five-dimensional plane waves \cite{Danielsson:2026emdb}.

While the matching condition imposed in \cite{Danielsson:2025ffk} fixes $\Delta\kappa_1=1$, it remains to be understood whether this particular choice of mixed boundary conditions follows from the underlying ten-dimensional theory and whether it ensures a universal gravitational coupling to all matter sectors.

\end{itemize}

\subsection*{Non-abelian gauge fields}
The abelian sector is well understood and gives no trouble. A $U(1)$ gauge field is carried by the DBI part of the $\mathrm{D}3$-brane action, and once its backreaction is accounted for it reproduces ordinary electromagnetism, including the correct radiation energy density, on the induced cosmology (Section \ref{sec: Decorating}). The reason it works is the same sign flip that appears throughout the construction. The gauge field couples to a bulk two-form, and a wave on the brane sources a discontinuity in the bulk field strength that is linear in $F$. This bulk backreaction enters the junction conditions with the opposite sign to the brane contribution and twice its size, so the naive wrong-sign energy density on the brane is overturned and the net $4d$ stress tensor comes out correct.

Non-abelian gauge fields are a different matter, as argued in \cite{Basile:2025lwx}. For an $SU(N)$ field the trace of $F$ vanishes, so the term that sourced the bulk discontinuity linearly in the abelian case is absent. The leading non-vanishing coupling is cubic, of order $\mathrm{Tr}(F^3)$, and hence suppressed by $\alpha'^2$. There is therefore no leading-order bulk backreaction to flip the sign, and the wrong-sign brane contribution survives uncompensated. The gluon energy density couples to the induced gravity with the wrong sign, while the electroweak sector, whose masses come from the Higgs, is unaffected at tree level. This logic, applied to the proton where roughly half the mass is carried by gluons, gives gravitational and inertial masses that differ at order one, a severe violation of the equivalence principle well outside what experiment allows. A resolution would require a different way of coupling worldvolume gauge fields to the induced gravity, one that does not rely on the two-form backreaction and so does not vanish with $\mathrm{Tr}F$. The proposed candidate is the same mixed-boundary-condition mechanism that supplies the graviton modes above. If the non-normalisable modes can be fixed at the holographic cutoff rather than sourced through the bulk two-form, the sign of the source need not be tied to a linear coupling in $F$. The abelian channel, where the gauge field couples through the $B$-field, has been studied in the pp-wave background of \cite{Danielsson:2026emdb}, where this point is discussed. The non-abelian case remains open.

\subsection{Dark Bubbles and the Swampland}

Let us conclude this Section with some general remarks on the Dark Bubble scenario in relation to the Swampland program. The viability of this construction relies heavily on higher-dimensional physics in a way that is not encoded by a standard EFT. On the contrary, both gravity and matter are delocalised. This means that, while Swampland conditions are expected to apply to the bulk theory, \textit{they need not apply to the dark bubble itself}. However, the interplay between the two entails that Swampland conditions do play a role in the dark bubble, albeit somewhat indirectly. Indeed, the dS conjecture \cite{Obied:2018aa} (even in its milder formulation) was a major motivation for other attempts to realise a (quasi-) dS cosmology beyond the standard paradigm of compactifications. An isolated de Sitter bubble approaches the AdS boundary only at infinite wall proper time. The estimate in \cite{Banerjee:2019fzz} concerns bubble collisions and does not by itself establish a bound on the duration of the de Sitter phase of the kind discussed in \cite{Bedroya:2019snp, Dvali:2017eba, Dvali:2018jhn}.

Moreover, the conjectured instability of non-supersymmetric AdS vacua, motivated by the Weak Gravity Conjecture \cite{Ooguri:2017aa}, is central to the dark bubble scenario. From a bottom-up perspective, the kinematic existence of the nucleated branes breaking the higher-form symmetry associated to the flux is consistent with the completeness of charge spectra, the absence of global symmetries and, relatedly, the triviality of cobordism classes \cite{McNamara:2019rup}.

These connections do not seem to extend to the Swampland distance conjecture of \cite{Ooguri:2006in}, at least in its original formulation, since the moduli corresponding to the five internal dimensions beyond $\text{AdS}_5$ are stabilised. 

These general considerations are not restricted to the Dark Bubble, which is a rather complicated dynamical scenario without SUSY, but may also apply to the other braneworld models discussed in this section. It would therefore be natural to begin a systematic investigation of the relation between Swampland conditions and braneworld-like settings, as recently discussed in \cite{Anastasi:2025puv}.

\newpage

%% file: contents/9_conclusions.tex
\section{Conclusions and Outlook}
\label{sec: Conclusions}
\begin{tcolorbox}
    \conclusions
\end{tcolorbox}

We have now come to the end of our cosmic journey. We have encountered branes, bubbles and strings stretching through non-compact extra dimensions. We have seen that, according to the Dark Bubble model, our world could be just a shadow of a higher-dimensional reality, and that gravity as experienced by an observer on the bubble would emerge dynamically from the way the brane is embedded in the higher-dimensional spacetime. 

Before turning to the final conclusions and tentative next steps for this model, let us briefly recap the main highlights of the Dark Bubble.

The motivation for introducing the Dark Bubble stems from the challenging (if not impossible!) task of obtaining metastable---or even unstable---de Sitter vacua from time-independent geometric string compactifications. We started by reviewing the three main foundations of the Dark Bubble in Section \ref{sec: Foundations}: Coleman-de Luccia and Brown-Teitelboim instantons as the basic language for vacuum decay and bubble nucleation; the conceptual connection to Swampland ideas, especially the non-SUSY AdS instability conjecture and its relation to codimension-one branes mediating the decay of these vacua; and the geometrical machinery of hypersurfaces, together with the Gauss-Codazzi and Israel junction equations, required to describe the induced dynamics on the brane. These intertwined ingredients then led us naturally to the simplest Dark Bubble configuration, i.e. that of an expanding brane mediating the decay between two five-dimensional non-SUSY AdS vacua, as discussed in Section \ref{sec: Basic Dark Bubble}. With the appropriate interpretation of scales, we saw that the induced geometry on the four-dimensional hypersurface is that of an accelerated expanding cosmology whenever the brane tension is slightly subcritical ($\sigma\lesssim\sigma_{\rm{cr}}$), the induced 4d energy density being $\Lambda_4\propto\sigma_{\rm{cr}}-\sigma>0$. The smallness of the CC is therefore reinterpreted as the near-criticality of the bubble wall, rather than a fine-tuning problem.

Since explaining the phenomenology of our universe from a higher-dimensional perspective should not just stop at obtaining a positive cosmological constant $\Lambda_{4}$, we then explored in more detail how bulk and brane communicate with each other. This first required us to understand first the peculiar behaviour of gravity in such a construction, as reviewed in Section \ref{sec: gravity_and_strings}. While gravity may at first seem ill-defined in a purely static treatment (ignoring the bulk response to matter on the brane, for example, leads to an energy momentum tensor with the negative sign), this turns out to be an artefact of ignoring the intrinsically dynamical interplay between bulk, boundary and brane. Once the correct boundary conditions and backreaction effects are taken into account, the four-dimensional universe riding on the bubble can be consistently endowed with the familiar energy densities of cosmology, including gravitational waves, electromagnetic radiation, dust and other matter sources, as discussed in Section \ref{sec: Decorating}.

Moreover, given the quantum gravity origin of all the ingredients of the Dark Bubble (strings, branes, etc.), it is crucial to look beyond effective five-dimensional descriptions towards a UV-complete embedding of the model in string theory. In this spirit, in Section \ref{sec: Embedding} we presented explicit stringy realisations of the Dark Bubble, with most detail for the examples in Type IIB and in (the non-SUSY) Type 0'B string theory. While the former deforms a familiar AdS-like setup by breaking supersymmetry softly via a rotating stack of D$3$-branes and gives rise to a perfectly de Sitter cosmology on the brane, the latter starts from an intrinsically non-SUSY background and leads more naturally to a dynamical dark energy component on the bubble's worldvolume. Together with the new proposal of \cite{Menet:2026mle}, these constructions illustrate that the Dark Bubble may arise from genuine string-theoretic dynamics, but a fully controlled and phenomenologically complete embedding is still in progress.

We did not want to end this \textit{invitation} without understanding what makes the Dark Bubble truly special and distinctive from other braneworld constructions proposed over the decades.  Although all these constructions share similar geometric tools and AdS backgrounds, Section \ref{sec: challenges} made clear that the Dark Bubble differs in a key conceptual point: the brane where our universe resides is not placed in a static background but emerges \textbf{dynamically} as the interface mediating the decay between non-SUSY AdS vacua. Moreover, four-dimensional gravity emerges from the intricate interplay between the bulk and the brane. This decay-driven, inside-outside configuration links the model directly to Swampland conjectures about AdS instabilities and Weak Gravity. Furthermore, due to its unique geometrical configuration, it also leads to an inverted hierarchy between four- and five-dimensional gravity that is absent in other setups.

Overall, the Dark Bubble model provides a new route to describe our expanding universe, which allows us to avoid the daunting problems of realising dark energy as a metastable de Sitter vacuum in string compactification. It also offers a useful arena in which to investigate Swampland conditions when neither matter nor gravity are localized in a standard 4d EFT. The WGC and the AdS instability conjecture are crucial motivations for the vacuum decay, but other Swampland conditions may affect the induced cosmology only indirectly through the bulk. A systematic investigation of Swampland conditions is therefore a natural and interesting research direction.

Despite some phenomenological challenges which, to this date, persist in the model (see, for instance, the discussion of non-abelian fields in Section \ref{sec: challenges}), the Dark Bubble offers a phenomenologically viable 4d cosmology endowed with a small and positive cosmological constant. It is possible to recover gravity, matter and radiation on the brane. Fully embedding the Dark Bubble into a UV-complete theory remains an open question at the present moment, but we believe the interested reader will find these unresolved questions not only obstacles, but open directions for doing research.

It is in this spirit that this work is intended: not just as a mere collection of lecture notes, but as a proper \textbf{invitation} to explore, in its full glory, the interplay between vacuum decay, induced gravity on the brane, string dynamics and cosmology that defines the Dark Bubble construction at its core.

\newpage

%% file: contents/appendix_material/app_useful_formulae.tex
\section{Notation Conventions and Useful Formulae}
\label{sec: app_useful}

This appendix will outline the basic notation and conventions used in this work. 

\subsection*{The metric and its coordinates}
The metric can be written in a $X^{M}$-coordinate chart as:
\begin{equation}
    g=g_{MN}(X) \,\,\mathrm{d} X^M \otimes \mathrm{d} X^N,
\end{equation}
with a Lorentzian/Euclidean signature of mostly plus entries
\begin{equation}
    g= \text{diag} (-, +, \cdots, \cdots, +), \qquad \qquad g^{\rm E}= \text{diag} (+, +, \cdots, \cdots, +).
\end{equation}
The determinant of the metric will be represented by $|g| = \mp \det{g}$. As we are going to deal with Lorentzian metrics of different dimensionalities, it could be adequate to specify the index notation used to describe these coordinates. This can be summarised as:
\begin{itemize}
    \item Four-dimensional spacetime coordinates: Latin lower case letters
    \begin{equation}
        \{a, b, c, \cdots\}.
    \end{equation}
    \item Spatial coordinates in three dimensions or more directions:
    \begin{equation}
        \{i, j, k\}.
    \end{equation}    
    \item Five-dimensional spacetime and external coordinates of higher dimensional spaces: Greek lower case letters
    \begin{equation}
        \{\mu, \nu, \gamma\}.
    \end{equation}
    \item Ten or $D$-dimensional spacetime coordinates: Latin capital letters 
    \begin{equation}
        \{M, N, P\}.
    \end{equation}
\end{itemize}
In addition, it could be useful to define how coordinates and/or tensors are represented in different dimensionalities.
\begin{itemize}
    \item Generic coordinates in four or five dimensions are defined as $x$.
    \item Generic coordinates that make reference to induced or internal geometries are indicated with $y$.
    \item Generic coordinates from ten or $D$-dimensions are given by $X$.
    \item Ten or $D$-dimensional non-geometrical tensors (like field strengths) are written with upper and lower case $\mathfrak{GothiC}$ letters. 
\end{itemize}
Finally, it could be convenient to specify the form and signs of the energy-momentum tensor $T_{MN}$. A perfect fluid is described by:
\begin{equation}
    T_{MN} = (\rho + p) u_{M} u_{N} + p \, g_{MN},
\end{equation}
where $u_M = (-N (t), 0, 0, 0)$ is the fluid four-velocity (assuming no relativistic motion of this), and $(\rho, p)$ its energy density and pressure. To easily read the right entries of the energy-momentum tensor, one needs the tensor to have one contravariant index and a covariant one as:
\begin{equation}
    T^{a}_{b} = \begin{pmatrix}-\rho&0&0&0\\0&p&0&0\\0&0&p&0\\0&0&0&p\end{pmatrix},
\end{equation}
where we have a four-dimensional case as an example.

\subsection*{Differential forms}

A $p$-form in a coordinate chart $X^{M}$ is expressed in component as:
\begin{equation}
    \omega^{(p)} = \frac{1}{p!}\omega^{(p)}_{M_{1} \ldots M_{p}}\, \dpar X^{M_{1}}\wedge \ldots \wedge \dpar X^{M_{p}},
\end{equation}
where $\wedge$ is the wedge product. This product gives a $(p+q)$-form of the factors $p$-form and a $q$-form, with $p+q \leq D$, with $D$ the dimensionality of the space on which these forms are defined on. It is defined to be totally antisymmetric and satisfies
\begin{equation}
    \omega^{(p)} \wedge \omega^{(q)}=(-)^{p q} \omega^{(q)} \wedge \omega^{(p)} .
\end{equation}
Continuing with operations on forms, when two $p$-forms of the same rank are contracted, we will use the notation:
\begin{equation}
    \begin{split}
        &|\omega^{(p)}| = \frac{1}{p!} \, \omega_{M_{1} \ldots M_{p}} \, \omega^{M_{1} \ldots M_{p}}.\\
        &|\omega^{(p)}|_{MN} = \frac{1}{(p-1)!} \omega_{M M_{2} \ldots M_{p}} \, \omega_{N}^{M_{2} \ldots M_{p}}.
    \end{split}
\end{equation}
Among the forms, one of the most important ones is the canonical volume form of a manifold $\mathcal{M}$. This tensor is given by the combination of  the Levi-Civita symbol $\epsilon^{(LC)}_{M_{1} \ldots M_{p}}$ and the Jacobian $\sqrt{|g|}$ as:
\begin{equation}
    \label{eq: app_volume form}
    \epsilon_{M_{1} \ldots M_{p}} = \sqrt{|g|}\, \epsilon^{(LC)}_{M_{1} \ldots M_{p}},
\end{equation}
where
\begin{equation}
    \epsilon^{(LC)}_{M_1 M_2 \ldots M_D}= \begin{cases}+1 & \text { if } M_1 M_2 \ldots M_D \text { is even permutation of } 01 \ldots D, \\ -1 & \text { if } M_1 M_2 \ldots M_D \text { is odd permutation of } 01 \ldots D, \\ 0 & \text { else }.\end{cases}
\end{equation}
This tensor allows us to define the \textbf{Hodge} operator as:
\begin{equation}
    \star\left(\mathrm{d} X^{M_1} \wedge \ldots \wedge \mathrm{d} X^{M_p}\right)=\frac{1}{(D-p) !} \epsilon_{N_1 \ldots N_{D-p}}{ }^{M_1 \ldots M_p} \mathrm{d} X^{N_1} \wedge \ldots \wedge \mathrm{d} X^{N_{D-p}}.
\end{equation}
Finally, we define the exterior derivative $\mathrm{d}$ as a linear map from $p$-forms to $(p+1)$-forms of the form:
\begin{equation}
    \mathrm{d} \omega^{(p)}=\frac{1}{p !} \partial^{}_{[N} \omega_{M_1 \ldots M_p]}^{(p)} \mathrm{d} X^N \wedge \mathrm{d} X^{M_1} \wedge \ldots \wedge \mathrm{d} X^{M_p} .
\end{equation}

\subsection*{Hypergeometric functions and Chebyshev polynomials}
Hypergeometric differential equations are of the form:
\begin{equation}\label{eq: app_hyper_diff}
    z(1-z) \frac{d^2 w}{d z^2}+[c-(a+b+1) z] \frac{d w}{d z}-a b w=0,
\end{equation}
with three singular points at $z = \{0, 1, \infty\}$. Solutions are given by hypergeometric functions as:
\begin{equation}\label{eq: app_hyper_func}
    _{2}F_{1}(a, b, c; z) = 
    \sum_{n=0}^{\infty} \frac{(a)_n(b)_n}{(c)_n} \frac{z^n}{n !}=1+\frac{a b}{c} \frac{z}{1 !}+\frac{a(a+1) b(b+1)}{c(c+1)} \frac{z^2}{2 !}+\cdots
\end{equation}
When $b = -a$, with $a \in \mathbb{Z}$ and $c = 1/2$, Eq. (\ref{eq: app_hyper_func}) can be expressed as:
\begin{equation}
    _{2}F_{1}(a, -a, 1/2; z) = T_{n} \left(1- 2z\right).
\end{equation}
Here $T_{n}(x)$ represents the Chebyshev polynomial of first kind, given by:
\begin{equation}\label{eq: app_chevy_1}
    T_{n}(x) = \cos \left(n \arccos (x)\right),
\end{equation}
and second kind $U_{n}(x)$:
\begin{equation}\label{eq: app_chevy_2}
    U_{n}(x)^{2} = \frac{T_{n+1}(x)^{2} - 1}{x^{2}-1}.
\end{equation}

\subsection*{Vector and tensor spherical harmonic decomposition}
Our dear reader is probably aware of the joy and relief that scalar spherical harmonics provide. This celebration can be continued with the decomposition of vectors and tensors in such a delightful basis. We will not explictly describe each of its components in this section (see \cite{Lindblom:2017maa}). Here we will only present its basic properties.

The spatial geometry is that of $S^{3}$ 

\begin{equation}
    V^a=g^{a b} \sum_{k=k_{\min }^{}}^{\infty} \sum_{\ell=\ell_{\min }^{}}^k \sum_{m=-\ell}^{\ell} V^{k \ell m} Y_{(1)b}^{k \ell m},
\end{equation}
where $V_{}^{k \ell m}$ is a Fourier coefficients with time dependence.  $Y_{b}^{k \ell m}$ is the spherical harmonic part, that can be composed in three different ways. For convenience, we will only show here the first way in Lindblom's paper \cite{Lindblom:2017maa}.
\begin{equation}
    Y_{(1) a}^{k \ell m}=\frac{1}{\sqrt{\ell(\ell+1)}} \epsilon_a{ }^{b c} \nabla_b Y^{k \ell m} \nabla_c \cos \gamma,
\end{equation}
where $\epsilon_a{ }^{b c}$ is the full antisymmetric tensor volume and $\nabla$ the covariant derivative with respect to $S^{3}$ geometry. This harmonic decomposition satisfies the following eigenvalue relation and divergence identity:
\begin{equation}
    \begin{split}
        \nabla^b \nabla_b Y_{(1) a}^{k \ell m}&= 1-k(k+2) Y_{(1) a}^{k \ell m},\\
        \nabla^{a} Y^{klm}_{(1)a} &=0.
    \end{split}
\end{equation}
\textbf{Tensors} allow for richer and more involved compositions (up to five different ways). In this thesis we will only present the fourth one from Lindblom:
\begin{equation}
    T_{ab}=g^{a b} \sum_{k=k_{\min }^{}}^{\infty} \sum_{\ell=\ell_{\min }^{}}^k \sum_{m=-\ell}^{\ell} T^{k \ell m} Y_{(4)ab}^{k \ell m},
\end{equation}
where
\small
\begin{equation}
    \begin{split}
        Y_{(4) a b}^{k \ell m}= &\sqrt{\frac{(\ell-1)(\ell+2)}{2 k(k+2)}}\left\{\frac{1}{2} E^{k \ell}\left(\nabla_a F_b^{\ell m}+\nabla_b F_a^{\ell m}\right)\right. \\
        & \left.\quad+\csc ^2 \gamma\left[\frac{1}{2}(\ell-1) \cos \gamma E^{k \ell}+C^{k \ell}\right]\left(F_a^{\ell m} \nabla_b \cos \gamma+F_b^{\ell m} \nabla_a \cos \gamma\right)\right\}.
    \end{split}
\end{equation}
\normalsize
The quantity $E^{k \ell}$ is given by:
\begin{equation}
    E^{\ell \ell}(\gamma)=-\frac{2 \cos \gamma}{\ell-1} C^{\ell \ell}(\gamma),
\end{equation}
if $k = \ell$. For $k > \ell$:
\small
\begin{equation}
    E^{k \ell}(\gamma)=-\frac{2(k+2) \cos \gamma}{(\ell-1)(\ell+2)} C^{k \ell}(\gamma)+\frac{2 \sqrt{(k+1)(k-\ell)(k+\ell+1)}}{(\ell-1)(\ell+2) \sqrt{k}} C^{k-1 \ell}(\gamma),
\end{equation}
\normalsize
where $C^{k \ell}$ are Gegenbauer polynomials \cite{Lindblom:2017maa}. Finally, $F_a^{\ell m}$ is:
\begin{equation}
F_a^{\ell m} =\frac{1}{\sqrt{\ell(\ell+1)}} \epsilon_a{ }^{b c} \nabla_b\left(\sin ^{\ell} \gamma Y^{\ell m}\right) \nabla_c \cos \gamma,
\end{equation}
As harmonic functions, they satisfy the following relationships (the eigenvalue, divergence and traceless equations):
\begin{equation}
    \begin{split}
        \nabla^c \nabla_c Y_{(4) ab}^{k \ell m}&= 2-k(k+2) Y_{(4) ab}^{k \ell m},\\
        \nabla^{a} Y^{klm}_{(4)ab} &=0,\\
        g^{ab} Y^{klm}_{(4)ab}&=0.
    \end{split}
\end{equation}

\subsection*{Isotropy and homogeneity}
To integrate over all possibles phases of a wave (e.g. in chapter \ref{sec: Decorating}).
\begin{equation}\label{eq: app_integrate_phases}
    \langle T^{i}_{\:\:j}\rangle = \lim_{L\rightarrow \infty} \left(\tfrac{1}{L}\int_{1}^{L}\dpar \theta\,T^{i}_{\:\:j} \,\right).
\end{equation}
To isotropise:
\begin{equation}\label{eq: app_isotropise}
    \langle T^{i}_{\:\:j}\rangle_{\rm Total} = \tfrac{1}{3} \left(\langle T^{i}_{\:\:j}\rangle_{\theta_{1}} +  \langle T^{i}_{\:\:j}\rangle_{\theta_{2}} +  \langle T^{i}_{\:\:j}\rangle_{\theta_{3}}\right)
\end{equation}
\subsection*{Some Riemannian geometry relations}
\begin{equation}\label{eq: app_commute}
    \left[\nabla_{a}\, ,\nabla_{b}\right]X^{cd} = R^{c}_{\:\:\:iab}\, X^{id} +R^{d}_{\:\:\:jab}\, X^{dj}
\end{equation}
\begin{equation}\label{eq: app_divergence}
    \nabla_a v^a=\frac{1}{\sqrt{|g|}} \partial_a\left(\sqrt{|g|} v^a\right)
\end{equation}